\providecommand{\columnwiselinenumbersfalse}{}
\providecommand{\runningpagewiselinenumbers}{}
\providecommand{\linenumbers}{}

\documentclass[desactivate]{aa}  

\usepackage{amsmath}
\usepackage{graphicx}
\usepackage{txfonts}
\usepackage{ulem}
\usepackage{color}
\usepackage{hyperref}

\begin{document}

   \title{Average solar active region}
   \subtitle{II. Extrapolated magnetic field and response of the atmosphere}

    \author{
        Michal {\v S}vanda\inst{1, 2}\corrauth{svanda@asu.cas.cz}
        \and Alena Zemanov\'a\inst{1}\email{zemanova@asu.cas.cz}
        \and Iulia Chifu\inst{3}\email{iulia.chifu@uni-goettingen.de}
        \and Nazaret Bello Gonz\'alez\inst{4}\email{nbello@leibniz-kis.de}
    }

    \institute{
        Astronomical Institute of the Czech Academy of Sciences, Fri\v{c}ova 298, CZ-25165, Ond{\v r}ejov, Czech Republic
        \and Astronomical Institute, Faculty of Mathematics and Physics, Charles University, V Hole\v{s}ovi\v{c}k\'ach 2, CZ-18200, Prague, Czech Republic
        \and Institute for Astrophysics and Geophysics, Friedrich-Hund-Platz 1, 37077 G\"ottingen, Germany
        \and Institut f{\"u}r Sonnenphysik (KIS), Georges-K\"ohler-Allee 401A, D-79110 Freiburg im Breisgau, Germany
	}
   \date{Received \,--\,; accepted \,--\,}

 
  \abstract
{Solar active regions (ARs) are the main sites of concentrated magnetic energy and enhanced atmospheric emission, yet their three-dimensional coronal magnetic field cannot routinely be measured directly. Ensemble averaging suppresses individual variability and reveals systematic properties common to bipolar ARs.}
{We investigate the three-dimensional magnetic structure and atmospheric response of an average bipolar AR during flux emergence and up to the time of maximum magnetic flux, focusing on the coronal field geometry, its free-energy content and electric currents, and their relation to the atmospheric thermal structure.}
{We applied nonlinear force-free field extrapolations to spatially and temporally normalised vector magnetograms of an ensemble-averaged AR. We also analysed eight AIA UV and EUV passbands and reconstructed differential emission measures (DEMs) from six coronal channels.}
{The extrapolated field emerges in a nearly vertical configuration and opens into funnels above both polarities, expanding in both horizontal directions. The free-energy fraction stays within 5--8\% throughout the emergence; the total electric current rises gradually throughout the evolution. The bimodal DEM evolves towards a broader temperature distribution with increasing amounts of hot plasma. The hottest plasma is concentrated above the polarity inversion line, whereas cooler plasma occupies the regions above the magnetic polarities and the expanding funnels.}
{The average AR field is close to potential, suggesting that most free magnetic energy in individual ARs resides in smaller-scale structures suppressed by ensemble averaging. The total unsigned electric current, the free magnetic energy, and the light curves of the hotter coronal channels all share a two-phase temporal evolution -- a steep rise during the first third of the emergence phase and a shallower growth afterwards -- consistent with a common dependence on the unsigned magnetic flux rather than demonstrating a direct causal link to coronal heating.}


   \maketitle

\section{Introduction}

Solar active regions (ARs) are the primary sites of magnetic flux concentration in the solar
atmosphere and the principal drivers of solar activity across all timescales. Their formation
is understood in terms of the emergence of a magnetic flux tube from the deep convection
zone: as the tube rises buoyantly it is fragmented and randomised by convective buffeting, so
that each individual AR carries a unique imprint of these turbulent interactions superimposed
on an underlying, largely coherent bipolar structure~\citep{2025A&A...700A..40S}. By
ensemble-averaging a sample of bipolar ARs observed with the Helioseismic and Magnetic
Imager~(HMI) and the Atmospheric Imaging Assembly~(AIA) aboard the Solar Dynamics
Observatory~(SDO), the random component introduced by convection can be suppressed,
revealing the systematic evolutionary pattern common to bipolar sunspot groups and providing
direct support for their scale-invariant character. The present study extends that photospheric
investigation to the overlying atmosphere, focusing on the structure of the atmospheric magnetic field and the coronal and transition-region
response of the average AR as seen in the extreme-ultraviolet~(EUV).

The coronal plasma above an AR is maintained at temperatures far exceeding those of the
quiet Sun. While the general solar corona reaches temperatures of order~$1$~MK, EUV and
X-ray observations reveal that the cores of active regions\,--\,where the magnetic field is
strongest\,--\,harbour plasma at temperatures of~$5$~MK and above, confined within closed
coronal loops~\citep{2012ApJ...750L..10T, 2010LRSP....7....5R}. The increased radiative
output of AR corona compared to the quiet Sun reflects the strong dependence of coronal
heating on the local magnetic field~\citep{2001SoPh..203...71G}: the energy density stored in
the magnetic field exceeds the thermal, gravitational, and kinetic energy densities by at least
three orders of magnitude throughout the low-$\beta$ coronal environment above an AR,
placing the coronal plasma in a magnetically dominated regime in which the Lorentz force
effectively vanishes under equilibrium conditions~\citep{2000JGR...10523153F}.

During the earliest phases of AR formation, energy is released through the rapid
reconfiguration of the surface magnetic field, with simultaneous flux emergence and
cancellation heating the local plasma~\citep{2011ApJ...726...12E}. However, the active
corona persists for days to weeks after the peak of emergence~\citep{2014ApJ...783...12U},
far longer than can be explained by a single burst of energy input. The most widely discussed
class of mechanisms invokes impulsive, small-scale energy releases driven by the ongoing
evolution of the photospheric field. In particular, intermittent coronal brightenings in
active-region loops have been observed to follow the cancellation of photospheric magnetic
flux, suggesting that small-scale reconnection events\,--\,including nanoflares\,--\,driven by flux
cancellation contribute substantially to sustained coronal
heating~\citep{2018A&A...615A..84C}. On larger scales, random footpoint motions in the
photosphere can braid the coronal magnetic field, storing free energy in the form of
field-aligned electric currents that are subsequently dissipated when regions of
oppositely-directed field are brought into close proximity~\citep{2014ApJ...780..102T}.

At coronal heights, the magnetic field evolves quasi-statically in response to the slow
($\lesssim$~few km\,s$^{-1}$) motions of its photospheric footpoints, because the coronal
Alfv\'en speed ($\sim 10^{3}$~km\,s$^{-1}$) is vastly larger than those driving velocities.
The field therefore passes through a succession of near-equilibrium states, departing from
them\,--\,sometimes violently, in the form of flares or coronal mass ejections\,--\,only when the
accumulated free energy constitutes a sufficient energy reservoir: for a C-class flare to occur, the free magnetic energy must be at least $\sim 10^{24}$~J; M- and X-class events require at least an
order of magnitude more, and the total free energy released in large events amounts to
approximately $60\pm26$\% of the pre-flare free-energy budget, with the remainder retained
in the corona~\citep{2022ApJ...924..143L}. Studying 21 erupting and confined X-class
flares, \cite{2022ApJ...924..143L} found that on average both magnetic energy and helicity
decreased in both photospheric and coronal measures, persisting for a few hours after
eruptions. No clear changes, notably in relative helicity, were registered for confined events.
On longer timescales (event time $+12$~hr), replenishment of free magnetic energy and
helicity to near pre-event levels was observed for eruptive events.

The three-dimensional magnetic field structure above the photosphere cannot yet be measured
directly in routine observations. Determining the field in the chromosphere, transition region,
and corona requires measuring and interpreting the polarisation signals introduced by the
Hanle and Zeeman effects in spectral line radiation, which demands EUV spectropolarimetry
at sensitivity levels only now becoming accessible~\citep{2022ARA&A..60..415T}. In
practice the coronal field can be inferred through nonlinear force-free field~(NLFFF)
extrapolations anchored in photospheric vector
magnetograms~\citep{2021LRSP...18....1W}, with the resulting field-line geometries
validated by comparison with the spatial morphology of EUV coronal loops observed by AIA.

Building on the photospheric characterisation of \citet{2025A&A...700A..40S}, we apply
NLFFF extrapolation to the time sequence of HMI vector magnetograms defining the average
AR, and compare the extrapolated magnetic field with the multi-wavelength EUV emission
maps derived from AIA. Our goal is to characterise the typical behaviour of the coronal
magnetic field\,--\,its geometry, free-energy content, and spatial distribution\,--\,as the average
AR evolves from emergence through peak flux to decay.

\section{Data and method}

The sample was built from archival HMI \citep{2012SoPh..275..207S,2012SoPh..275..229S}
and AIA \citep{2012SoPh..275...17L} data downloaded from the Joint Science Operations
Center\footnote{\url{jsoc.stanford.edu}} archive as spatially limited patches around selected
ARs, mapped into Postel's azimuthal equidistant projection at a 12-minute cadence to
minimise geometrical distortion. We also utilised surface flows computed by the local
correlation tracking technique \citep[LCT;][]{1986ApOpt..25..392N, pyflowmaps} from HMI
intensitygrams. For details of the methodology, see \cite{2025A&A...700A..40S}.

Only bipolar ARs with clearly separated polarities, sunspots in both polarities, and emergence
within 60\degr{} of the central meridian were included, with a preference for the eastern
hemisphere to ensure the time series was limited by the AR's own evolution rather than by
solar rotation. We identified 36 suitable active regions observed in 2010--2024 in a clean sample without contamination by neighbouring magnetic field.
Of the 36 regions, 17 were in the northern hemisphere and 19 in the southern. All were remapped to the northern-hemisphere convention of cycle~25; 
a sample without a significant prevalence of one hemisphere is needed to ensure that the average helicity is not biased.

Because individual ARs differ in spatial extent and evolutionary duration, a normalisation
step was required before stacking so that common features would not average out \citep[for
details see][]{2025A&A...700A..40S}. The normalisation was done both in space and time for
each individual AR in the sample. The spatial normalisation was based on determined
positions of the leading and trailing polarities. Polarity positions were identified in two
stages. First, an automatic peak-detection routine from SciKit \citep{2014PeerJ...2..453V}
was applied separately to the time-averaged vertical magnetic field $B_Z$ (thresholded at
20~G) and to the time-averaged intensitygram. The peaks detected independently in both
averaged observables were paired so that the peak in intensity (representing the sunspot
location) was identified with a peak in the vertical magnetic field, one for each magnetic
polarity. Average polarity boundaries were then determined using a flood-filling algorithm
\citep{Heckbert1990} applied to the masked average magnetogram. In the second stage, the
flux-weighted barycentres of both magnetic polarities were computed in each frame using the
averaged polarity masks, fine-tuned automatically per frame. These barycentre time-series
provided a continuous robust representative of each polarity position throughout the
evolution. Spatial normalisation was performed using an affine transform that mapped each
AR onto a predefined coordinate grid in which the two polarity barycentres lay at fixed
east--west positions symmetrically about the frame centre. Vector fields were transformed
consistently as vectors, and directional and signed observables (LCT flows, line-of-sight and
vector magnetic field) were adjusted so that all ARs were treated as if located on the
northern hemisphere in cycle~25, with the leading polarity always negative.

The temporal normalisation was achieved by fitting a three-segment broken line to the total
magnetic flux evolution curve between the first frame and the flux maximum: the first break
point, marking the onset of the steep flux increase, was defined as normalised time $T=0$,
and the flux maximum as $T=1$. Each AR's time axis was then linearly rescaled to this
normalised grid, and the spatially normalised frames were interpolated onto a common
normalised time axis spanning $T=-0.5$ to $T=+2.0$. 

After normalisation, arithmetic averages (medians in the case of AIA observables) of all observables were computed across the full
sample. The analysis was focused on $T \in \langle 0, 1.1\rangle$, where full sample
coverage was secured. The resulting average AR had a mean polarity separation of
approximately 70~Mm (corresponding to 1.0 in normalised units) at flux maximum and a mean emergence duration of 3.50~days
(standard deviation 1.21~days), consistent with prior studies. The sample of ARs extended
over $\pm 25$~degrees in latitude.

In the current study, we included all observables from AIA, incorporated the extrapolation of
the magnetic field to chromospheric and low-coronal heights, and inverted AIA measurements
for the differential emission measure (DEM), focusing on the typical atmospheric behaviour
of the average bipolar magnetic region. The features seen in the averaged images are consequence of the averaging and their connection to the real phenomena occurring on the Sun may be ambiguous. To emphasise this fact we occasionally use the prefix ``pseudo''. 

\subsection{NLFFF extrapolations}
\label{subsec:NLFFF}

We modelled the magnetic field of the average active region (hereafter ``AAR'') from the photosphere to the low
corona using the nonlinear force-free field extrapolation method. Modelling the coronal
magnetic field is feasible under the assumption that the solar corona is magnetically
dominated. The plasma-$\beta$ model presented by \cite{2001SoPh..203...71G} demonstrates
that, in the corona, the magnetic energy density exceeds the thermal, gravitational, and 
kinetic energy densities by orders of magnitude, so that the Lorentz force dominates 
the momentum balance. In addition, the kinematic ram pressure associated with plasma flows is
considered negligible \citep{2012LRSP....9....5W}. Under the force-free assumption the
Lorentz force vanishes and the field must fulfil
\begin{equation*}
\mathbf{j} \times \mathbf{B} = 0 \ \text{and}\  \nabla \cdot \mathbf{B} = 0.
\end{equation*}

\cite{WheatlandEtal2000} introduced an optimisation-based approach for solving the
force-free magnetic field equations, subsequently implemented and further developed by
\cite{Wiegelmann04} and \cite{Wiegelmann10}. We use a reimplementation of this method \citep{svanda_2026_nlfff} for a general use in
which the cost functional is modified as described below to (optionally) account also for peculiarities connected with the
ensemble averaged magnetograms. The method requires
observations of all three magnetic field components at the lower boundary as input
conditions and minimises the scalar cost functional
\begin{equation}
  {\cal L}_{\mathrm{tot}} = {\cal L}_\textit{1} + \lambda_d\,{\cal L}_\textit{2} + \nu\,{\cal L}_\textit{3},
  \label{Ltot}
\end{equation}
where
\begin{gather}
  {\cal L}_\textit{1}=\int_V w\,g(z)\,\frac{|(\nabla \times \mathbf{B}) \times
    \mathbf{B}|^2}{B^2} \;d^3r,
  \label{L1}\\
  {\cal L}_\textit{2}=\int_V w\, |\nabla \cdot \mathbf{B}|^2 \;d^3r,
  \label{L2}\\
  {\cal L}_\textit{3}= \sum_{(x,y)\in S} m(x,y)\,
           \big|\mathbf{B}(x,y,0)-\mathbf{B}_{\mathrm{obs}}(x,y)\big|^2 ,
  \label{L3}
\end{gather}
where $w$ is the weight function, $g(z)$ allows for the relaxation of the force-free constraint in the near-photospheric
layers, and $m$ masks only those points in the field of view that belong to the initial magnetogram. 
The functional is evaluated on the computational grid in dimensionless units, and the
volume integrals are evaluated as sums over the grid points. The
term ${\cal L}_\textit{3}$ is a sum over the grid points $S$ of the lower boundary. The functional is minimised
by a steepest-descent iteration with an adaptive step size \citep{WheatlandEtal2000}, using
the exact gradient of the discretised functional.

The computational box has an inner physical domain surrounded by a buffer zone at the top
and lateral boundaries, 40 grid points wide on the finest grid. The weight function $w$
equals unity in the physical domain and decreases to zero across the buffer zone following
a cosine profile \citep[see][]{Wiegelmann04}, so that the field on the top and lateral
boundaries, which is kept fixed at the initial potential field, has only a limited
influence on the solution in the physical domain. The force-free and divergence-free
conditions are satisfied when the first two terms (Eqs.~\ref{L1} and \ref{L2}) are
minimised to zero.

In contrast to the standard formulation, the force-free term (Eq.~\ref{L1}) contains an
additional height-dependent weight,
\begin{equation}
  g(z)=
  \begin{cases}
    g_0+(1-g_0)\,\dfrac{1}{2}\left[1-\cos\left(\dfrac{\pi z}{z_L}\right)\right], & z<z_L,\\[6pt]
    1, & z\ge z_L,
  \end{cases}
  \label{gz}
\end{equation}
with $g_0=0.1$ and $z_L=2$~Mm, which roughly corresponds to the boundary of the chromosphere. The photosphere and the low chromosphere are not force-free,
because the plasma $\beta$ is of order unity there, and the observed photospheric field is
in general not compatible with a force-free field above it. The reduced weight in the
lowest 2~Mm allows the Lorentz forces required by the boundary data to reside in this layer
instead of being removed by modifying the boundary data, whereas force-freeness is enforced
with full weight above it. The divergence term (Eq.~\ref{L2}) keeps its full weight at all heights.

The divergence term is weighted by $\lambda_d$ in (\ref{Ltot}) and we chose $\lambda_d=30$. This value is 
a result of several trial-and-error tests while observing the solenoidality of the resulting field. For a weak divergence
penalty the optimisation can reduce the force-free term by weakening the field through a
non-solenoidal component, which leads to solutions whose magnetic energy is below that of
the potential field; the stronger penalty suppresses this behaviour.

The third term (Eq.~\ref{L3}) measures the difference between the observed
($\mathbf{B}_{\rm obs}$) and modelled magnetic field at the lower boundary.
The vertical component $B_Z$ at the lower boundary is fixed to the observed values during
the whole iteration, and only the horizontal components are allowed to depart from the
observations. The Lagrangian multiplier $\nu$ in (\ref{Ltot}) controls how tightly the lower boundary of
the model is tied to the data. For large $\nu$ the model boundary follows the observations
closely at the expense of larger residual forces in the layers above, because the
photospheric field is not force-free; for small $\nu$ the boundary relaxes towards a state
compatible with the force-free model in the volume and the departures from the observed
field grow. We adopted $\nu=1$, with which the modelled horizontal field at the lower
boundary differs from the observed one by a few gauss (rms), below the measurement noise.
The mask $m$ equals unity within the observed field of view. Before the extrapolation the
magnetogram was embedded in a margin of 32 pixels on each side, in which the observed
field decreases smoothly to zero and the net magnetic flux is balanced by a compensating
ring of vertical field; $m=0$ in this margin, so that the horizontal field there is not
constrained. The observed data themselves were not modified: neither the usual
preprocessing of the photospheric vector field \citep{2006SoPh..233..215W} nor any rescaling to balance the magnetic
flux was applied. In the
ideal case all terms vanish simultaneously, but when photospheric observations are used
as boundary conditions the NLFFF assumptions are not strictly satisfied, so finite
residuals remain in each term.

For the NLFFF modelling, we used the vector components of the photospheric magnetic field
derived from HMI observations of each individual active region via a Milne-Eddington
inversion implemented by the Very Fast Inversion of the Stokes Vector
\citep[VFISV;][]{2011SoPh..273..267B} pipeline within JSOC. The components (radial
$B_\mathrm{r}$, transverse $B_\mathrm{t}$, and longitudinal $B_\mathrm{p}$) were mapped
to Postel-projected frames and processed to yield the normalised average components $B_X$,
$B_Y$, and $B_Z$.

The NLFFF extrapolations were performed using a multi-scale approach. On the coarsest
grid of $96 \times 96 \times 48$ points, the initial condition was a potential field derived
from the radial component ($B_Z$) of the HMI photospheric magnetic field. At each
successive refinement level, the solution was interpolated onto the next finer grid and used
as the initial condition for the subsequent extrapolation, doubling the resolution each time.
The final model was obtained on a grid of $768 \times 768 \times 384$ points.

The NLFFF reconstructions were computed iteratively until the magnetic field $\mathbf{B}$
relaxed toward a force-free equilibrium state. The computational domain extended over the height range $0-1.5$ in the normalised $Z$
coordinate (corresponding to 105~Mm), with a spatial resolution of approximately 0.27~Mm per grid cell.

The NLFFF extrapolation is an ill-posed and ill-conditioned problem, as uncertainties in the
boundary conditions amplify with increasing height. Furthermore, the force-free assumption
is only partially satisfied in the photosphere and chromosphere, while it holds more
accurately in the corona. The NLFFF approach consequently describes only the magnetic field configuration, without accounting for plasma thermodynamics or dynamic effects.
The extrapolations cover normalised times $T = -0.5$ to $T = 1.5$.

The free magnetic energy is evaluated with respect to a potential field computed in the same computational box from the vertical 
component $B_Z$ at the lower boundary which has the same normal components on all the sides of the computational box as the NLFFF
magnetic-field model. 

The quality of the resulting models is assessed in Appendix~\ref{app:benchmarks}, following recipes
from other comparative studies such as by \cite{2015ApJ...811..107D}. The fields are solenoidal to the accuracy
of the grid, but they are not strictly force-free. The averaged photospheric boundary data
are far from being compatible with a force-free field, so that substantial residual Lorentz
forces remain in the volume (see Fig.~\ref{fig:b0}) and the electric currents are poorly aligned with the magnetic field (see Tables~\ref{tab:sigma} and \ref{tab:sigma_bins}). We therefore keep the term NLFFF for the method, and we treat its results as
divergence-free models of the field that reproduce the observed lower boundary and are
relaxed towards a force-free state as far as the data permit. This must be kept in
mind when interpreting the electric currents and the free energy.

\section{Differential Emission Measure inversions}
\label{sec:DEM_inv}

The EUV radiation from the optically thin solar corona and transition region can be written as
\begin{equation}
 {I_{ji}} = \frac{1}{4\pi} \int_h G_{ji}(n_{\rm e},\,\Theta)\,n_{\rm e}^2\,dh ,
\end{equation}
where $i$ and $j$ label the lower and upper atomic energy levels of the electronic transition producing the optically thin spectral line (the emission is produced by the $j\to i$ de-excitation). $h$ is the coordinate along the line of sight, and $G_{ji}(n_{\rm e},\,\Theta)$ is the line contribution function; $n_{\rm e}$ is the
electron density, and $\Theta$ is the temperature. The contribution function includes atomic data
such as element abundances, ionisation fractions, line emissivities, and hydrogen $n_{\rm H}$
and electron $n_{\rm e}$ number densities \citep{2018LRSP...15....5D, 2011ApJ...730...85B}.
Assuming a unique relationship between $n_{\rm e}$ and $\Theta$ and neglecting density
effects, this simplifies to
\begin{equation}
 {I_{ji}} = \int_\Theta G_{ji}(\Theta)\, {\rm DEM}(\Theta)\,d\Theta,
\end{equation}
where the column differential emission measure is defined as
\begin{equation}
    {\rm DEM}(\Theta) = n_{\rm e}^2 \frac{dh}{d\Theta} \quad [\mathrm{cm}^{-5}\,\mathrm{K}^{-1}].
\end{equation}
Thus ${\rm DEM}(\Theta)$ indicates the amount of plasma along the line of sight that
emits within the temperature interval $[\Theta,\,\Theta + \Delta\Theta]$
\citep{2018LRSP...15....5D}.

For imaging observations through broadband filters such as the six SDO/AIA coronal
channels, the signal $g_c$ in the $c$-th channel is related to the DEM by
\begin{equation}
    g_c = \int_\Theta K_c(\Theta)\,{\rm DEM}(\Theta)\,d\Theta + \delta g_c,
\end{equation}
where $K_c(\Theta)$ is the temperature response function \citep{2012SoPh..275...41B} and
$\delta g_c$ is the measurement uncertainty. The response function is
\begin{equation}
    K_c (\Theta)= \int_\lambda G_\lambda(\lambda,\,\Theta)\,R_c(\lambda)\,d\lambda,
\end{equation}
where $G_\lambda(\lambda,\Theta)$ is the spectral contribution function \citep{2011A&A...535A..46D} and
$R_c(\lambda)$ the instrument wavelength response.

Inverting this set of Fredholm equations of the first kind \citep{1976A&A....49..239C} is
an ill-posed problem: the solution may not be unique and can be unstable, with small changes
in $g_c$ producing large changes in ${\rm DEM}(\Theta)$
\citep{1976A&A....49..239C,1997ApJ...475..275J}. Methods proposed in the literature
include iterative \citep{1980SoPh...67..285S, 2019SoPh..294..135M}, probabilistic
\citep{1998ApJ...503..450K, 2010A&A...523A..44G}, regularisation-based
\citep{2012A&A...539A.146H, 2023A&A...672A.120M}, and sparsity-based
\citep{2015ApJ...807..143C} approaches; \cite{2015SoPh..290.2733A} compared several
forward-fitting methods on synthetic models.

Here we used the Python implementation by
I.~G.~Hannah\footnote{\url{https://github.com/ianan/demreg/tree/master}}, based on
\citet{2012A&A...539A.146H} and the optimised pixel-by-pixel extension of
\citet{2013A&A...553A..10H}, the latter capable of computing tens of thousands of DEMs per
second. The regularised inversion of \citet{2012A&A...539A.146H} introduces an additional
smoothness constraint to limit noise amplification and implements General Singular Value
Decomposition. Besides being computationally fast, it naturally provides vertical (amplitude)
and horizontal (temperature resolution) error bars on the solution.

\begin{figure*}[!ht]
    \includegraphics[width=0.33\textwidth]{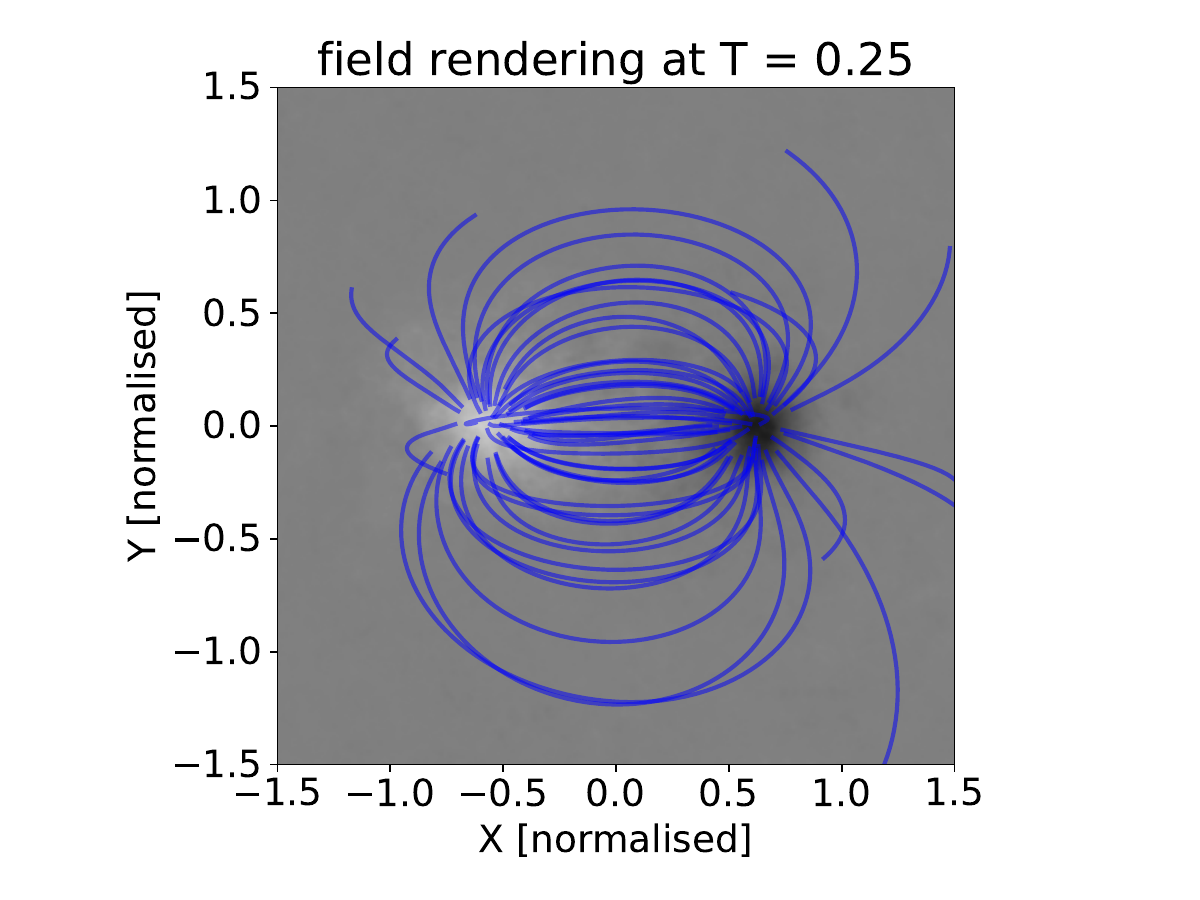}
    \includegraphics[width=0.33\textwidth]{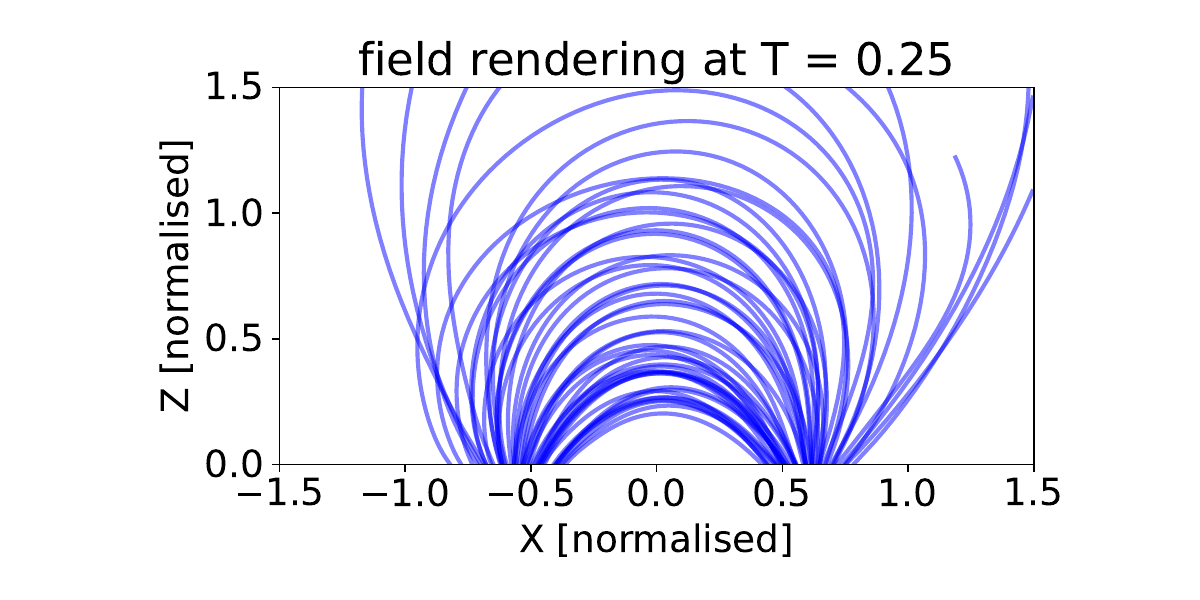}
    \includegraphics[width=0.33\textwidth]{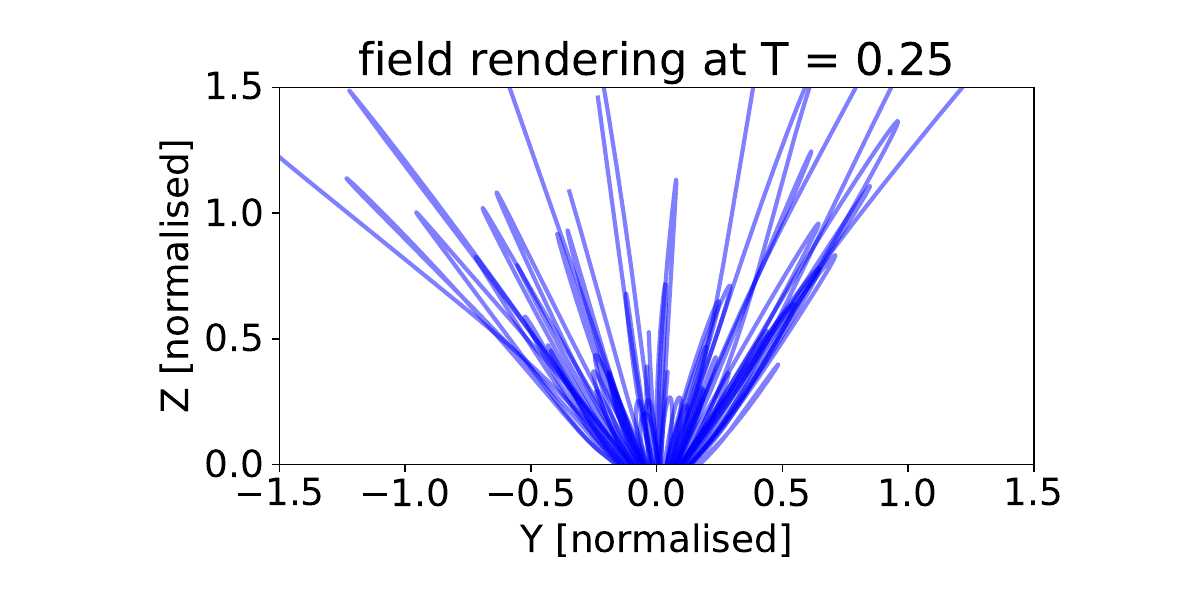}\\
    \includegraphics[width=0.33\textwidth]{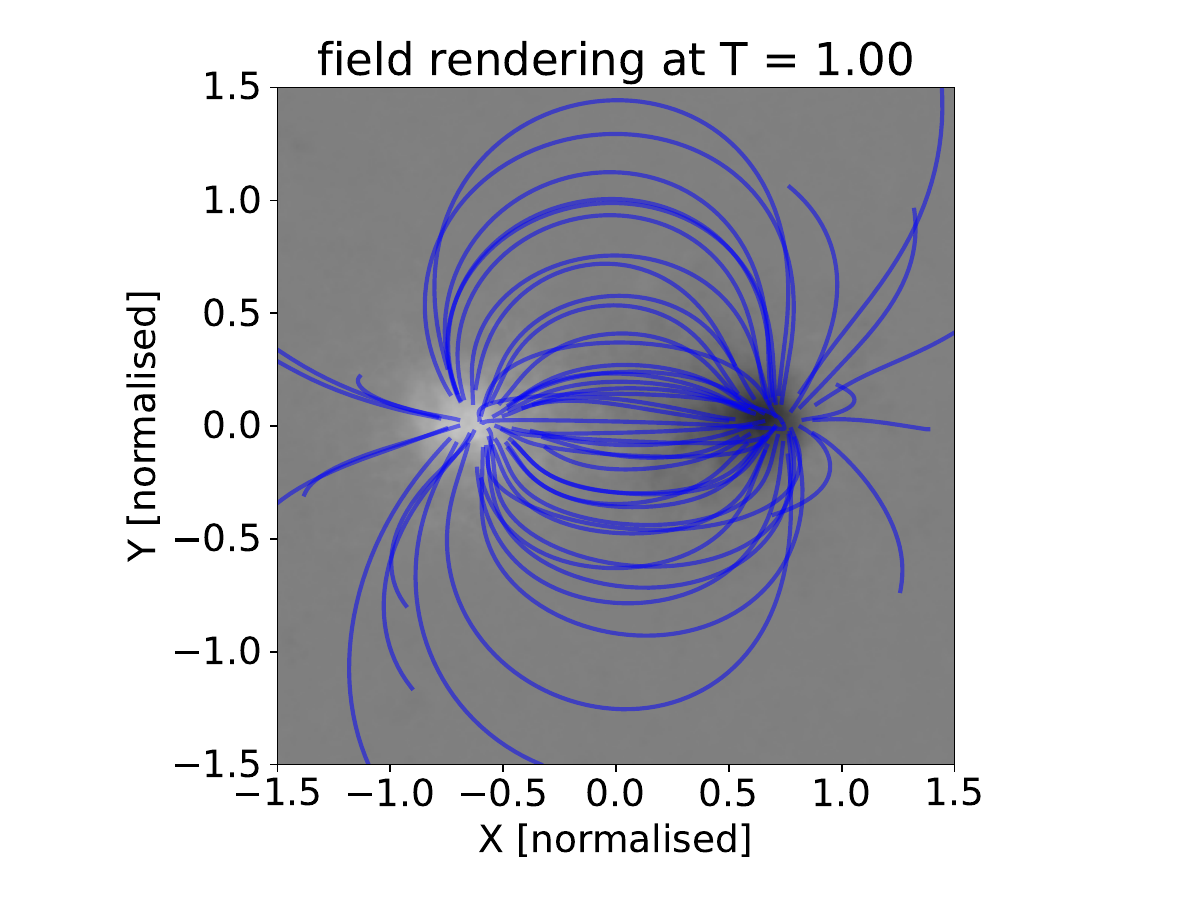}
    \includegraphics[width=0.33\textwidth]{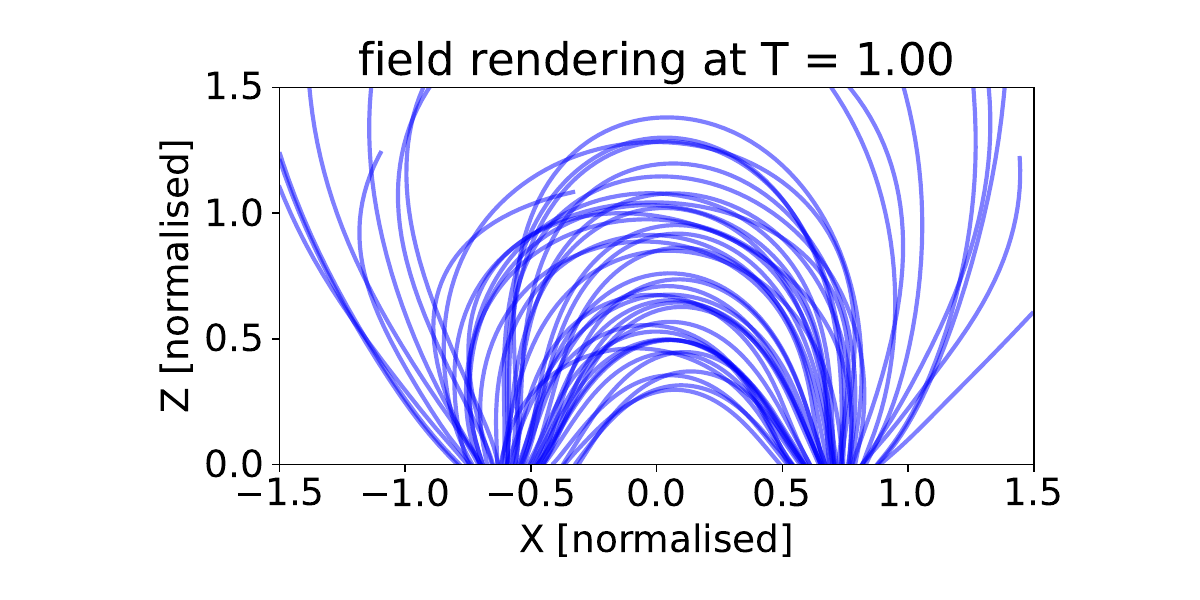}
    \includegraphics[width=0.33\textwidth]{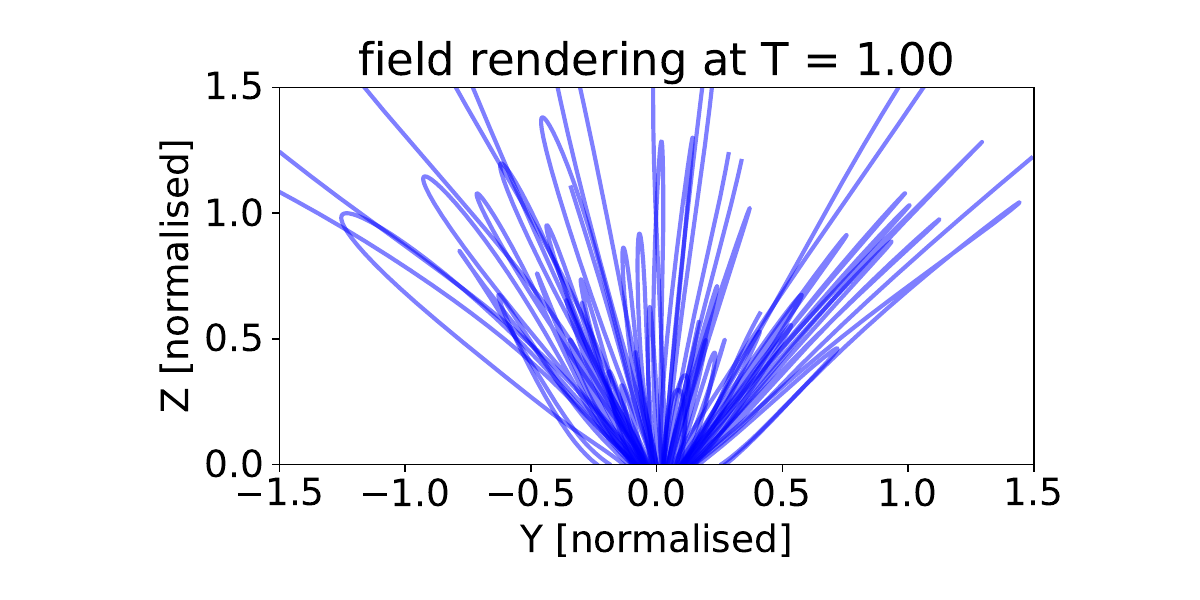}    
    \caption{Rendered field lines of the extrapolated magnetic field in three different projections at two time instants. Only field lines originating from points with vertical components larger than 500~G are plotted. A line-of-sight magnetogram serves as the background. Movies of the full evolution are available from Zenodo (\protect\url{https://doi.org/10.5281/zenodo.25395557}).}
    \label{fig:fieldlines}
\end{figure*}

The data used for the DEM inversion are averaged image sequences produced from standard
SDO/AIA data. Sequences were produced for eight AIA filters (94, 131, 171, 193, 211, 304,
335, and 1600~\AA), of which the 1600 and 304~\AA\ filters were omitted from the DEM
analysis. Prior to averaging, the AIA data were processed by the standard preparation
pipeline for pointing and registration. PSF deconvolution was omitted as sub-arcsecond
detail is not required, and respiking is unnecessary since cosmic-ray spikes do not survive
averaging. Detector degradation correction is critical because AIA channel sensitivities
changed substantially over the multi-year observation period; degradation correction and
exposure normalisation to DN/s were therefore applied to each individual frame before
averaging\footnote{In our previous paper \citep{2025A&A...700A..40S} we did not correct
for exposure time and detector degradation, so images of the average AR in the 1600, 304,
and 171~\AA\ filters differ slightly in details.}. The average UV emission maps were then
constructed following the same procedure as for the photospheric observables
\citep{2025A&A...700A..40S}.

Temperature response functions $K_c(\Theta)$ for the six coronal AIA channels were
computed with \texttt{aia\_get\_response.pro} from SolarSoft
\citep[SSW;][]{1998SoPh..182..497F} using CHIANTI v9 \citep{2019ApJS..241...22D} atomic
data and stored for repeated use. Per-pixel measurement uncertainties $\delta g_i$ were
estimated with \texttt{aia\_bp\_estimate\_error.pro} from SSW.

\section{Results}

To investigate the average coronal response to the evolving magnetic field, we utilised the
sets of average UV emission maps to characterise the temperature structure of the corona.
Emission features seen in AIA UV channels necessarily represent fully three-dimensional
coronal structures, so projecting them onto a pre-defined two-dimensional spatial grid
introduces unavoidable positional inaccuracies. Taking into account the limits in
central-meridian distance and the typical formation heights of the AIA channels, the
positional uncertainty in the mapped images may reach 0.1 in normalised coordinates (not accounting for additional line-of-sight projection effects), leading
to smearing and artefacts in the averaged frames. We therefore restrict our discussion to
large-scale features on scales larger than 0.1 in normalised coordinates; all details below
this scale must be considered highly uncertain.

To demonstrate the consistency between the extrapolated magnetic field and the SDO/AIA
observables, we overplotted the independent quantities for a particular active region at a
specific evolutionary instant (see Appendix~\ref{app:case}). This case demonstrates that the
methodology applied to the averaged observables yields results consistent with the literature
for an individual active region.

\subsection{Properties of the magnetic field}

The averaged vector magnetogram is inherently more vertical than it would be expected from the individual ARs. This is a consequence of the averaging: the vertical field has the same sign within each polarity in all ARs and adds up coherently, whereas the directions of the horizontal field of small-scale structures differ from one AR to another and partially cancel. One needs to keep this in mind when interpreting the results of the field extrapolation.  

\begin{figure}[!ht]
    \includegraphics[width=0.5\textwidth]{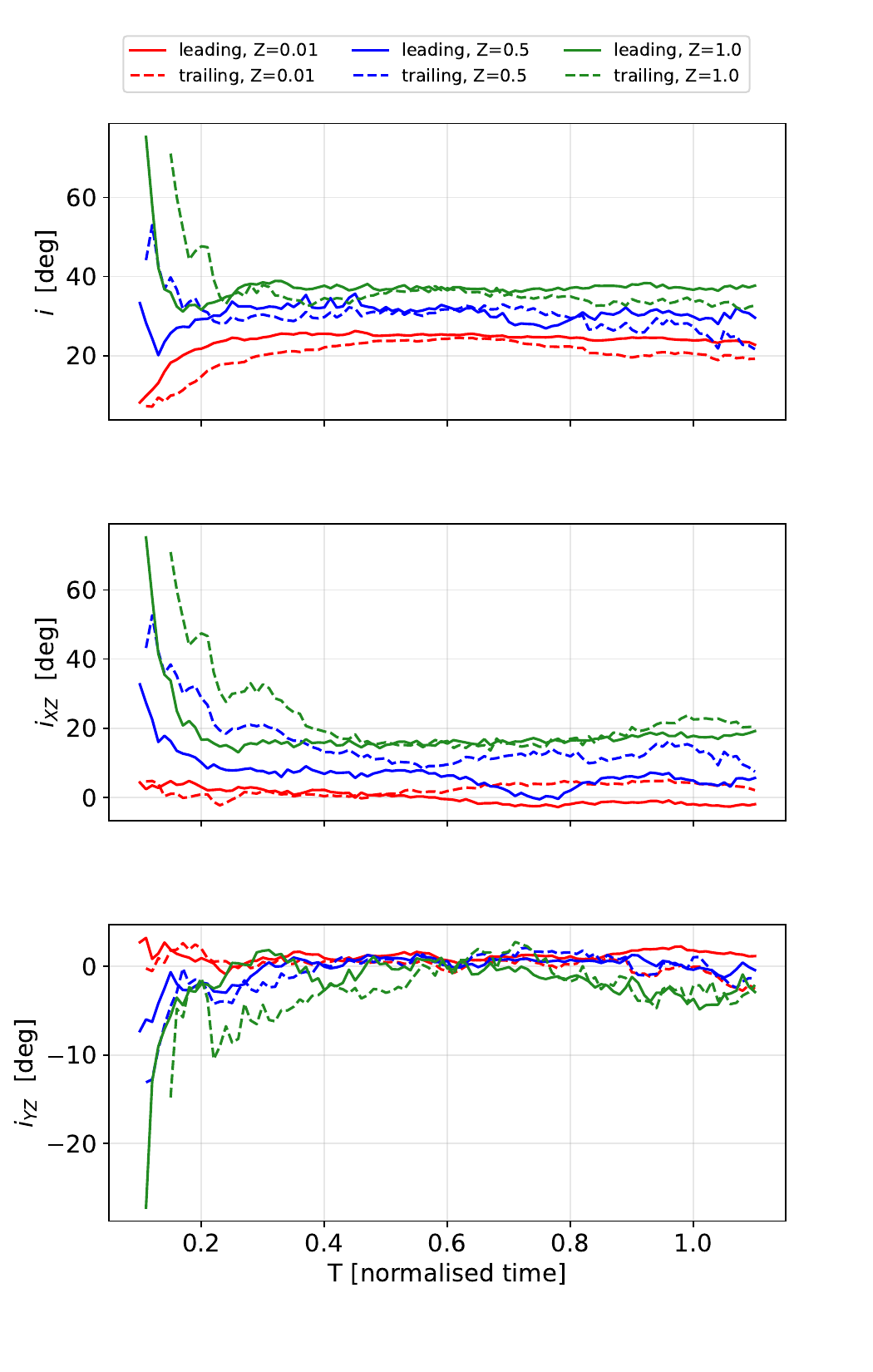}
    \caption{Average inclinations of the field in time. Field lines are traced from footpoints with $|B_Z|\geq 500$~G. Upper panel: mean total inclination $i$ (Eq.~\ref{eq:i_total}). Middle panel: mean signed zonal inclination $i_{XZ}$ (Eq.~\ref{eq:i_xz}); positive = tilt away from the leading polarity. Lower panel: mean signed meridional inclination $i_{YZ}$ (Eq.~\ref{eq:i_yz}); positive = poleward tilt. About 20--50 field lines were traced and averaged for each polarity.}
    \label{fig:inclinations}
\end{figure}

A convenient way to display the topology of the 3D vector magnetic field is by using field lines. The field lines are traced by fourth-order Runge-Kutta integration from seed points in both
polarity regions at the lower boundary ($z=0$); a seed point is used only if
$|B_Z|\geq 500$~G at that location, the same threshold as in Fig.~\ref{fig:fieldlines}.
For each field line, the inclination is evaluated at the first crossing of each reference
height $Z$ on the ascending (footpoint-to-apex) and descending (apex-to-footpoint) branches.
The three inclination diagnostics in Fig.~\ref{fig:inclinations} are defined from the
local field vector $\mathbf{B}=(B_X,B_Y,B_Z)$ as:
\begin{align}
  i        &= \arctan\!\left(\frac{\sqrt{B_X^2+B_Y^2}}{|B_Z|}\right), \label{eq:i_total}\\
  i_{XZ}   &= \arctan\!\left(\frac{B_X}{|B_Z|}\right),                 \label{eq:i_xz}\\
  i_{YZ}   &= \arctan\!\left(\frac{B_Y}{|B_Z|}\right),                 \label{eq:i_yz}
\end{align}
where $i$ is the total inclination from the vertical; $i_{XZ}$ is positive when the field leans
in the $+X$ direction (trailing-to-leading direction in the northern-hemisphere cycle-25
convention); and $i_{YZ}$ is positive poleward. All three angles are averaged over all field
lines that reach a height of $Z$.

The strong magnetic field emerges in a nearly vertical configuration at the footpoints
(Fig.~\ref{fig:inclinations}). At $T \approx 0.1$, when the field lines rooted in
the strong field can first be traced reliably, the mean inclination with respect to the
normal is below 10$^\circ$ in both polarities. It grows to $\approx 25^\circ$ in the
leading and $\approx 22^\circ$ in the trailing polarity by $T \approx 0.3$--$0.5$ and
stays almost constant afterwards. The field in the trailing polarity is thus
systematically more vertical than in the leading polarity, although only by a few
degrees, and the difference persists until the flux maximum. The signed inclination
components at the footpoints remain within a few degrees of zero during the whole
evolution. Because the unsigned inclination of 20--25$^\circ$ has no counterpart in the
directional (signed) inclination components, it does not represent a systematic tilt of
the flux bundle but the fanning out of the field lines around the vertical, that is, an
opening funnel structure above both polarities.

The average inclination increases with height. For $T \gtrsim 0.3$ it amounts to
30--32$^\circ$ at $Z=0.5$ and to 35--38$^\circ$ at $Z = 1.0$ and hardly evolves; only in
the trailing polarity does it decrease slowly, by about 5$^\circ$, after $T \approx 0.7$.
The early phase is different. At $T \lesssim 0.2$ the field lines reaching these heights
are strongly inclined, by up to 70--75$^\circ$ at $Z=1.0$, and the inclination is almost
entirely zonal. The young bipole is still compact, and the few field lines that
reach such heights from the strong-field footpoints are sampled close to their apices.
As the bipole grows, the legs of the loop system steepen: in the leading polarity the
zonal inclination drops to $\approx 15^\circ$ at $Z=1.0$ and to below $10^\circ$ at
$Z=0.5$ by $T \approx 0.25$, whereas the trailing polarity reaches comparable values only
at $T \approx 0.45$. The trailing leg of the loop system therefore lags behind the leading
one in attaining its final geometry. Afterwards, the legs lean towards the opposite
polarity by 15--20$^\circ$ at $Z=1.0$, as expected for a system of closed loops, with a
modest increase towards the flux maximum that is more pronounced in the trailing polarity
($\approx 23^\circ$ at $T\approx 1.0$). At $Z=0.5$ the trailing leg remains more inclined
($10$--$15^\circ$) than the leading leg ($\lesssim 8^\circ$), which is nearly vertical
around $T \approx 0.75$. 

In the meridional plane, the field at larger heights is initially tilted in the negative
(equatorward) direction, by up to $\approx 27^\circ$ at $Z=1.0$ in the leading and
$\approx 15^\circ$ in the trailing polarity. This tilt disappears by $T \approx 0.3$ in
the leading and by $T \approx 0.45$ in the trailing polarity. From then on the meridional
inclination stays within about $\pm 3^\circ$ at all heights, with only a weak equatorward
tilt of 3--5$^\circ$ reappearing at $Z=1.0$ after $T \approx 0.85$. Apart from the
earliest phase, the loops connecting the two polarities therefore lie, on average, in the
vertical plane containing the AR axis, as illustrated in Fig.~\ref{fig:fieldlines}.

\begin{figure}[!t]
    \includegraphics[width=0.5\textwidth]{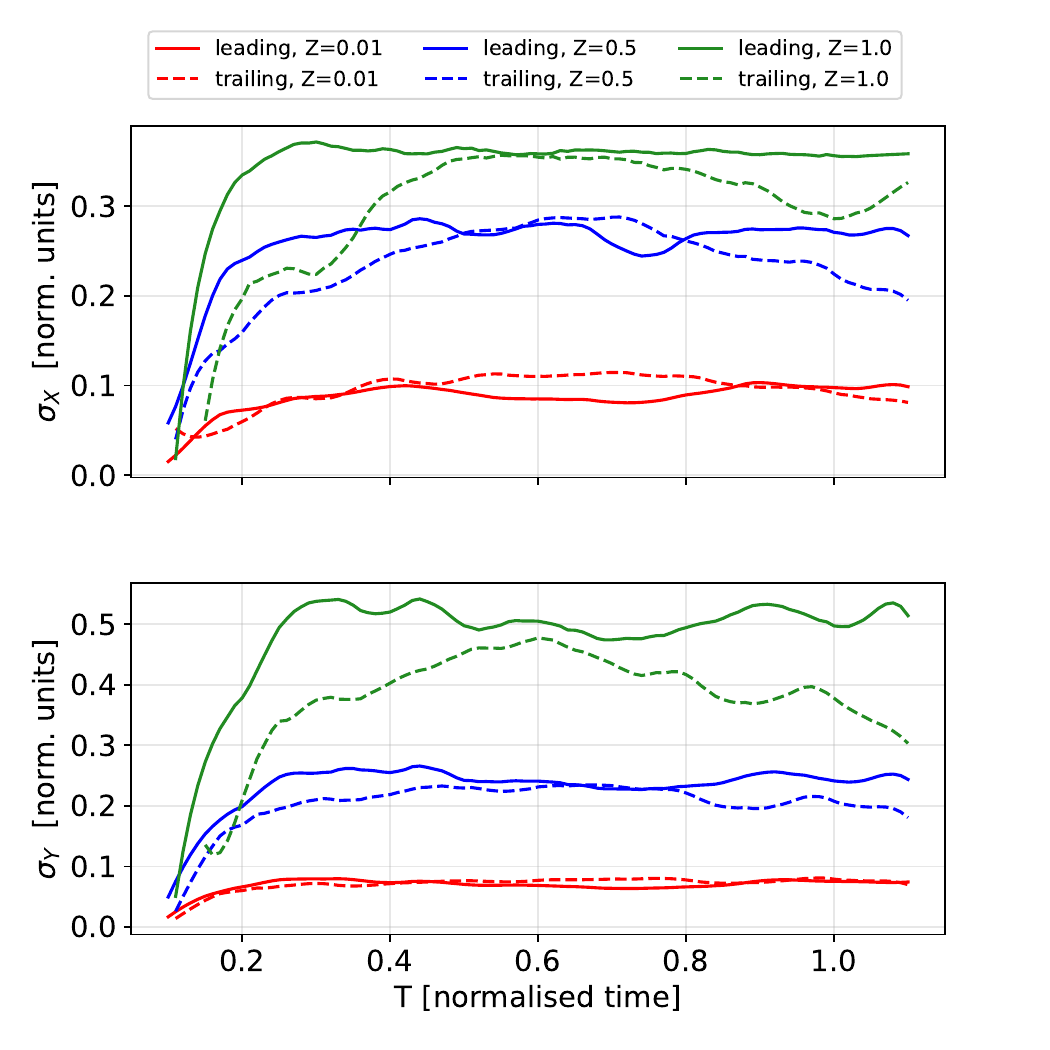}
    \caption{Average spread of the field lines traced from the strong-field regions at both polarities at three different heights in the zonal $X$ direction (upper panel) and meridional $Y$ direction (lower panel).}
    \label{fig:spreads}
\end{figure}

The bundle of field lines traced from the strong-field footpoints expands with height in both horizontal directions (Fig.~\ref{fig:spreads}).
The spread is characterised by the standard deviation of the crossing-point coordinates: $\sigma_X(Z)=\mathrm{std}\{x_i^Z\}$ and $\sigma_Y(Z)=\mathrm{std}\{y_i^Z\}$, where $(x_i^Z,y_i^Z)$ is the horizontal position at which field line $i$ first crosses height~$Z$. At the footpoints the spread is
$\sigma_X \approx 0.09$--$0.10$ and $\sigma_Y \approx 0.07$ in normalised units. At
$Z=0.5$ it reaches $\approx 0.27$ and $\approx 0.24$, respectively, so the expansion is
nearly isotropic there. At $Z=1.0$ the bundle of the leading polarity has
$\sigma_X \approx 0.36$ and $\sigma_Y \approx 0.50$--$0.54$, about four and seven times
the footpoint values. The funnel is thus moderately elongated in the meridional direction,
with an aspect ratio of about 1.4 at $Z=1.0$. In the leading polarity this configuration
is established already by $T \approx 0.25$--$0.3$ and remains steady until the flux
maximum. The trailing polarity again lags behind: its zonal spread at $Z=1.0$ reaches the
value of the leading polarity only at $T \approx 0.45$, and its meridional spread peaks at
$\approx 0.48$ around $T \approx 0.6$ and then contracts to $\approx 0.3$ at the end of
the studied interval. The funnel above the trailing polarity is therefore narrower and
less stable in time than that above the leading polarity, in line with the more
dispersed character of the trailing polarity in the photosphere
\citep{2025A&A...700A..40S}.

\begin{figure}[!ht]
    \includegraphics[width=0.5\textwidth]{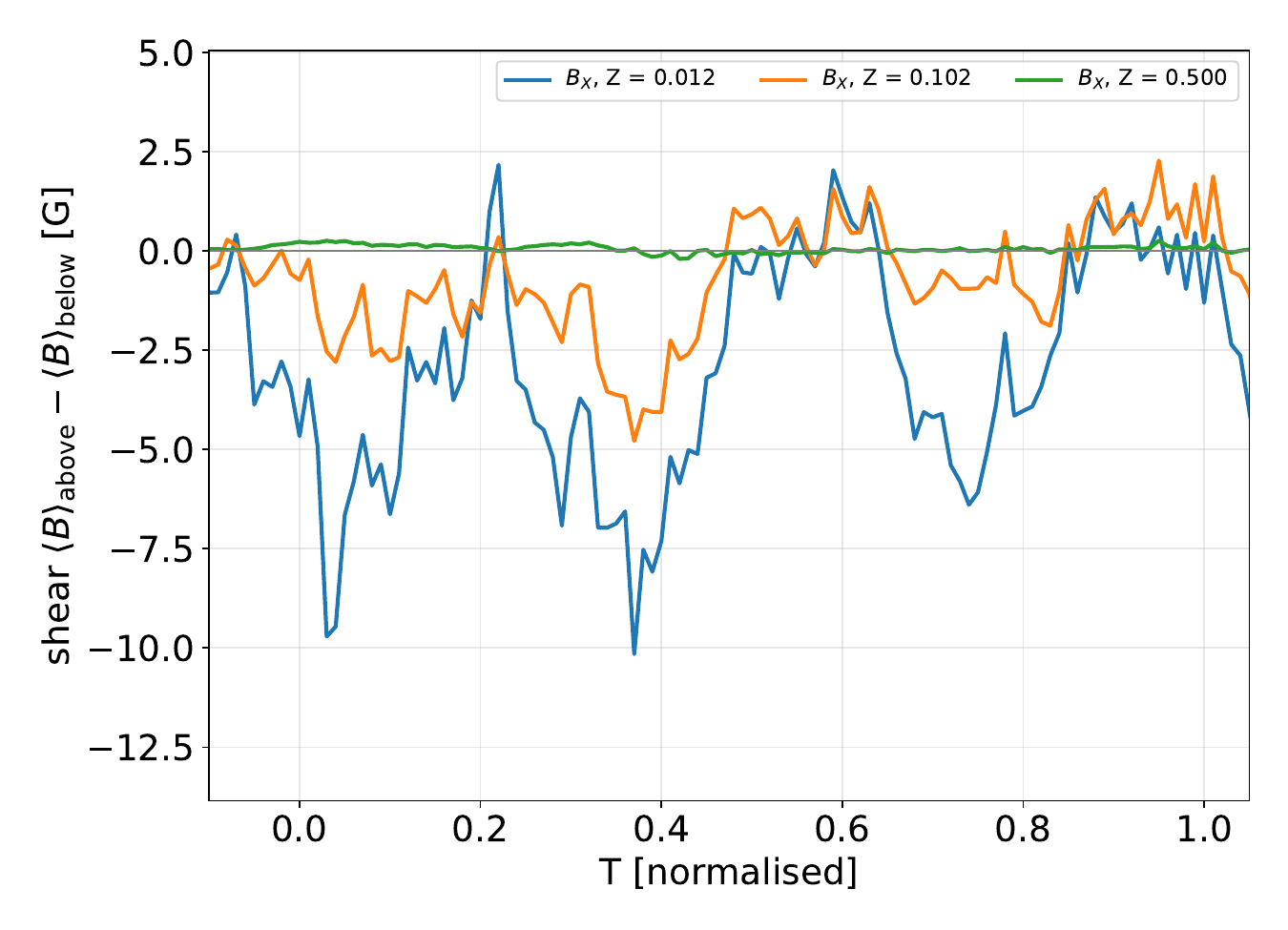}
    \caption{Time evolution of the north--south asymmetry of $B_X$: $\langle B_X\rangle_{\rm above} - \langle B_X\rangle_{\rm below}$ at three heights, where ``above'' means $Y>0$ and ``below'' $Y<0$.}
    \label{fig:shear}
\end{figure}

\begin{figure}[!b]
    \includegraphics[width=0.5\textwidth]{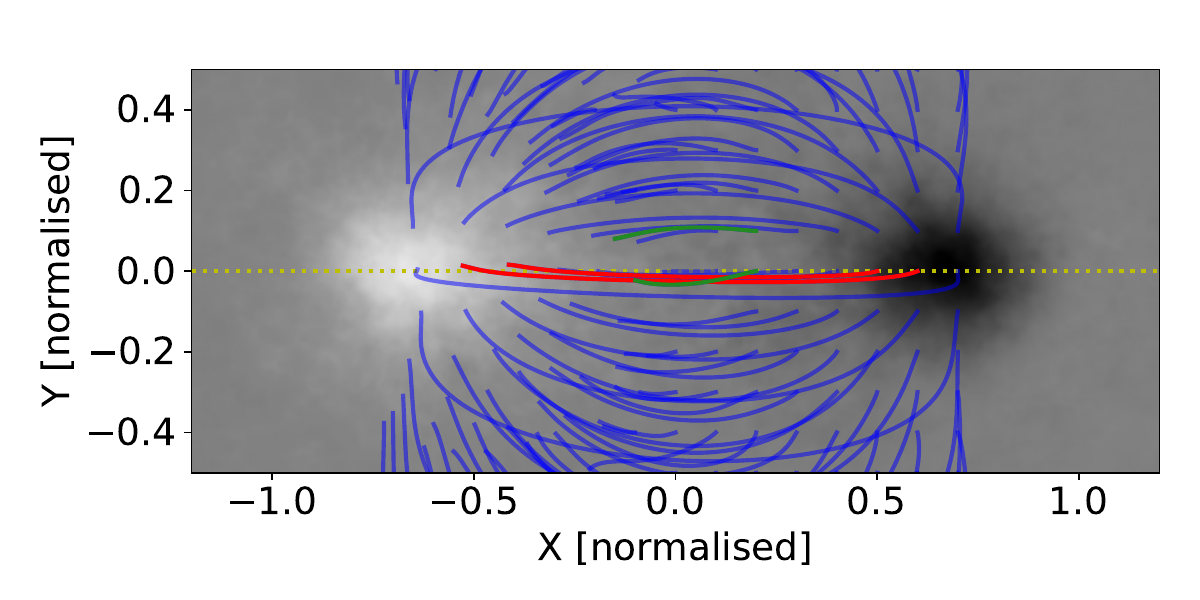}
    \caption{Rendering of the field lines in the core of the average AR at $T=0.60$ with the indication of the writhe enhanced by colour.}
    \label{fig:writhe-0.6}
\end{figure}

In the horizontal plane, the field is slightly asymmetric with respect to the AR axis
(Fig.~\ref{fig:shear}). Close to the surface ($Z=0.012$) the zonal component is, on
average, stronger in the equatorward half for most of the evolution. The asymmetry does
not develop secularly but in three episodes, at $T \approx 0$--$0.2$, $0.25$--$0.45$, and
$0.65$--$0.85$, with amplitudes of 6--10~G. The episodes are separated by intervals at
$T \approx 0.22$, $0.5$--$0.65$, and $0.85$--$1.0$ in which the field is symmetric or the
poleward half is marginally stronger (by $\lesssim 2$~G). These differences are
small compared with the mean zonal field at this height. The shear decreases rapidly with
altitude: at $Z=0.102$ it follows the same pattern with less than half the amplitude, and
at $Z=0.5$ it is negligible. The shear is therefore confined to the lowest layers of the
atmosphere. The field lines in the core of the AR are only weakly writhed; the
low-lying field lines close to the AR axis show at most a slight S-shaped deformation, as
illustrated in Fig.~\ref{fig:writhe-0.6}. 

\begin{figure}[!ht]
    \includegraphics[width=0.5\textwidth]{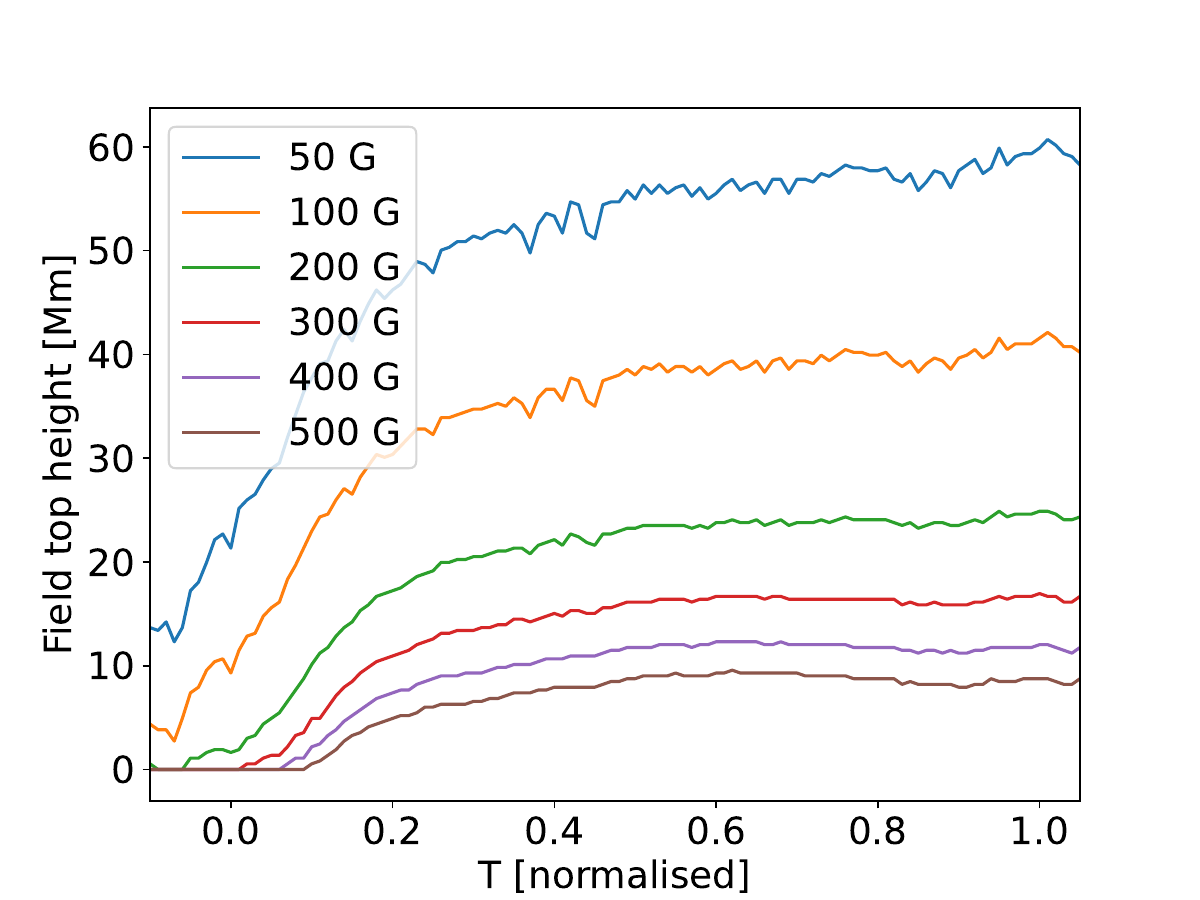}
    \caption{The maximum height reached by field of a given threshold strength as a function of time.}
    \label{fig:loop-top}
\end{figure}

\begin{figure}[!bh]
    \includegraphics[width=0.5\textwidth]{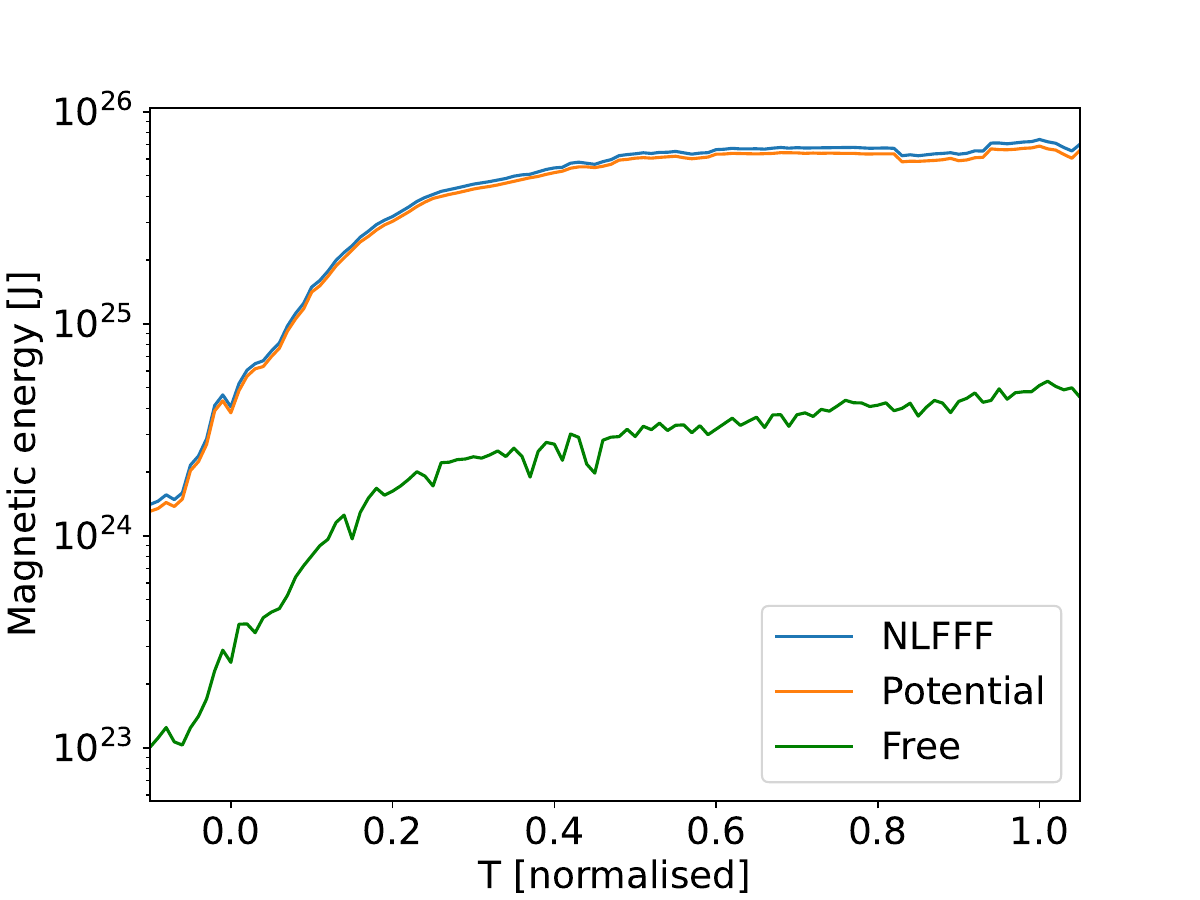}
    \caption{Energy of the magnetic field as a function of normalised time.}
    \label{fig:mgenergy}
\end{figure}

Figure~\ref{fig:loop-top} shows the time evolution of the uppermost height reached by field
of a given strength. Already before the onset of the rapid emergence, a 50\,G field is
present up to $\approx 13$\,Mm and a 100\,G field up to $\approx 4$\,Mm, and both levels
are rising at that time, so an intensification is apparent before $T = 0.0$. All levels
expand upward rapidly until $T \approx 0.25$. The levels of 200\,G and more saturate by
$T \approx 0.3$--$0.4$, at heights of $\approx 24$, 16, 12, and 9\,Mm for 200, 300, 400,
and 500\,G, respectively. The weaker field keeps rising slowly: the 100\,G level climbs
from $\approx 38$\,Mm at $T\approx 0.45$ to $\approx 40$\,Mm at the flux maximum, and the
50\,G level from $\approx 48$\,Mm at $T \approx 0.25$ through $\approx 55$\,Mm at
$T \approx 0.5$ to almost 60\,Mm at $T = 1.0$. The strong-field core of the AR thus
attains its final vertical extension within the first third of the emergence phase,
whereas the weak-field envelope continues to expand until the flux maximum.

\begin{figure}[!th]
    \includegraphics[width=0.5\textwidth]{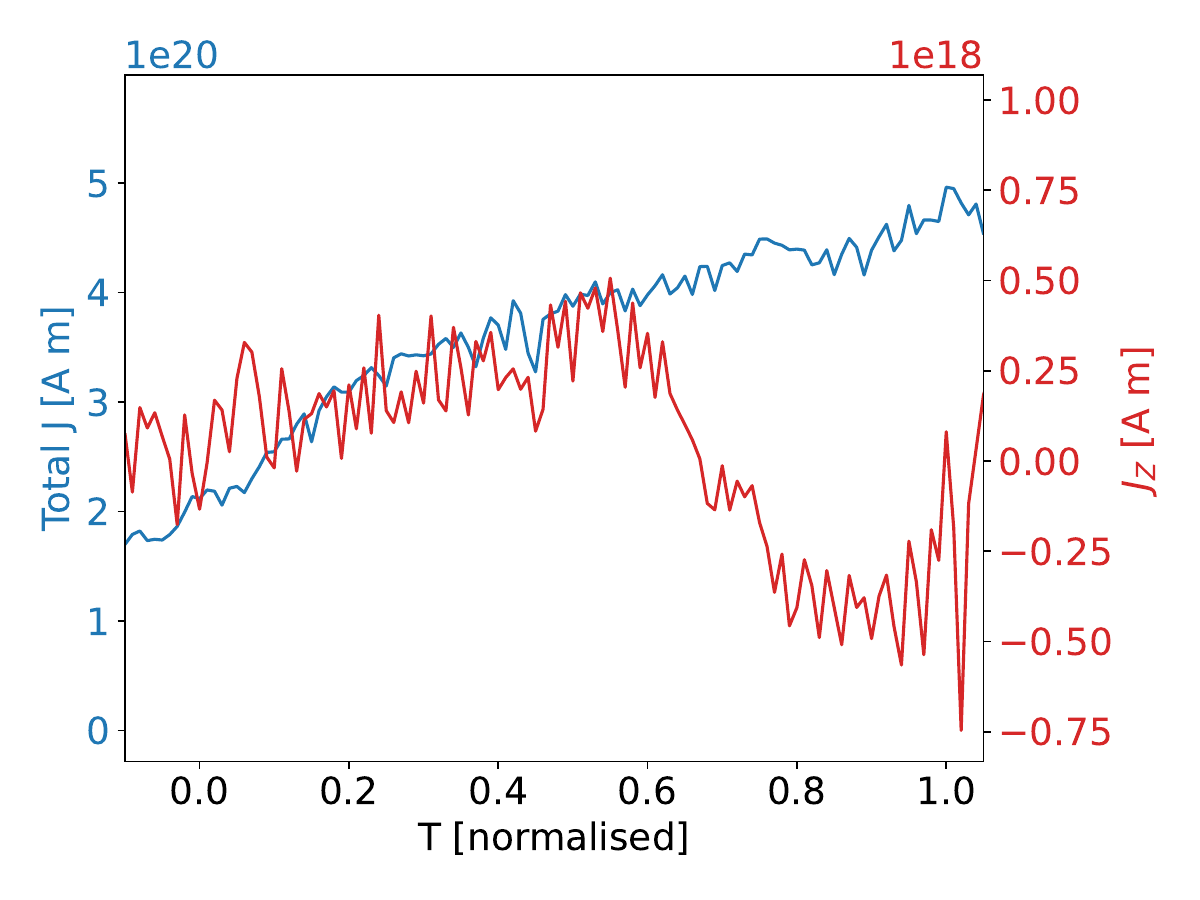}
    \caption{Temporal evolution of the total unsigned electric current $\int|\mathbf{J}|\,\mathrm{d}V$ integrated over the full computational box (left axis). A spatial integral of the signed $Z$-component of the current (right axis) is also overplotted.}
    \label{fig:Jtime}
\end{figure}

The total magnetic energy of the average AR (Fig.~\ref{fig:mgenergy}) amounts to
$\approx 4 \times 10^{24}$\,J at $T=0$ and increases to about $6$--$7 \times 10^{25}$\,J
at flux maximum; most of this increase takes place before $T \approx 0.5$, after which the
total energy is approximately constant. The free magnetic energy\,--\,defined as the
excess energy of the extrapolated field over the potential field with the same normal
component on the boundaries\,--\,is positive throughout the evolution, as it must be for a solenoidal field (Appendix~\ref{app:benchmarks} confirms the solenoidal error per cell is below $10^{-3}$, so Thomson\'s theorem applies).
It grows from $\approx 3$--$4\times10^{23}$\,J at $T=0$ to
$\approx 1.6 \times 10^{24}$\,J at $T \approx 0.2$ and $\approx 3 \times 10^{24}$\,J at
$T \approx 0.5$, and it continues to increase slowly to $\approx 5 \times 10^{24}$\,J at
the flux maximum, that is, also in the phase when the total energy no longer changes.
The free-energy fraction therefore stays within about 5--8\% without any
pronounced episode: the free energy follows the total energy during the rapid emergence,
and the fraction rises slightly towards the flux maximum. These values are several times
lower than free-energy estimates for individual ARs in the
literature \citep[e.g.][]{2007ApJ...669L..53R}; in individual ARs the free energy commonly
constitutes up to $30$\% of the total \citep[see e.g.][]{2013A&A...550A..14T}. We interpret
this difference as evidence that in our ensemble-averaged field the small-scale
non-potential structures responsible for a large part of the free energy in individual
regions are smoothed out by the averaging procedure. Because the extrapolated field is not strictly
force-free (Appendix~\ref{app:benchmarks}), this excess is not entirely energy stored in
field-aligned currents. It should be regarded as a measure of the non-potentiality of the
model rather than as the energy available for release.

\begin{figure}[!ht]
    \includegraphics[width=0.5\textwidth]{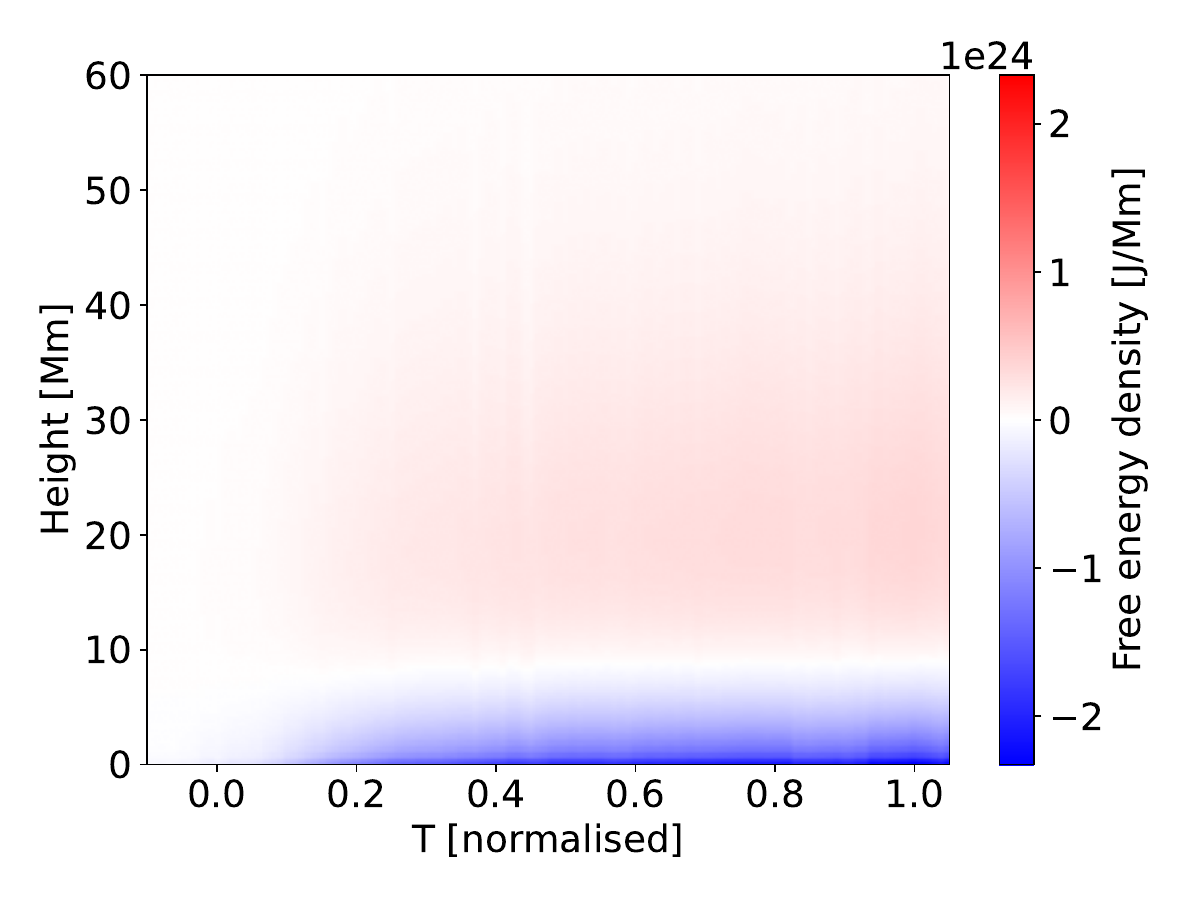}
    \caption{Free energy as a function of time and height.}
    \label{fig:freeE_zT}
\end{figure}

The total unsigned electric current, $\int |\mathbf{J}|\,\mathrm{d}V$
(Fig.~\ref{fig:Jtime}), evolves in a similar way as the free energy. It increases
monotonically, from $\approx 2 \times 10^{20}$\,A\,m at $T=0$ to
$\approx 3.5 \times 10^{20}$\,A\,m at $T \approx 0.4$, and perhaps a bit slower afterwards,
reaching $\approx 5 \times 10^{20}$\,A\,m at the flux maximum. Both quantities thus show
a two-phase evolution, with a steeper rise during the first third of the emergence phase followed by a shallower gradual growth.
Being the integral of an unsigned quantity, the
total current contains a contribution of noise-induced currents, which do not cancel.
The value of $\approx 1.8 \times 10^{20}$\,A\,m found before the onset of the
emergence corresponds to a diffuse background of $\approx 4.5$\,kA\,m$^{-1}$ in the
vertically integrated current over the whole field of view (cf.~Fig.~\ref{fig:AIA2}); it
represents this floor and not currents of the AR. The background level also increases
slightly with time. The signed vertical current $\int J_Z\,\mathrm{d}V$ overplotted on the same
figure remains within $\pm 0.75 \times 10^{18}$~A\,m throughout the evolution, that is less than 1~\% of the total
currents, confirming that the growing unsigned current is fully compensated. The apparent secular evolution is likely a 
leftover from the slight flux imbalance on the lower boundary. 

The free energy is not distributed uniformly with height (Fig.~\ref{fig:freeE_zT}). From
$T \approx 0.1$--$0.2$ onwards, the extrapolated field contains less energy than the potential
field in the lowest layers, below $\approx 8$--$10$\,Mm, and more energy above. The
deficit is largest directly above the photosphere and deepens with time, reaching
$\approx -2 \times 10^{24}$\,J\,Mm$^{-1}$ around the flux maximum. The excess forms a
broad layer with a maximum of $\approx 10^{24}$\,J\,Mm$^{-1}$ at heights of 15--25\,Mm and
fades only slowly towards larger heights, remaining positive up to at least 60\,Mm. The
lowest 3\,Mm contain approximately 20\% of the total energy of the extrapolated field; in
this layer its energy reaches $\approx 1.3 \times 10^{25}$\,J after $T \approx 0.5$,
about a quarter less than the $\approx 1.7 \times 10^{25}$\,J of the potential field. The excess at coronal heights outweighs this deficit, so that
the volume-integrated free energy is positive at all times.

A locally negative free energy does not contradict the minimum-energy property of the
potential field. The potential field has the lowest energy of all fields sharing the same
normal component on the boundary, but this statement concerns the integral over the whole
volume and places no constraint on the energy density in individual layers.

The deficit in the lowest layers follows directly from the boundary data. \cite{2013A&A...553A..38V} showed that 
locally negative free-energy density in a solenoidal field is physically permissible and distinct from the numerical 
artefact where non-solenoidality makes the volume-integrated free energy negative.  The vertical
component at the lower boundary is identical in both fields by construction, so the
difference resides in the horizontal component. For the boundary values of a force-free
field, and therefore also of the potential field, the sums of the squared horizontal and
vertical components are approximately equal, $\sum B_\mathrm{t}^2 \approx \sum B_Z^2$,
because the net vertical Lorentz force on the volume has to vanish
(Appendix~\ref{app:benchmarks}). In the averaged magnetograms, the horizontal field is much
weaker. The normalised net vertical force is $f_z \approx -0.45$ during the growth phase,
which corresponds to $\sum B_\mathrm{t}^2 \approx 0.4 \sum B_Z^2$. The magnetic energy
density at the lower boundary is therefore about 30\% lower than that of the potential
field, in agreement with the deficit of about a quarter found in the lowest 3\,Mm. Since
the modelled horizontal field at the boundary reproduces the observed one to within a few
gauss (Sect.~\ref{subsec:NLFFF}), the deficit is a property of the data and not of the
optimisation. It extends up to 8--10\,Mm, well above the 2\,Mm layer in which the weight of
the force-free term is reduced. A field that leaves the photosphere more vertically than
the potential one carries its flux to larger heights before it closes, which is consistent
with the excess of energy at coronal heights. We attribute the weak horizontal
field to the ensemble averaging as explained above. In the case of 
a single evolved AR magnetic field extrapolation (see Appendix~\ref{app:case}) the boundary magnetogram
is much closer to the force-free condition.

\begin{figure}[!b]
    \includegraphics[width=0.5\textwidth]{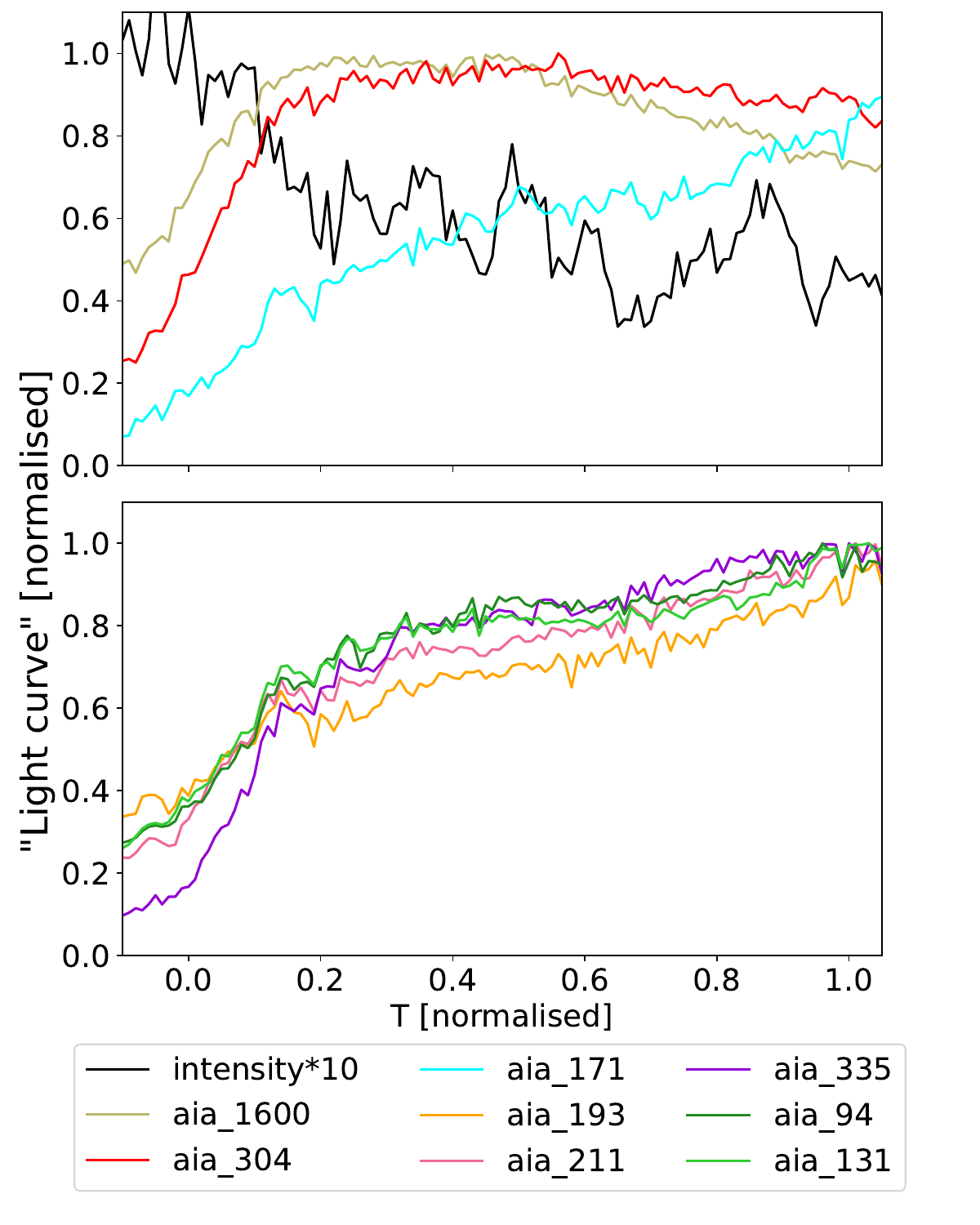}
    \caption{Light curves (spatially integrated intensity as a function of normalised time) for eight SDO/AIA channels, together with the HMI pseudo-continuum intensity reflecting the formation of sunspots.}
    \label{fig:lightcurves}
\end{figure}

\begin{figure*}[!ht]
    \includegraphics[width=0.3\textwidth]{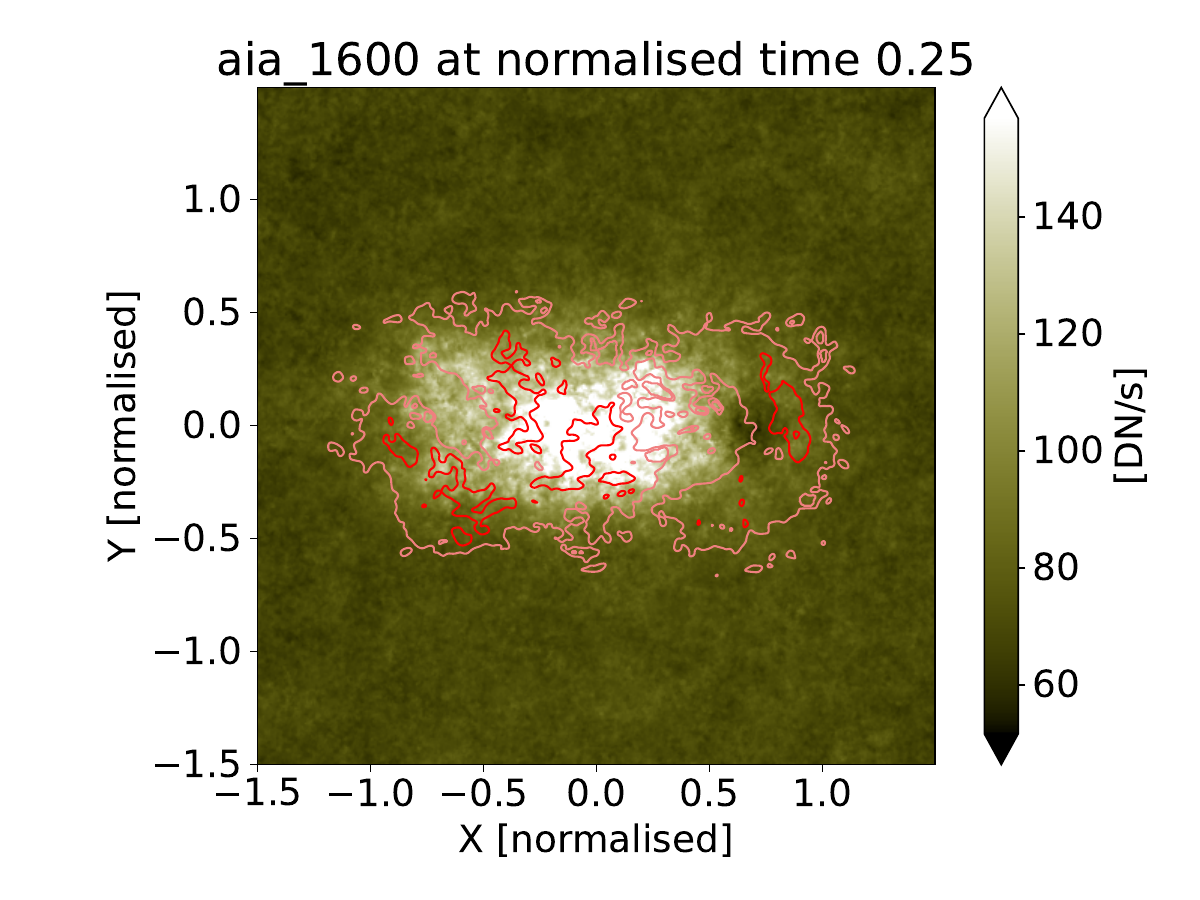}
    \includegraphics[width=0.3\textwidth]{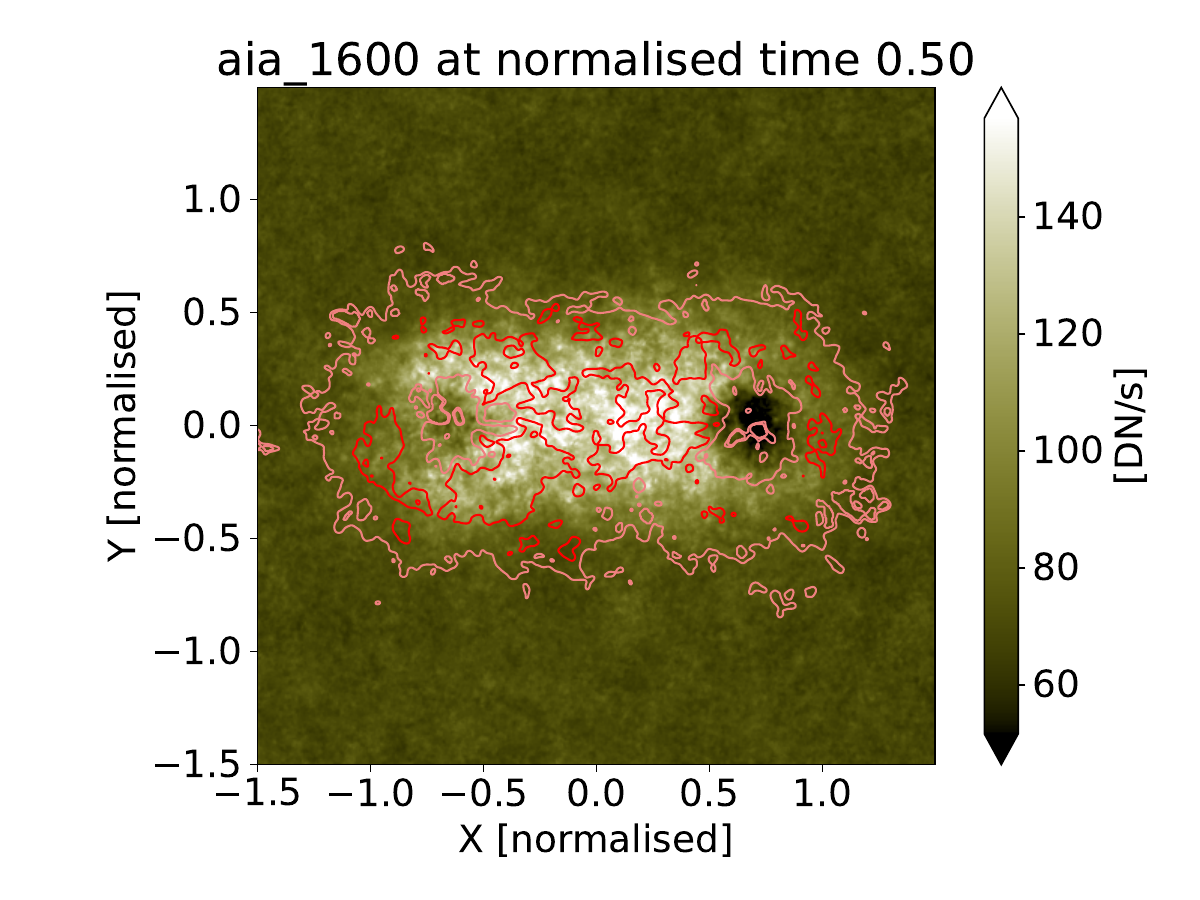}
    \includegraphics[width=0.3\textwidth]{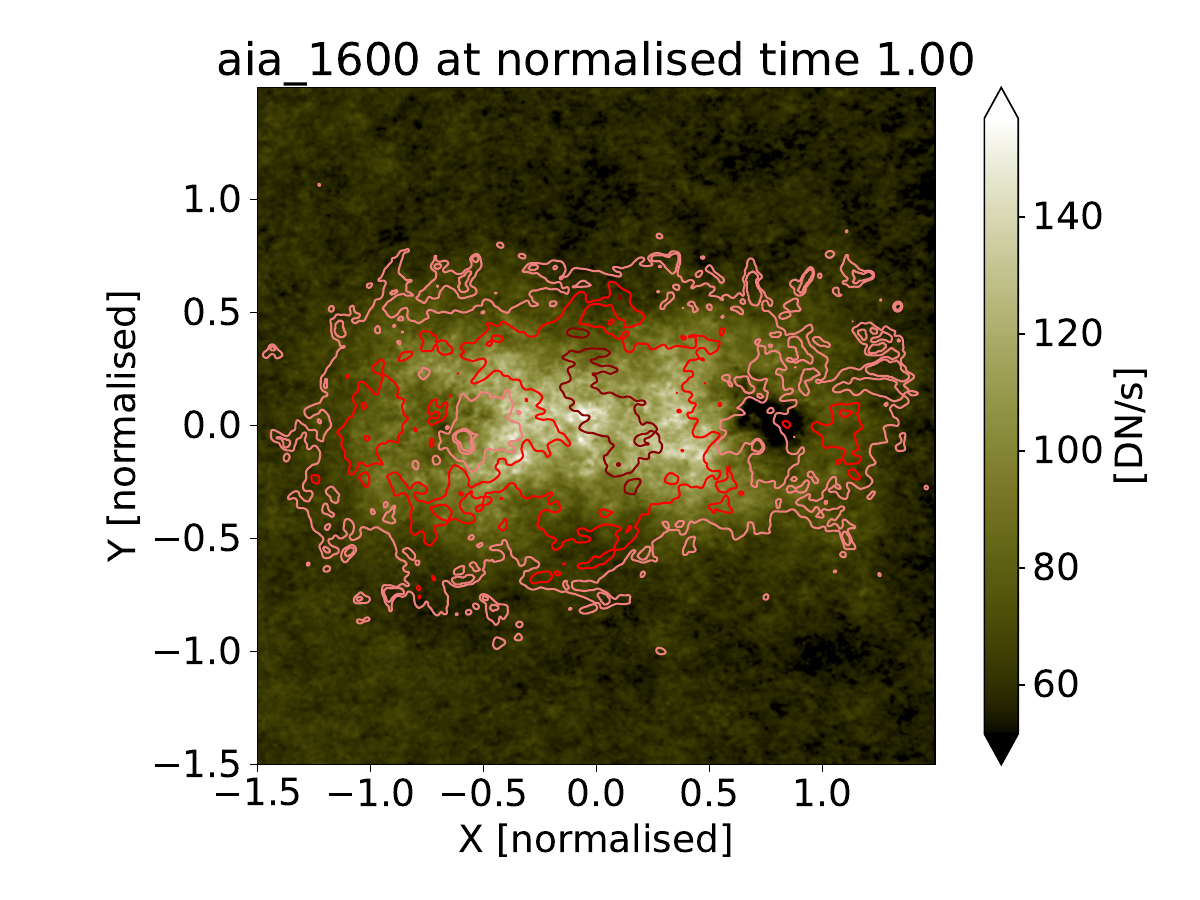} \\
    \includegraphics[width=0.3\textwidth]{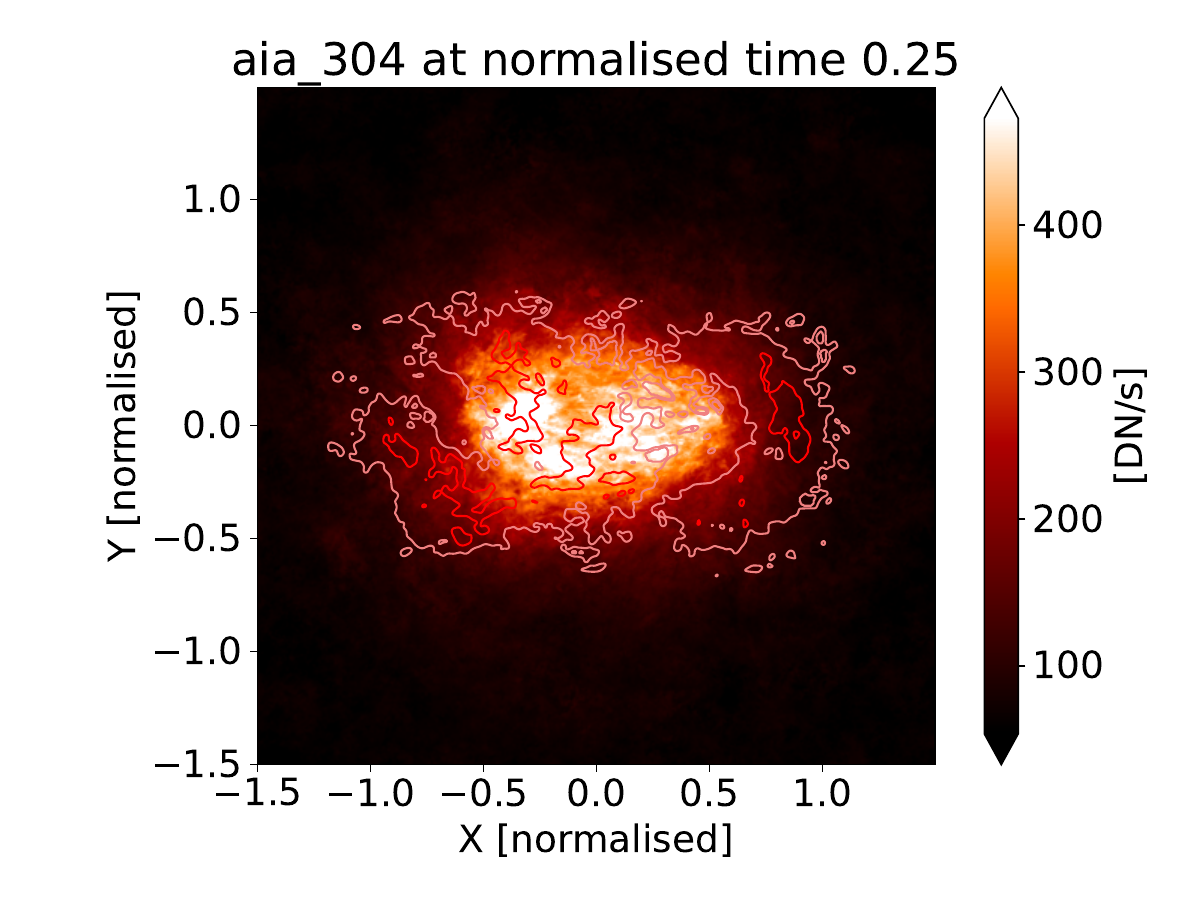}
    \includegraphics[width=0.3\textwidth]{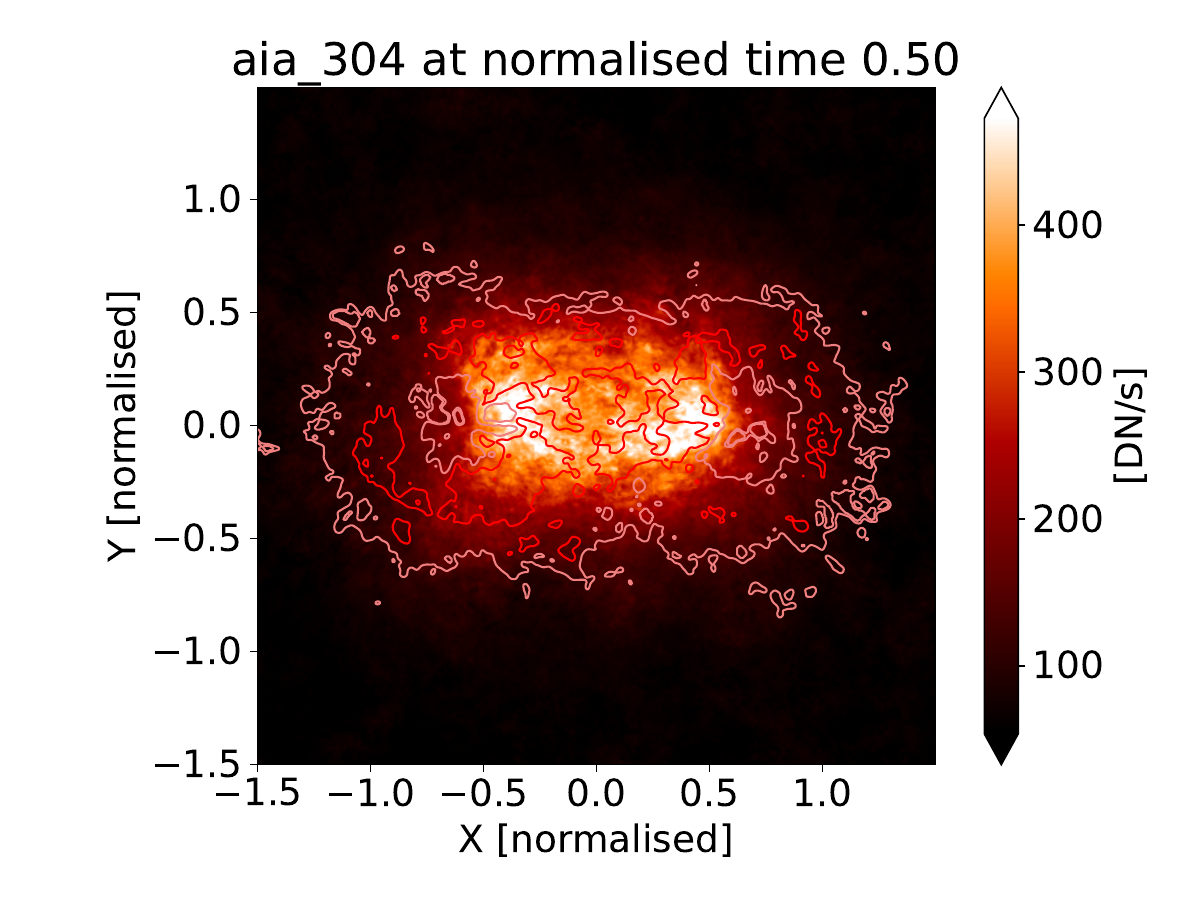}
    \includegraphics[width=0.3\textwidth]{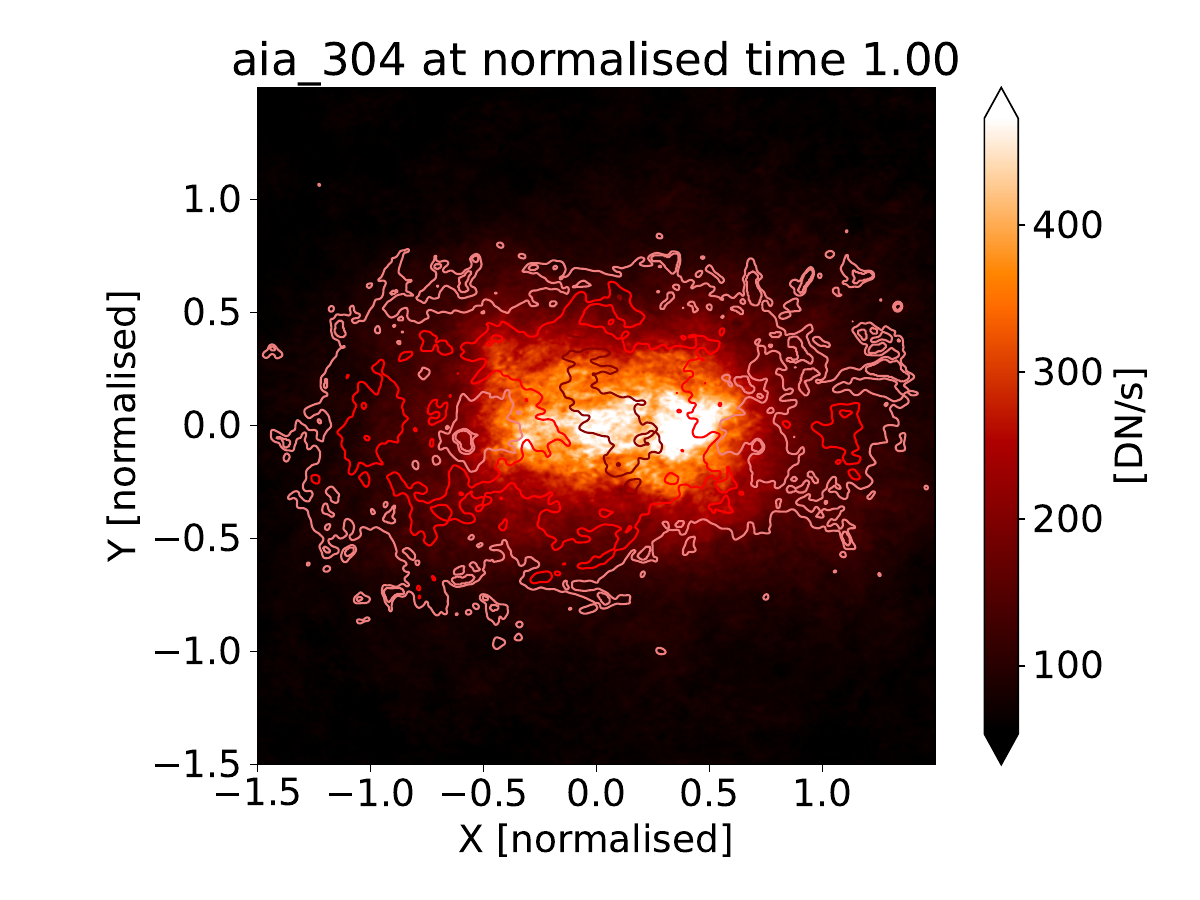} \\
    \includegraphics[width=0.3\textwidth]{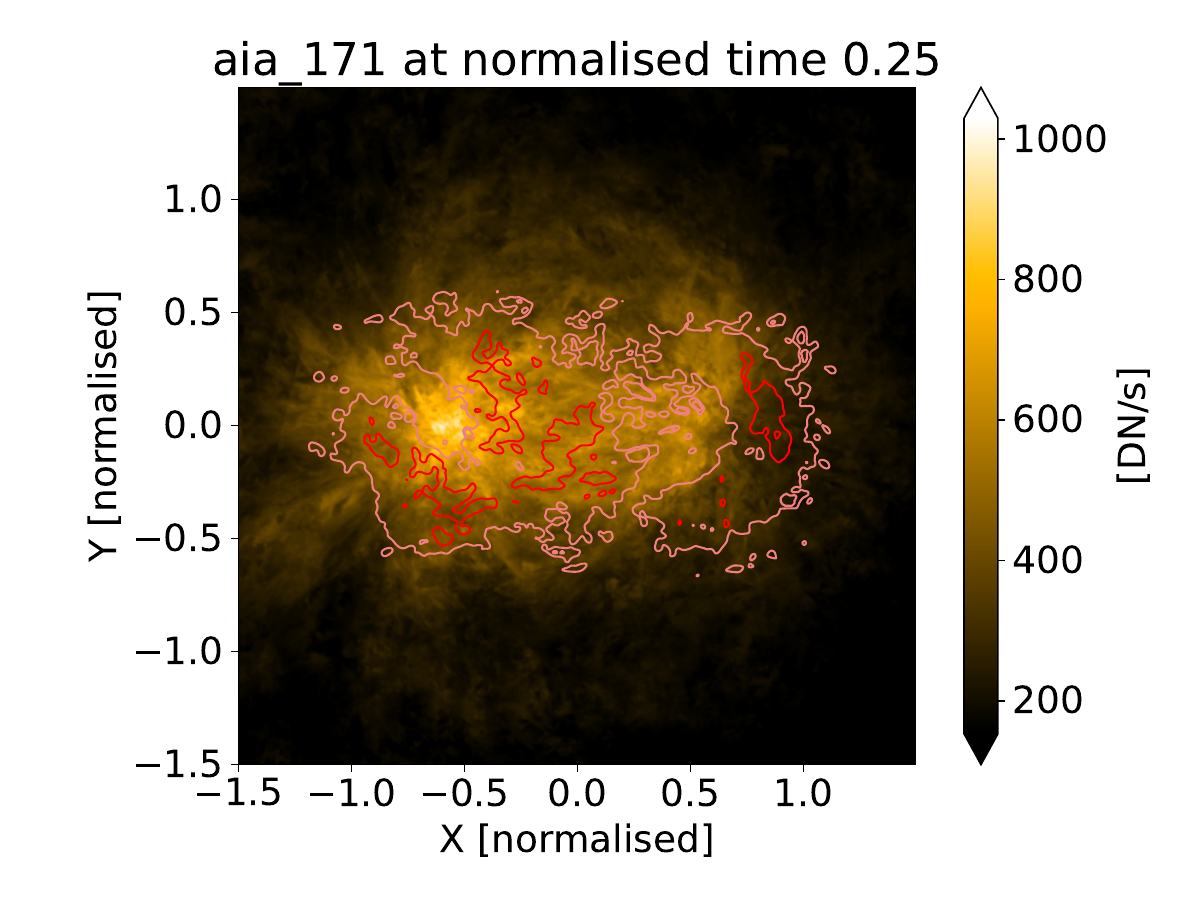}
    \includegraphics[width=0.3\textwidth]{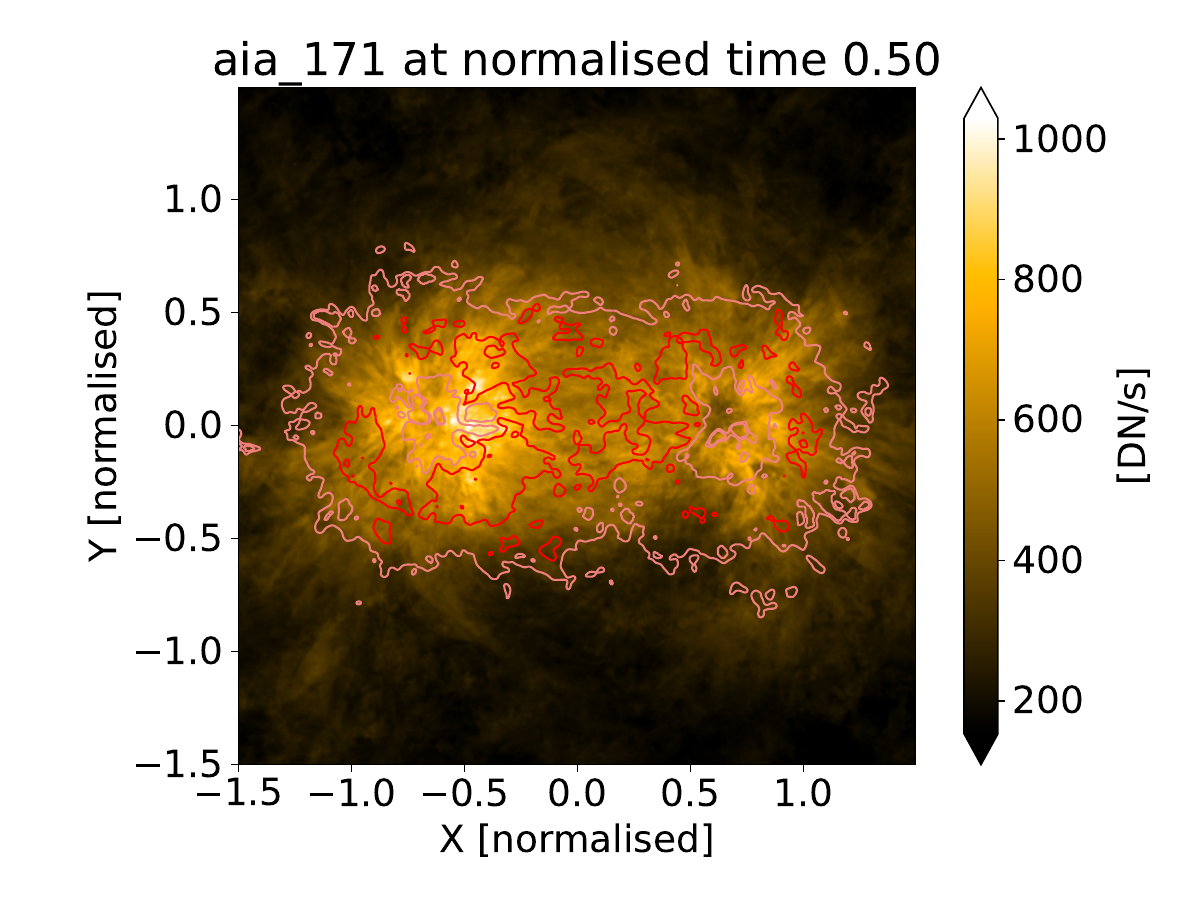}
    \includegraphics[width=0.3\textwidth]{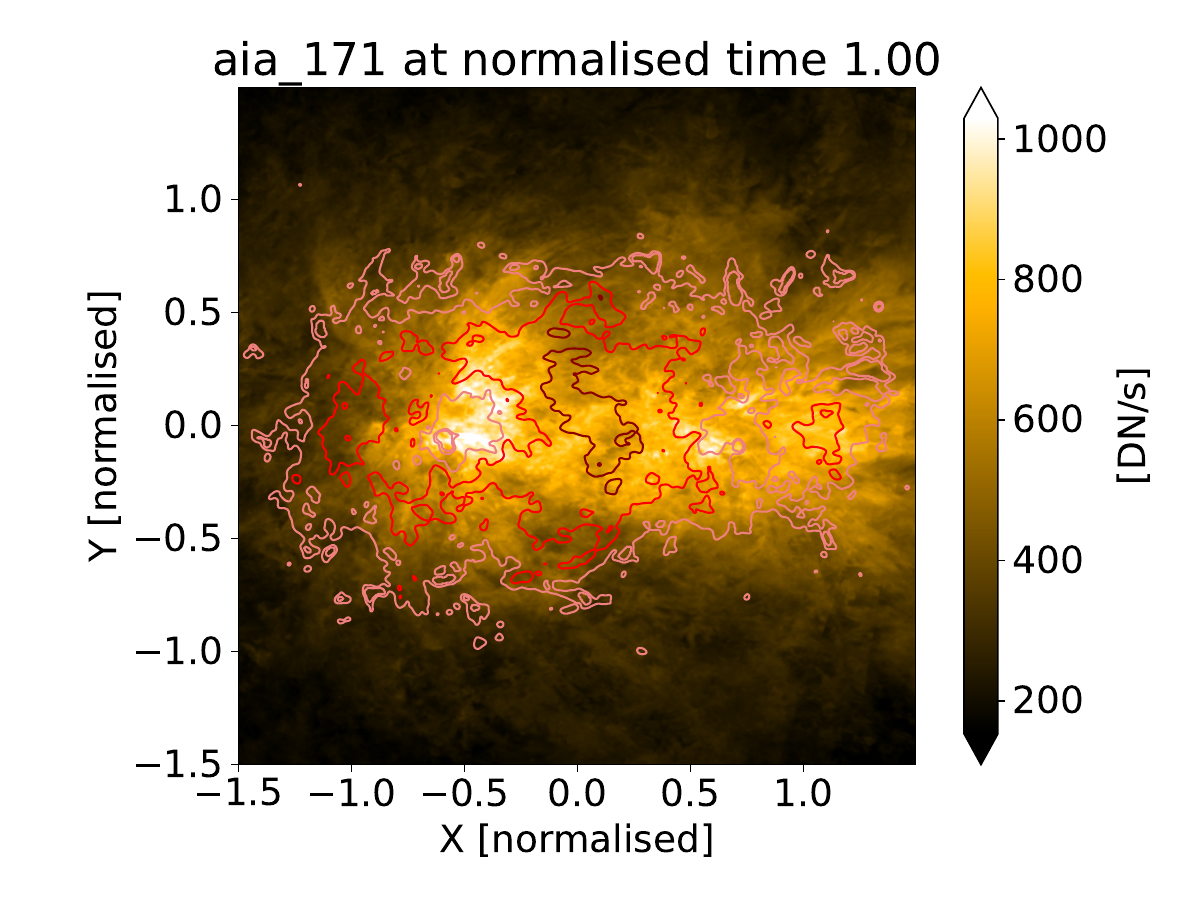} \\
    \includegraphics[width=0.3\textwidth]{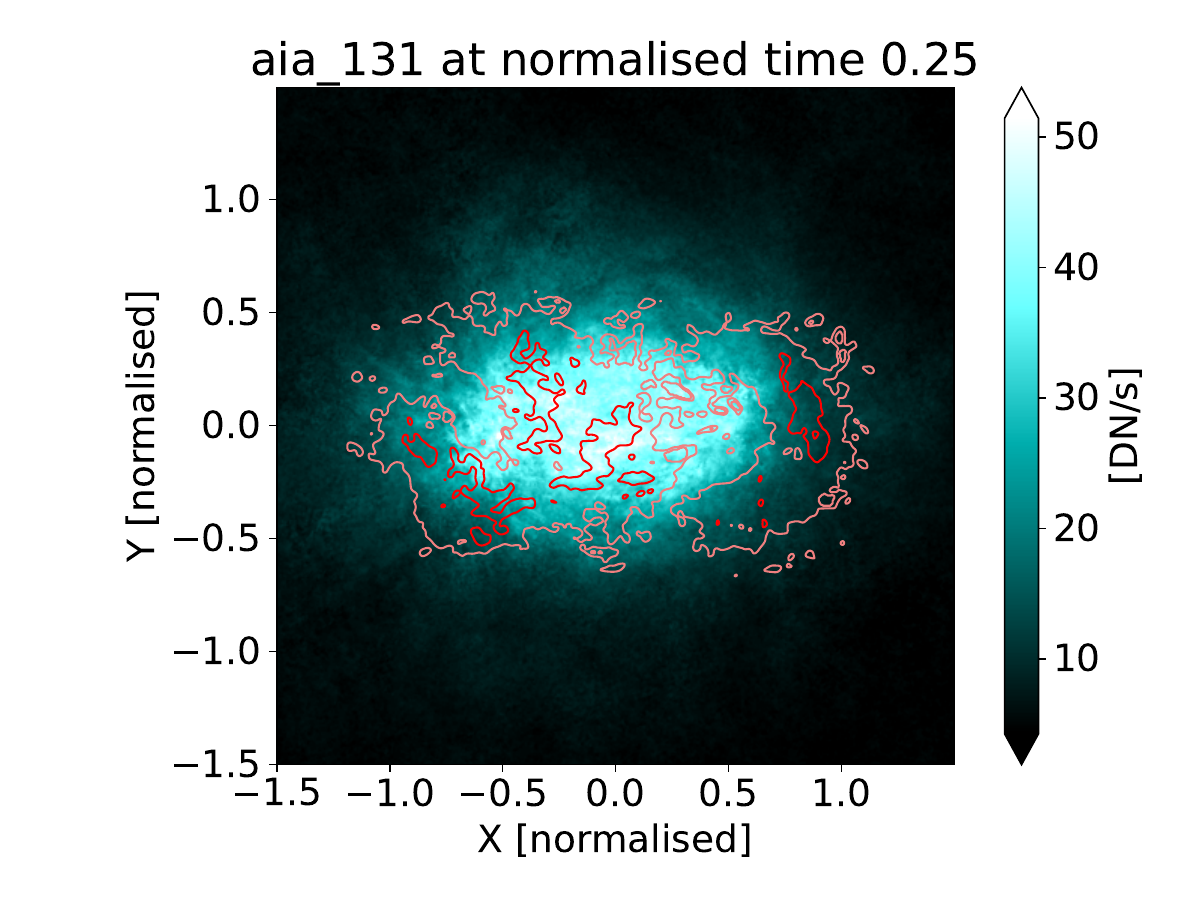}
    \includegraphics[width=0.3\textwidth]{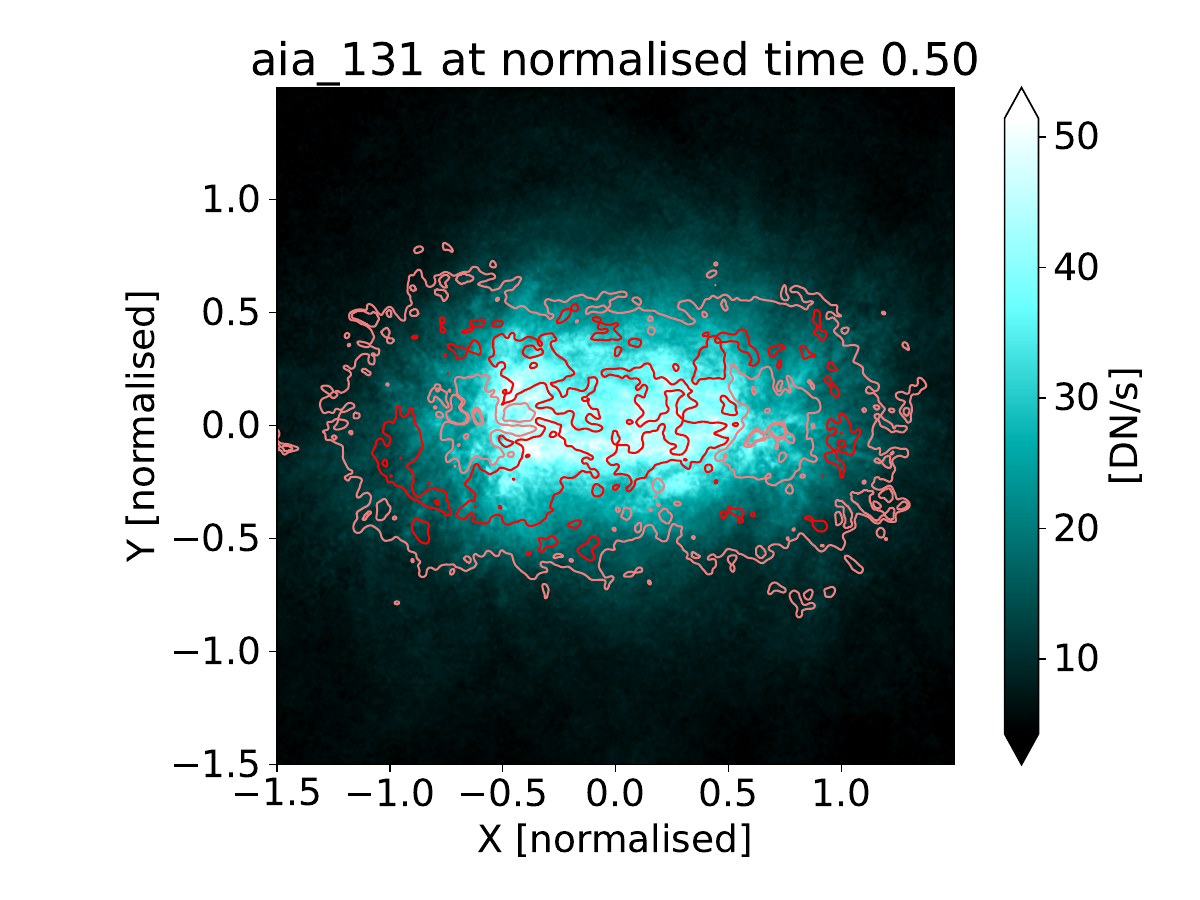}
    \includegraphics[width=0.3\textwidth]{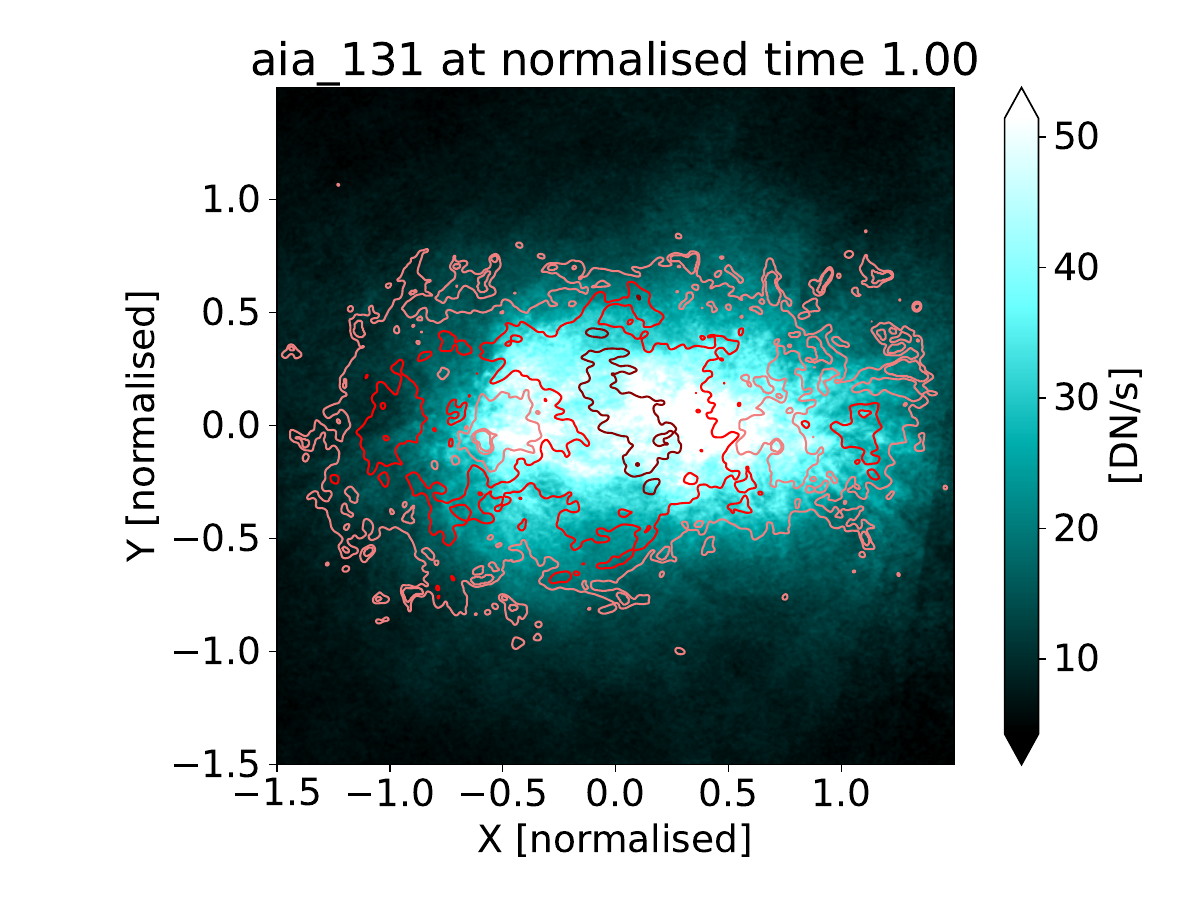} \\
    \includegraphics[width=0.3\textwidth]{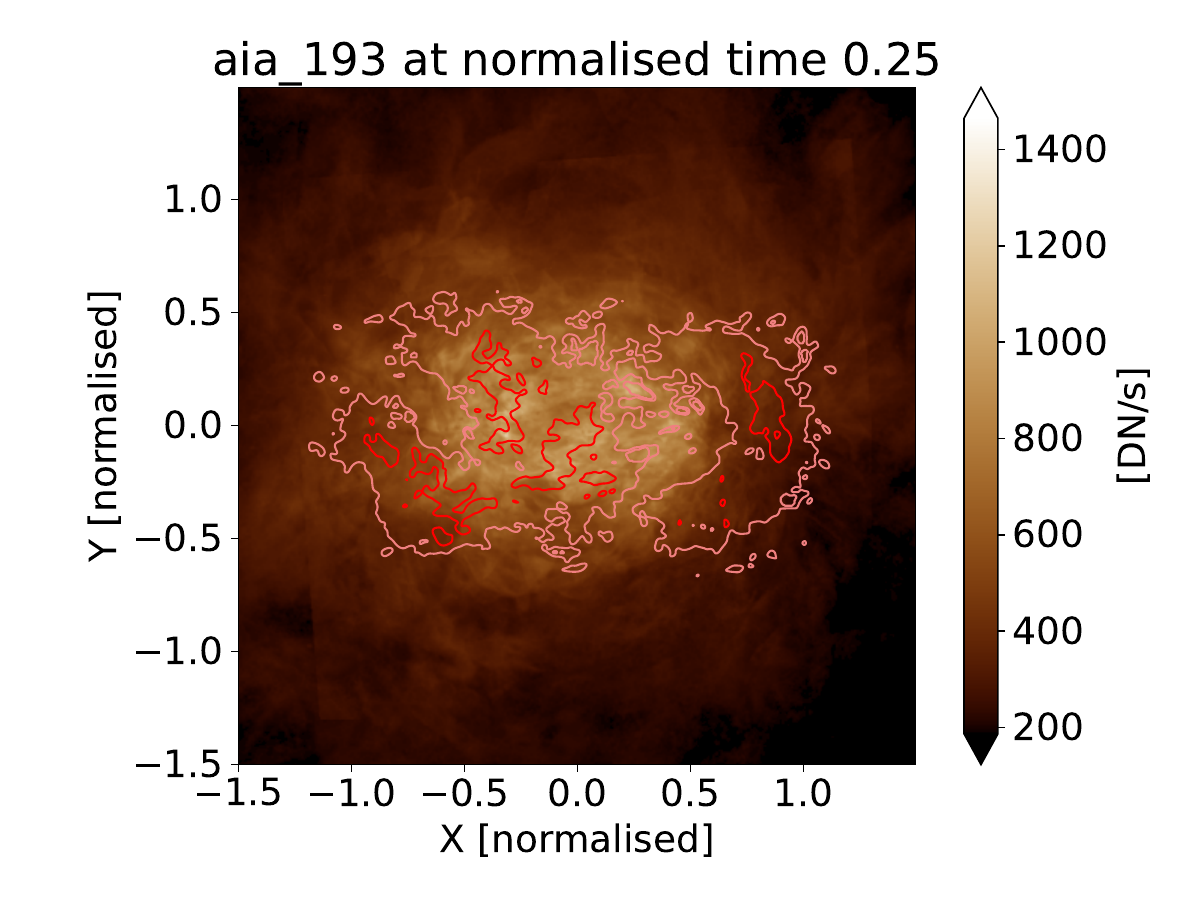}
    \includegraphics[width=0.3\textwidth]{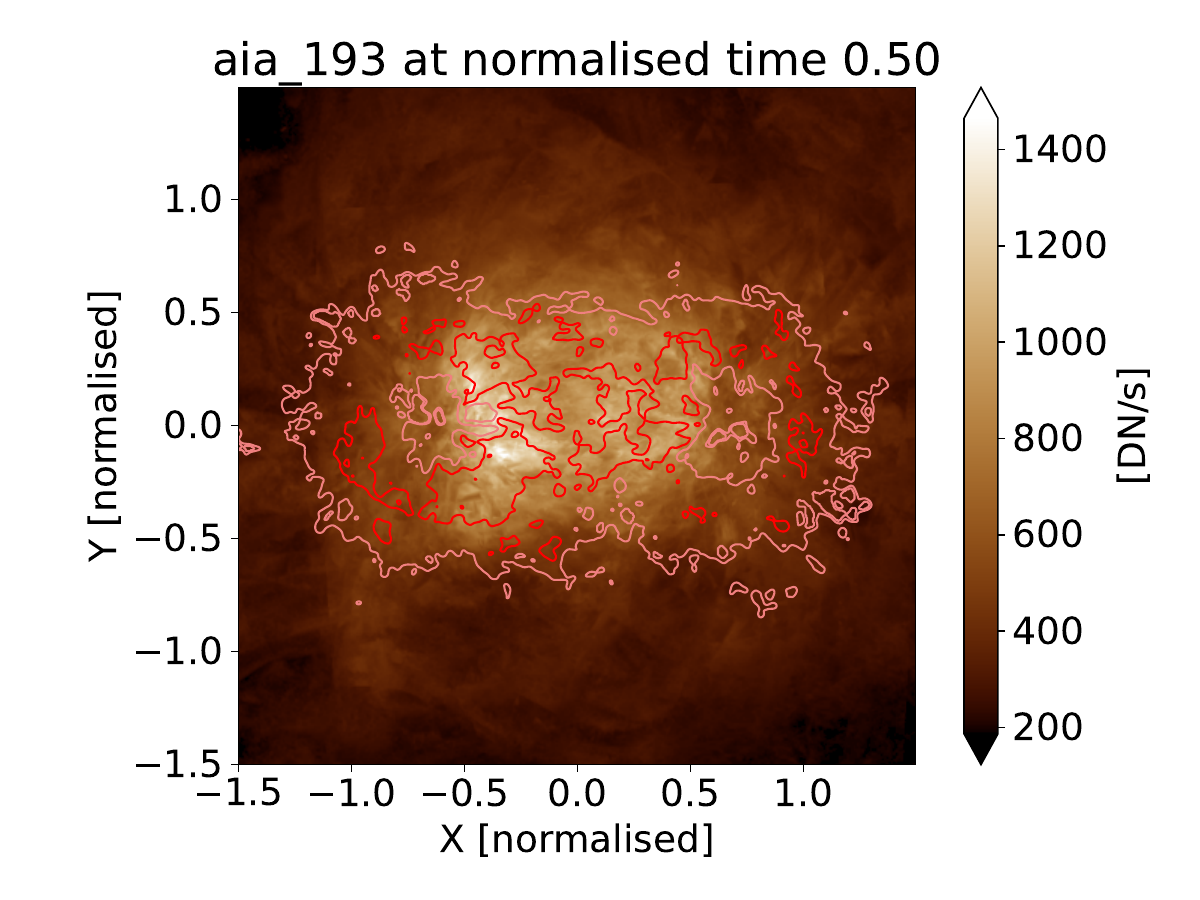}
    \includegraphics[width=0.3\textwidth]{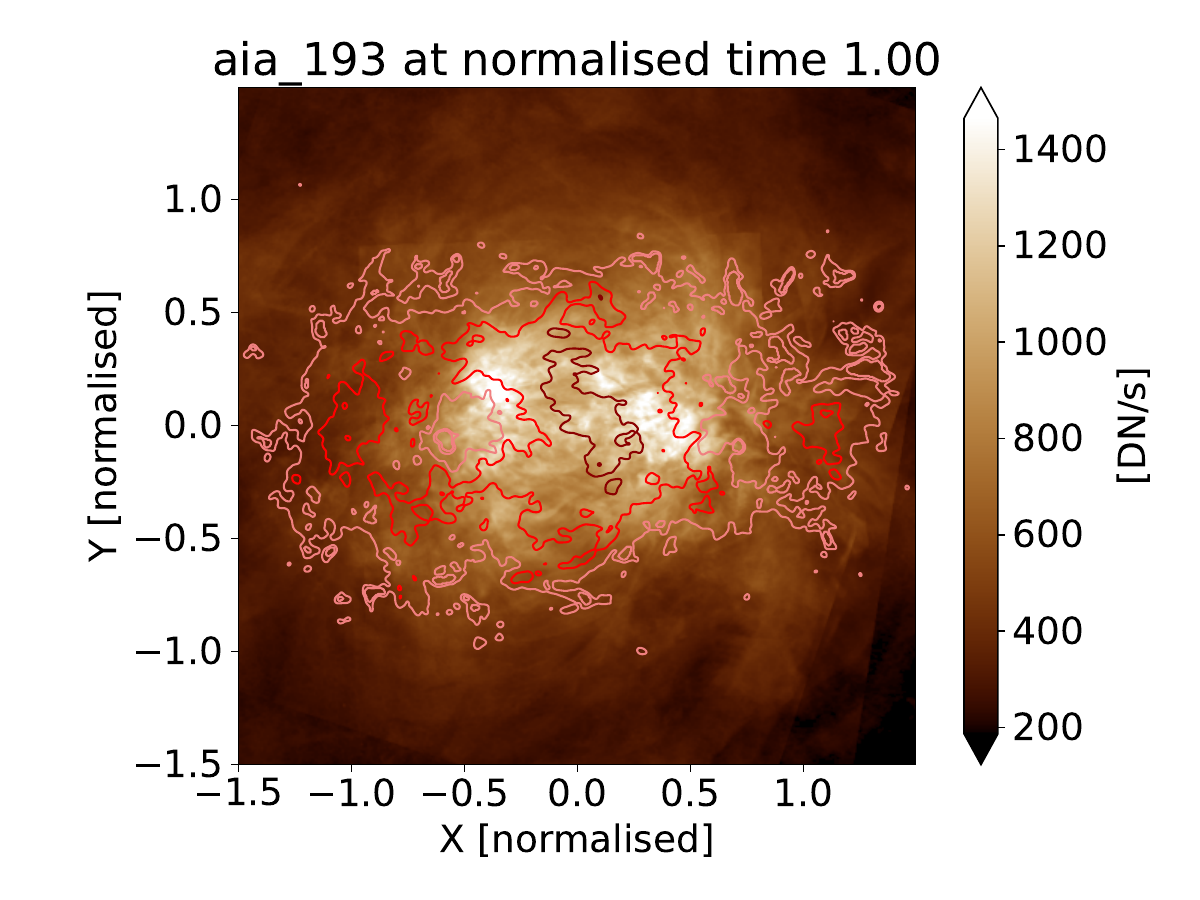}
    \caption{Snapshots of the average line-of-sight intensity of the normalised AAR in several AIA channels at normalised times 0.25, 0.5, and 1.0. Polarity barycentres are located at $\pm 0.5$ on the horizontal axis and 0 on the vertical axis. Contours of the vertically integrated electric current at 10, 20, and 30~kA/m are overplotted for reference. Channel 1600~\AA{} corresponds to $\approx$10\,000~K at 400--500~km height; 304~\AA{} to $\approx$50\,000~K at 2--3~Mm; 171~\AA{} to 0.63~MK at 5--10~Mm; 131~\AA{} has significant contributions at 0.4~MK and 10~MK, forming at 3--8~Mm and $>$40~Mm. Movies of the full evolution are available from Zenodo (\protect\url{https://doi.org/10.5281/zenodo.25395557}).}
    \label{fig:AIA1}
\end{figure*}

\begin{figure*}[!ht]
    \includegraphics[width=0.3\textwidth]{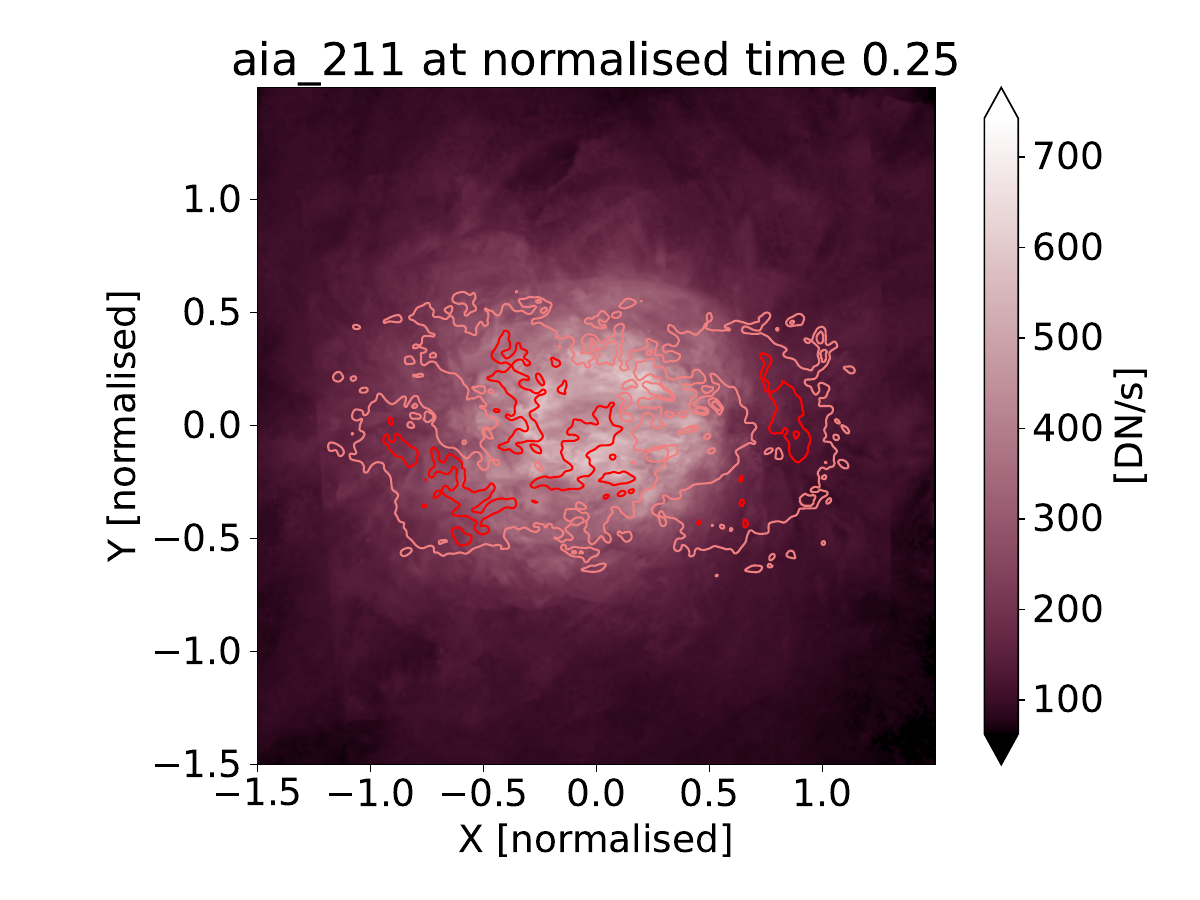}
    \includegraphics[width=0.3\textwidth]{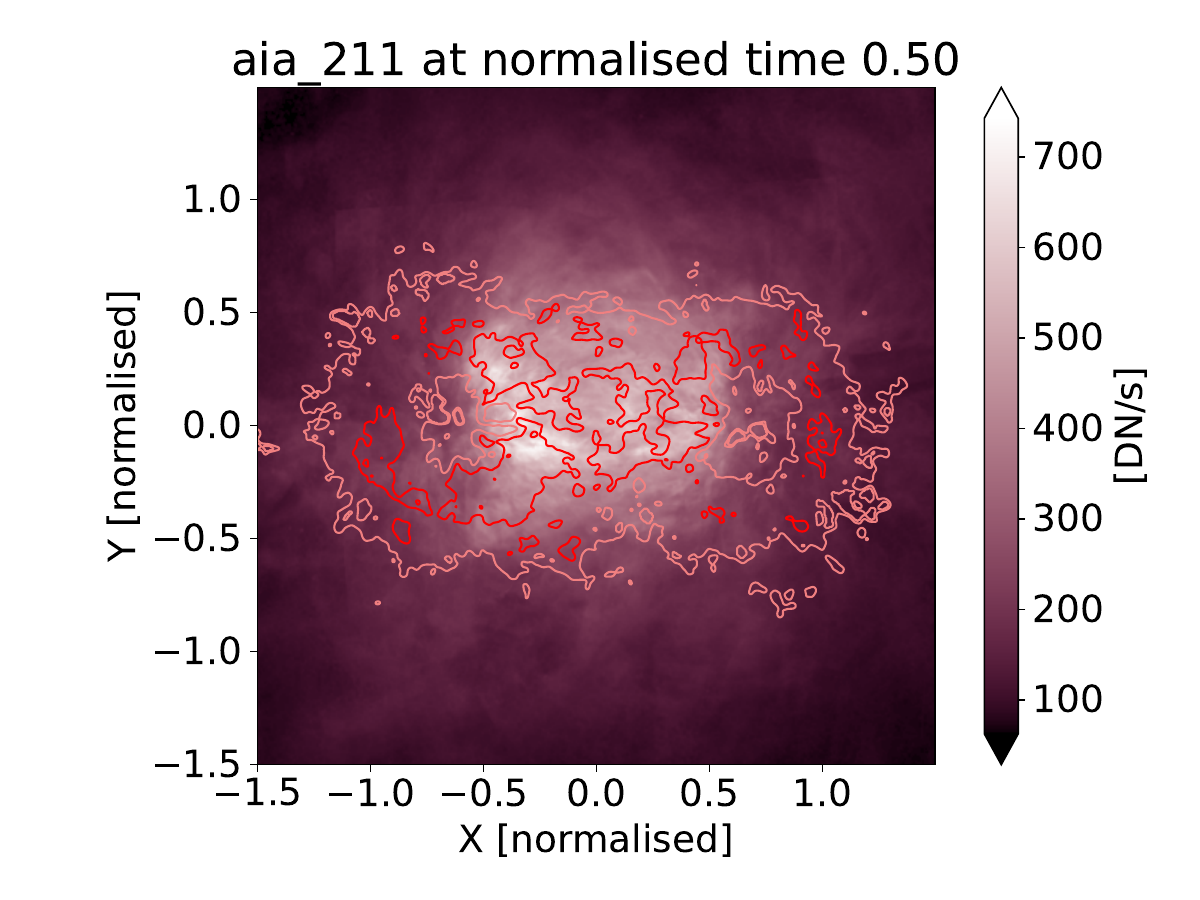}
    \includegraphics[width=0.3\textwidth]{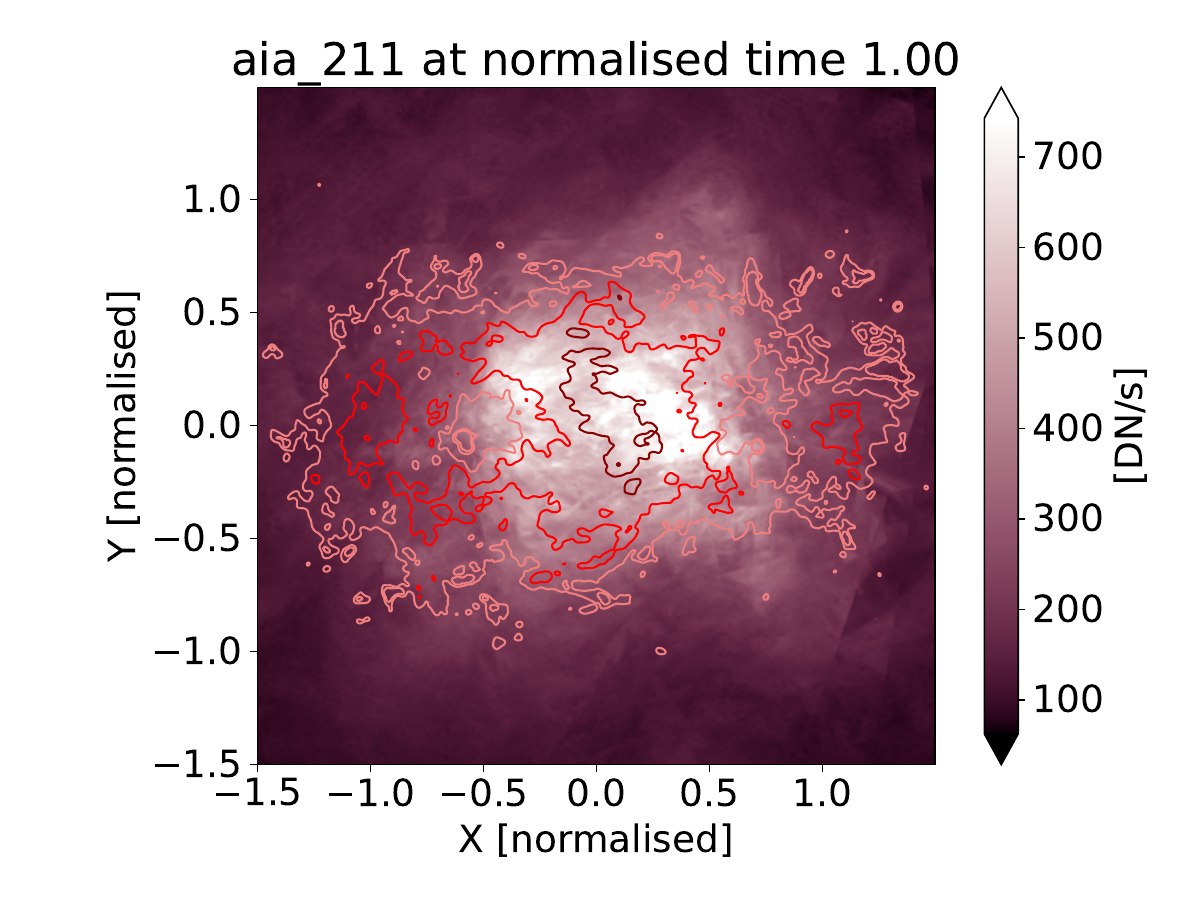} \\
    \includegraphics[width=0.3\textwidth]{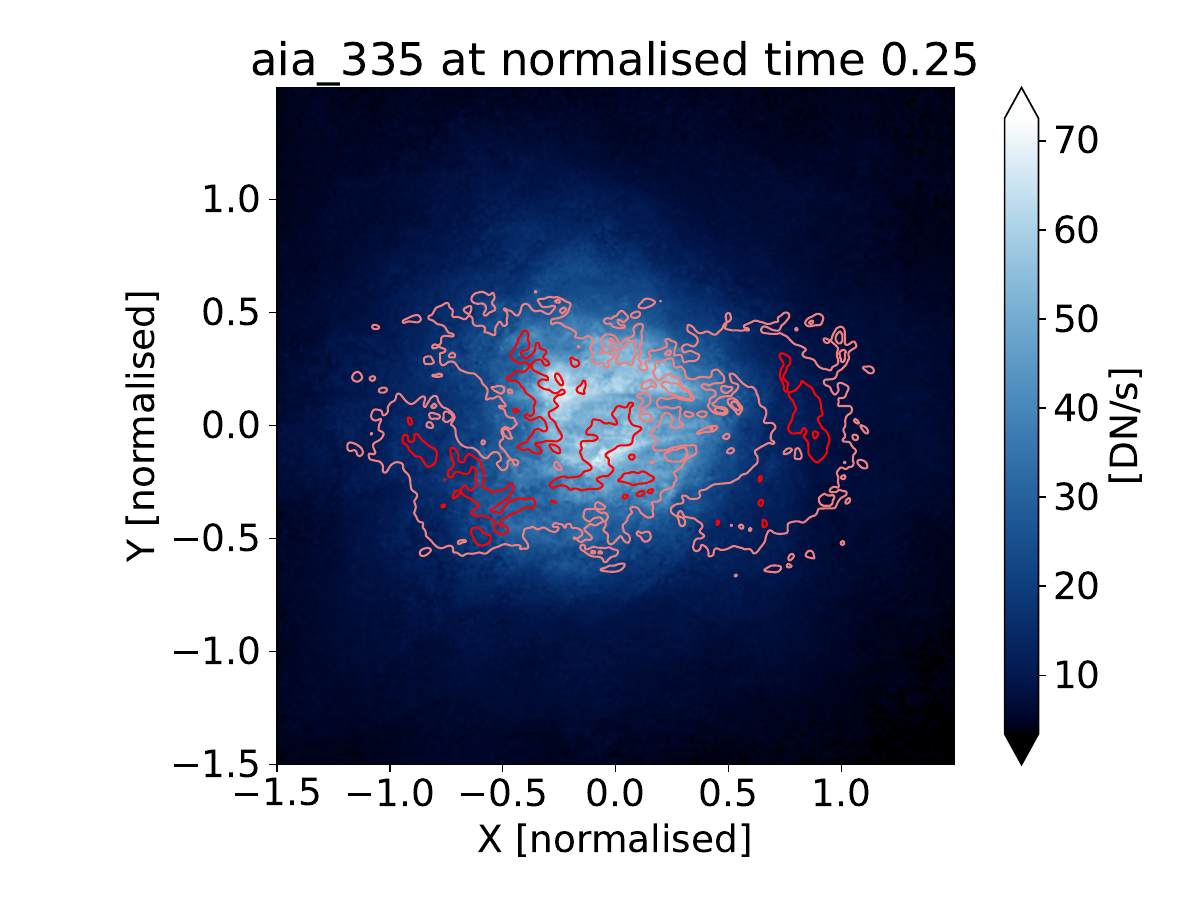}
    \includegraphics[width=0.3\textwidth]{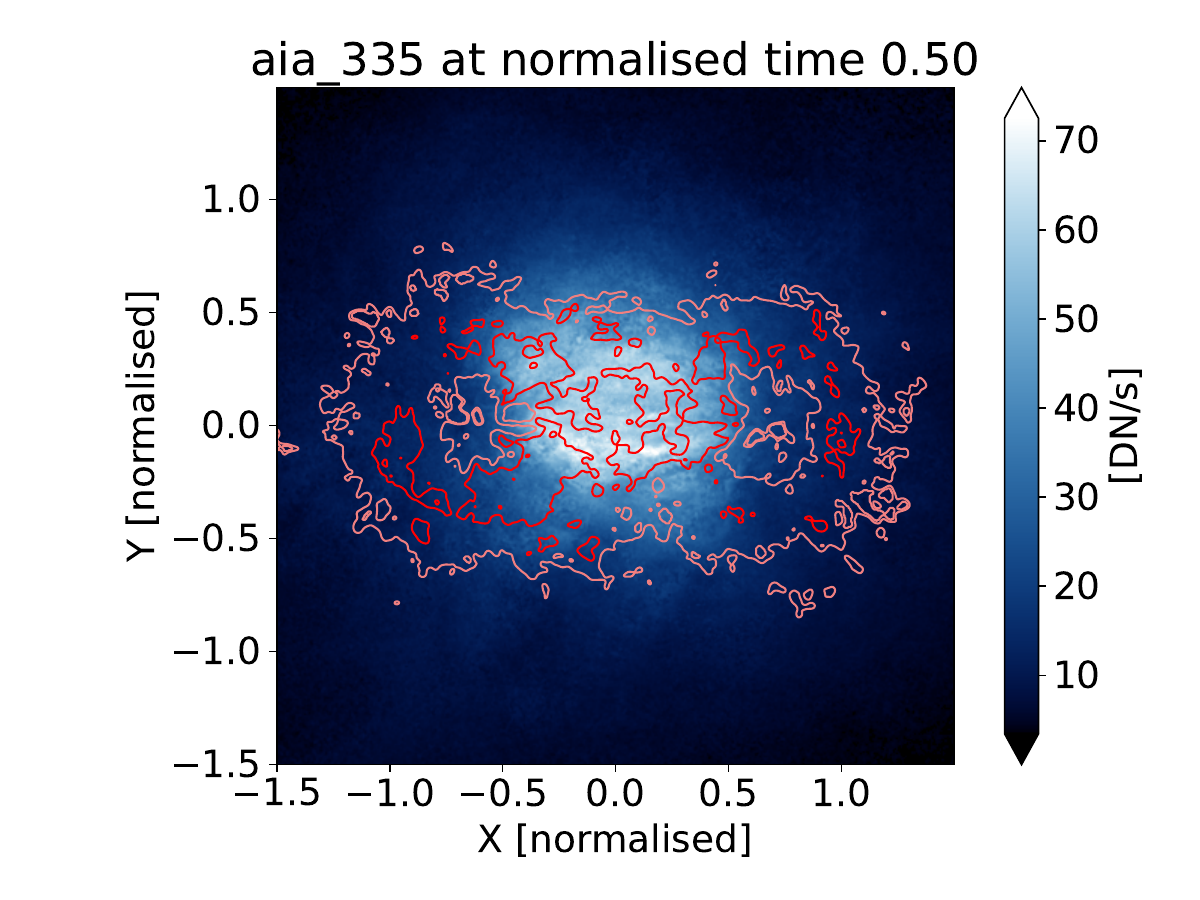}
    \includegraphics[width=0.3\textwidth]{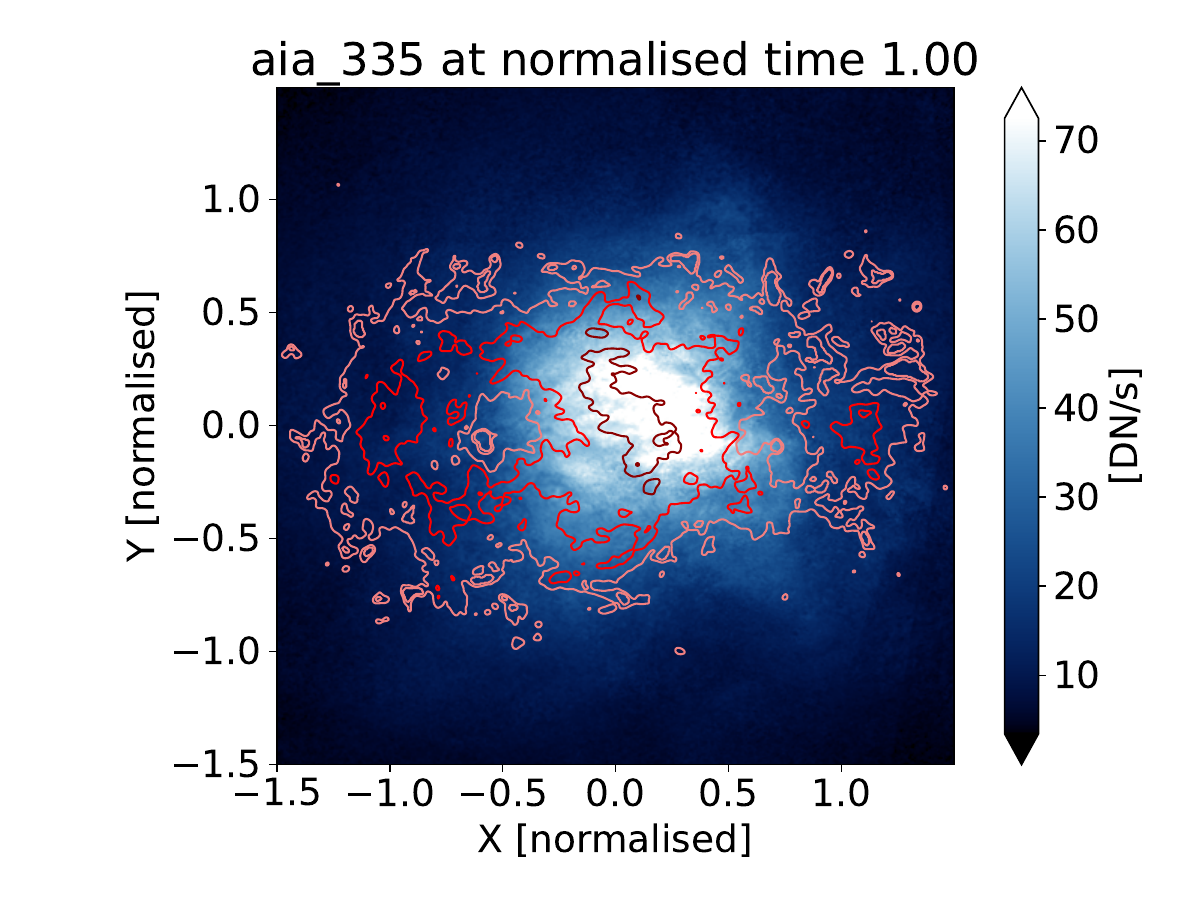} \\
    \includegraphics[width=0.3\textwidth]{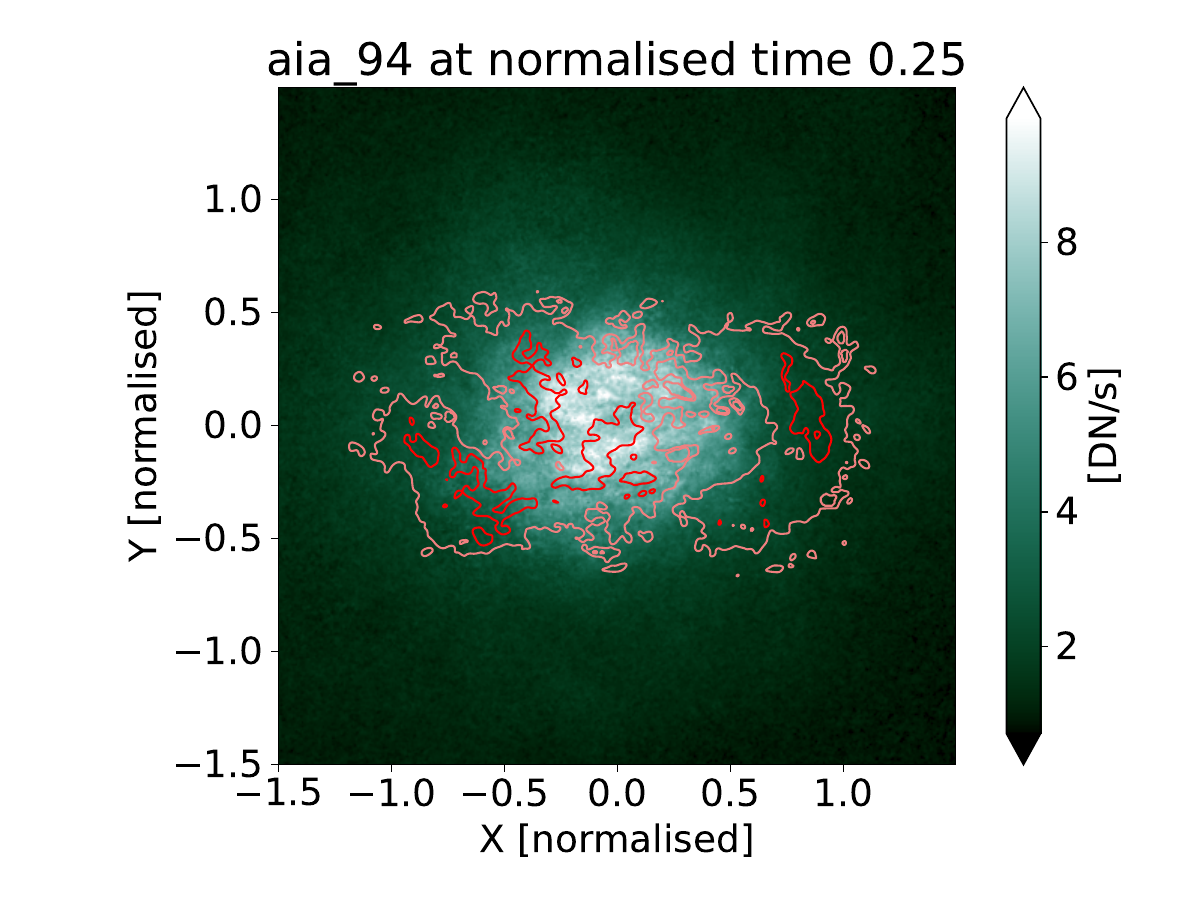}
    \includegraphics[width=0.3\textwidth]{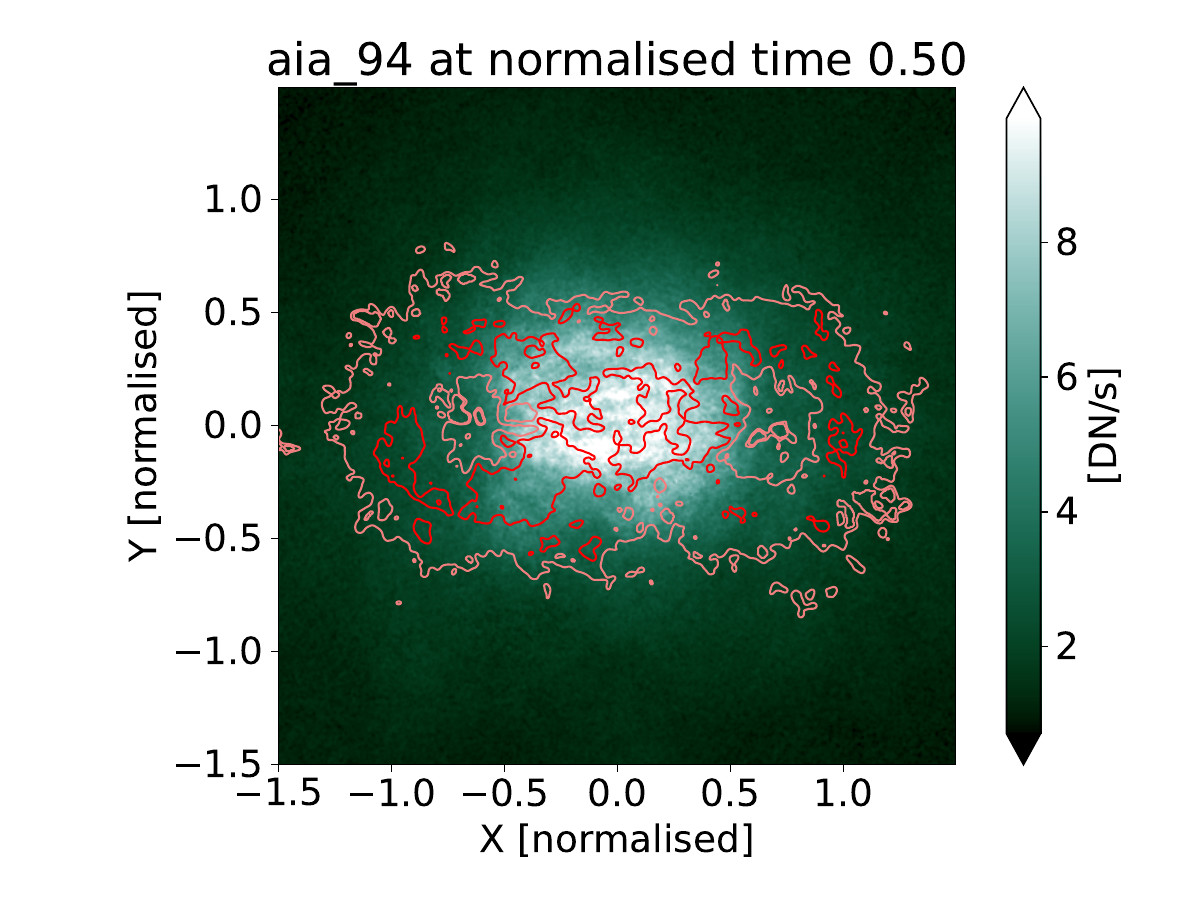}
    \includegraphics[width=0.3\textwidth]{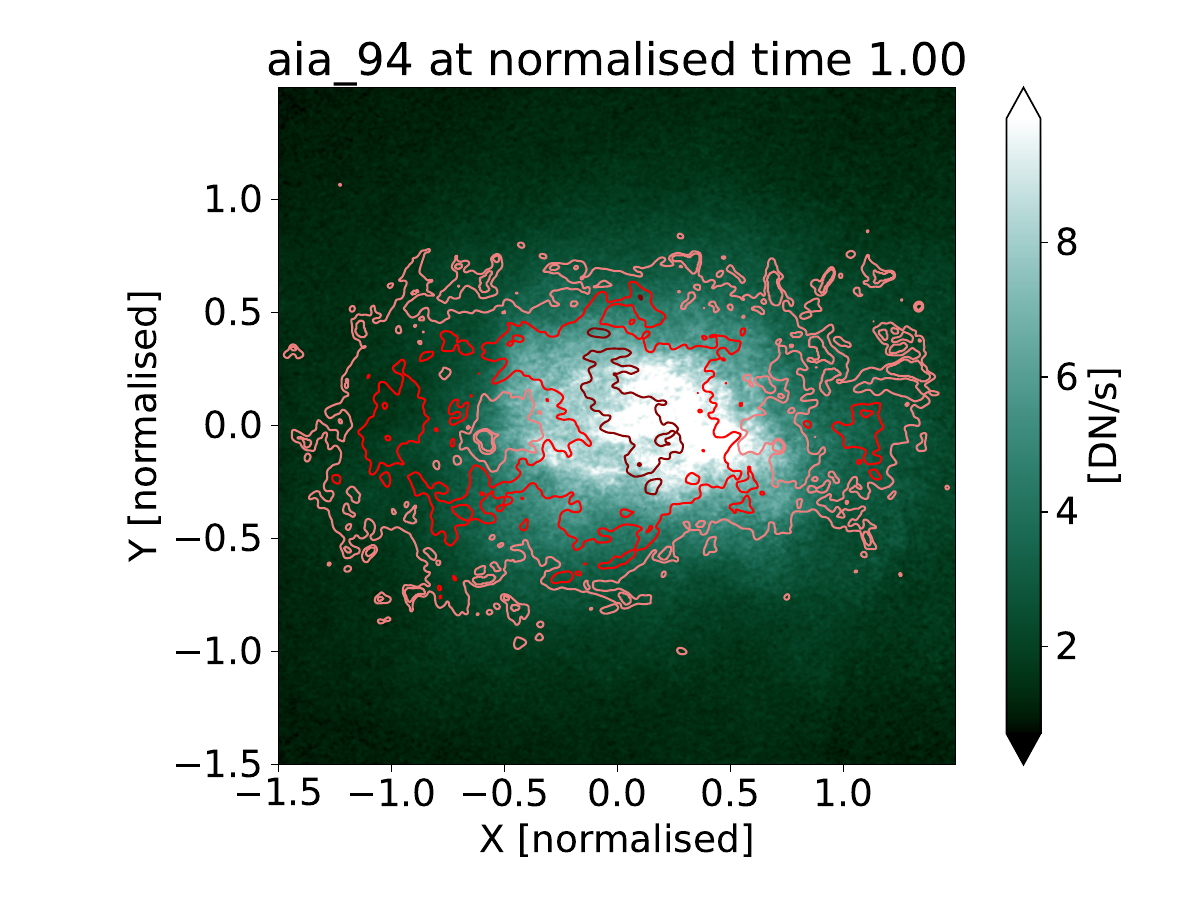} \\
    \includegraphics[width=0.3\textwidth]{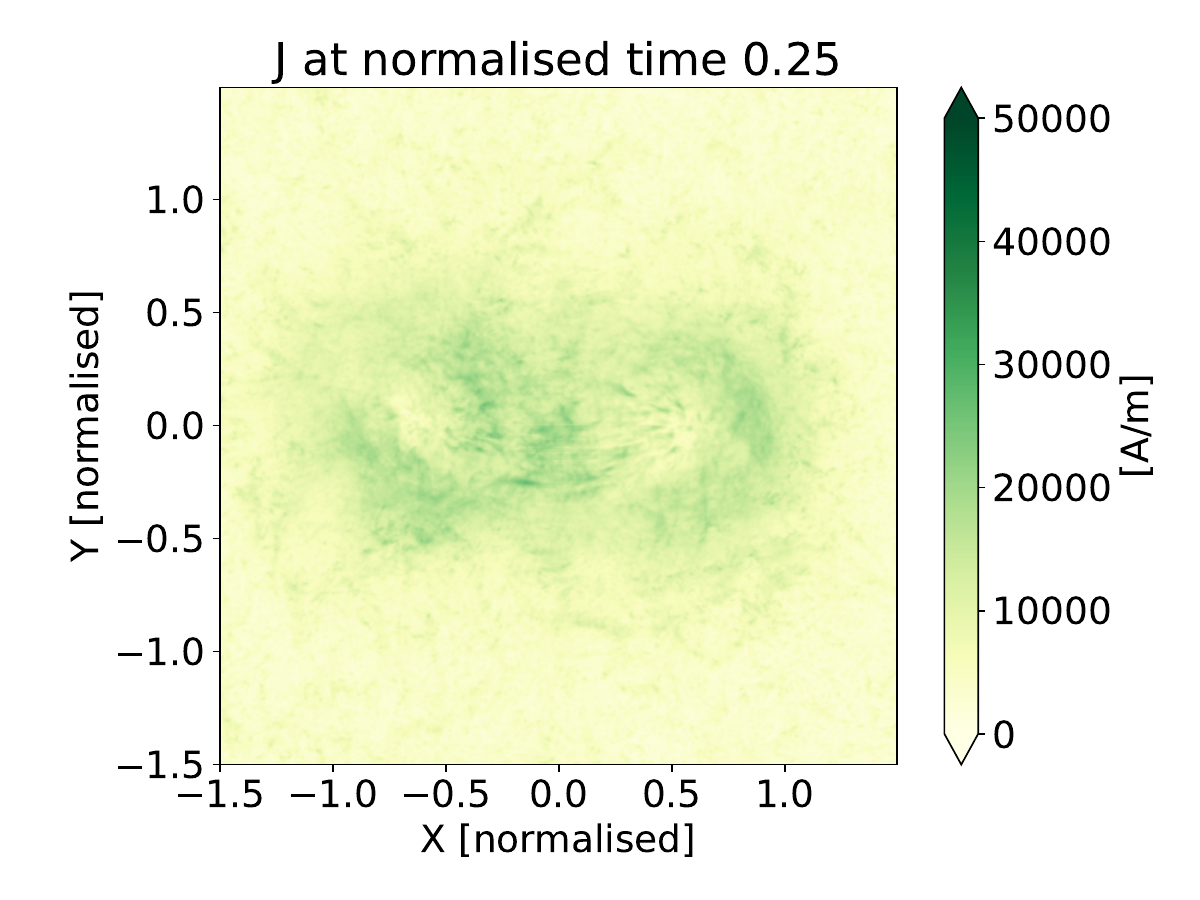}
    \includegraphics[width=0.3\textwidth]{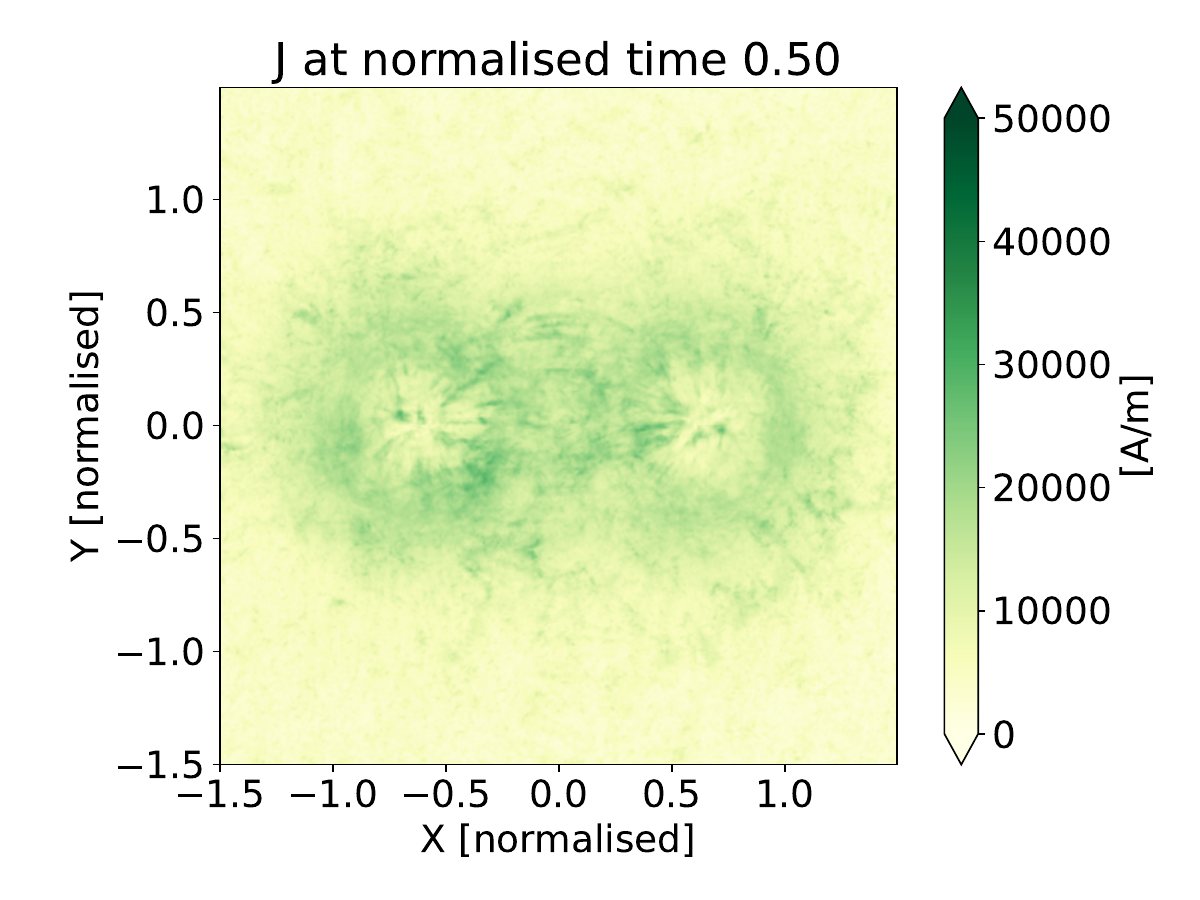}
    \includegraphics[width=0.3\textwidth]{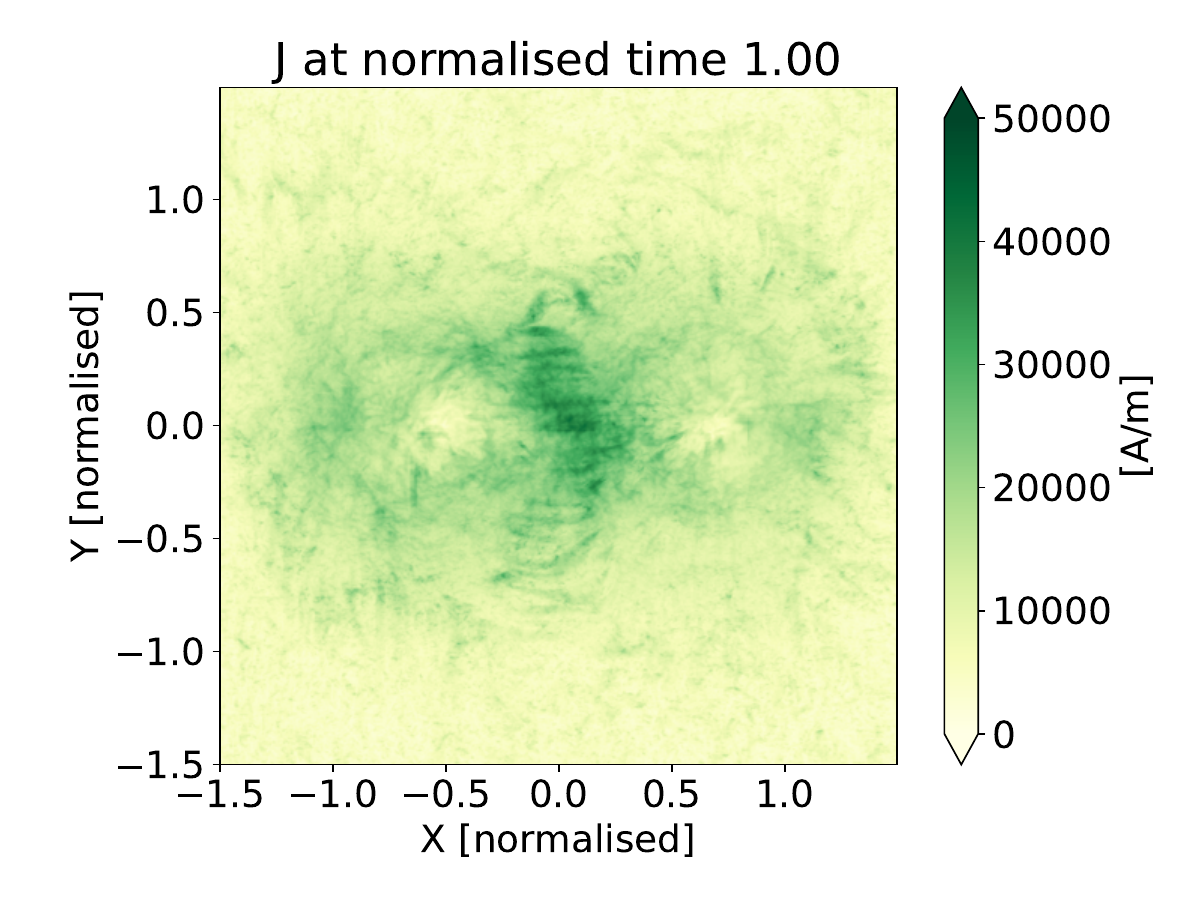} \\
    \includegraphics[width=0.3\textwidth]{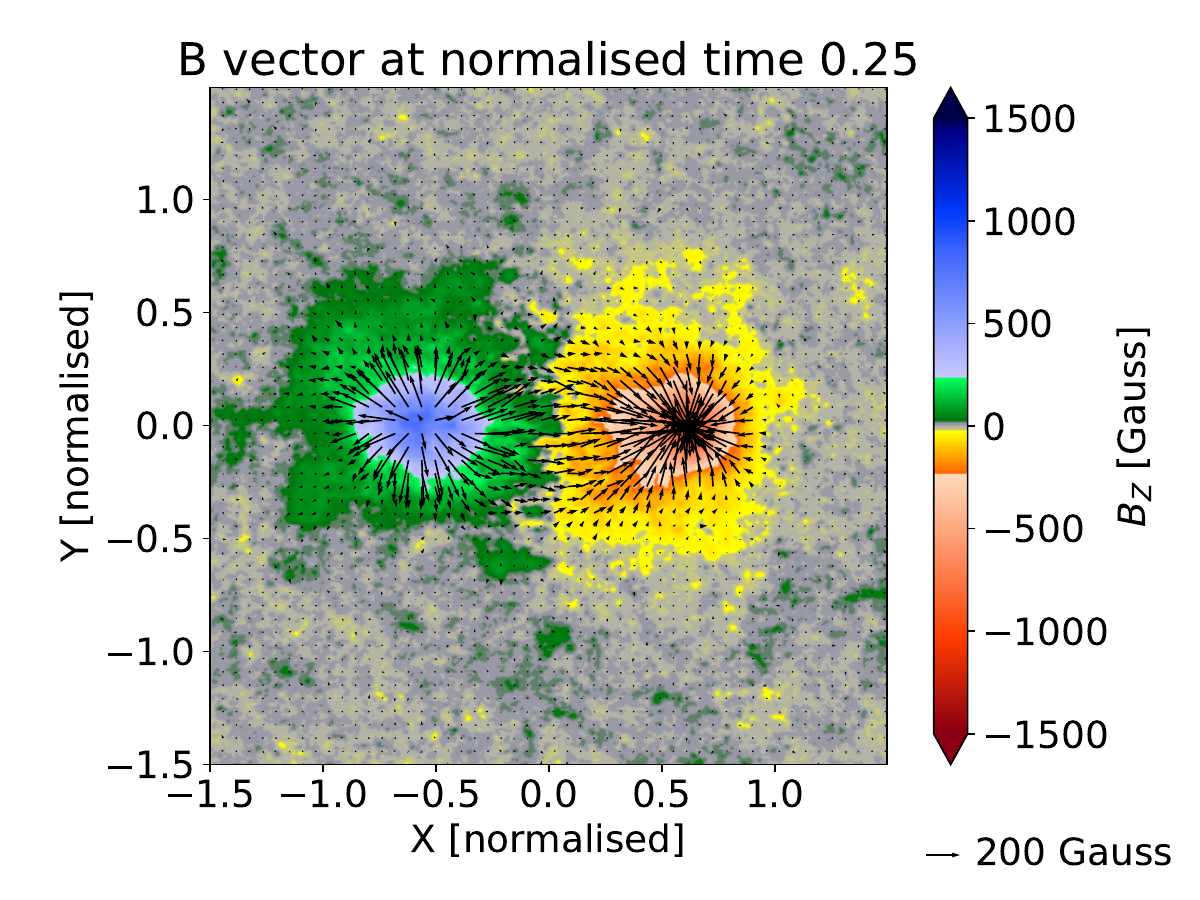}
    \includegraphics[width=0.3\textwidth]{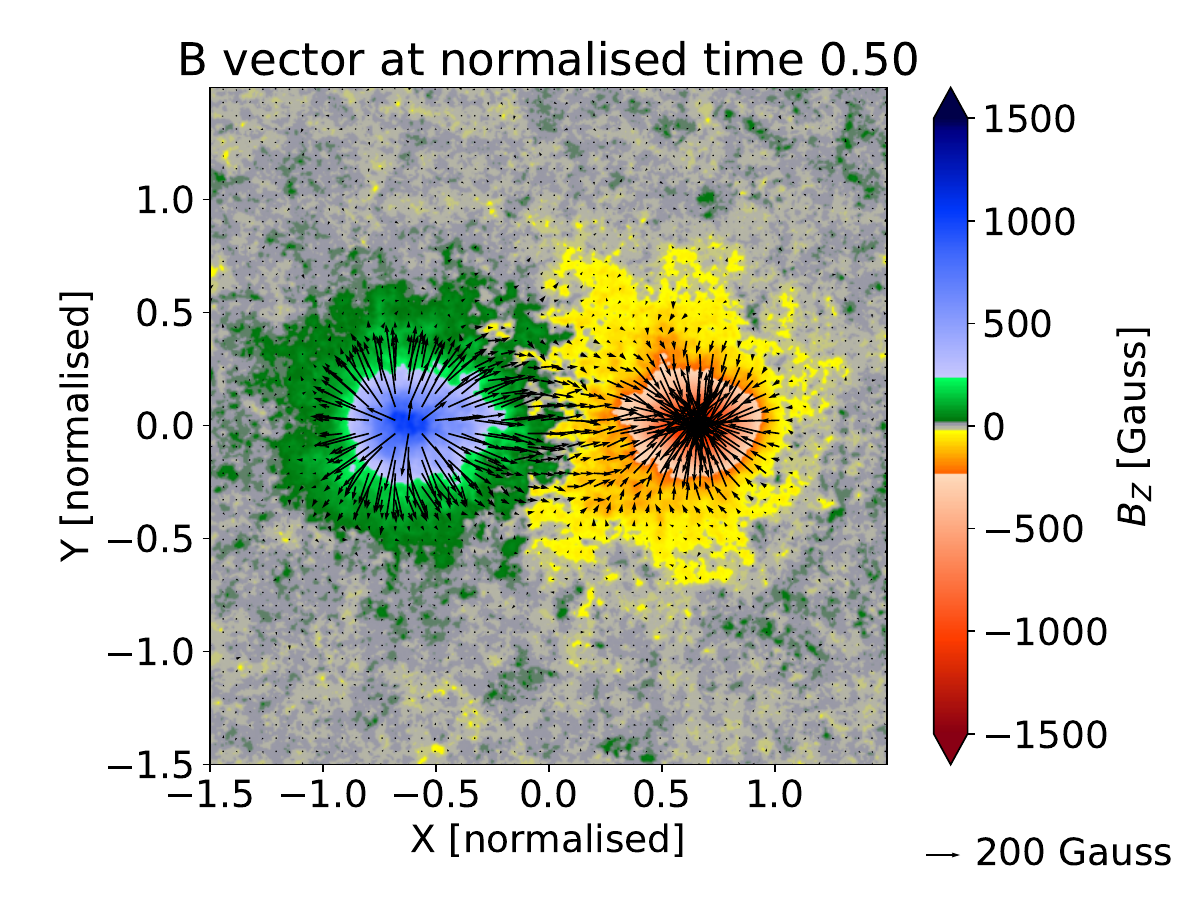}
    \includegraphics[width=0.3\textwidth]{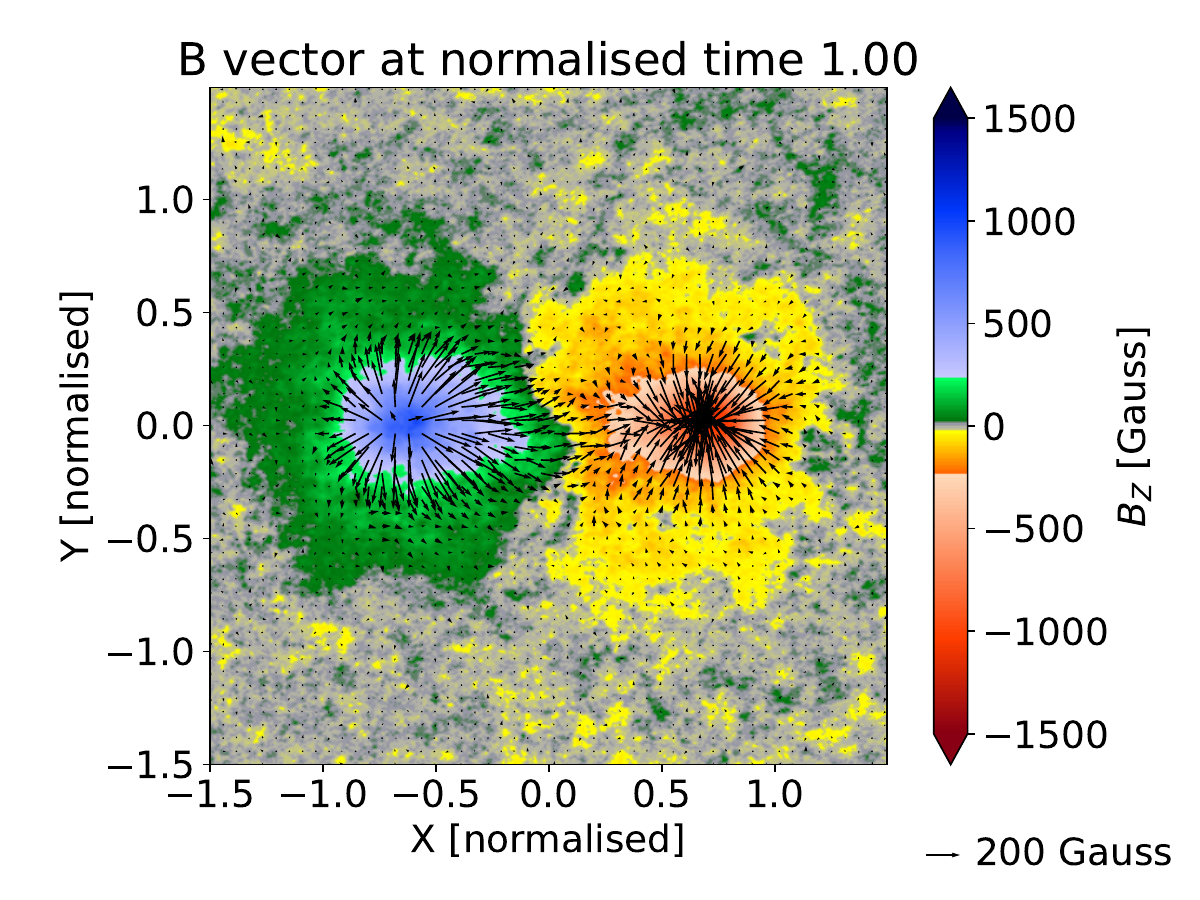}
    \caption{Continuation of Fig.~\ref{fig:AIA1}. Channel 193~\AA{} is sensitive to 1.5~MK and 20~MK at 10--30~Mm; 211~\AA{} to 2~MK at 15--40~Mm; 335~\AA{} to 2.5~MK at 20--50~Mm; and 94~\AA{} to 6.3~MK at 30--100~Mm. The bottom two rows show maps of the vertically integrated electric currents and the vector magnetic field.}
    \label{fig:AIA2}
\end{figure*}

Both the free energy and the total electric current build up mainly during the rapid
emergence phase and continue to grow slower afterwards. The light curves of the hotter AIA
channels (193, 211, 335, 94, and 131\,\AA; Fig.~\ref{fig:lightcurves}) evolve in a similar
way: they rise steeply until $T \approx 0.15$--$0.2$ and then increase gradually until the
flux maximum. The cooler 1600 and 304\,\AA\ channels behave differently, saturating at
$T\approx 0.2$--$0.3$ and declining afterwards. The magnetic energies and currents are
derived from extrapolations of the HMI data, whereas the EUV fluxes are independent
observational quantities from a different instrument. The common evolution nevertheless
does not by itself demonstrate a causal link between the currents and the coronal
emission. The diagnostics of the residual forces and of the current alignment follow the
growth of the unsigned magnetic flux (Appendix~\ref{app:benchmarks}), and both the total current
and the coronal emission may simply scale with the amount of emerged flux.
The steep rise of the hot channels ends somewhat earlier ($T \approx 0.2$) than
that of the currents and of the free energy ($T \approx 0.3$--$0.4$), and the small
brightness bump seen in these channels around $T \approx 0.15$ has no counterpart in the
magnetic quantities. 

The maps of the vertically integrated unsigned current (Figs.~\ref{fig:AIA1} and
\ref{fig:AIA2}, and Appendix~\ref{app:evol}) evolve systematically. At $T=0$ the current
is weak and diffuse, with only a slight enhancement along the polarity inversion line of
the emerging bipole. At $T=0.25$--$0.5$ the current is lowest in the umbrae, where the
field is strong, nearly vertical, and smooth, and it is concentrated in annuli around both
spots. These annuli coincide with the pseudo-penumbra, where the field is inclined, and
they extend to $\approx 0.5$ normalised units from the spot centres. The annulus around
the trailing polarity is stronger and more extended than that around the leading
polarity. From $T \approx 0.75$ onwards the largest values, 30--40\,kA\,m$^{-1}$, are found
in the core of the AR between the two polarities. This concentration is elongated in the
meridional direction along the polarity inversion line, where the vertical integration
crosses the whole arcade of loops connecting the polarities. The radial and striated fine
structure of the maps is below the scale of 0.1 in normalised coordinates and is not
interpreted.

These maps have to be read with the results of Appendix~\ref{app:benchmarks} in mind. The
currents in the models are poorly aligned with the magnetic field, and above 5\,Mm their
orientation with respect to the field is close to random. The maps therefore do not trace
field-aligned currents of a force-free equilibrium; they show where the modelled field
departs from the potential one. In this view the annuli mark the pseudo-penumbra
because the potential field would have a strong horizontal component there, whereas the
observed average horizontal field is weaker; in the umbrae both fields agree. The spatial distribution of the
vertically integrated currents correlates most closely with the emission measure at
$\approx 10^6$\,K, and in the AIA filters it resembles most closely the emission in the
171\,\AA\ channel and the core emission in the 131\,\AA\ channel, both of which have a
significant contribution from plasma near one million Kelvin. 

\subsection{AIA EUV channels and DEM inversion}\label{sec:AIA}

The UV/EUV appearance of the AAR depends on the filter.
Figure~\ref{fig:lightcurves} shows spatially integrated and normalised light curves (LCs)
from eight SDO/AIA filters and the HMI pseudo-continuum intensity versus normalised time
$T$. The pseudo-continuum intensity decreases from the beginning to about $T = 0.2$ and
then oscillates around 0.5, consistent with the formation of dark spots. The time evolution
of the LCs for 1600\,\AA\ and 304\,\AA\ differs from 171\,\AA\ and from the rest shown
in the bottom panel. The LCs of all UV/EUV channels rise approximately to $T = 0.2$. While
the cooler AIA channels saturate during $T=0.2$--$0.6$ and then decrease, the hotter EUV
channels rise slowly and continuously, with a steeper slope until $T \sim 0.15$ followed by
shallower slope afterwards. The LCs
thus mirror the evolution of the AAR as seen in the SDO/AIA channels (see
Appendix~\ref{app:evol}).

The evolution in the cooler channels, 1600 and 304\,\AA, differs from the hotter ones
(Figs.~\ref{fig:AIA1}, \ref{fig:AIA2}, and Appendix~\ref{app:evol}). At $T = 0.00$ both
channels show bright emission at the centre of the emerging AAR, shifted slightly to the
right. The early brightening is likely caused by reconnection events triggered by new flux
emergence into the pre-existing field. The integrated $J$ map traces low-lying
current-carrying loops at this location. From $T = 0.25$, the 1600\,\AA\ channel differs
from 304\,\AA\ because the emerging magnetic field of the main polarities
\citep{2022A&A...664A...2T, 2024A&A...690A.356T} suppresses the 1600\,\AA\ radiation
\citep{2019ApJ...870..114S}, making sunspots appear dark. The brightest emission at
$T = 0.25$ is located along the axis of the emerging bipole; later the emission in the central
part decreases and faint halos appear around the main polarities. In the 304\,\AA\ channel
the emission remains concentrated within the central part of the main bipole
(Appendix~\ref{app:evol}), and with time it traces the inner low-lying loops seen in the $J$
maps. The 304\,\AA\ band is sensitive to optical thickness effects: cool, dense material can
absorb the He\,\textsc{ii} emission and suppress the observed signal. The integrated
304\,\AA\ light curve saturates at $T \approx 0.5$ and subsequently decreases, consistent
with the formation of chromospheric condensations (e.g.\ coronal rain) that absorb in this
channel, as previously observed in individual active regions \citep{2015A&A...577A.136V}.

Among the hotter channels, we distinguish two subgroups: 171, 131, 193, 211\,\AA\ and
335, 94\,\AA. At $T = 0.00$, channels 171 and 131\,\AA\ show enhanced emission shifted
slightly to the right of centre, while 193 and 211\,\AA\ show enhanced emission over a faint
diffuse background (Figs.~\ref{fig:AIA1}, \ref{fig:AIA2}, and Appendix~\ref{app:evol}).
This diffuse background arises from coronal structures present before the AAR begins to
emerge. The 335 and 94\,\AA\ channels show rather faint emission, as they are also
sensitive to lines originating from temperatures $\log\Theta = 5.6$--$6.05$
\citep{2011A&A...535A..46D, 2013A&A...558A..73D}.

At $T=0.25$ and $T=0.50$, the 171 and 131\,\AA\ channels show the AAR developing a
typical bipolar AR structure with higher loops fanning out from the main polarities and lower
loops in the core (Figs.~\ref{fig:AIA1}, \ref{fig:AIA2}), consistent with the evolution of
integrated $J$. The loop structure is best visible in 171\,\AA\ owing to its temperature
response characteristics \citep{2012SoPh..275...41B, 2011A&A...535A..46D,
2013A&A...558A..73D}. The other channels, mainly 131\,\AA, show the brightest emission
primarily in the core of the AAR, with only a hint of fan loops visible
(Appendix~\ref{app:evol}). By $T=0.50$, channels 193 and 211\,\AA\ also resemble the
loop structure, 131\,\AA\ shows a developed fan of loops from the main polarities, and 335
and 94\,\AA\ show mainly a bright core. The AAR appears symmetric at this time. After
$T=0.50$ this symmetry breaks, especially in 171\,\AA\ but also in 131\,\AA\ and to a
lesser extent in 193 and 211\,\AA\
(Figs.~\ref{fig:AIA1}, \ref{fig:AIA2}, and Appendix~\ref{app:evol}). This apparent westward extension is most likely a projection effect, an artefact in `averaging', as many of the developed active regions in the sample were located on the western hemisphere due to the selection bias. 

At $T=0.75$ and $T=1.00$, core emission dominates in 131, 211, 335, and particularly
94\,\AA. The 131\,\AA\ channel still shows the fan of high loops from the main polarities.
The hot channels (335 and 94\,\AA) also show enhanced emission around the core and in the
fan at $T=1.00$ (Figs.~\ref{fig:AIA1}, \ref{fig:AIA2}, and Appendix~\ref{app:evol}).

For the DEM analysis we used averaged maps in the 94, 131, 171, 193, 211, and 335\,\AA\
channels, applying the regularised inversion of \cite{2012A&A...539A.146H} described in
Sect.~\ref{sec:DEM_inv}. Only a qualitative analysis is possible: the averaged maps contain
smeared structures rather than real coronal loops, and double-peaked temperature-response
functions for several SDO/AIA channels strongly influence the inversion results
\citep{1976A&A....49..239C, 2018LRSP...15....5D, 2013A&A...558A..73D}. We therefore
limit our discussion to describing the evolution of the inverted DEM profiles and comparing
them with published observations.

\begin{figure*}[!ht]
    \includegraphics[width=0.33\textwidth]{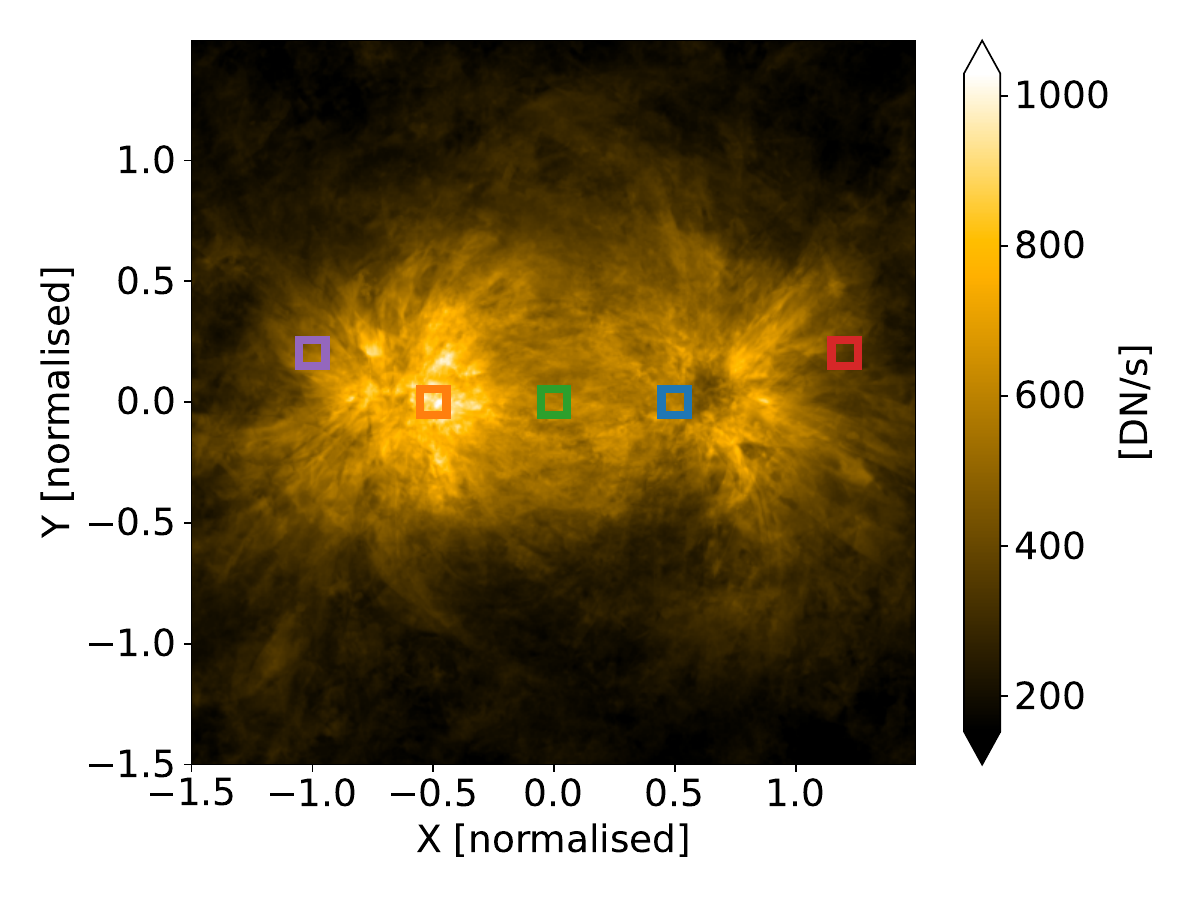} 
    \includegraphics[width=0.33\textwidth]{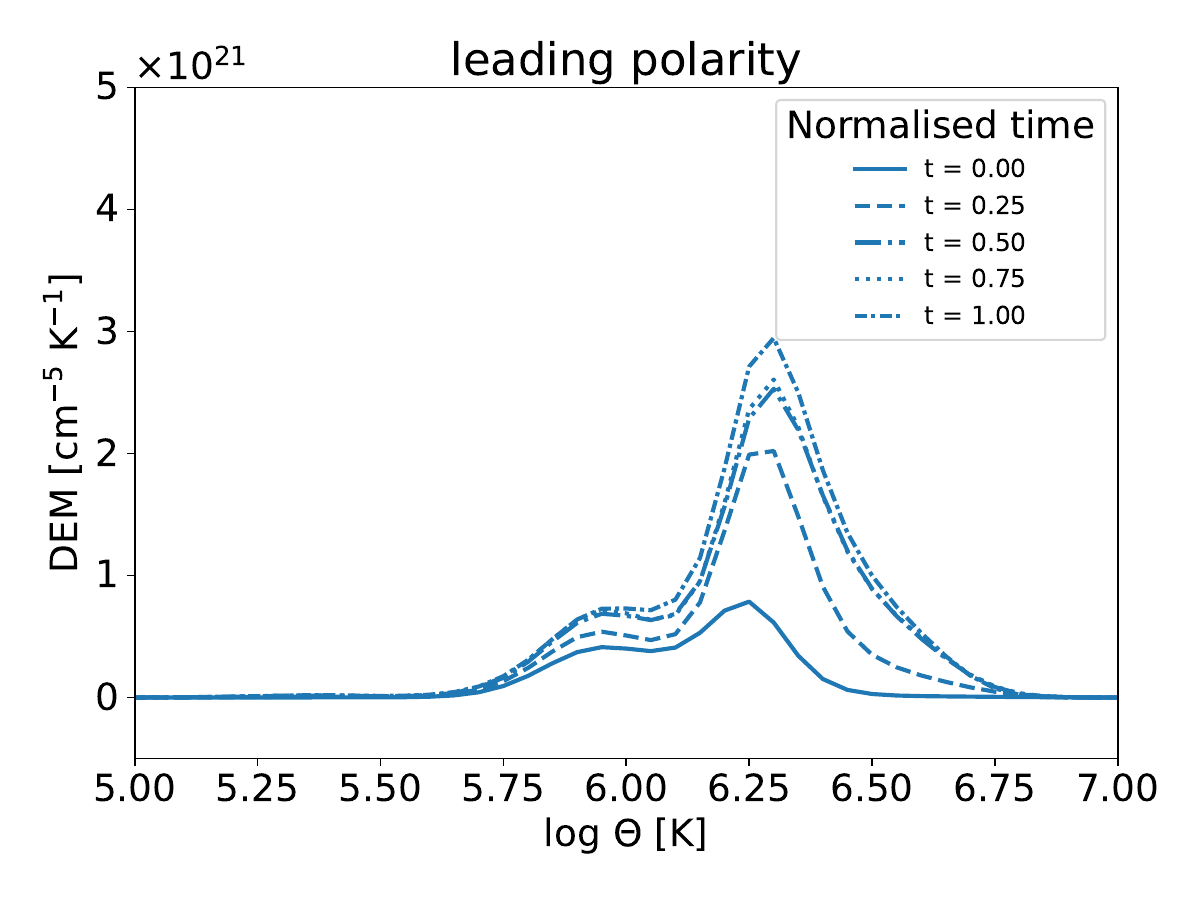} 
    \includegraphics[width=0.33\textwidth]{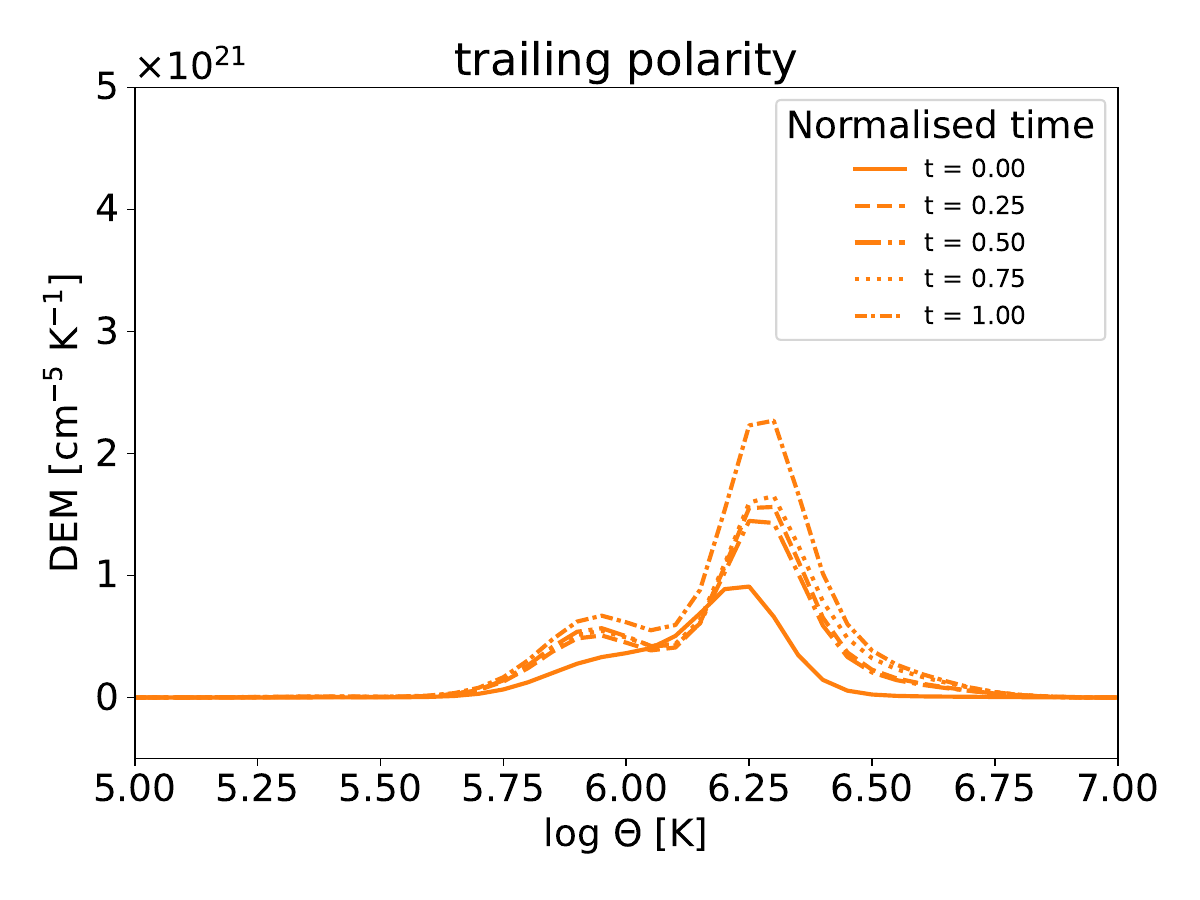} 
    \includegraphics[width=0.33\textwidth]{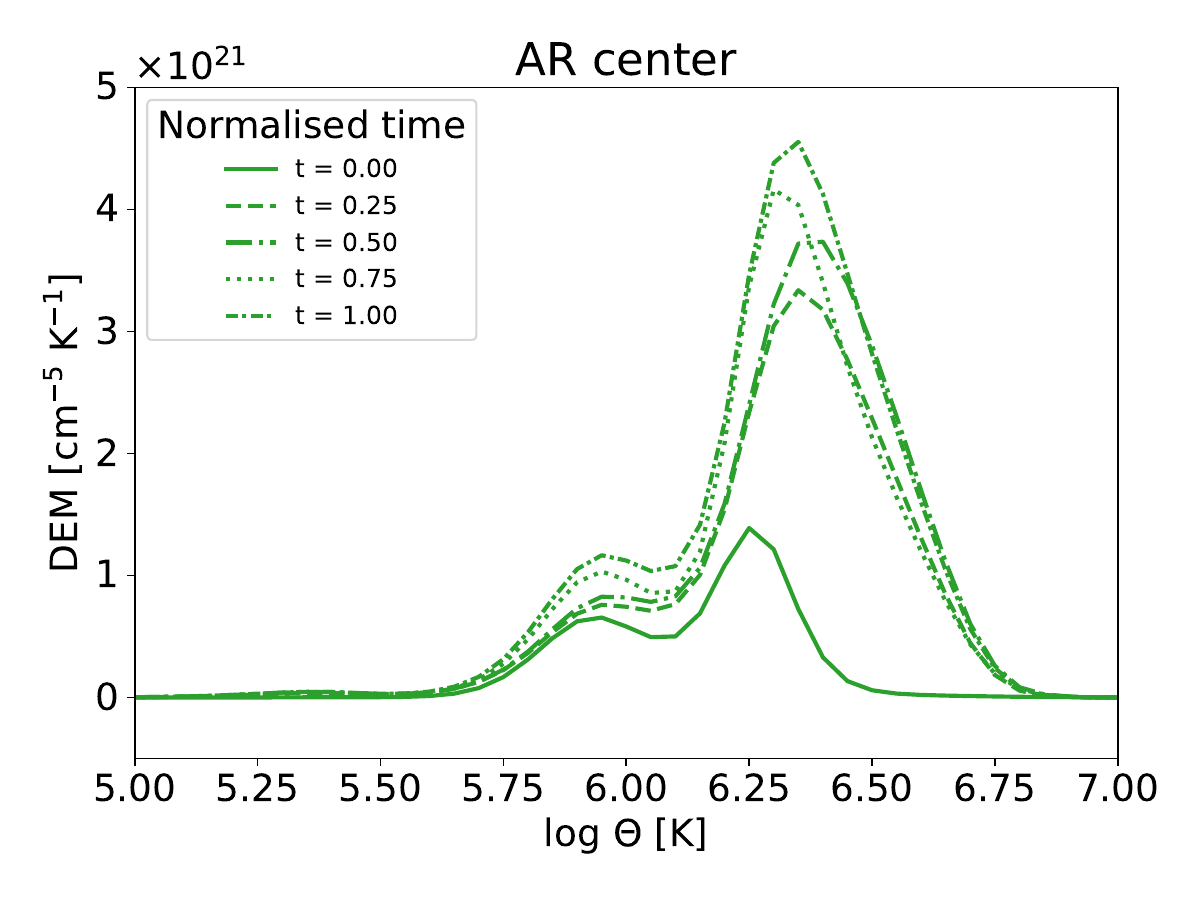}
    \includegraphics[width=0.33\textwidth]{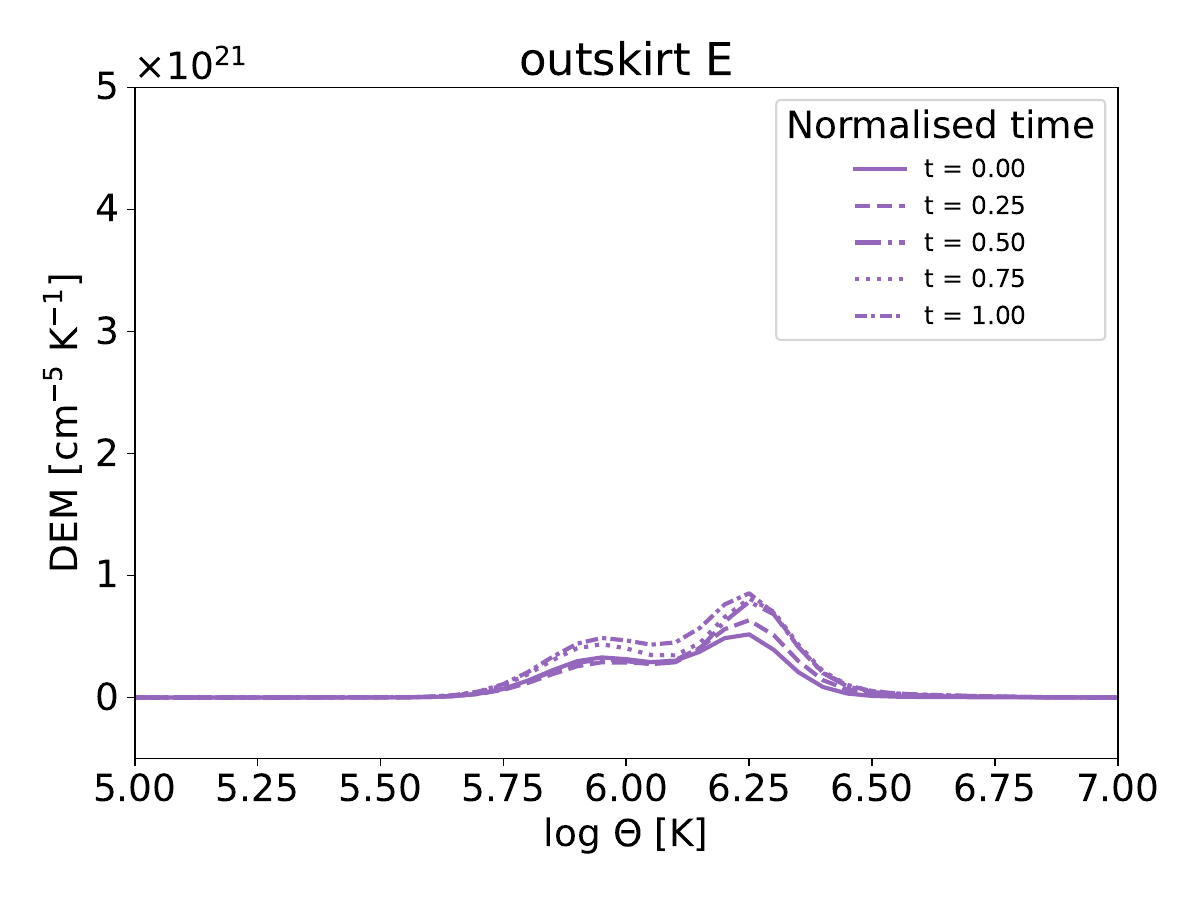} 
    \includegraphics[width=0.33\textwidth]{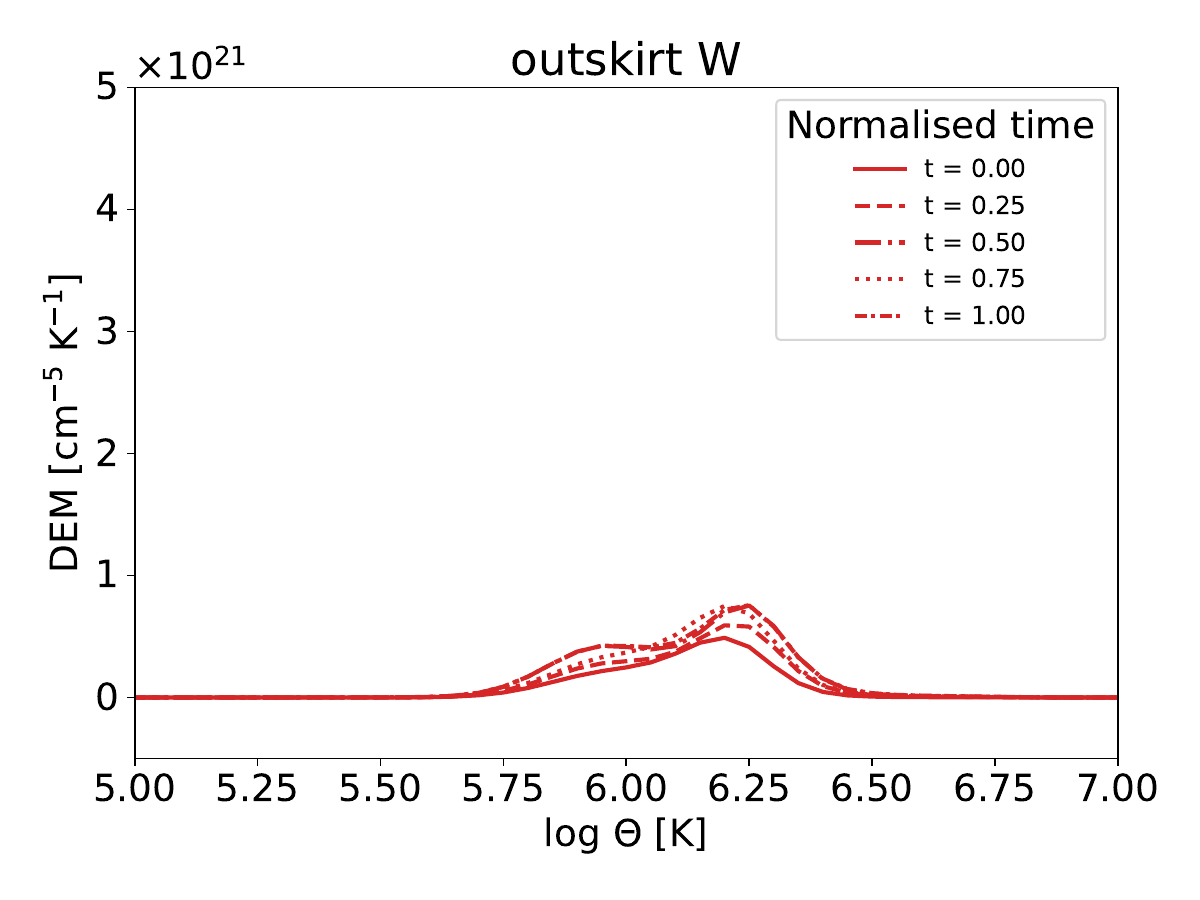} 
    \caption{DEM curves at selected locations in the field of view, indicated by coloured boxes in the first panel. The remaining panels show the evolution of the DEM at those locations at five specific normalised times.}
    \label{fig:DEM_0.5}
\end{figure*}

Several regions of interest were selected for the DEM analysis from the EM maps (Fig.~\ref{fig:EM}), as indicated in the first panel
of Fig.~\ref{fig:DEM_0.5}; the DEM evolution with normalised time $T$ is shown in
Appendix~\ref{app:evol}. At each instant $T = \{0.00, 0.25, 0.50, 0.75, 1.00\}$ the DEM
distributions are double-peaked for all selected regions, though this character is less
pronounced at the eastern (E) and western (W) outskirts (violet and red curves,
Fig.~\ref{fig:DEM_0.5}). The highest DEM values are found at the centre of the AAR (green
curve), where the amount of hot plasma grows to approximately four times the $T=0.00$ level
by $T=1.00$; the outskirt values remain nearly constant.

The remaining panels of Fig.~\ref{fig:DEM_0.5} show the evolution of the DEM curves for
representative locations. All regions except the outskirts show a clearly double-peaked DEM.
The first peak lies within $\log\Theta = 5.75$--$6.00$ (0.6--1.0\,MK; cool to warm
plasma) and the second within $\log\Theta = 6.25$--$6.50$ (1.8--3.0\,MK; hot plasma).
The hot-plasma maximum at $\log\Theta \approx 6.40$ (2.5\,MK) in the AR core is
consistent with EUV and X-ray spectrometric observations showing that active-region cores
are nearly isothermal at $\approx 3$\,MK \citep{2018LRSP...15....5D}. Beyond
$\log\Theta = 6.40$ the DEM for the core region (green curve) falls steeply, even though
the AIA 131, 94, and 193\,\AA\ filters are sensitive to plasma at $\log\Theta \gtrsim 7.00$.
\cite{2018SoPh..293..140R} studied active-region emission in the Mg\,\textsc{xii}
8.4\,\AA\ line ($\log\Theta = 6.60$; 4\,MK) and found no hot plasma in non-flaring
regions, consistent with our result. Our sample excludes major flaring events and ensemble
averaging further suppresses intermittent high-temperature emission, so the absence of
5--10\,MK plasma is expected. The cool DEM peak for the AR core sits at
$\log\Theta \approx 5.90$ (0.8\,MK) and contains only 1/4 of the 2.5\,MK plasma amount.
The DEM curves for the leading and trailing polarity regions (blue and orange) show more
plasma at $\log\Theta \approx 6.25$ than at 5.90, consistent with a mixture of warm
($\approx 1$\,MK) loops \citep{2003A&A...406.1089D, 2011A&A...535A..46D} and hotter
low-lying loops in the central part of the AAR. The outskirt regions (violet and red) show
two small peaks at $\log\Theta \approx 5.90$ (0.8\,MK) and $\log\Theta \approx 6.25$
(1.8\,MK) with slightly larger amounts of warm-to-hot plasma. These regions are visible in
171, 131, 193, and 94\,\AA\ since $T \geq 0.25$, and their double-peaked temperature
response functions \citep{2013A&A...558A..73D} make them sensitive to both cool and hot
emission \citep{2010A&A...521A..21O, 2013A&A...558A..73D}. They likely represent a
mixture of warm loops reaching $\approx 1$\,MK \citep{2018LRSP...15....5D} and cooler
($\approx 0.8$\,MK) fan loops from the main polarities
\citep{2011ApJ...730...85B, 2018LRSP...15....5D}.

We caution, however, that the projection of three-dimensional coronal structures onto the
two-dimensional image plane, combined with the smearing introduced by the averaging
procedure, limits our ability to uniquely assign plasma components to specific geometric
heights. The spatial temperature stratification described above should therefore be regarded
as the configuration most consistent both with the present data and with established
coronal-loop models, rather than a direct tomographic measurement. In particular, the
concentration of the highest-temperature EM bin ($10^{6.5}$\,K) above the PIL should be
interpreted with caution: this temperature range falls near the secondary high-temperature
peak of the 94\,\AA\ response function, where contamination from cooler spectral lines is
most difficult to disentangle without supporting spectroscopic data
\citep{2011A&A...535A..46D, 2013A&A...558A..73D}.

\section{Concluding remarks}

The photospheric field of the AAR has the shape of a bipole. At the onset of rapid flux emergence ($T \approx 0.1$, 
when field lines rooted in the strong-field regions can first be reliably traced) the field is 
already nearly vertical at the footpoints of both polarities, with a mean inclination 
below $10^\circ$. The inclination grows gradually with time, reaching $\approx 25^\circ$ in the 
leading and $\approx 22^\circ$ in the trailing polarity by $T \sim 0.3-0.5$, and remains 
approximately constant thereafter. Because the signed inclination components stay within a few 
degrees of zero throughout, this growing inclination does not represent a systematic tilt 
but the development of an opening funnel structure above both polarities.

Field lines originating from footpoints with $|B_Z| \geq 500$~G expand with height in both horizontal directions. 
The expansion is nearly isotropic at intermediate heights, but at $Z = 1.0$ the funnel is moderately elongated 
in the meridional (north–south) direction, with a $Y$-to-$X$ aspect ratio of about 1.4. The trailing-polarity 
funnel lags behind the leading one in reaching its final geometry.

At the beginning of the emergence the field at large heights is tilted equatorward, by up to $\approx 27^\circ$ in the 
leading polarity at $Z = 1.0$. This equatorward tilt disappears by $T \sim 0.3-0.45$ and the meridional inclination 
subsequently remains within $\pm 3^\circ$, so the loops connecting the two polarities lie, on average, 
in the vertical plane containing the AR axis. Along the AR axis the zonal component shows an 
episodic north–south asymmetry confined to the lowest atmospheric layers. The field 
lines in the core of the AR are only weakly writhed, with at most a slight S-shaped deformation at low heights.

The 50-G field is present up to $\sim 13$~Mm at the start of rapid emergence and expands to almost 60 Mm by the flux maximum. 
The stronger 100 G level climbs from $\sim 4$~Mm to $\sim 40$~Mm over the same interval. The strong-field 
core ($\geq 200$~G) attains its final vertical extension within the first third of the emergence phase, 
while the weak-field envelope continues to expand until flux maximum.

When averaged over the whole active region, the field is close to potential. The free magnetic energy rises 
monotonically from $\sim 3-4 \times 10^{23}$~J at $T = 0$ to $\sim 5 \times 10^{24}$~J at flux maximum, staying 
within 5--8\% of the total energy without any pronounced early peak. Most of the free energy in individual 
ARs must therefore reside in smaller-scale structures suppressed by ensemble averaging. No explicit constraint 
on flaring was imposed; however, impulsive events are suppressed by temporal averaging. Also the explicit 
choice of ARs with separated-bipole morphology favours individual ARs with a smaller flaring potential, which
usually is connected with much more complex magnetic field topologies. 

The total unsigned electric current $\int |\mathbf{J}| dV$ builds up in two phases: a steeper rise during 
the first third of the emergence followed by a shallower gradual growth. The signed vertical current 
$\int J_Z dV$ remains at the $\sim 1$\% level of the unsigned current throughout, confirming 
that the currents are well compensated. In the early phase of emergence the DEM in the core of the AAR shows enhanced emission at cooler temperatures ($\sim 0.9$~MK); the high-temperature component ($\sim 2$~MK) grows throughout the emergence, with the ratio between the two DEM peaks shifting progressively in favour of the hotter plasma. The concentration of the highest-temperature emission above the polarity inversion line, as opposed to the cooler emission above the polarities and in the expanding funnels, constitutes the most robust spatial signature of non-potential activity in the AAR.

\begin{figure}
    \includegraphics[width=0.5\textwidth]{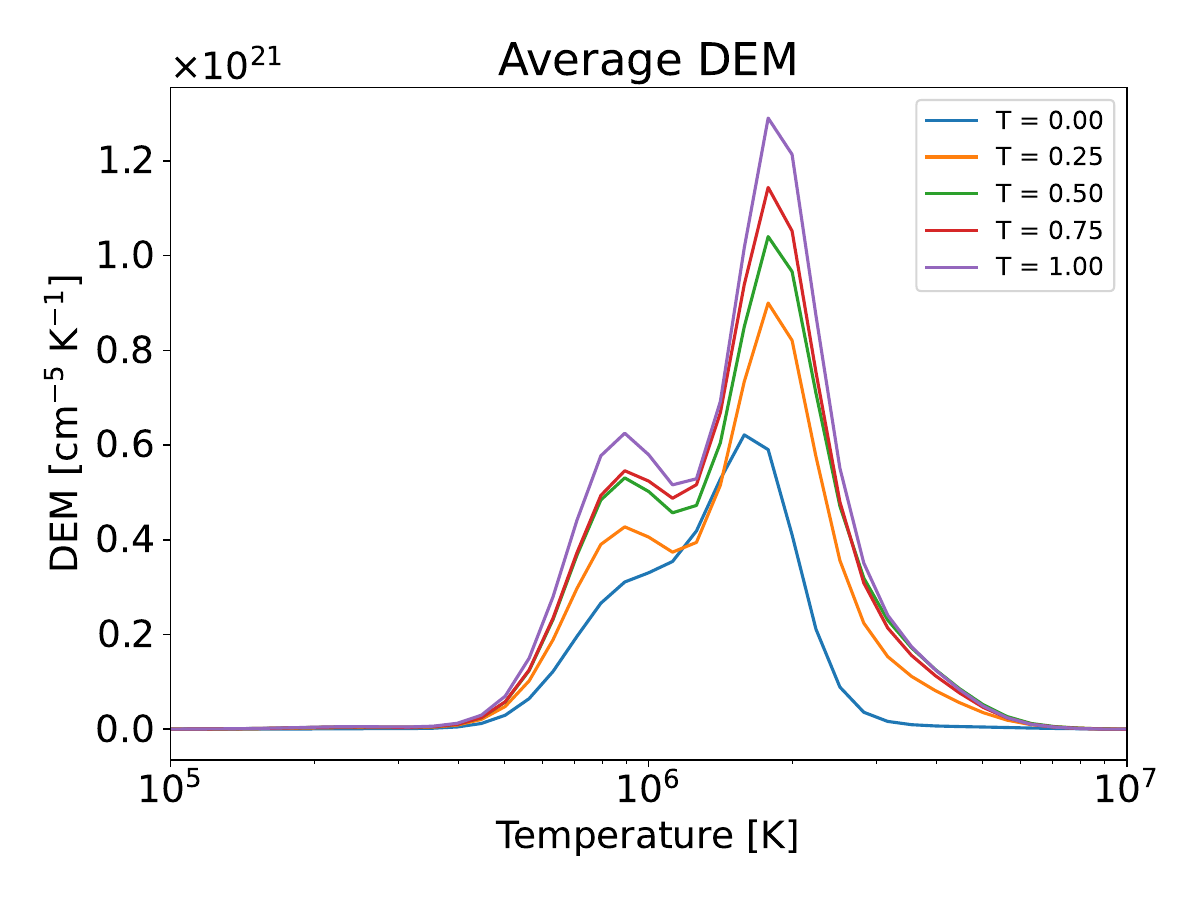}
    \includegraphics[width=0.5\textwidth]{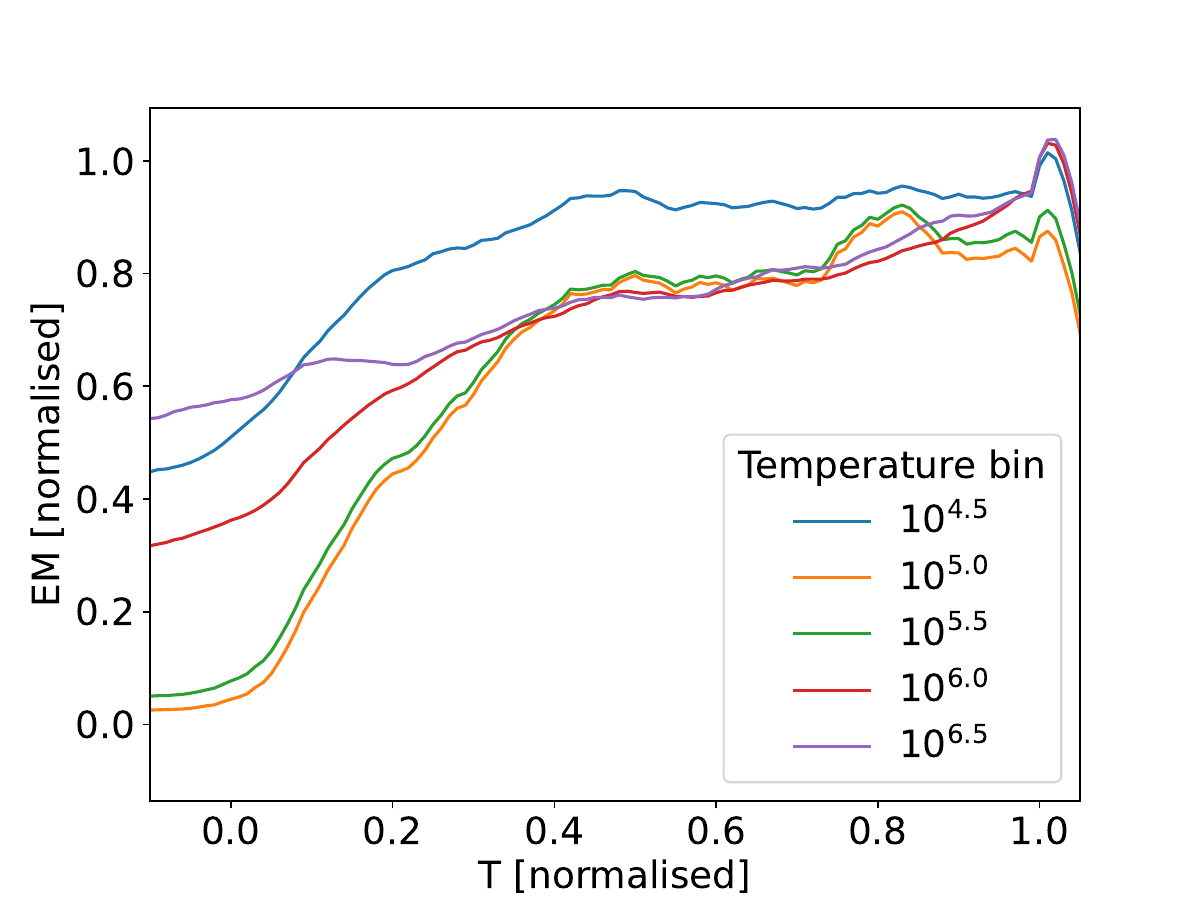}
    \caption{Upper panel: DEM curves averaged over the full field of view at five distinct normalised times. Lower panel: Evolution of the field-of-view averaged emission measure as a function of normalised time around selected temperature bins.}
    \label{fig:DEM-FOV}
\end{figure}

The DEM is bimodal throughout the emergence and changes over time. At first the
temperature distribution is skewed towards $\approx 1.5$~MK; as emergence proceeds it
becomes clearly bimodal with a lower peak around 0.9~MK and a higher peak at around
2~MK. The ratio between the peaks shifts in favour of the high-temperature component, and
the high-end tail becomes prominent, dropping below 10\% of the peak value at about 4~MK
(see Fig.~\ref{fig:DEM-FOV}). 

The total unsigned electric current, the free magnetic energy, and the light curves of the hotter coronal channels (193, 211, 335, 94, and 131 \AA) share a characteristic two-phase evolution that mirrors the flux emergence itself. This temporal correspondence is consistent with a physical connection between the build-up of magnetic non-potentiality and the response of the corona, but all three quantities scale with the unsigned magnetic flux, so their common evolution does not by itself establish a direct causal link. The currents in the extrapolated fields are poorly aligned with the magnetic field in the coronal sub-volume; the total unsigned current should therefore be read as a measure of the non-potentiality of the averaged boundary rather than as an indicator of force-free, energy-carrying coronal currents.

The coronal temperature is not uniform in space. The hottest plasma is found above the polarity inversion line at the very core of the active region, while cooler plasma occupies the regions above the magnetic polarities themselves and in the expanding funnels.

The ensemble-averaging approach identifies the systematic, reproducible properties of bipolar AR emergence that are distinct from the stochastic variability driven by convection. The results establish an observational baseline -- a nearly potential large-scale coronal field with 5--8\% free energy localised in the pseudo-penumbra and above the polarity inversion line -- that can be directly compared with MHD flux-emergence models and with statistical surveys of individual ARs, bridging event-based and population-based studies of AR corona.

\section*{Data availability}
The normalised datacubes of individual active regions and the final averaged datacubes are
available within the Czech National Data Repository (\url{https://datarepo.eosc.cz/}) under
 record No.~xb22g-pvp16 \citep{published_data}. The primary observations were retrieved from the Joint Science
Operations Center (\url{http://jsoc.stanford.edu/}). Processing codes are available upon
request from the corresponding author, Python implementation of the non-linear force-free field 
extrapolation is available from Github (\url{https://github.com/michalsvanda/nlfff-optimisation}) and Zenodo 
\citep{svanda_2026_nlfff}. The indicated movies are available from Zenodo (\url{https://doi.org/10.5281/zenodo.25395557}).

\begin{acknowledgements}
This research is supported by the Czech–German bilateral grant, funded by the Czech Science
Foundation under the project 23-07633K and by the Deutsche Forschungsgemeinschaft under
the project BE~5771/3-1 (eBer-23~13412). M\v{S} and AZ were further supported by the
institutional support RVO:67985815. 
I.C. acknowledges the support of the Coronagraphic German and US Solar Probe Plus Survey (CGAUSS) project for WISPR by the German Aerospace Center (DLR) under grant 50OL2301. 
The authors also acknowledge the help of Tatiana
V\'ybo\v{s}\v{t}okov\'a and Lucia Mravcov\'a, who performed a trial visual search for
active regions following specific requirements, including the bipoles. The sample used in
this study was built on their initial work. AI-assisted language and editorial tools (Claude.ai, Anthropic) were used in the preparation of this manuscript. The authors take full responsibility for all scientific content. Last but not least, valuable comments
from the anonymous referee are greatly appreciated, as they led to significant modifications of the
extrapolation code to obtain much more robust results. 
\end{acknowledgements}

\bibliographystyle{aa}
\bibliography{biblio}

\newpage

\clearpage

\begin{appendix}
\onecolumn
\section{The case of NOAA~13486}
\label{app:case}
\noindent To verify the consistency of the extrapolated magnetic field with the AIA
observables and DEM inferences, we chose one particular active region from our dataset
(NOAA~13486) at the instant when it appeared potential-like. We are aware that this cannot
strictly be the case in reality, as this AR showed external connections to NOAA~13487,
located about 10 heliographic degrees to the south-west. We selected the time corresponding
to 2023~Nov~15 11:24~UT, when the AR was approximately 50 degrees west of the central
meridian.

We used the observables in the normalised frame to keep the experiment as close as possible
to the analysis of the average active region. Snapshots of all observables with projected field
lines overlaid are given in Fig.~\ref{fig:1}, together with the height-integrated electric
current. The field lines of the extrapolated magnetic field follow the brighter features in AIA
images, including an open field configuration in the leading polarity that likely connects to
the neighbouring AR outside the field of view. A particular loop also matches a disconnected
brightening at coordinates roughly $(-1.2, -0.3)$, and an extended loop follows a diffuse
brightening at the bottom of the field of view.

Emission measure maps at selected temperature bins are shown in Fig.~\ref{fig:2}. Hot-plasma
regions convincingly coincide with the locations of the loops from the extrapolated field.
Plasma at temperatures of $10^6$ and $10^{6.5}$~K is most abundant in this region.

At this time instant, the total energy of the extrapolated magnetic field is $1.43\times
10^{26}$~J, the energy of the equivalent potential extrapolation is $1.32\times 10^{26}$~J,
giving a free energy of $1.09\times 10^{25}$~J, approximately 8\% of the total.

\begin{figure}[!h]
    \includegraphics[width=0.32\textwidth]{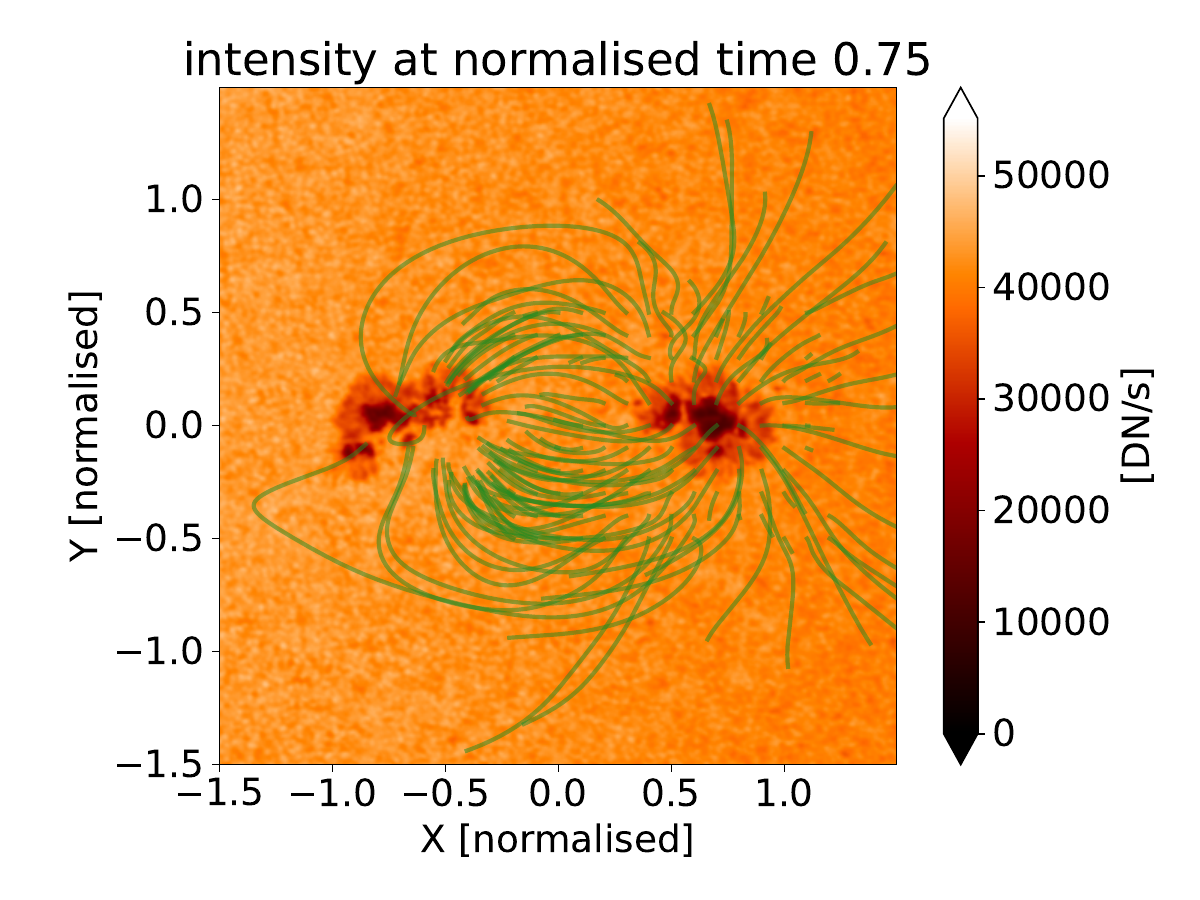} 
    \includegraphics[width=0.32\textwidth]{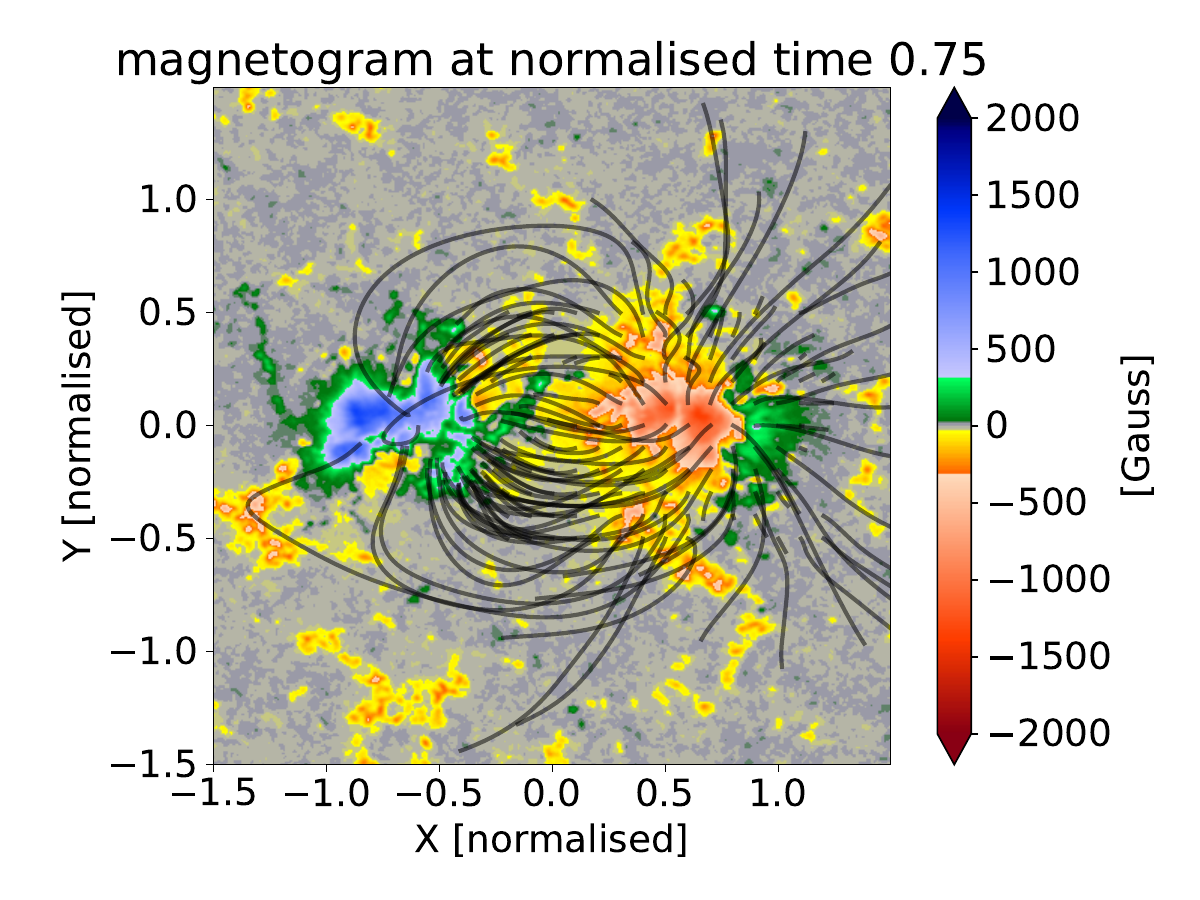} 
    \includegraphics[width=0.32\textwidth]{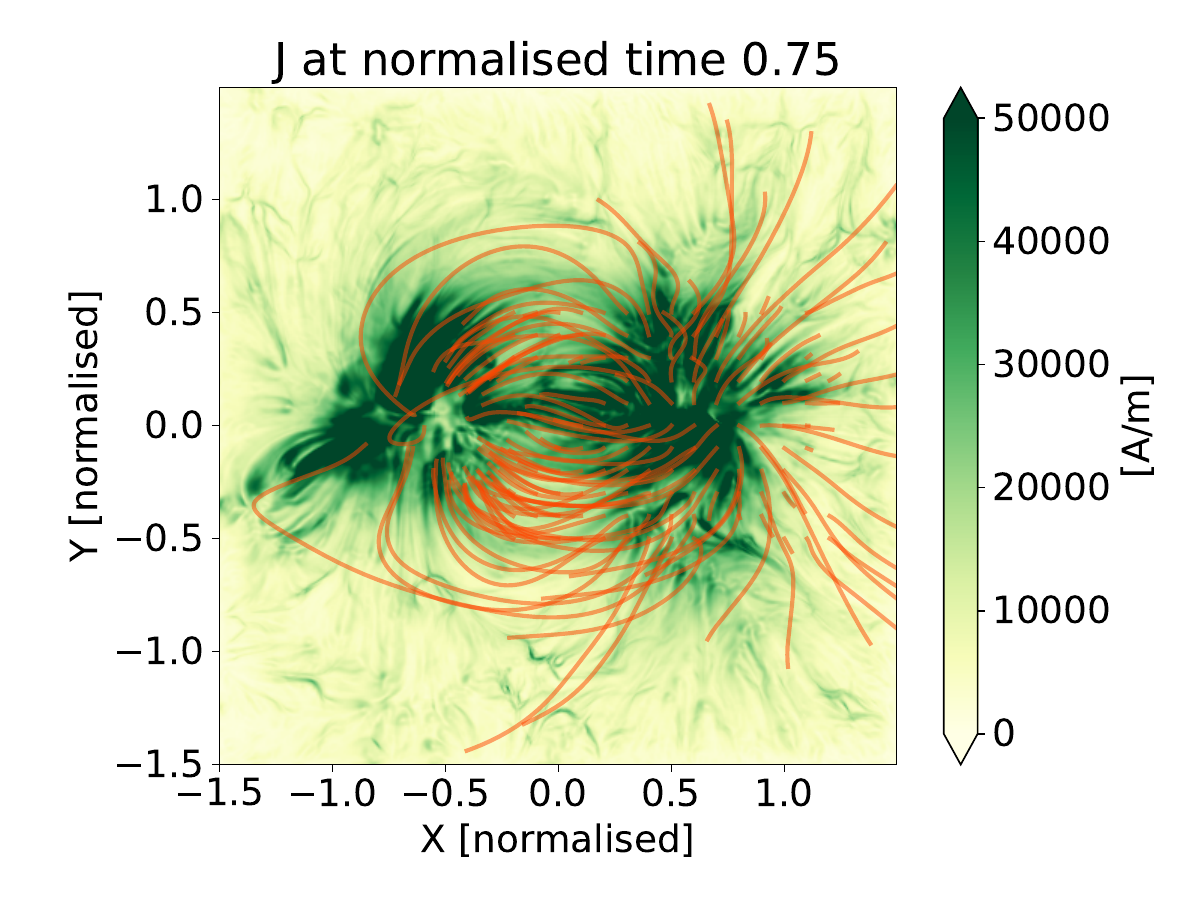} 
    \includegraphics[width=0.32\textwidth]{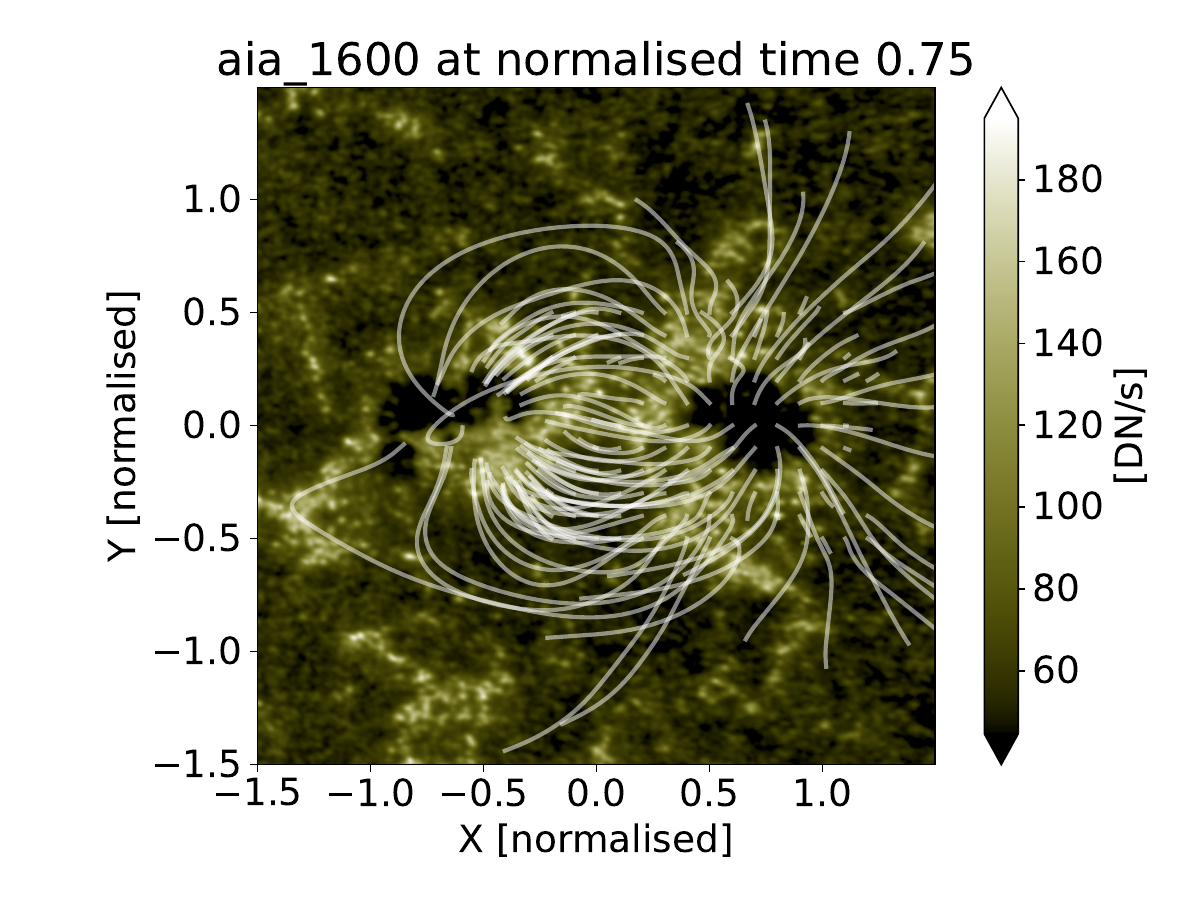} 
    \includegraphics[width=0.32\textwidth]{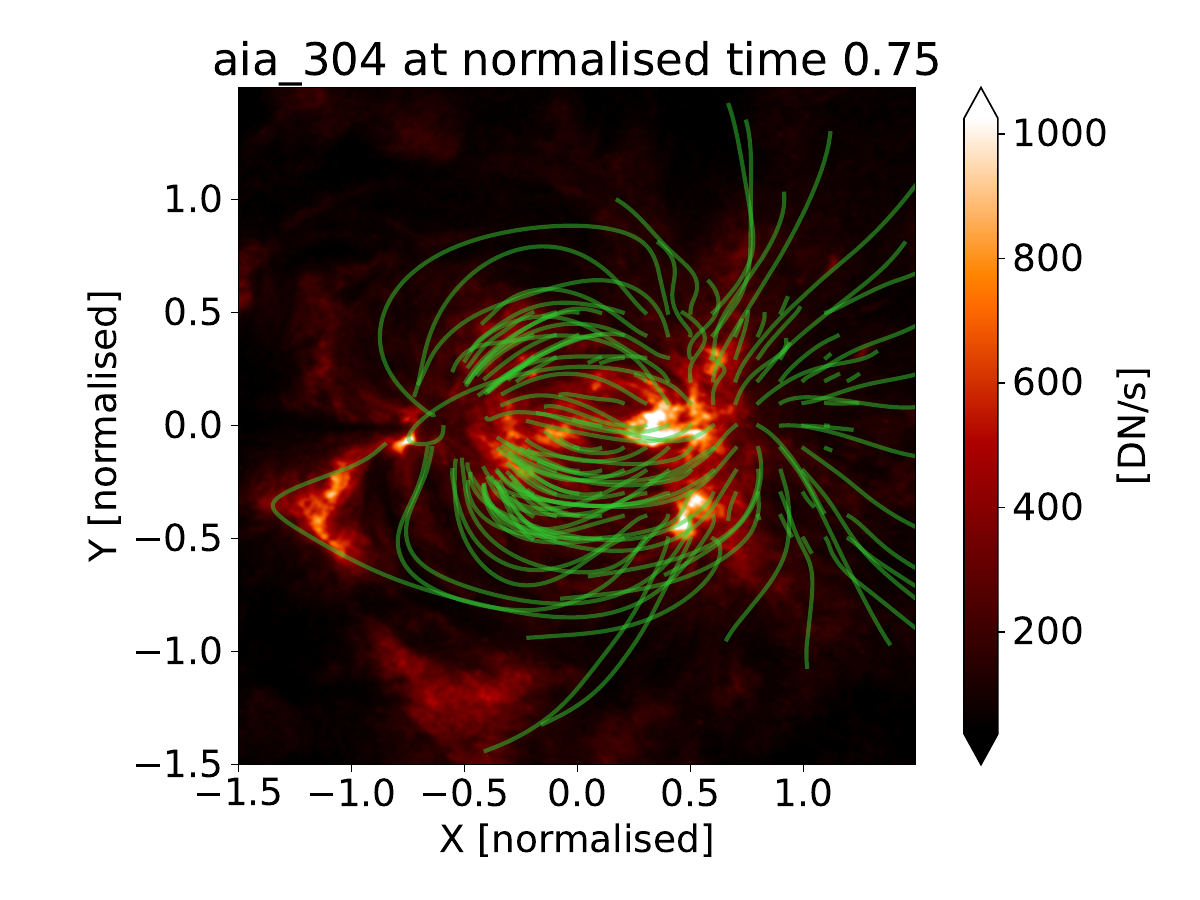} 
    \includegraphics[width=0.32\textwidth]{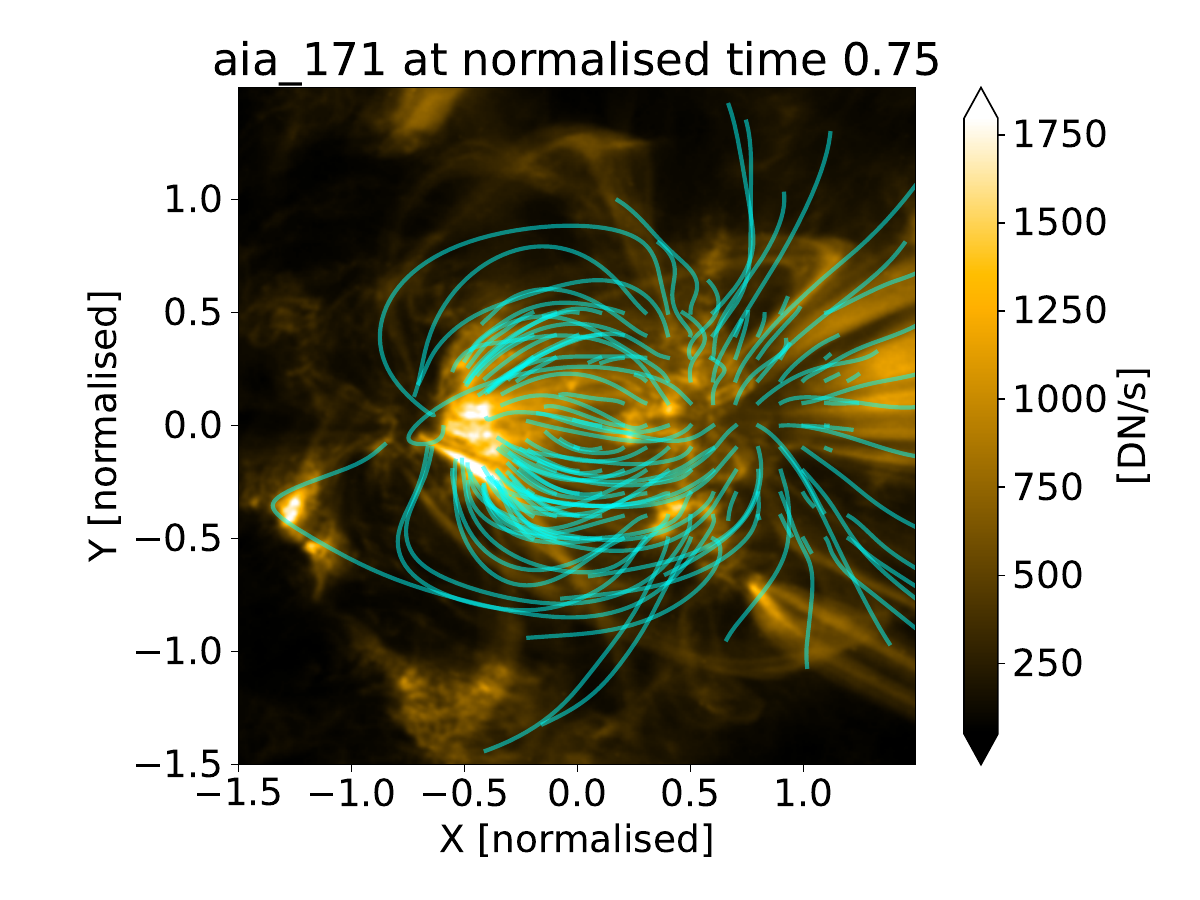} 
    \includegraphics[width=0.32\textwidth]{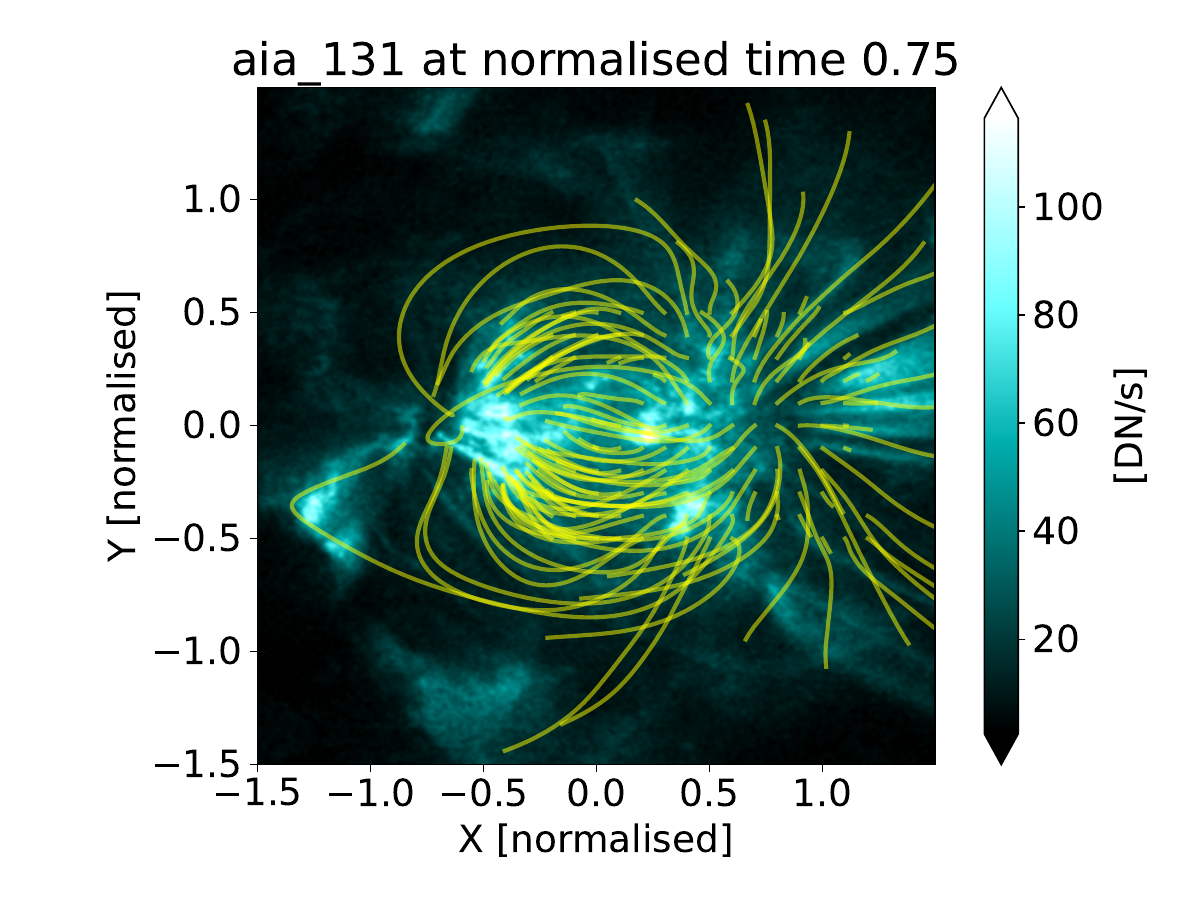} 
    \includegraphics[width=0.32\textwidth]{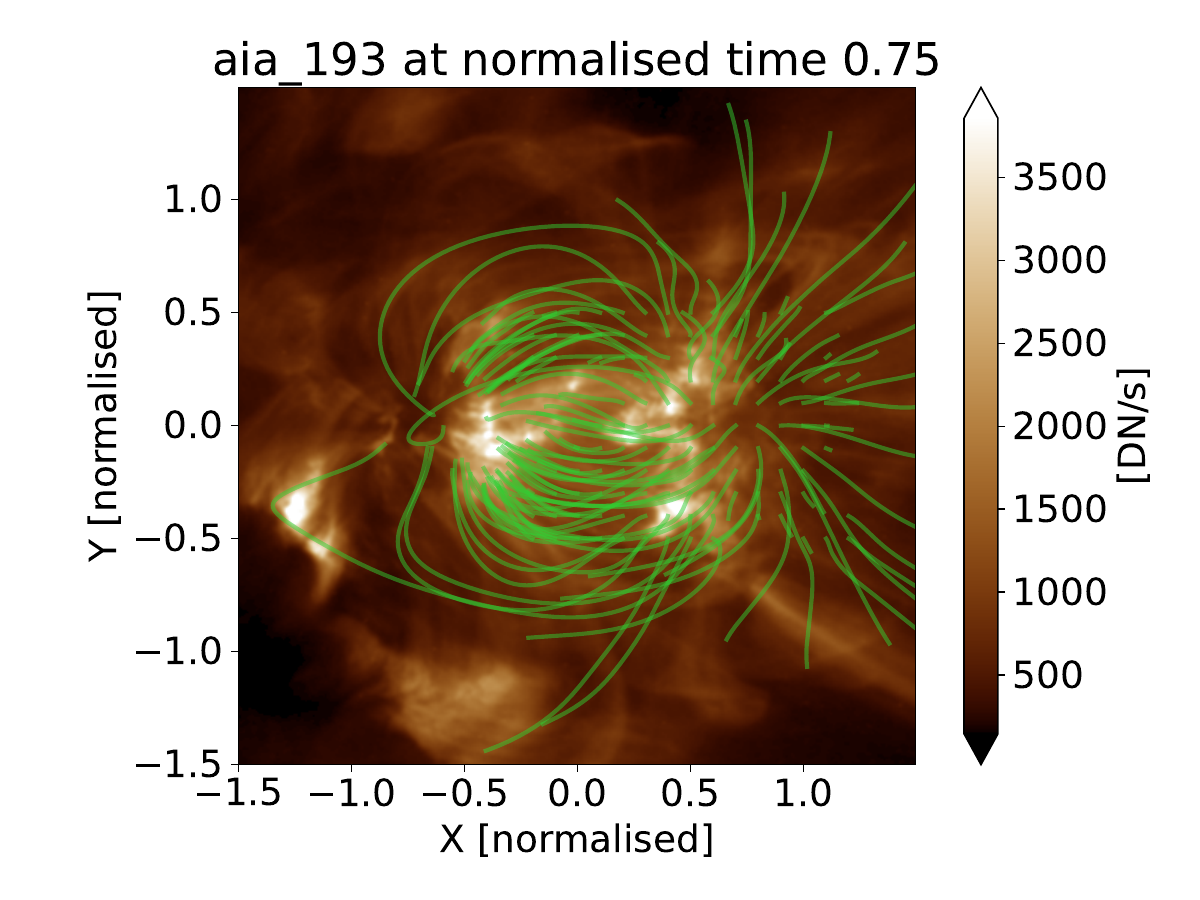} 
    \includegraphics[width=0.32\textwidth]{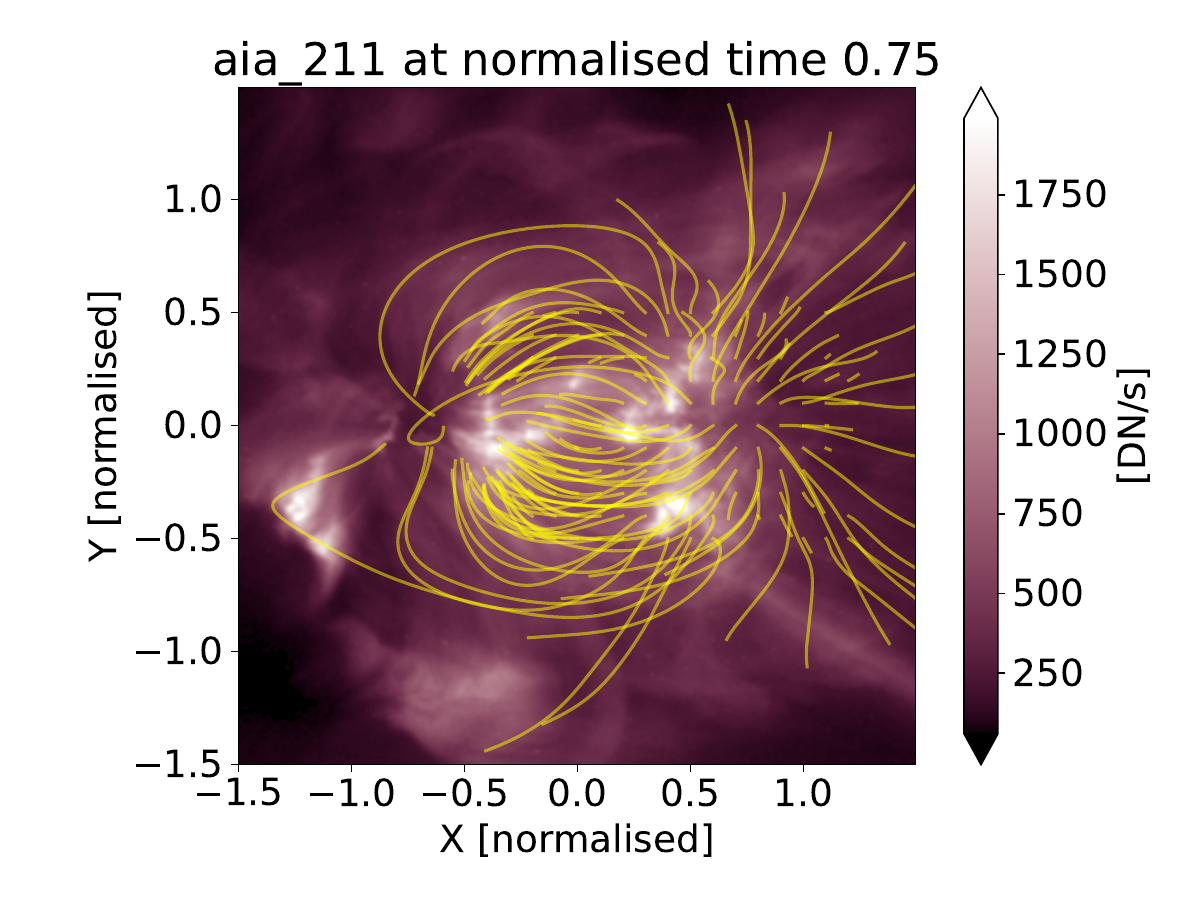} 
    \caption{Derived quantities for NOAA~13486 at normalised time $T=0.75$.}
    \label{fig:1}
\end{figure}

\begin{figure}[!h]
    \includegraphics[width=0.32\textwidth]{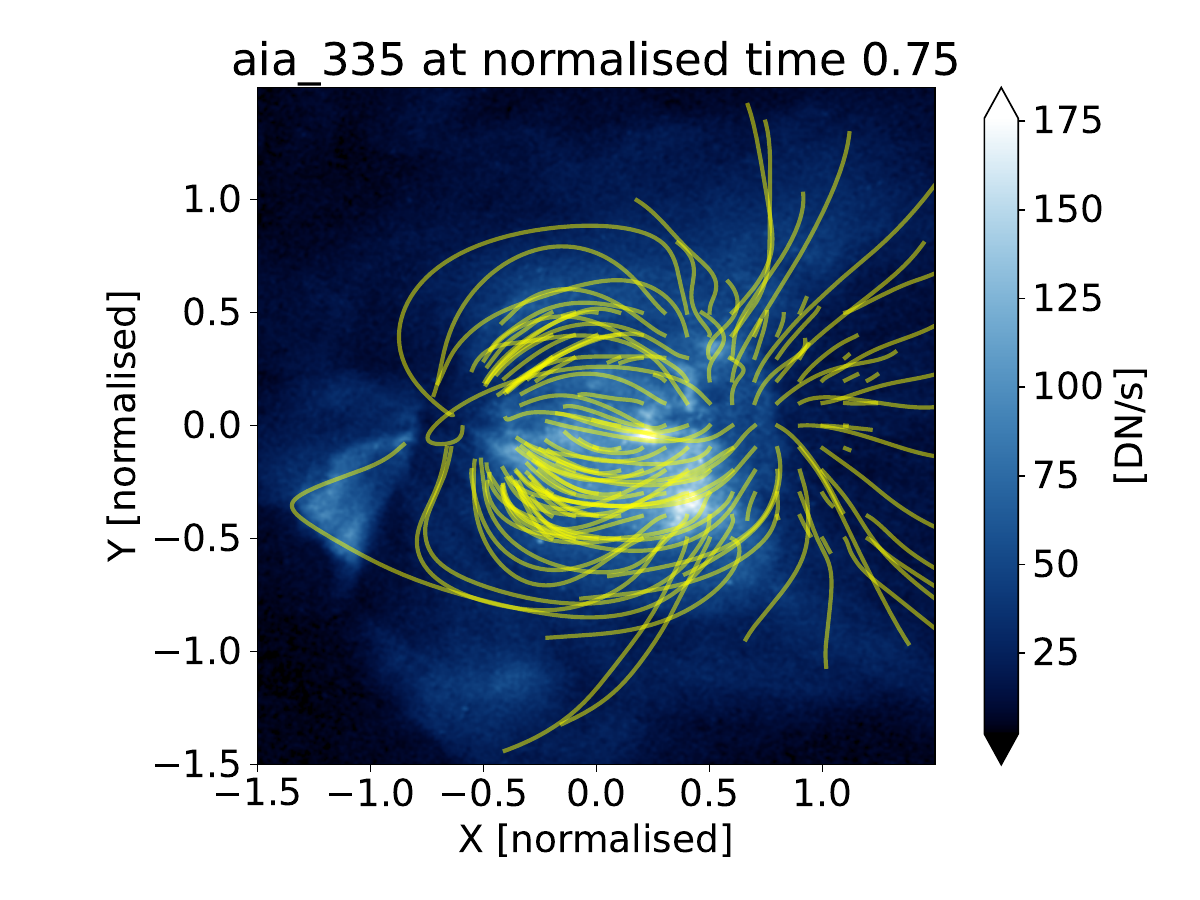} 
    \includegraphics[width=0.32\textwidth]{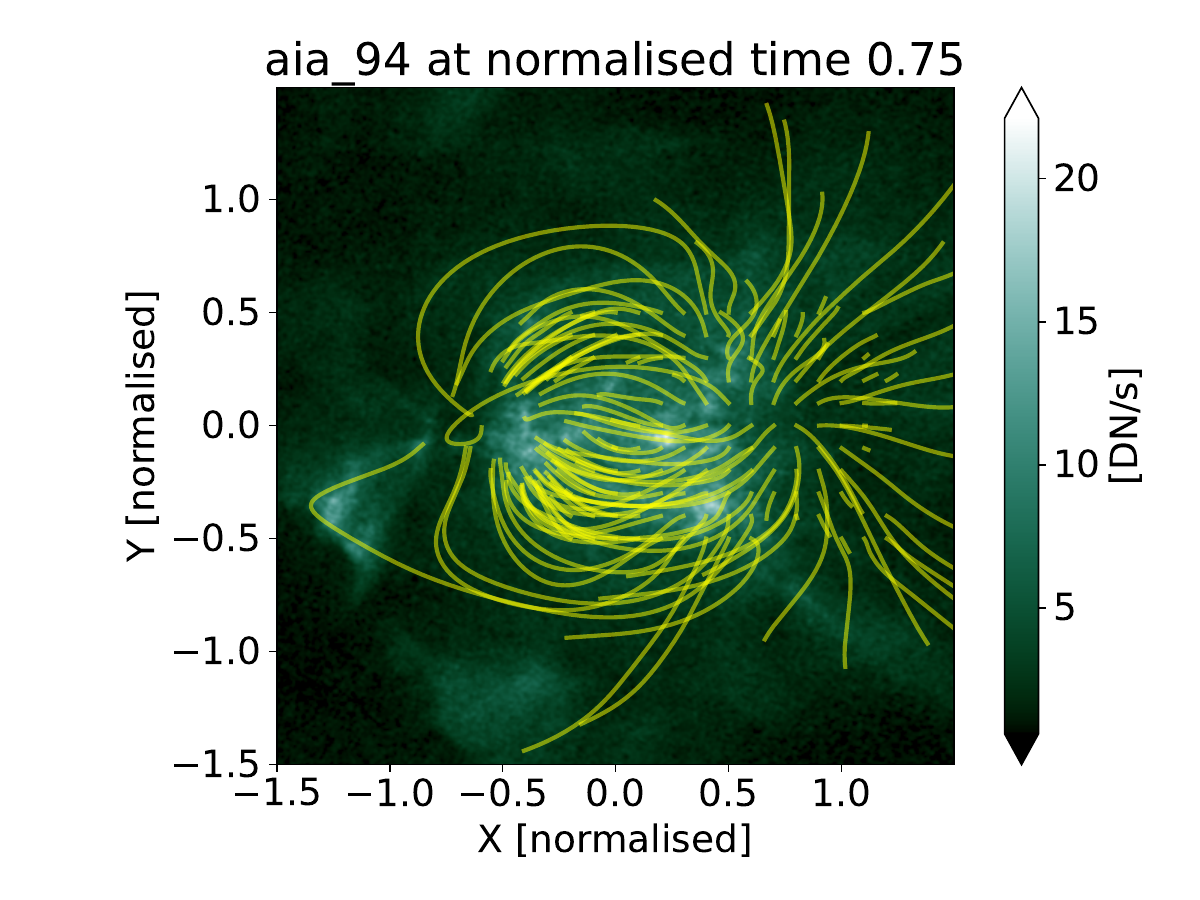}    
    \includegraphics[width=0.33\textwidth]{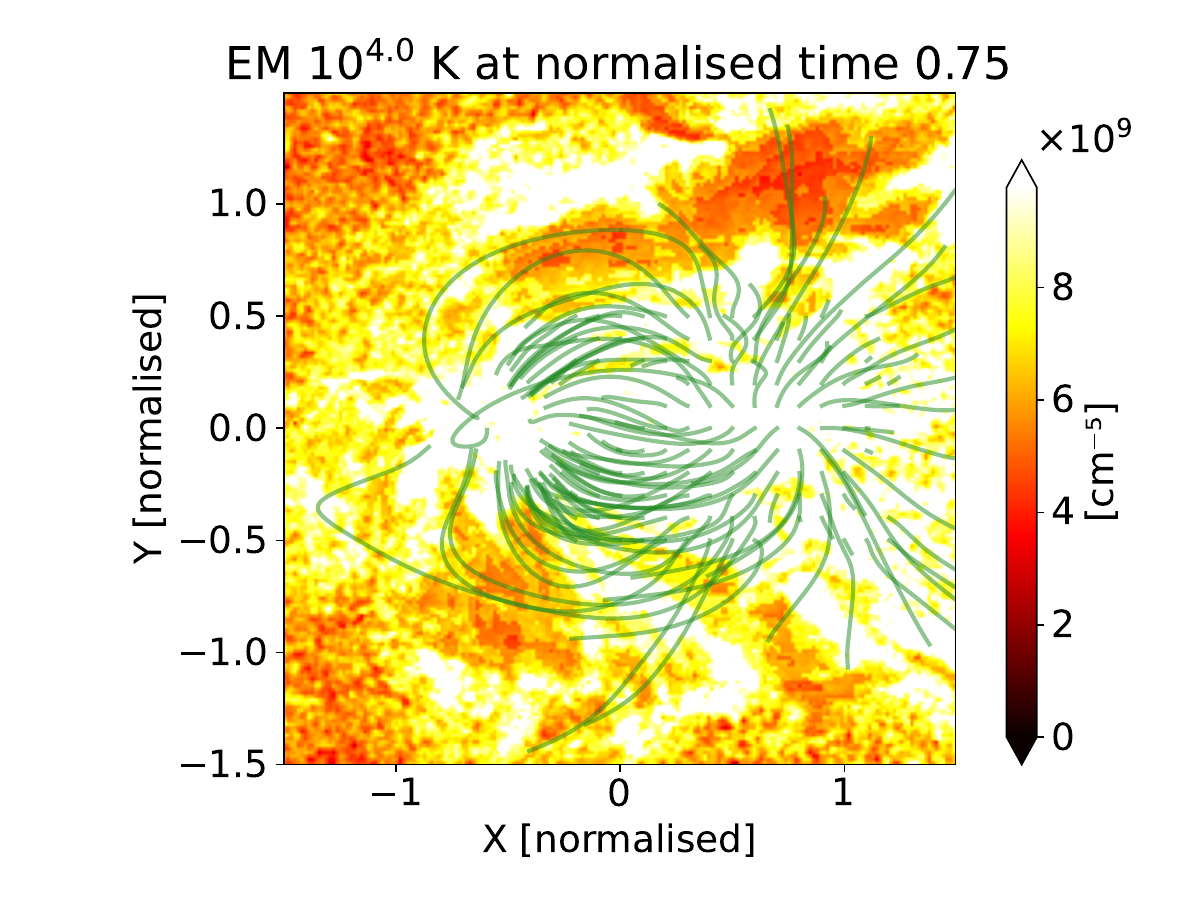} 
    \includegraphics[width=0.33\textwidth]{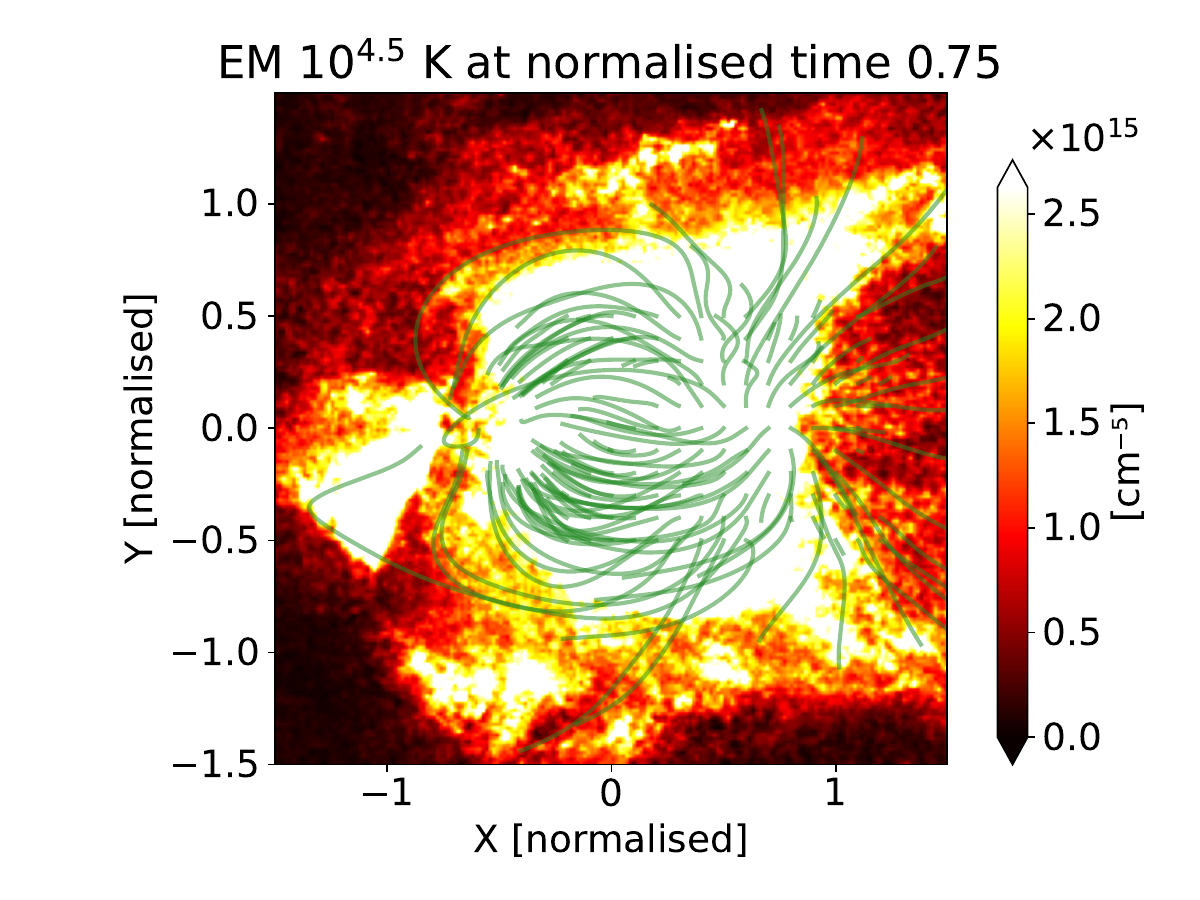} 
    \includegraphics[width=0.33\textwidth]{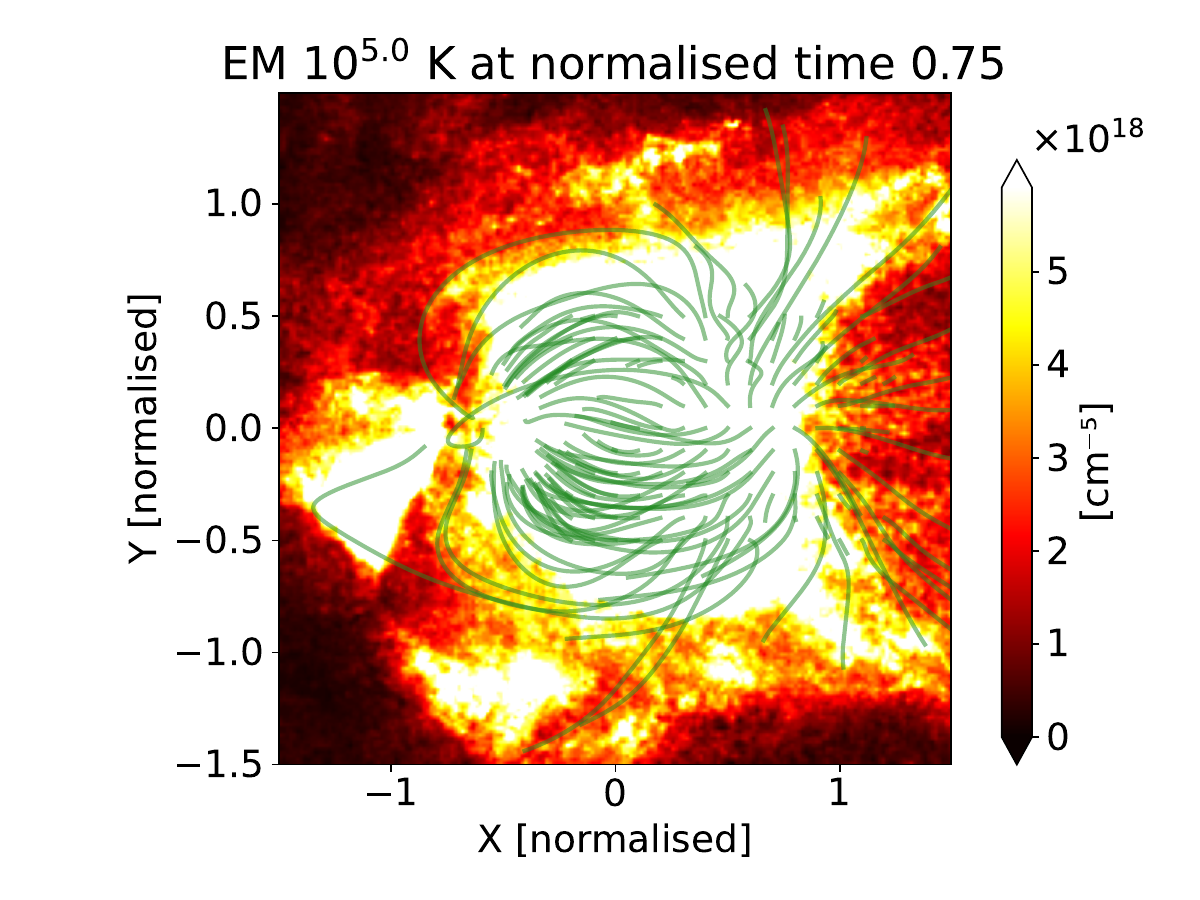} 
    \includegraphics[width=0.33\textwidth]{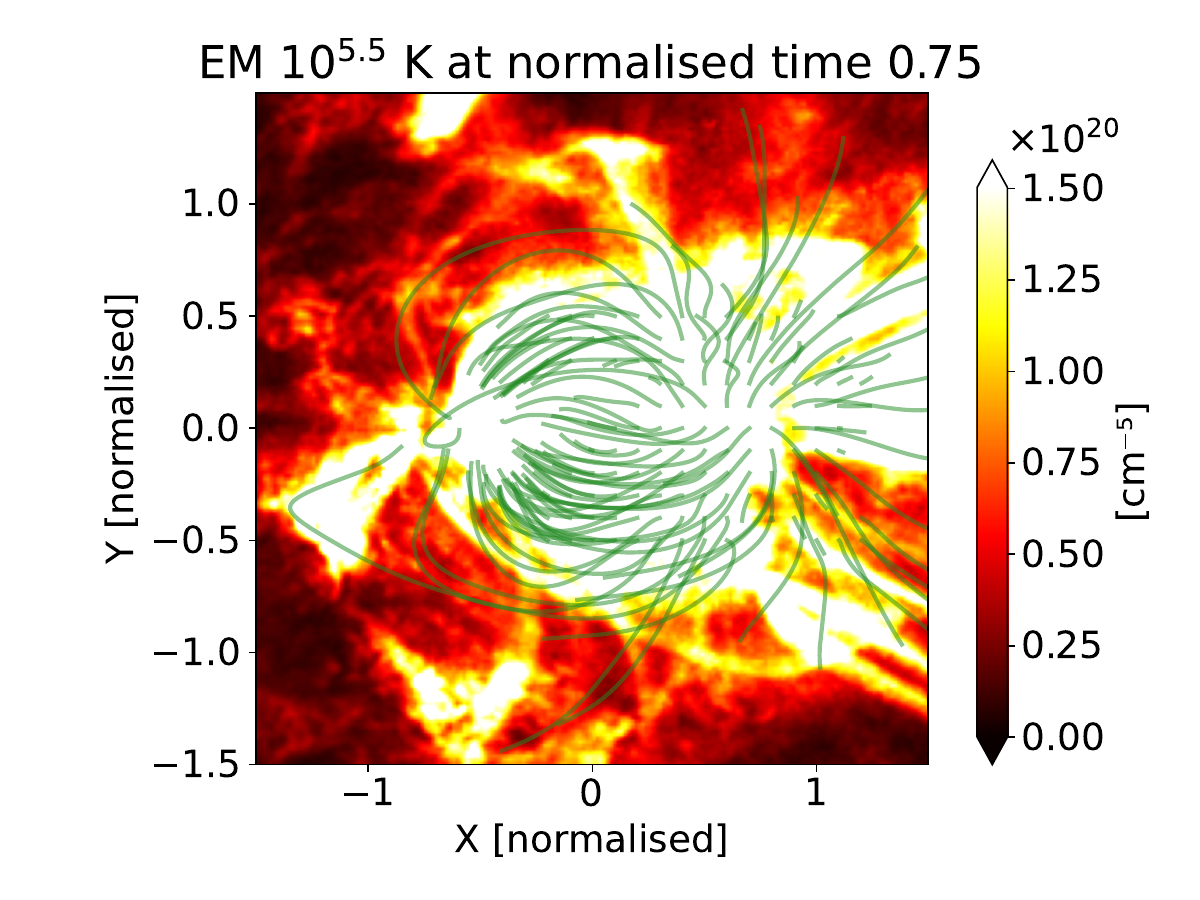} 
    \includegraphics[width=0.33\textwidth]{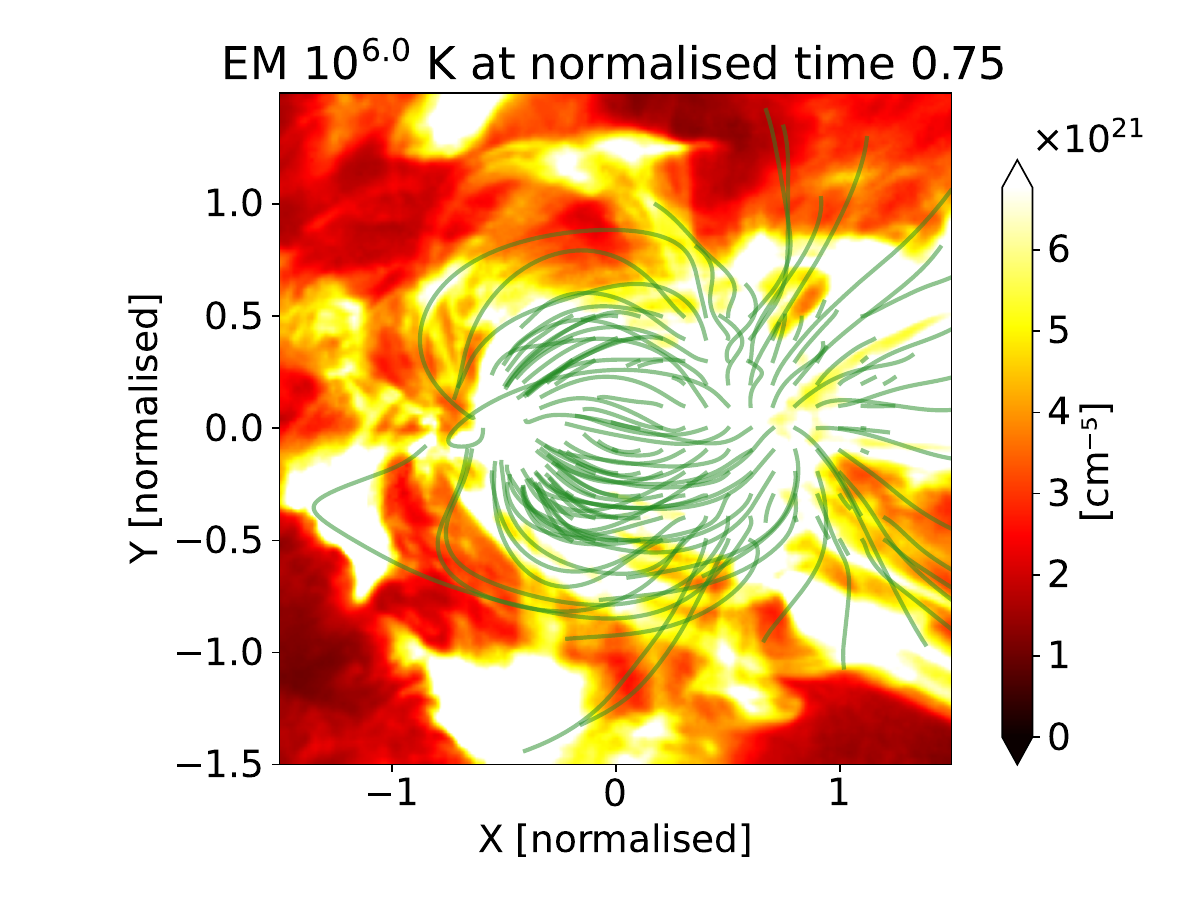} 
    \includegraphics[width=0.33\textwidth]{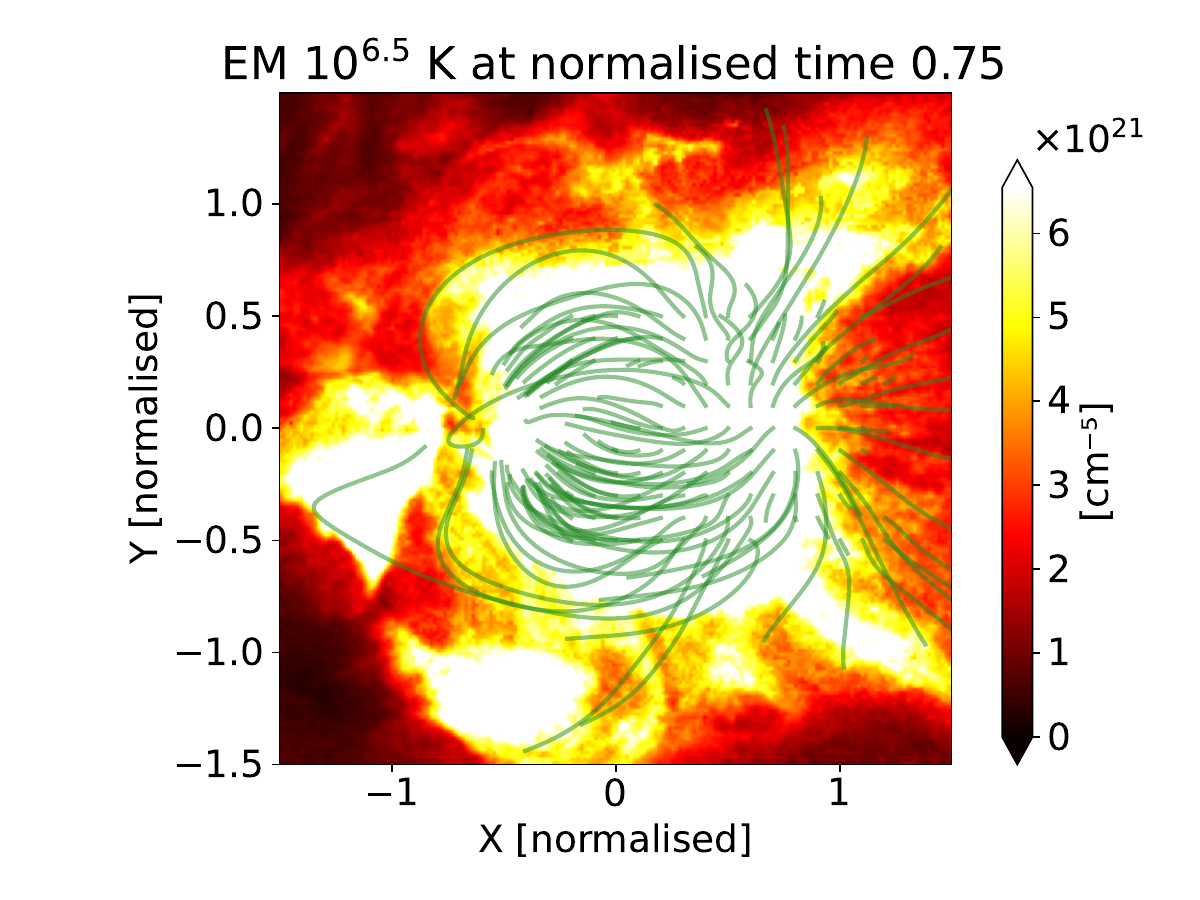} 
    \caption{Continuation of Fig.~\ref{fig:1} showing addition maps of additional AIA observables and emission measure maps 
    for selected temperature bins.}
    \label{fig:2}
\end{figure}

\section{Benchmarking the magnetic field extrapolations}
\label{app:benchmarks}
\newcommand{\B}{\mathbf B}
\newcommand{\J}{\mathbf J}

We document the diagnostics computed for a time series of 200
non-linear force-free field (NLFFF) extrapolations of an emerging average active
region (AAR). Two groups of
diagnostics are used: (i) integral criteria evaluated on the input
photospheric vector magnetograms, which measure how compatible the lower
boundary is with a force-free field, and (ii) volume diagnostics of the
extrapolated fields, which measure the residual Lorentz force and the residual
divergence. All quantities are constructed as dimensionless. The skeleton code is part
of the NLFFF implementation and is available online \citep{svanda_2026_nlfff}. 

For the purpose of the description, we split the evolution of AAR into four phases 
according the normalised time $T$: quiet background ($T<-0.1$), onset of flux emergence
($-0.1\le T<0.15$), active phase (growth) ($0.15\le T<1.05$)
and late phase (early decay) ($T\ge1.05$). We keep the early decay phase only for reference here and do not discuss it 
in the main text because of a poor coverage among the AR sample.

Volume diagnostics are evaluated in the inner
region $x,y\in[40,\,728)$, $z\in[2,\,344)$ grid points, i.e.\ heights
$0.55$--$94$\,Mm, excluding the lowest boundary layers. The ``coronal'' sub-volume has the same $x,y$ range and
$z\ge5$\,Mm. Let us remind that the pixel size corresponds to
approximately $274$\,km. 

\paragraph{Lower-boundary (magnetogram) diagnostics} For a force-free field above the plane $z=0$ the net Lorentz force and torque
exerted on the volume vanish, which imposes integral constraints on the
boundary data \citep{1989SoPh..120...19A}. With sums over the
magnetogram pixels and $x,y$ measured from the centre of the field of view 
we utilise \citep[following][]{2006SoPh..233..215W}:
\begin{align}
f_x&=\frac{\sum B_xB_z}{\sum B^2},\qquad
f_y=\frac{\sum B_yB_z}{\sum B^2},\qquad
f_z=\frac{\sum (B_t^2-B_z^2)}{\sum B^2},\\[2pt]
\epsilon_{\rm force}&=|f_x|+|f_y|+|f_z| ,\\[2pt]
\epsilon_{\rm torque}&=\frac{\big|\sum x(B_t^2-B_z^2)\big|+\big|\sum y(B_t^2-B_z^2)\big|
+\big|\sum(yB_xB_z-xB_yB_z)\big|}{\sum\sqrt{x^2+y^2}\,B^2},
\end{align}
where $B_t^2=B_x^2+B_y^2$. Both $\epsilon$s vanish for boundary data of a
force-free field; values of order $0.1$ and larger indicate non-force-free
data. The torque depends on the choice of origin when the net force is not zero.
In addition we record the flux imbalance $\epsilon_{\rm flux}=\sum B_z/\sum|B_z|$
and the unsigned flux $\Phi=\sum|B_z|\,\Delta^2$ in Mx.

\paragraph{Current--field alignment.} With $\J=\nabla\times\B$ and $\theta$ the
angle between $\J$ and $\B$,
\begin{equation}
\sigma_J=\left(\frac{\int|\J\times\B|^2/B^2\,dV}{\int J^2\,dV}\right)^{1/2},
\qquad
\sigma_J^{\rm CW}=\frac{\sum_i|\J_i|\sin\theta_i}{\sum_i|\J_i|} .
\label{eq:sigma}
\end{equation}
$\sigma_J$ is the $J^2$-weighted rms of $\sin\theta$; $\sigma_J^{\rm CW}$ is the
$|J|$-weighted mean of $\sin\theta$ \citep{WheatlandEtal2000,2015ApJ...811..107D}.
Both are $0$ for a force-free field. Both depend only on the {\it direction}
of the current, not on its magnitude. For currents oriented isotropically at
random with respect to $\B$, $\langle\sin^2\theta\rangle=2/3$ and
$\langle\sin\theta\rangle=\pi/4$, giving the reference values
\begin{equation}
\sigma_J^{\rm rand}=\sqrt{2/3}\approx0.82,\qquad
\sigma_J^{\rm CW,\,rand}=\pi/4\approx0.79 .
\label{eq:sigma_rand}
\end{equation}

\paragraph{Solenoidality.} Following the fractional flux of \cite{2015ApJ...811..107D} we define
\begin{equation}
f_{\rm div}=\frac{\Delta}{6}\left(\frac{\int(\nabla\cdot\B)^2\,dV}{\int B^2\,dV}\right)^{1/2},
\label{eq:fdiv}
\end{equation}
as the $B^2$-weighted rms fractional flux through the sides of a grid cell.

\paragraph{Force balance relative to the magnetic forces.} The Lorentz force is
the difference of the magnetic tension and the magnetic pressure gradient,
\begin{equation}
\J\times\B=(\B\cdot\nabla)\B-\nabla\!\left(\tfrac12B^2\right),
\label{eq:split}
\end{equation}
and in a force-free field the two terms cancel. We define
\begin{equation}
\xi=\frac{\int|\J\times\B|\,dV}{\int\big(|(\B\cdot\nabla)\B|+|\nabla(B^2/2)|\big)\,dV},
\qquad
\xi_\perp=\frac{\int|\J\times\B|\,dV}{\int\big(|(\B\cdot\nabla)\B|_\perp+|\nabla(B^2/2)|_\perp\big)\,dV},
\label{eq:xi}
\end{equation}
where $\perp$ denotes the components perpendicular to $\B$. The components
{\it along} $\B$ of tension and pressure gradient are identical,
$\B\cdot(\B\cdot\nabla)\B=\B\cdot\nabla(B^2/2)$, and cancel in any field. $\xi_\perp$
measures the unbalanced force relative to the perpendicular forces that have to
balance in a force-free field. Due to the contribution of the forces along $\B$,  $\xi\le\xi_\perp$. 
Unlike $\sigma_J$,
both measures account for the magnitude of the currents: a nearly potential
field with weak, randomly oriented currents has a large $\sigma_J$ but a small
$\xi$. A reference value for $\xi_\perp$: if the perpendicular tension and
pressure forces had equal magnitudes and independent, uniformly distributed
directions in the plane perpendicular to $\B$, then
$|\mathbf a-\mathbf b|/(|\mathbf a|+|\mathbf b|)=\sin(\varphi/2)$ with $\varphi$
uniform in $[0,\pi]$, whose mean is $2/\pi\approx0.64$.

\paragraph{Field-strength categories.} In each height layer the 30th and 60th
percentiles $P_{30}(z)$, $P_{60}(z)$ of $|\B|$ in the inner $x,y$ region are
computed, and points are classified as {\it weak} ($|\B|<P_{30}$),
{\it mid-range} ($P_{30}\le|\B|<P_{60}$) and {\it strong} field
($|\B|\ge P_{60}$). $\sigma_J$, $\sigma_J^{\rm CW}$, $\xi$ and $\xi_\perp$ are
evaluated separately in each category, for the whole inner volume and for the
coronal sub-volume. Because the percentiles are taken per layer, ``strong''
denotes the strongest 40\,\% of the field at each height (in the low
atmosphere: umbrae, penumbrae and plage; higher up: the loops rooted there),
not a fixed field-strength threshold.

\subsection{Results}
\begin{table}[h]
\caption{Medians of the boundary diagnostics per phase.}
\centering
\begin{tabular}{lccccccc}
\hline
phase & $\epsilon_{\rm force}$ & $\epsilon_{\rm torque}$ & $f_x$ & $f_y$ & $f_z$ & $\epsilon_{\rm flux}$ & $\Phi$ [Mx]\\
\hline
quiet  & 0.45 & 0.14  & $-0.156$ & $-0.010$ & $-0.29$ & $+20.5\,\%$ & $6.4\times10^{21}$\\
onset  & 0.65 & 0.17  & $-0.132$ & $-0.004$ & $-0.53$ & $+11.0\,\%$ & $1.02\times10^{22}$\\
active & 0.50 & 0.024 & $+0.031$ & $-0.005$ & $-0.45$ & $+2.1\,\%$  & $2.18\times10^{22}$\\
late   & 0.62 & 0.027 & $+0.042$ & $-0.029$ & $-0.52$ & $-0.03\,\%$ & $2.51\times10^{22}$\\
\hline
\end{tabular}

\label{tab:b0}
\end{table}

\begin{figure}[p]
\sidecaption
\includegraphics[width=0.6\textwidth]{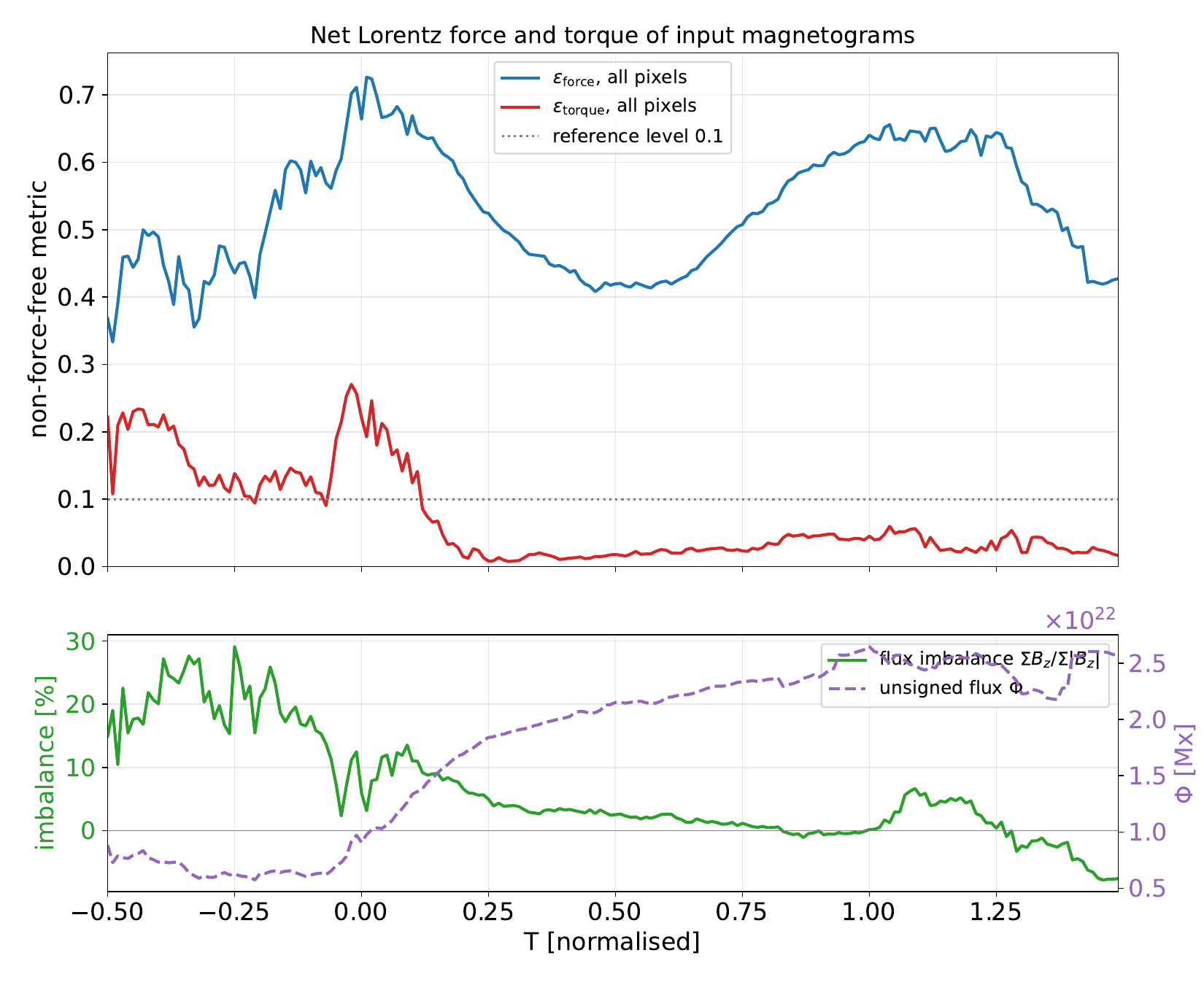}
\caption{Boundary diagnostics. Top: $\epsilon_{\rm force}$ and $\epsilon_{\rm torque}$
with the reference level $0.1$. Bottom: flux imbalance and unsigned flux.}
\label{fig:b0}
\end{figure}

\begin{table}[h]
\caption{Medians of $\sigma_J$ and $\sigma_J^{\rm CW}$ per phase.}
\centering
\begin{tabular}{lcccc}
\hline
phase & $\sigma_J$ & $\sigma_J^{\rm CW}$ & $\sigma_J$, $z\ge5$\,Mm & $\sigma_J^{\rm CW}$, $z\ge5$\,Mm\\
\hline
quiet  & 0.33 & 0.36 & 0.53 & 0.55\\
onset  & 0.51 & 0.55 & 0.72 & 0.73\\
active & 0.70 & 0.73 & 0.84 & 0.85\\
late   & 0.63 & 0.69 & 0.80 & 0.82\\
\hline
\end{tabular}

\label{tab:sigma}
\end{table}

\begin{table}[h]
\caption{Medians of $\sigma_J$ in the field-strength categories.}
\centering

\begin{tabular}{lcccccc}
\hline
 & \multicolumn{3}{c}{all heights} & \multicolumn{3}{c}{$z\ge5$\,Mm}\\
phase & weak & mid-range & strong & weak & mid-range & strong\\
\hline
quiet  & 0.24 & 0.26 & 0.39 & 0.29 & 0.42 & 0.61\\
onset  & 0.26 & 0.34 & 0.64 & 0.34 & 0.56 & 0.78\\
active & 0.32 & 0.46 & 0.80 & 0.48 & 0.70 & 0.88\\
late   & 0.31 & 0.43 & 0.75 & 0.46 & 0.68 & 0.85\\
\hline
\end{tabular}
\label{tab:sigma_bins}
\end{table}

\begin{figure}[p]
\sidecaption
\includegraphics[width=0.6\textwidth]{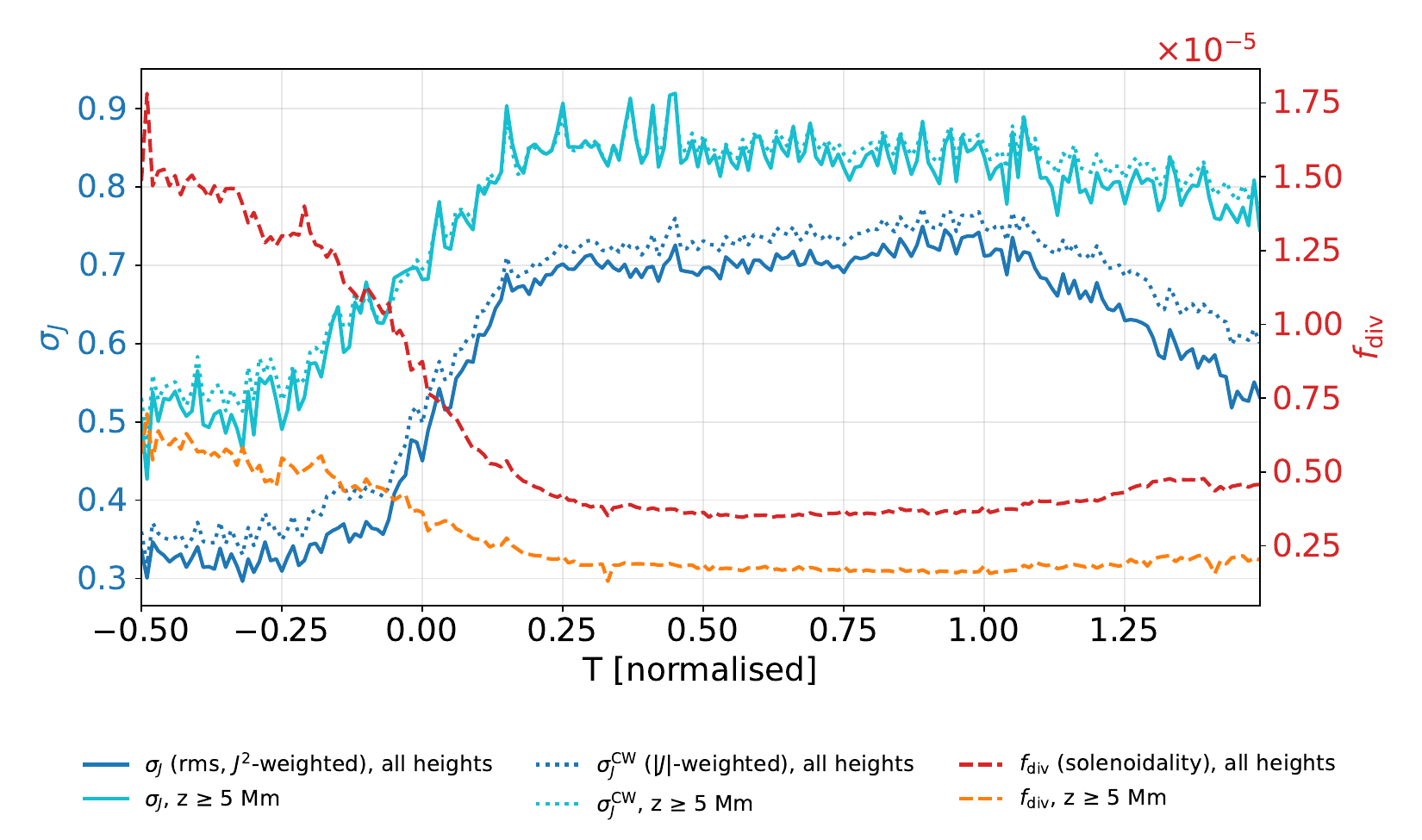}
\caption{$\sigma_J$, $\sigma_J^{\rm CW}$ (left axis) and $f_{\rm div}$ (right
axis) for the whole inner volume and for $z\ge5$\,Mm (second-order derivatives).}
\label{fig:sigma}
\end{figure}

\begin{figure}[p]
\sidecaption
\includegraphics[width=0.6\textwidth]{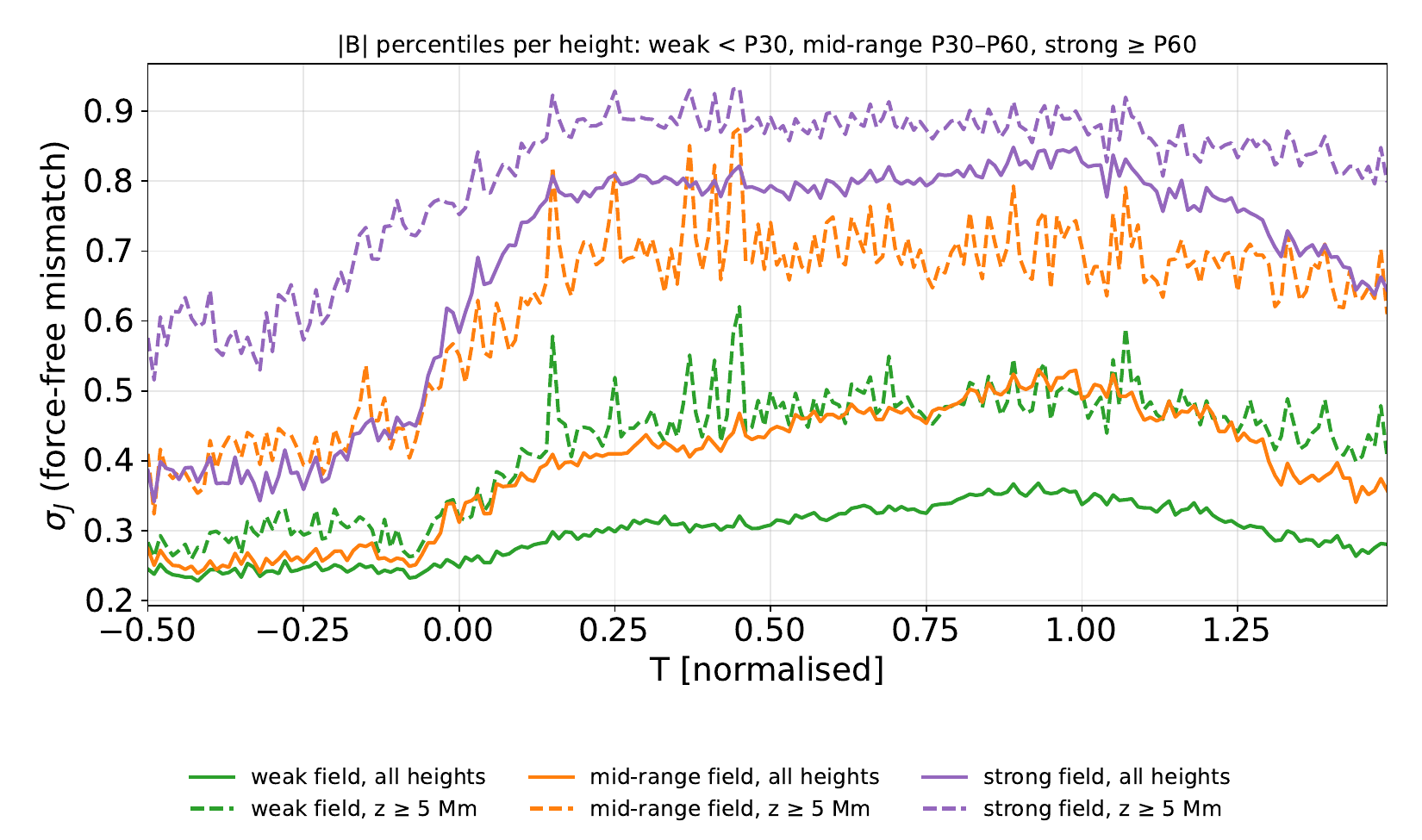}
\caption{$\sigma_J$ in the field-strength categories (percentiles of $|\B|$ per
height), whole inner volume (solid) and $z\ge5$\,Mm (dashed).}
\label{fig:bins}
\end{figure}

\begin{table}[h]
\caption{Medians of $\xi$ and $\xi_\perp$ per phase.}
\centering
\begin{tabular}{lcccc|c}
\hline
phase & $\xi$ & $\xi$, $z\ge5$\,Mm & $\xi_\perp$ & $\xi_\perp$, $z\ge5$\,Mm & $\xi_\perp/\xi$\\
\hline
quiet  & 0.230 & 0.183 & 0.401 & 0.349 & 1.7\\
onset  & 0.234 & 0.196 & 0.470 & 0.420 & 1.9\\
active & 0.173 & 0.174 & 0.560 & 0.556 & 3.3\\
late   & 0.202 & 0.196 & 0.560 & 0.554 & 2.9\\
\hline
\end{tabular}

\label{tab:xi}
\end{table}

\begin{table}[h]
\caption{Medians of $\xi$ and $\xi_\perp$ in the field-strength categories.}
\centering
\begin{tabular}{lcccccc}
\hline
 & \multicolumn{3}{c}{all heights} & \multicolumn{3}{c}{$z\ge5$\,Mm}\\
phase & weak & mid-range & strong & weak & mid-range & strong\\
\hline
\multicolumn{7}{l}{$\xi$}\\
quiet  & 0.200 & 0.237 & 0.232 & 0.159 & 0.190 & 0.183\\
onset  & 0.208 & 0.288 & 0.235 & 0.165 & 0.243 & 0.192\\
active & 0.232 & 0.326 & 0.168 & 0.213 & 0.296 & 0.169\\
late   & 0.246 & 0.341 & 0.193 & 0.230 & 0.303 & 0.188\\
\multicolumn{7}{l}{$\xi_\perp$}\\
quiet  & 0.257 & 0.327 & 0.438 & 0.211 & 0.283 & 0.368\\
onset  & 0.284 & 0.451 & 0.475 & 0.259 & 0.427 & 0.424\\
active & 0.358 & 0.572 & 0.562 & 0.354 & 0.556 & 0.558\\
late   & 0.366 & 0.558 & 0.566 & 0.369 & 0.549 & 0.561\\
\hline
\end{tabular}

\label{tab:xi_bins}
\end{table}

\begin{figure}[p]
\sidecaption
\includegraphics[width=0.6\textwidth]{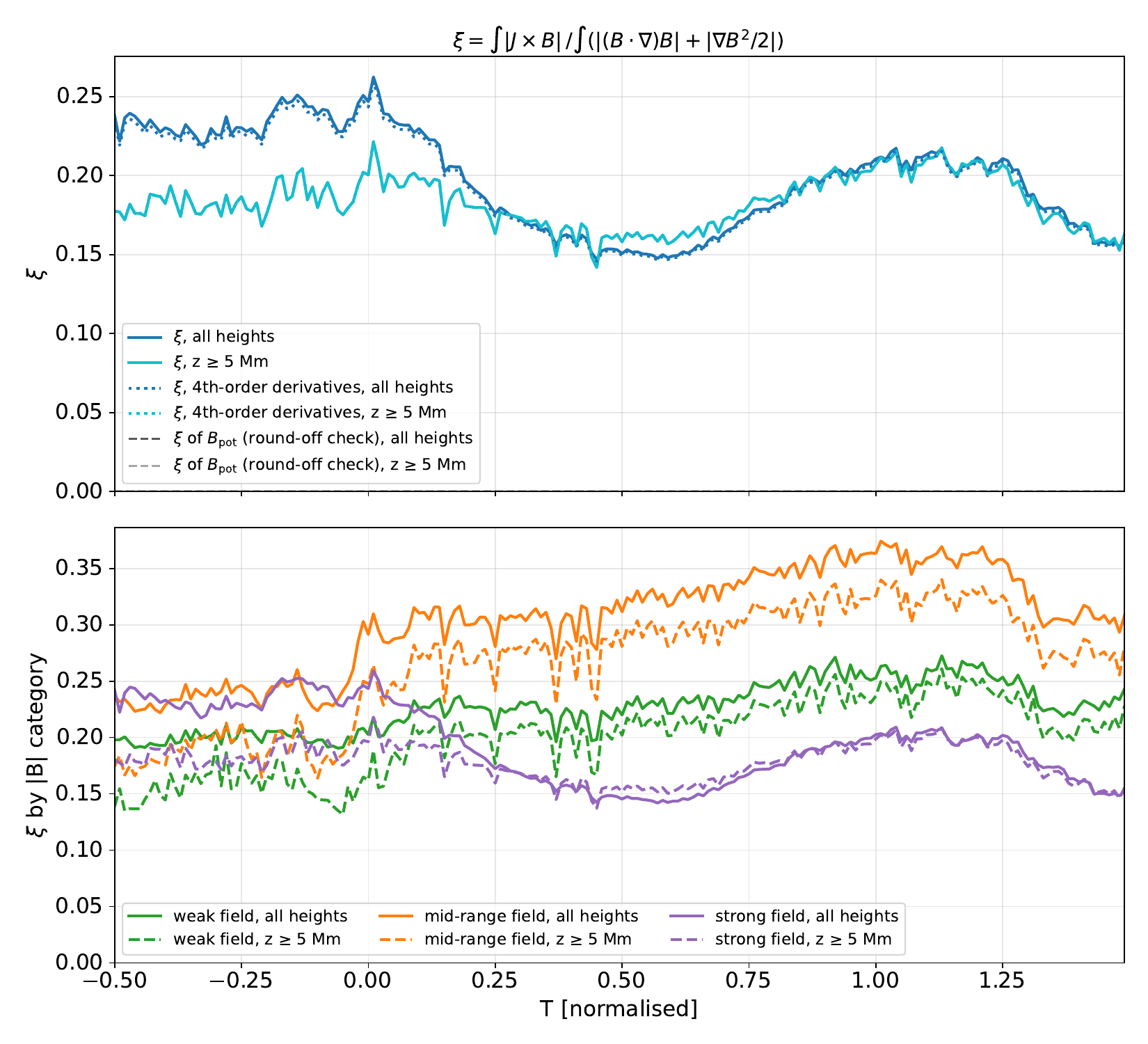}
\caption{Top: $\xi$ for the whole volume and $z\ge5$\,Mm, second-order (solid)
and fourth-order (dotted) derivatives; grey: potential-field round-off check.
Bottom: $\xi$ in the field-strength categories.}
\label{fig:xi}
\end{figure}

\begin{table}[h]
\caption{Pearson correlation coefficients over the 200 slices.}
\centering
\begin{tabular}{lccc}
\hline
volume diagnostic & $\epsilon_{\rm force}$ & $\Phi$ & $|\epsilon_{\rm flux}|$\\
\hline
$\sigma_J$                 & 0.22 & 0.87 & $-0.90$\\
$\sigma_J$, $z\ge5$\,Mm    & 0.25 & 0.83 & $-0.90$\\
$\xi$                      & 0.50 & $-0.69$ & 0.65\\
$\xi$, $z\ge5$\,Mm         & 0.83 & $-0.01$ & 0.06\\
$\xi_\perp$                & 0.29 & 0.94 & $-0.92$\\
\hline
\end{tabular}

\label{tab:corr}
\end{table}

\begin{itemize}
\item $\epsilon_{\rm force}$ lies between $0.33$ and $0.73$ throughout the
series, well times above $0.1$. The boundary data are strongly non-force-free
at all times. The maximum ($0.73$) occurs at $T=0.01$, at the onset of flux
emergence, together with the maximum of $\epsilon_{\rm torque}$ ($0.27$ at
$T=-0.02$).
\item The net force is dominated by the vertical component $f_z$, which is
negative in every slice: $\sum B_z^2$ exceeds $\sum B_t^2$ by 30--50\,\% of
$\sum B^2$. The horizontal component $f_x$ is significant only in the quiet and
onset phases. The minimum of $\epsilon_{\rm force}$ in the active phase
($0.41$ at $T=0.46$) therefore reflects a genuine decrease of $|f_z|$, not a
change of sign.
\item The torque is small ($\lesssim0.05$) after $T\approx0.15$. Before that,
the large flux imbalance (up to $+29\,\%$) and non-zero net force make
$\epsilon_{\rm torque}$ origin-dependent and of limited meaning.
\item The field is 
divergence-free with respect to the second-order discretisation (the values of the diagnostics differ by less than $5\,\%$
when using the fourth-order discretisation scheme, which is much more expensive in terms of the
CPU usage). The fractional flux error per cell is
below $10^{-3}$; the field is solenoidal to the accuracy of the grid and the
Thomson's theorem is valid for all cuts in time.
\item $\sigma_J$ rises sharply at the onset of emergence ($T\approx0$), stays on a
plateau of $\approx0.70$ during the active phase (maximum $0.75$ at $T=0.89$)
and decreases in the late phase (Fig.~\ref{fig:sigma}, Table~\ref{tab:sigma}).
In the coronal sub-volume $\sigma_J$ is systematically higher and during the
active phase ($0.84$--$0.85$) it reaches the value for randomly oriented
currents, Eq.~(\ref{eq:sigma_rand}). In the field-strength categories
(Fig.~\ref{fig:bins}, Table~\ref{tab:sigma_bins}) the alignment is worst in the
strong field ($0.80$, coronal $0.88$) and best in the weak field. 
Because $\sigma_J$ does not depend on the current magnitude, high values may
come from weak currents that carry little force. 
\item $\xi$ ranges from $0.15$ to $0.26$ (coronal $0.14$--$0.22$); both reach
their maximum at $T=0.01$, coincident with the maximum of
$\epsilon_{\rm force}$. The value of $\xi$ suggests that the residual
force is about a fifth of the magnetic forces and that it {\it decreases} in
the active phase, with the strong field as the best category
(Tables~\ref{tab:xi}, \ref{tab:xi_bins}; Fig.~\ref{fig:xi}).
\item This picture is changed by $\xi_\perp$. The ratio $\xi_\perp/\xi$ is
$1.7$--$3.8$ and grows from $1.7$ (quiet) to $3.3$ (active): as the region
develops, an increasing part of the tension and pressure forces is directed
along $\B$, where the two always cancel. Relative to the perpendicular forces,
the unbalanced force grows from $0.40$ (quiet) to $0.56$ (active and late
phases). This is close to the value $2/\pi\approx0.64$ for perpendicular
tension and pressure forces with unrelated directions.
\item In $\xi_\perp$ the strong and mid-range fields are equally poorly
balanced in the active phase ($0.56$--$0.57$), the weak field behaves better
($0.36$). The apparently good state of the strong field in $\xi$ is driven by
the large field-aligned components there. $\xi_\perp$ is thus consistent
with $\sigma_J$, which also ranks the strong and mid-range fields worst.
\item The coronal sub-volume is not better balanced than the whole volume:
$\xi_\perp$ is $0.556$ versus $0.560$ in the active phase. The higher coronal
$\sigma_J$ is a consequence of weaker but less aligned currents, which
compensate in the force measures.
\item The potential-field check gives $\xi\le8\times10^{-7}$, i.e.\ round-off
level. It confirms that $\xi\approx0.2$ is not a round-off effect. Furthermore we 
tested that the impact of the numerical scheme for computing the
derivatives (second-order vs. fourth-order accuracy schemes) is negligible.
\item $\sigma_J$ and $\xi_\perp$ follow the growth of the unsigned flux (correlation
$0.87$ and $0.94$) rather than the net boundary force (Table~\ref{tab:corr}).
The coronal $\xi$, in contrast, closely follows $\epsilon_{\rm force}$
(correlation $0.83$), including the maximum at the onset of emergence and the
minimum around $T\approx0.45$. Since the unsigned flux and the flux imbalance
are themselves strongly anti-correlated during emergence, their individual
effects cannot be separated from these correlations; the coincidence of the extrema at $T=0.01$ in
$\epsilon_{\rm force}$, $\epsilon_{\rm torque}$, $\xi$ and the onset of the rise
of $\sigma_J$ is nevertheless a clear indication that the deterioration of the
force balance originates in the boundary data.

\end{itemize}

\subsection{Implications for the extrapolations}

The extrapolated fields are divergence-free to the accuracy of
the grid. Energies and free energies derived from extrapolated datacubes satisfy Thomson's theorem and are not affected by spurious
divergence. The extrapolated fields are not force-free. Relative
to the perpendicular tension and pressure forces that must balance in a
force-free field, the unbalanced Lorentz force is about $40\,\%$ in the quiet
phase and about $56\,\%$ during the active and late phases. The residual is largest in the mid-range
and strong field, i.e.\ in the core of the active region, and it is present
in the coronal heights as well as in the whole volume. The lower boundary is strongly inconsistent with a force-free
field throughout the series, dominated by
an excess of $\sum B_z^2$ over $\sum B_t^2$. This inconsistency is transferred upwards into the volume. 
The coincidence of
the extrema of the boundary and volume diagnostics at the onset of emergence and
the correlation of the coronal $\xi$ with $\epsilon_{\rm force}$ support this.
The reduced weight of the force-free term in the lowest 2\,Mm does not confine
the inconsistency to that layer. Increasing the width of the layer where force-free term
is not enforced to 10~Mm only marginally improves the results. 

Our analysis shows that $\sigma_J$ alone is misleading where the
currents are weak (coronal values near the random-orientation limit), and $\xi$
is misleading where field-aligned forces are large. $\xi_\perp$ combined with
$\sigma_J$ gives a consistent picture and is recommended for further
comparisons, together with the field-strength categories.

\clearpage
\section{More snapshots of the discussed quantities}
\label{app:evol}
Movies of the full evolution are available from Zenodo (\url{https://doi.org/10.5281/zenodo.25395557}).
\begin{figure}[!h]
    \includegraphics[width=0.33\textwidth]{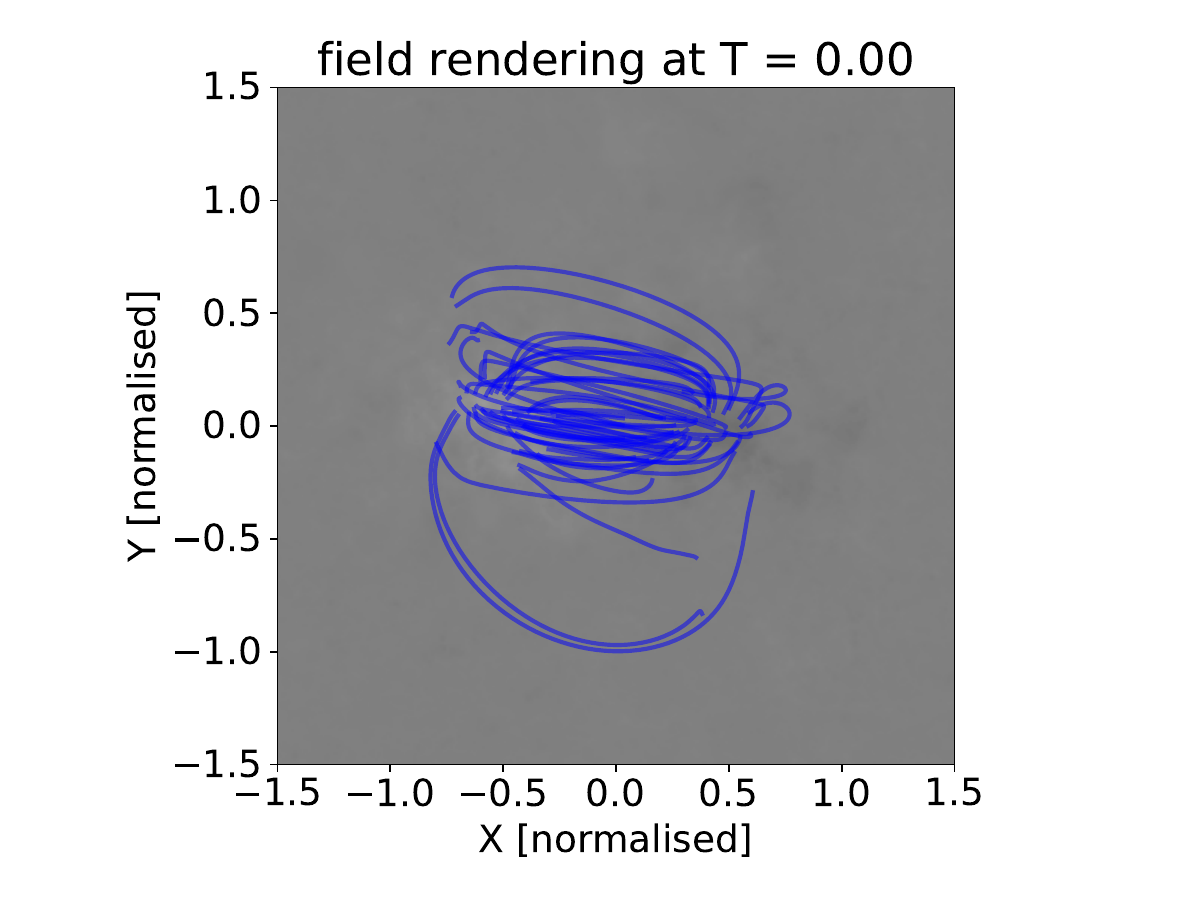}
    \includegraphics[width=0.33\textwidth]{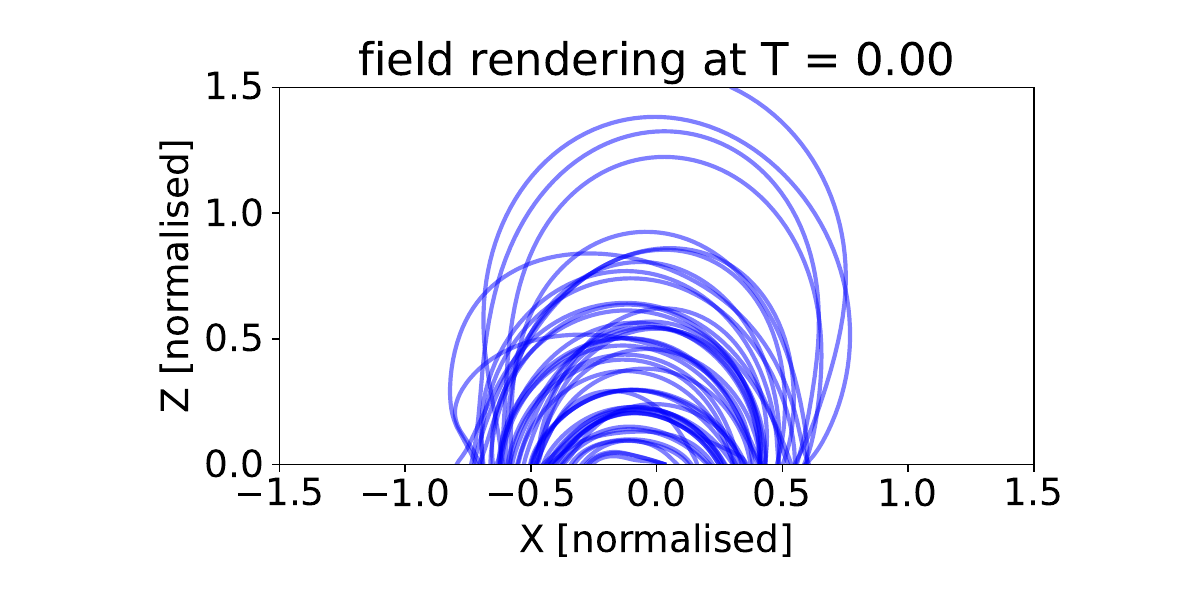}
    \includegraphics[width=0.33\textwidth]{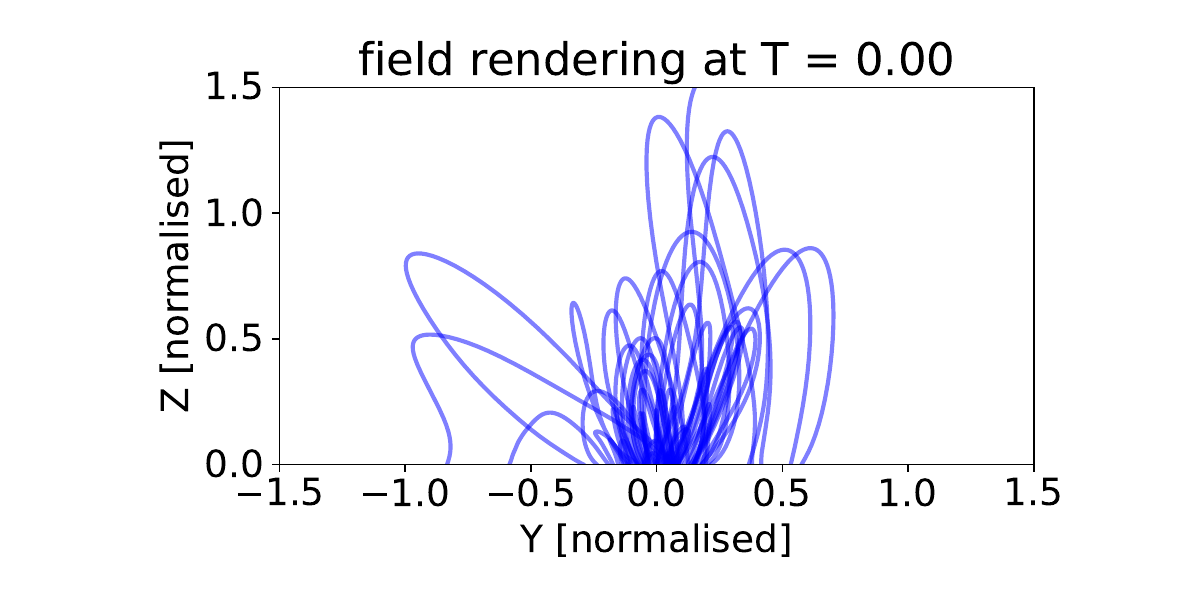}
    \includegraphics[width=0.33\textwidth]{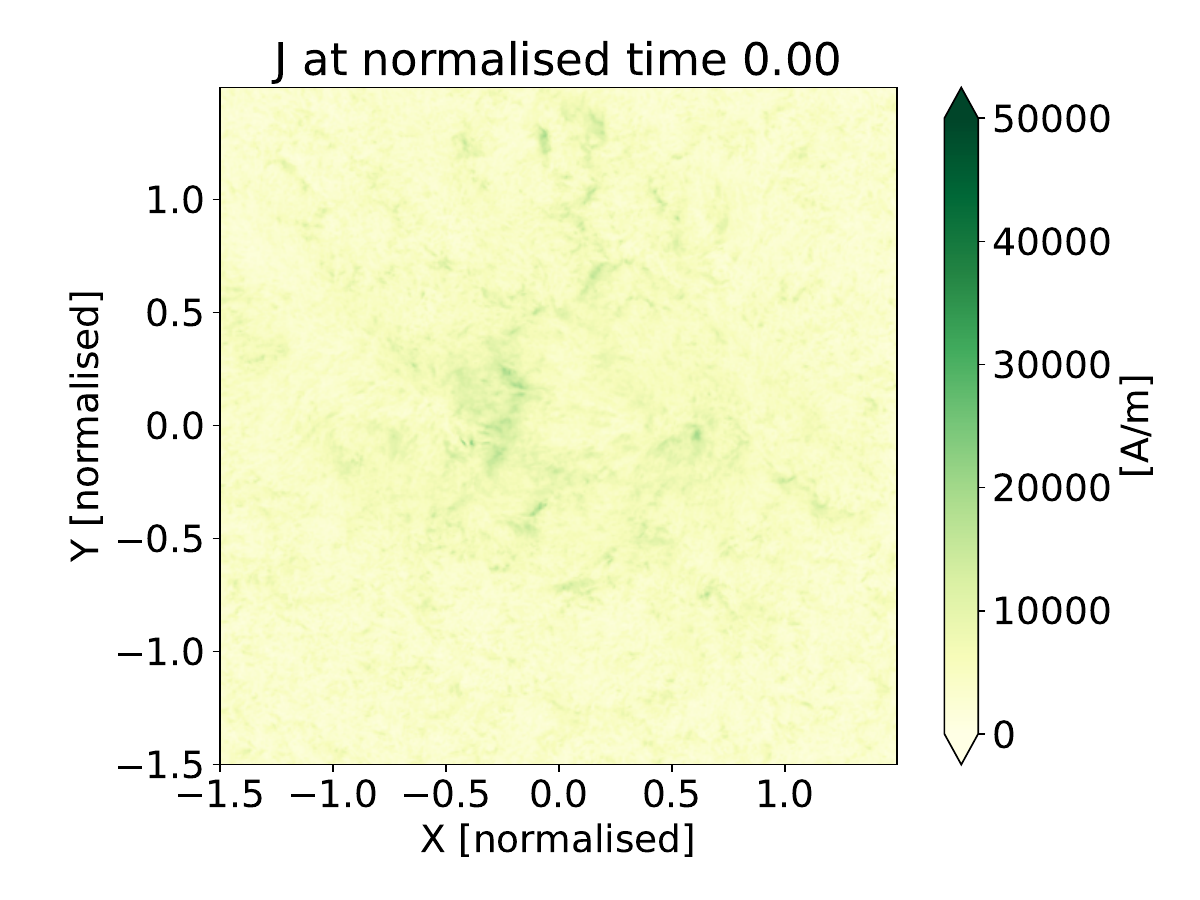} 
    \includegraphics[width=0.33\textwidth]{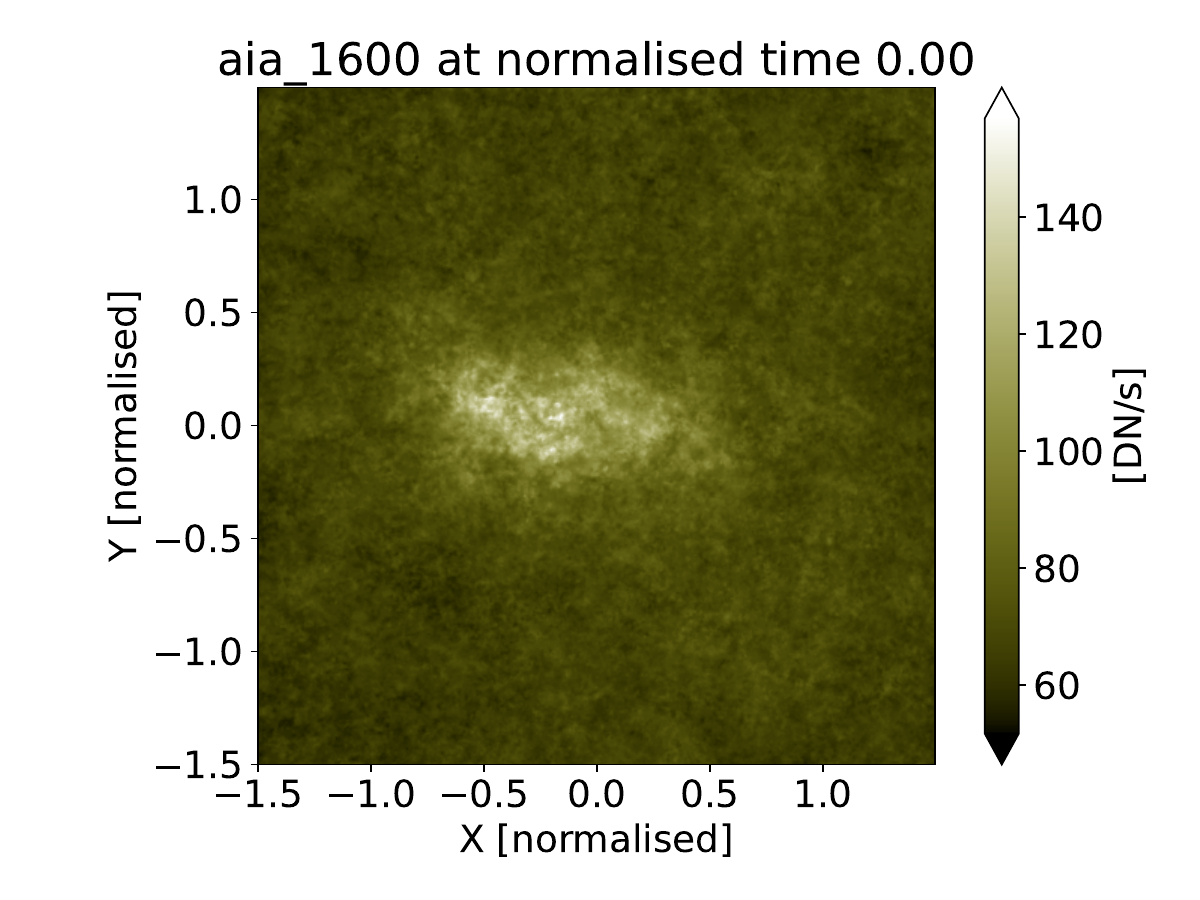} 
    \includegraphics[width=0.33\textwidth]{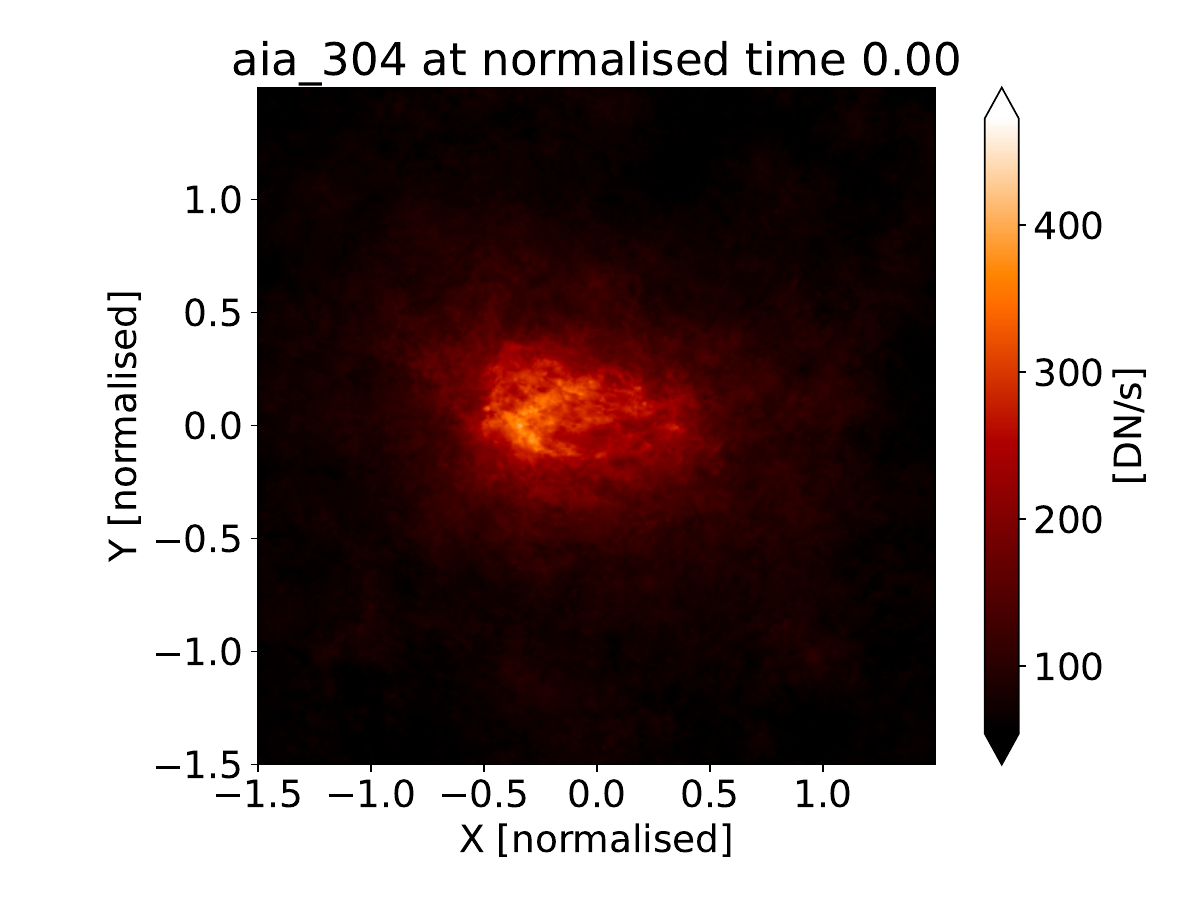} 
    \includegraphics[width=0.33\textwidth]{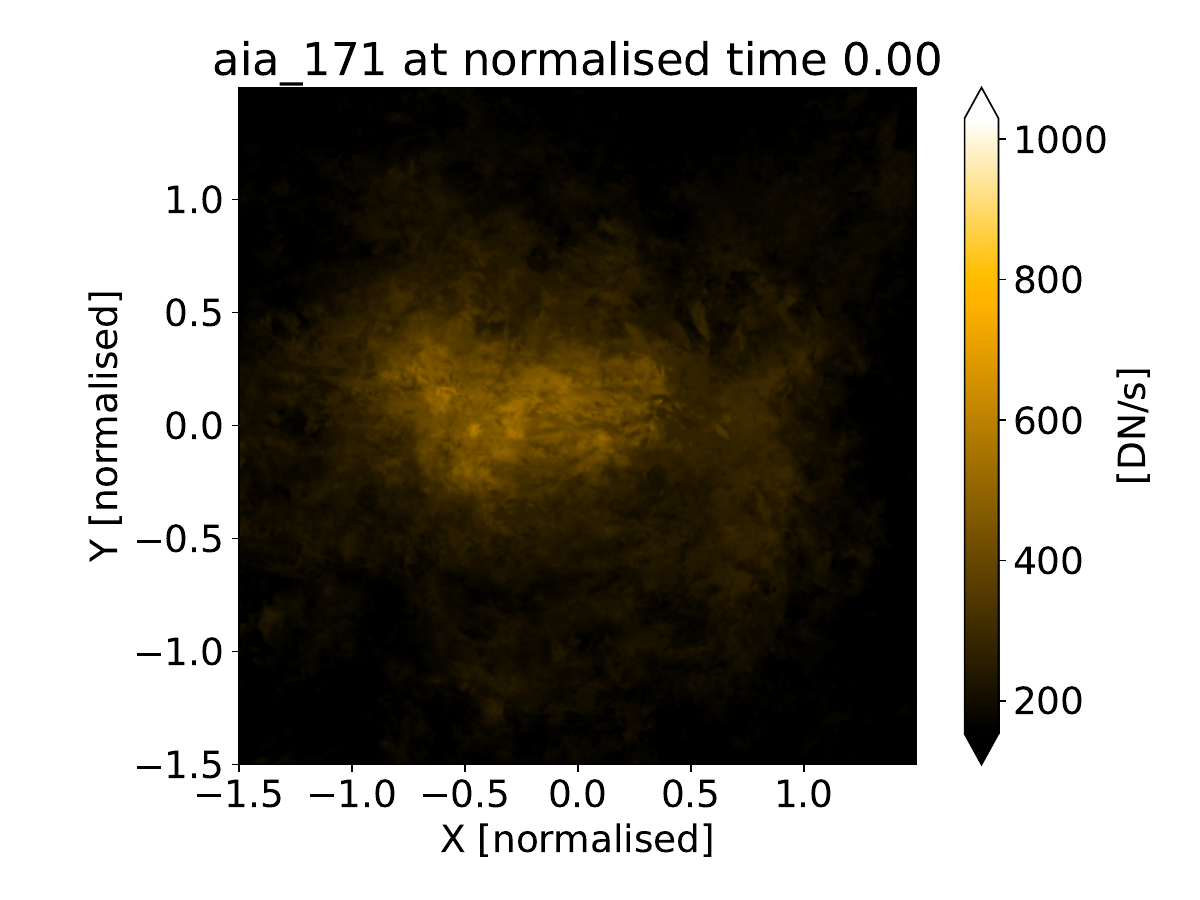} 
    \includegraphics[width=0.33\textwidth]{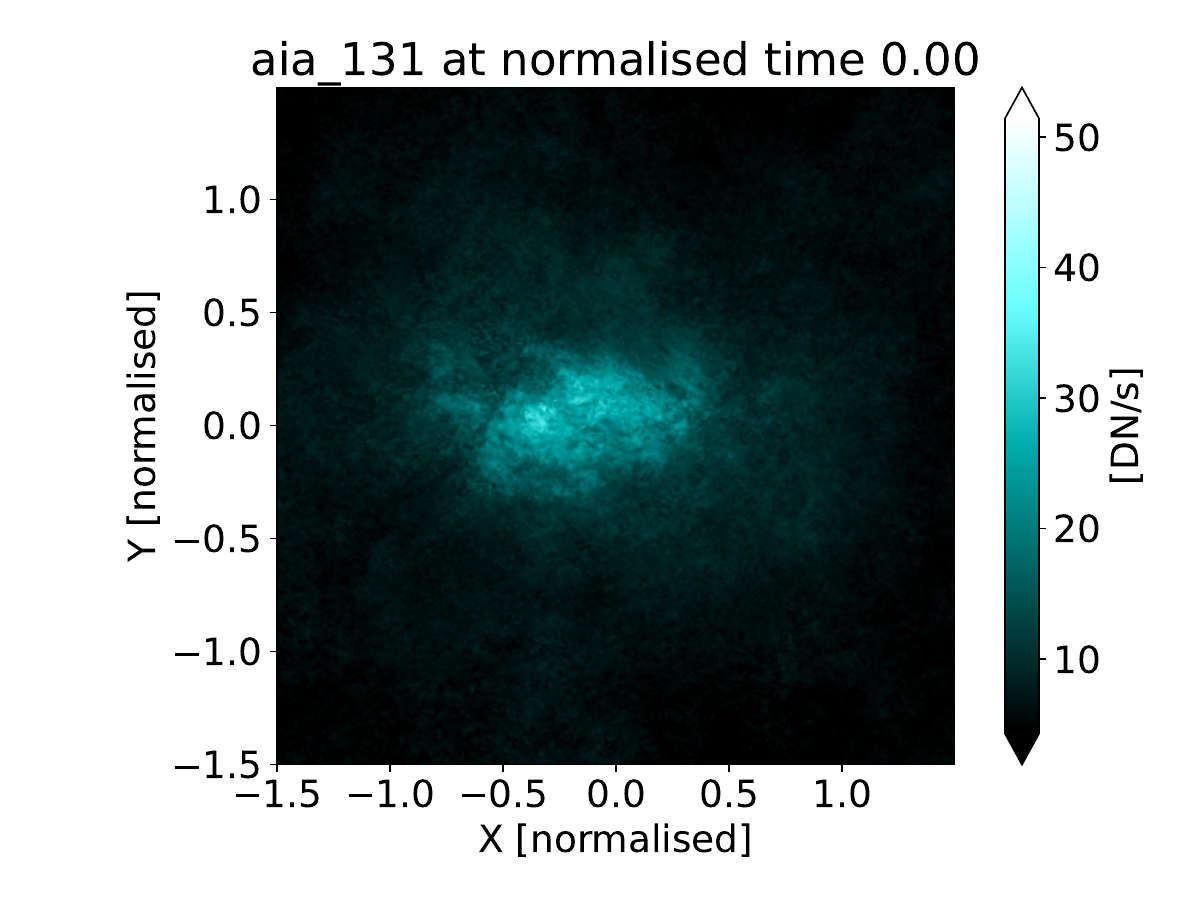} 
    \includegraphics[width=0.33\textwidth]{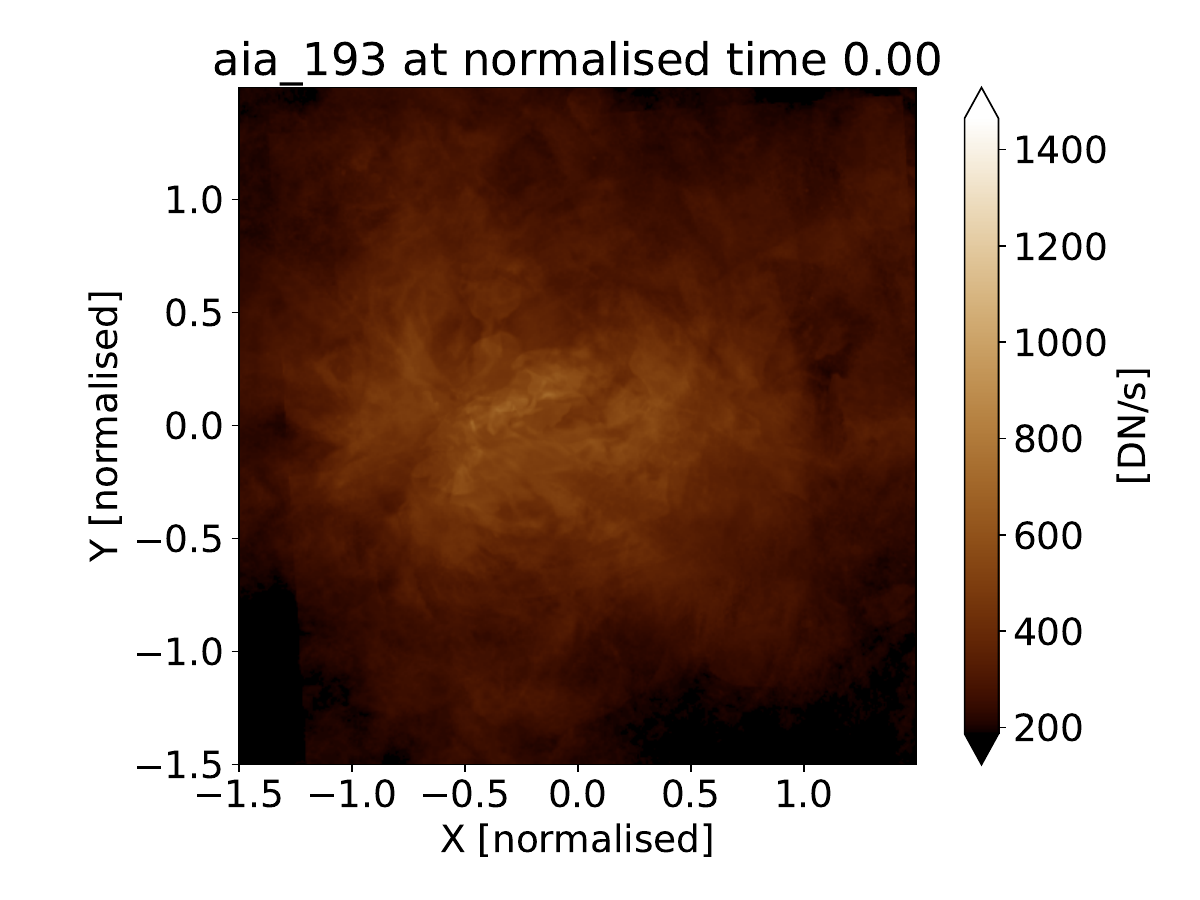} 
    \includegraphics[width=0.33\textwidth]{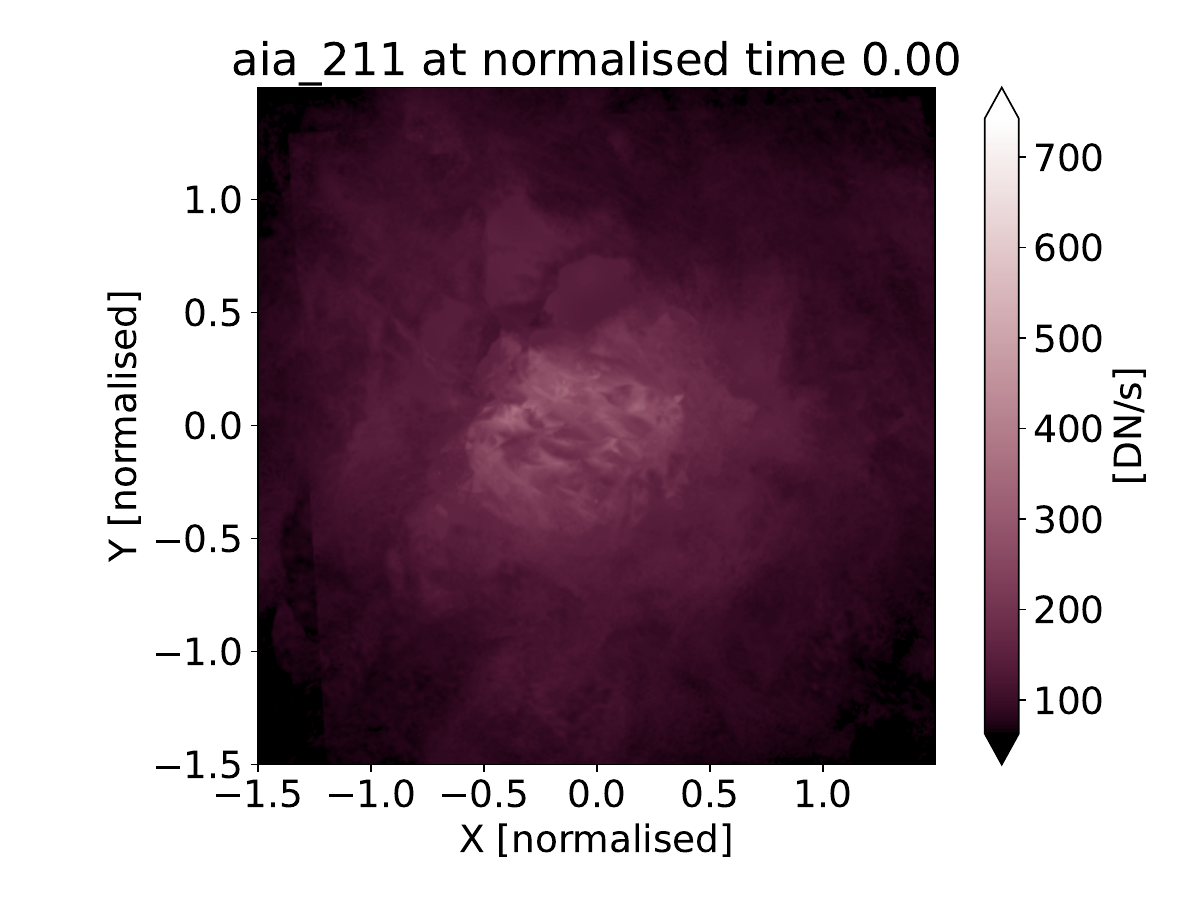} 
    \includegraphics[width=0.33\textwidth]{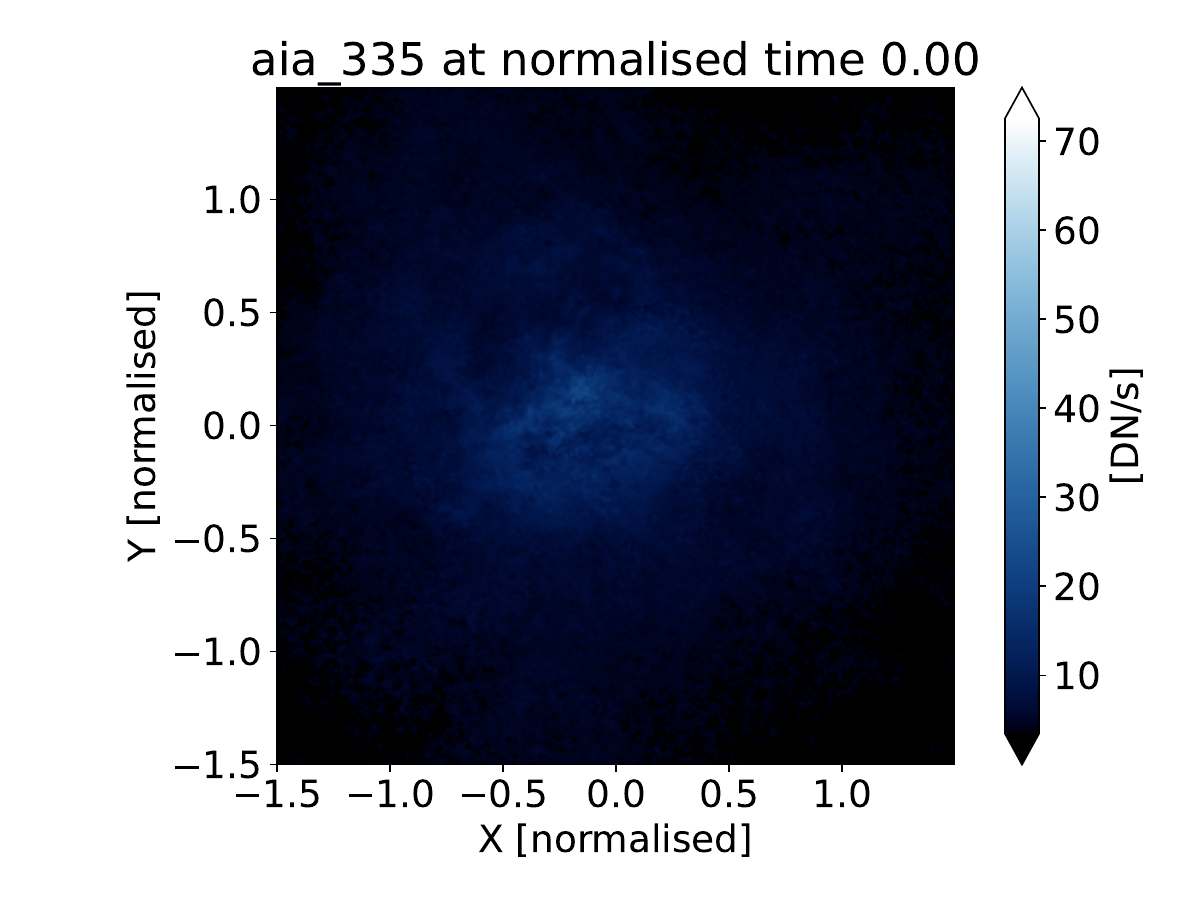} 
    \includegraphics[width=0.33\textwidth]{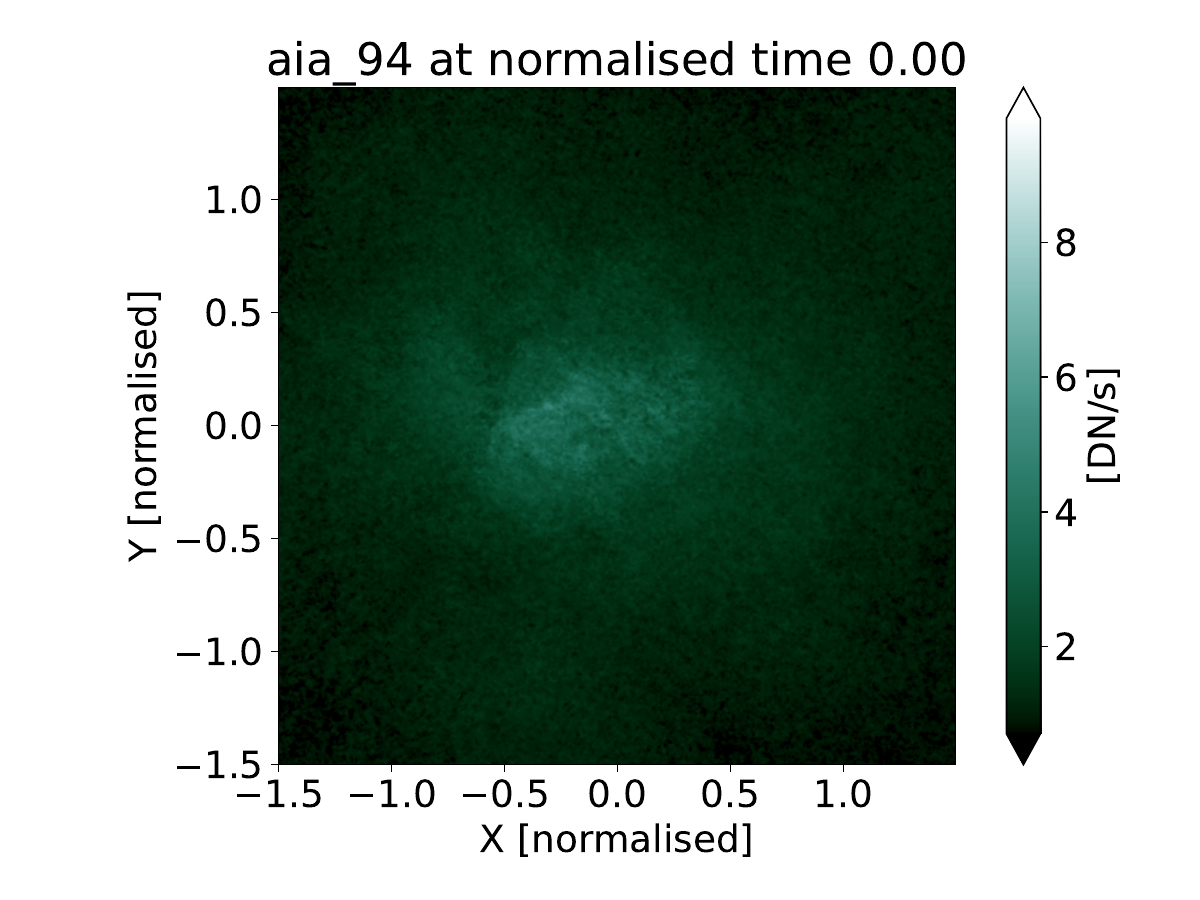} 
    \includegraphics[width=0.33\textwidth]{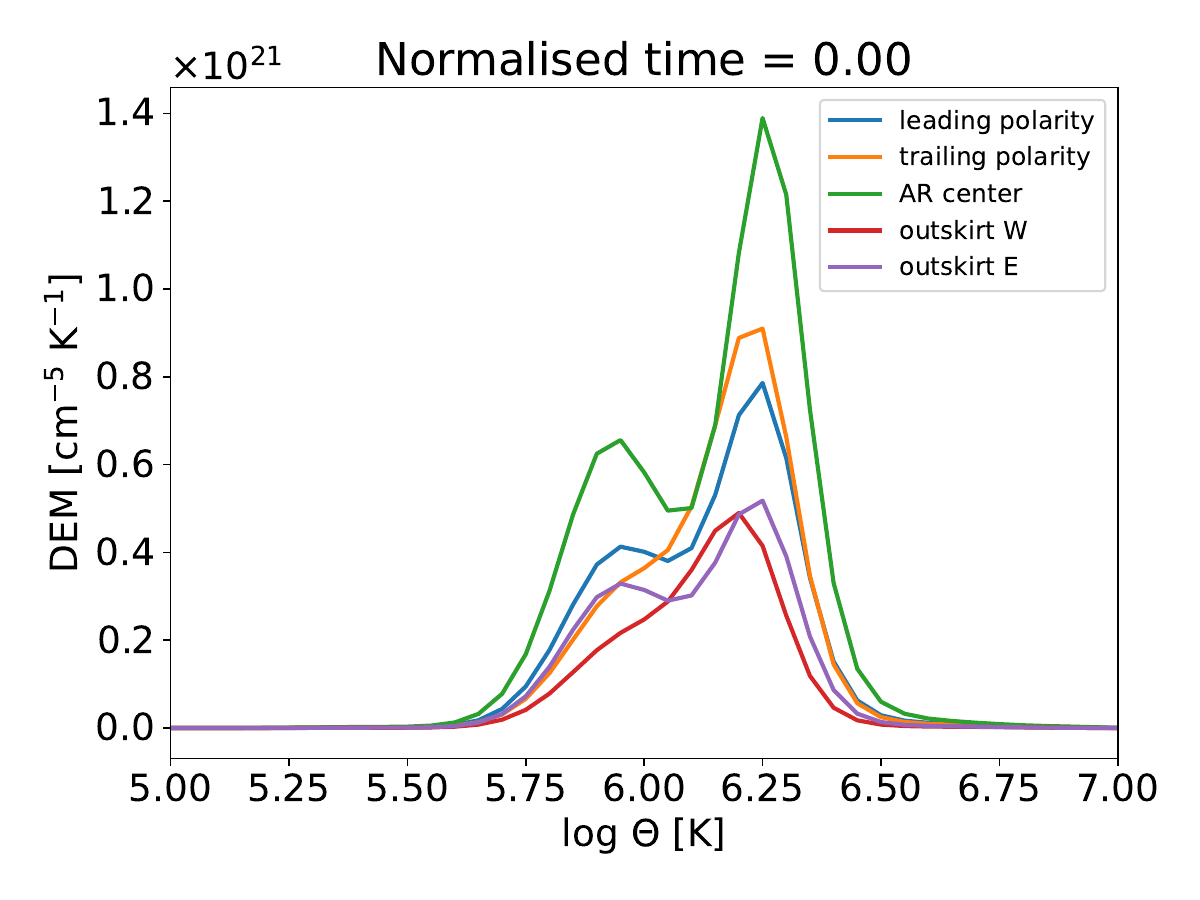}
    \caption{Derived quantities at normalised time $T=0.0$.}
\end{figure}
\newpage

\begin{figure}[!h]
    \includegraphics[width=0.33\textwidth]{plots/final-magnetogram-T0.25-XY-streamlines.pdf}
    \includegraphics[width=0.33\textwidth]{plots/final-magnetogram-T0.25-XZ-streamlines.pdf}
    \includegraphics[width=0.33\textwidth]{plots/final-magnetogram-T0.25-YZ-streamlines.pdf}
    \includegraphics[width=0.33\textwidth]{plots/final-J-T0.25.pdf} 
    \includegraphics[width=0.33\textwidth]{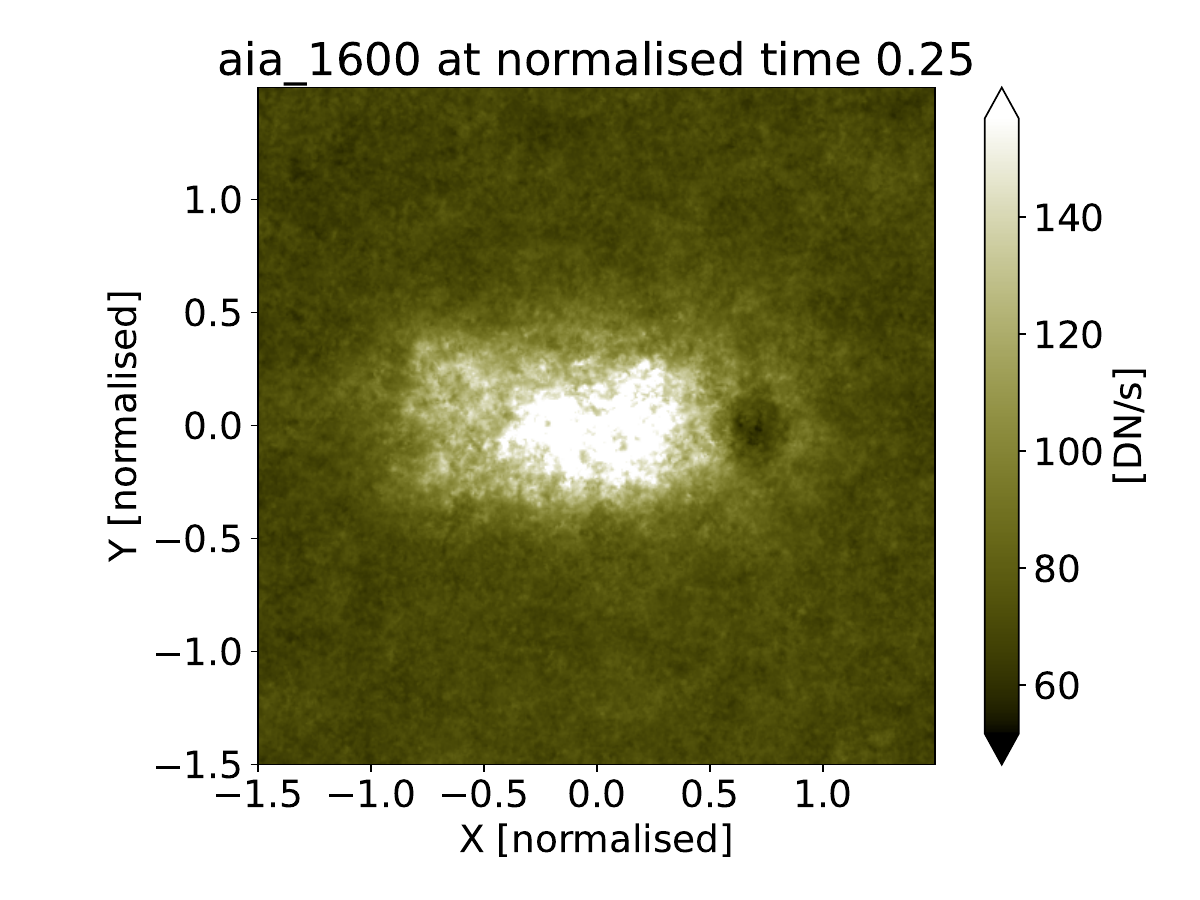} 
    \includegraphics[width=0.33\textwidth]{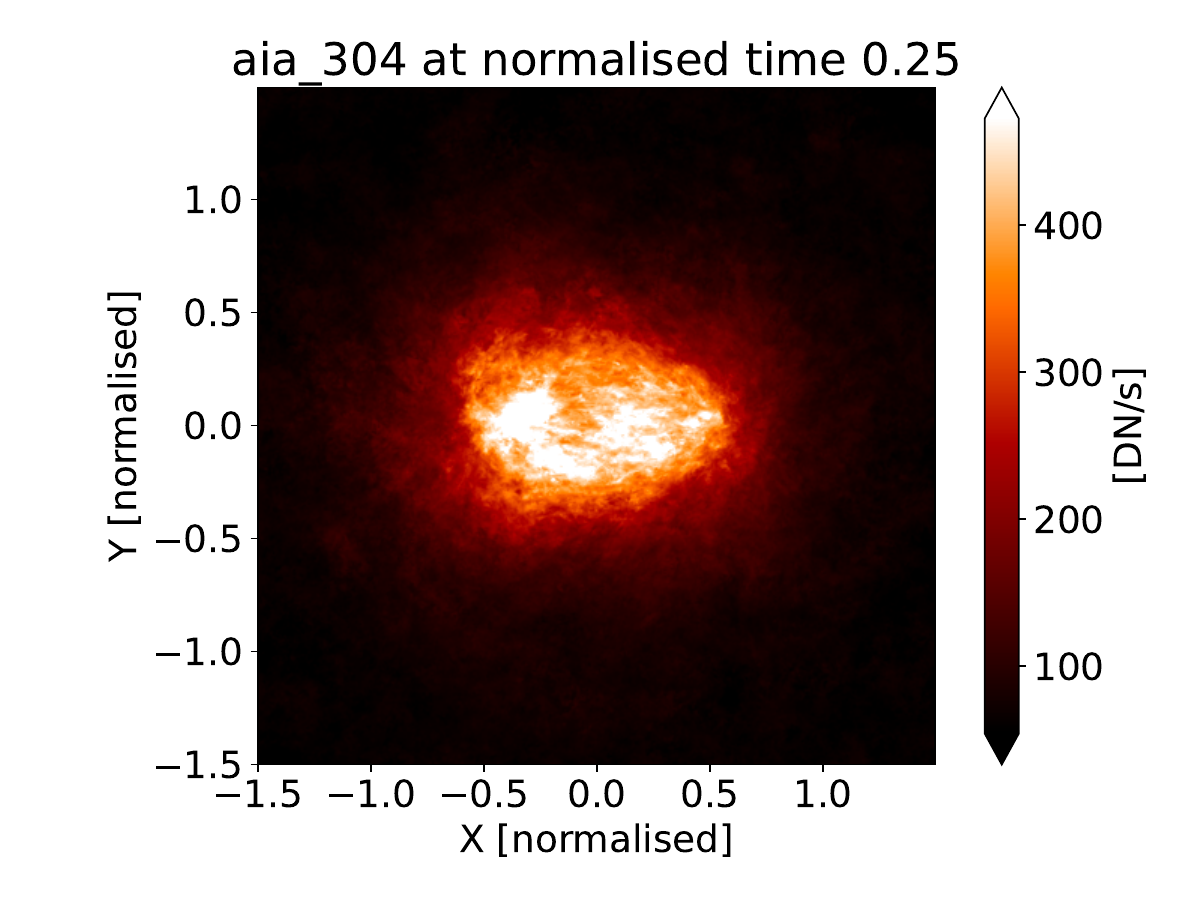} 
    \includegraphics[width=0.33\textwidth]{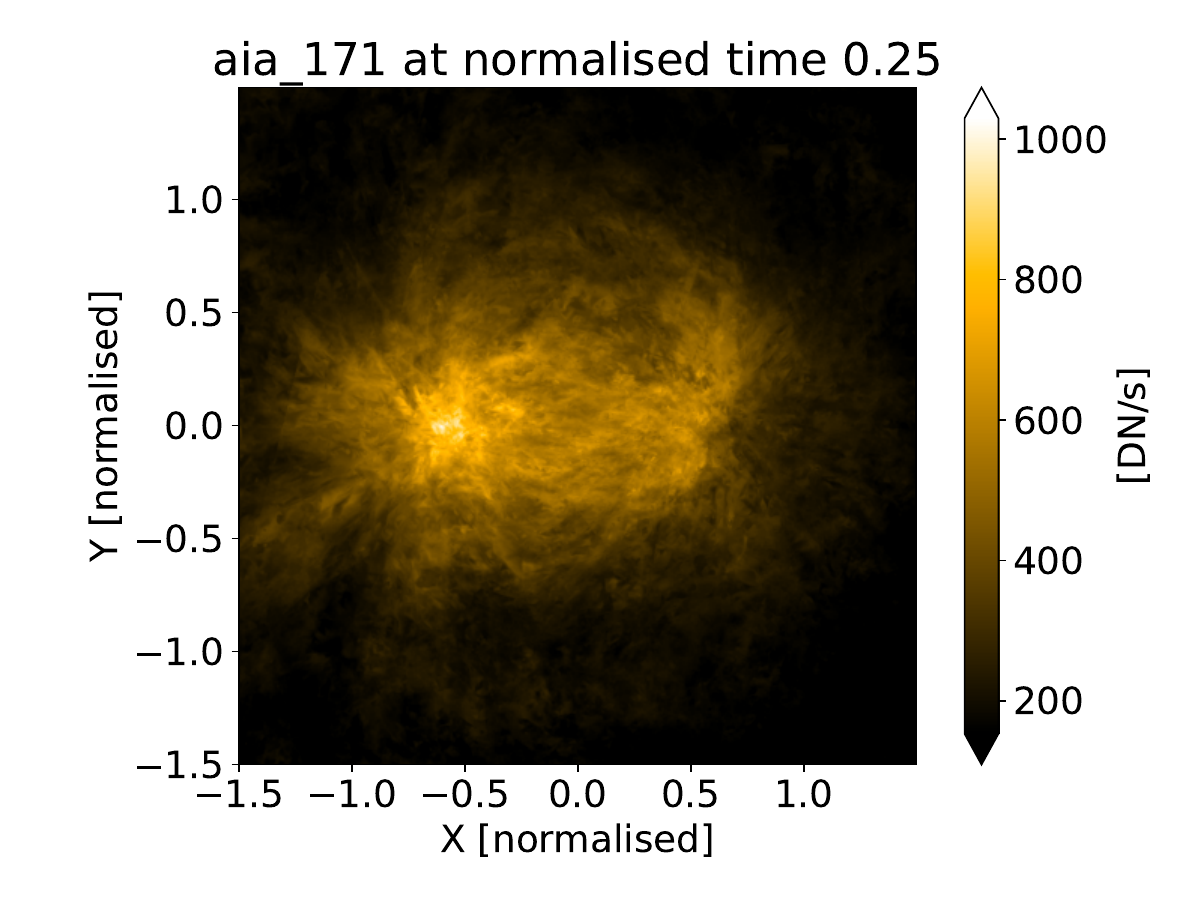} 
    \includegraphics[width=0.33\textwidth]{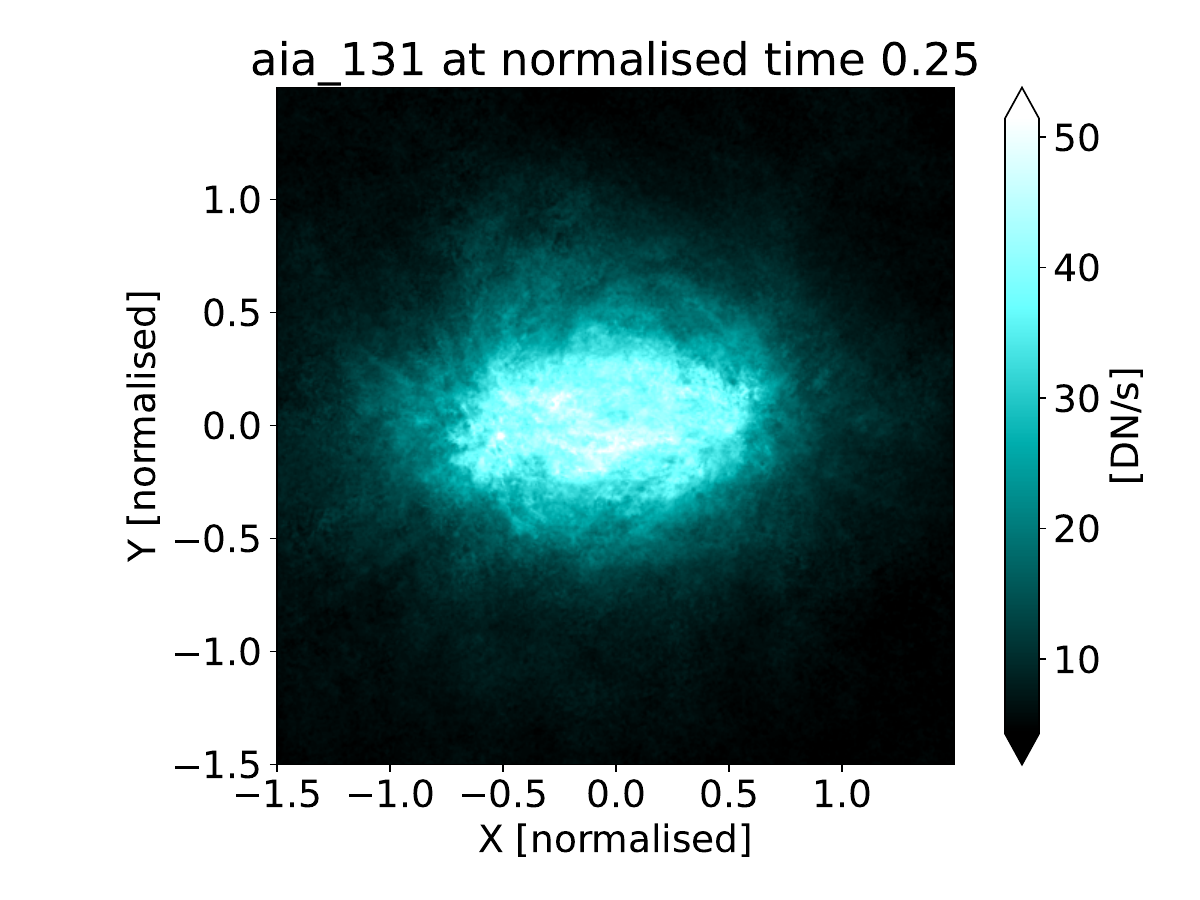} 
    \includegraphics[width=0.33\textwidth]{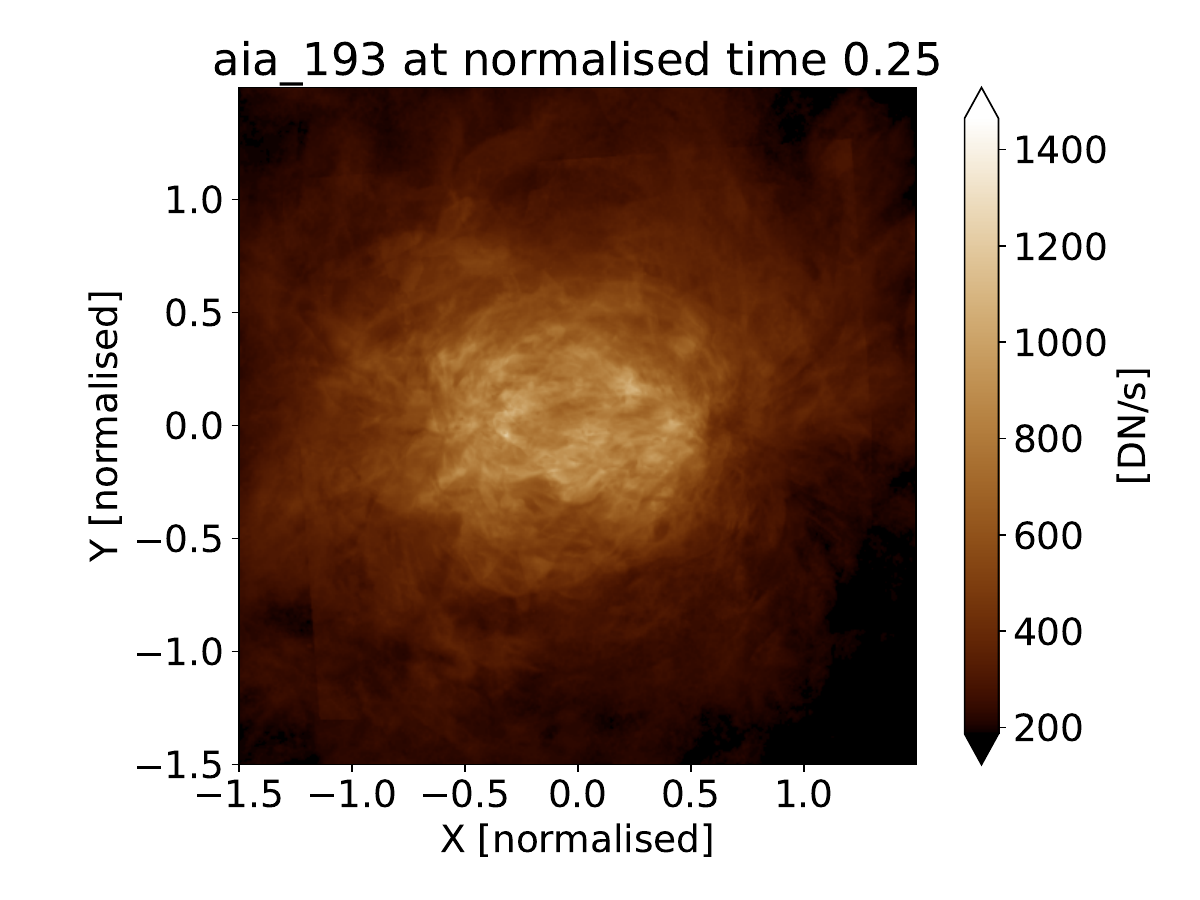} 
    \includegraphics[width=0.33\textwidth]{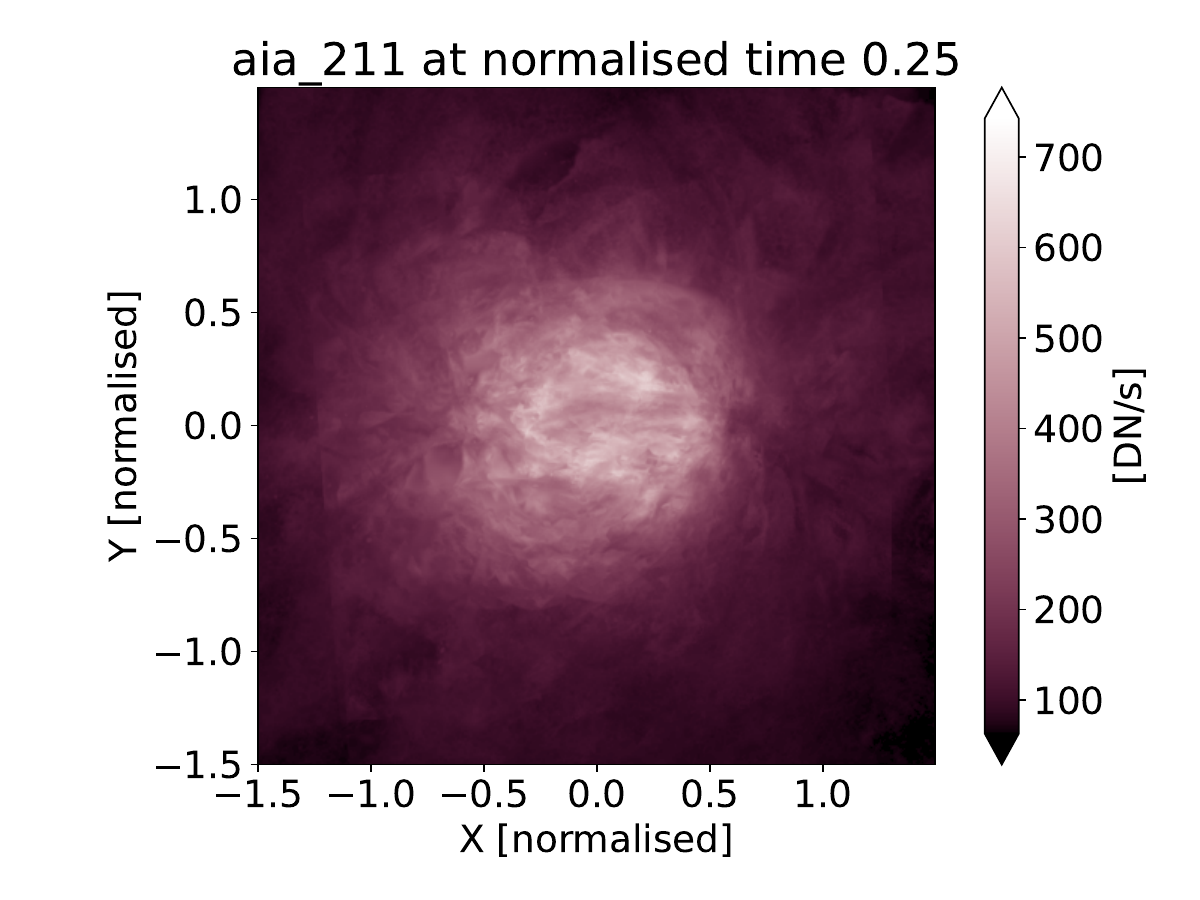} 
    \includegraphics[width=0.33\textwidth]{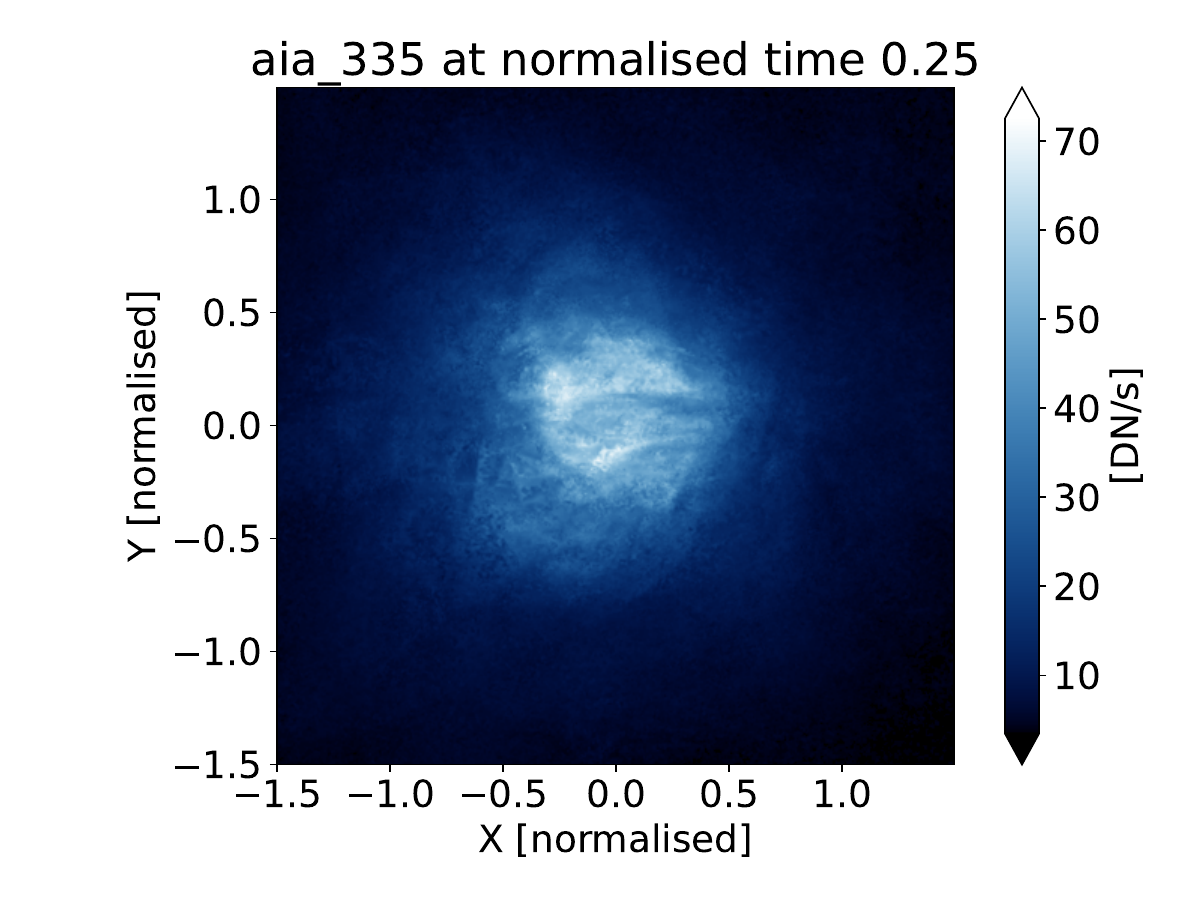} 
    \includegraphics[width=0.33\textwidth]{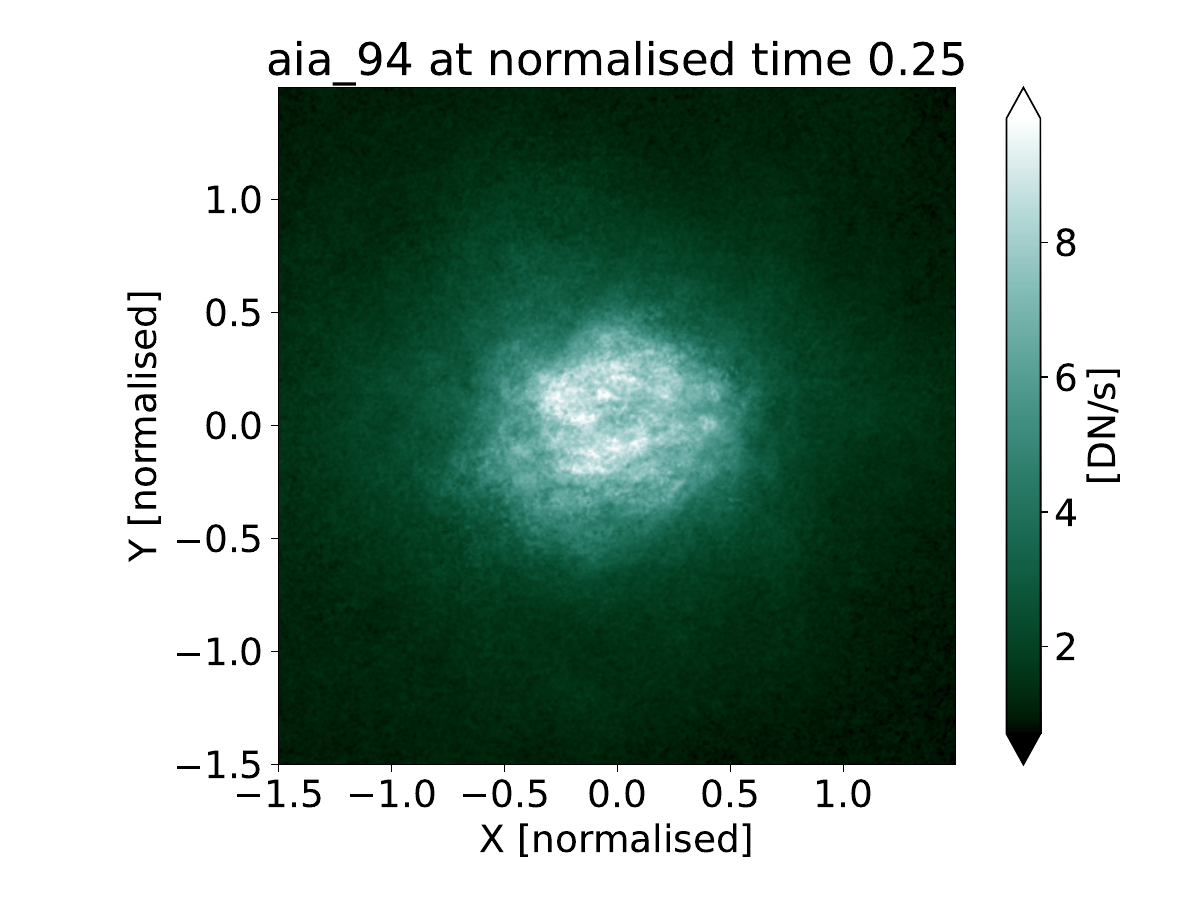} 
    \includegraphics[width=0.33\textwidth]{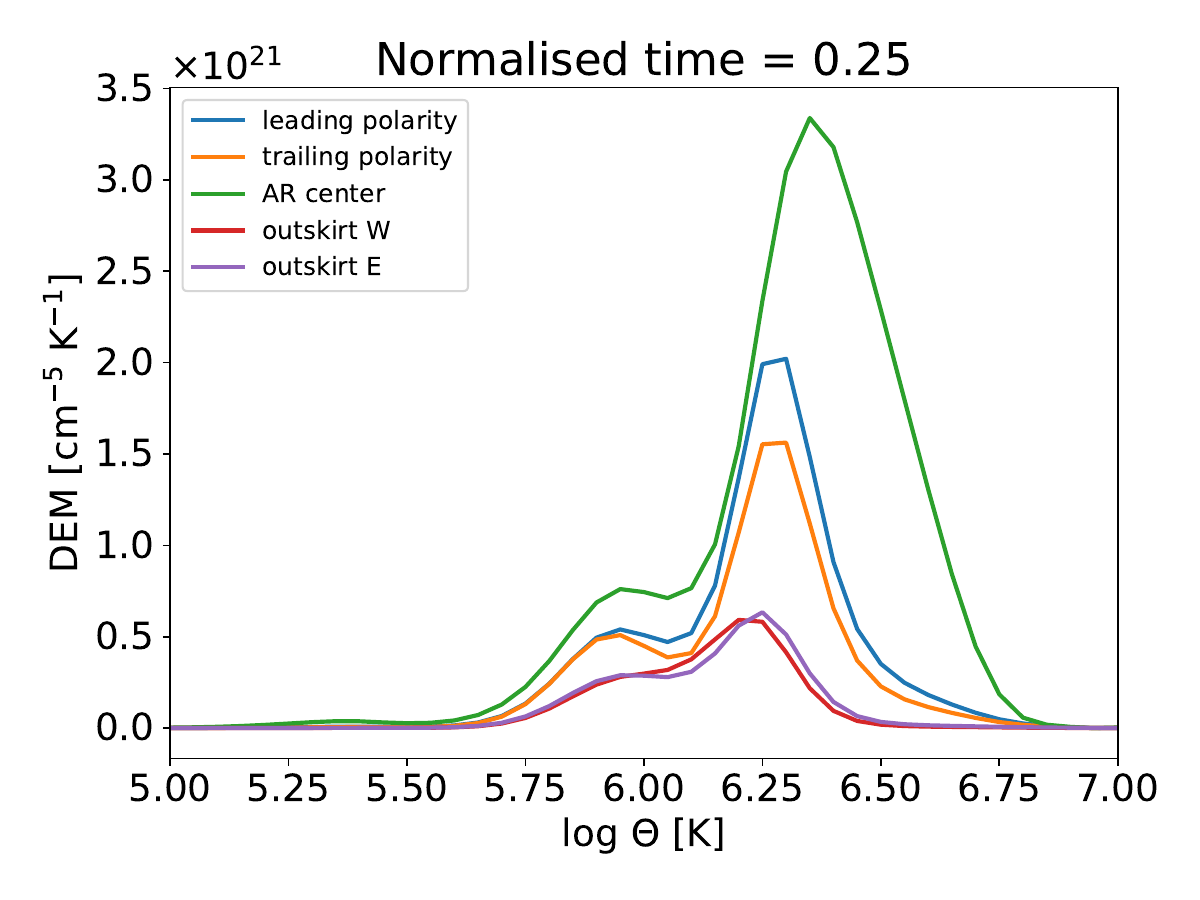}
    \caption{Derived quantities at normalised time $T=0.25$.}
\end{figure}
\newpage

\begin{figure}[!h]
    \includegraphics[width=0.33\textwidth]{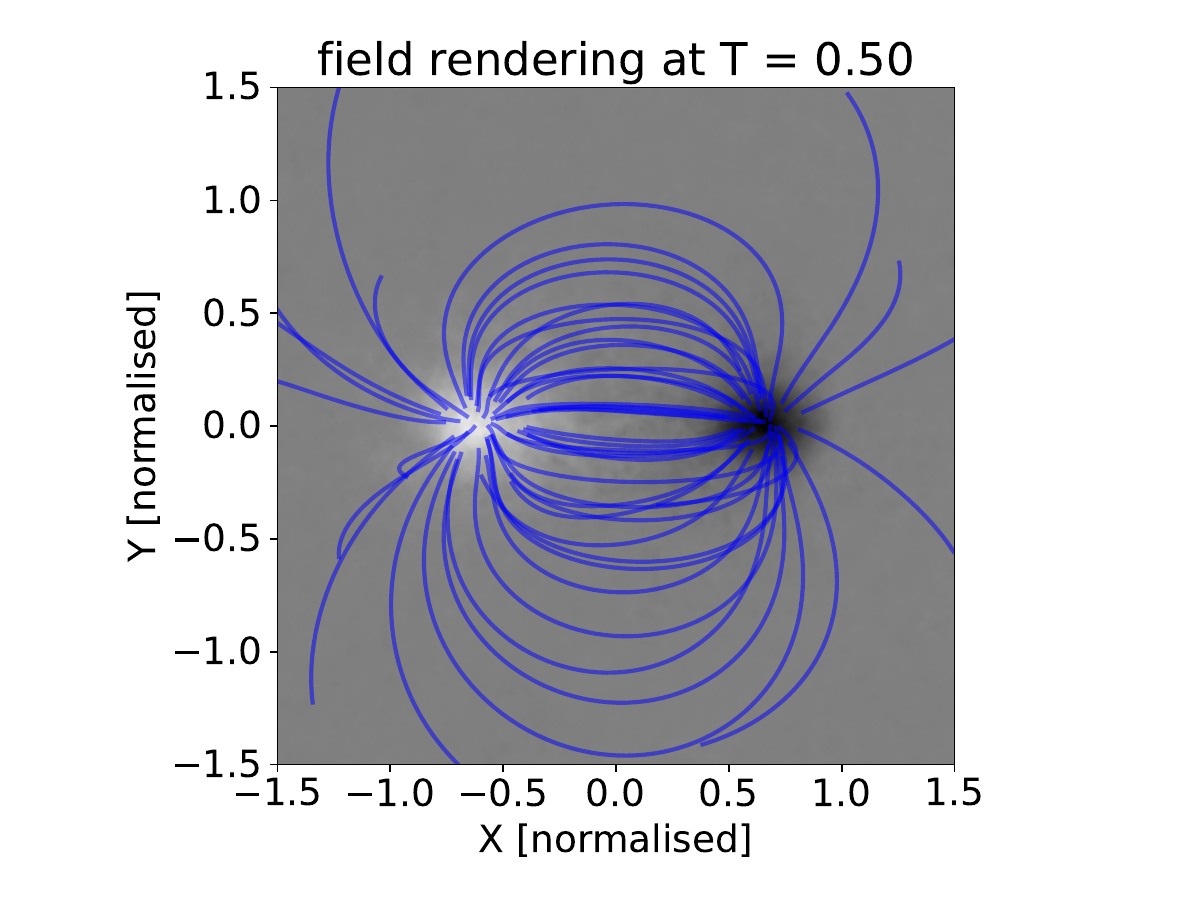}
    \includegraphics[width=0.33\textwidth]{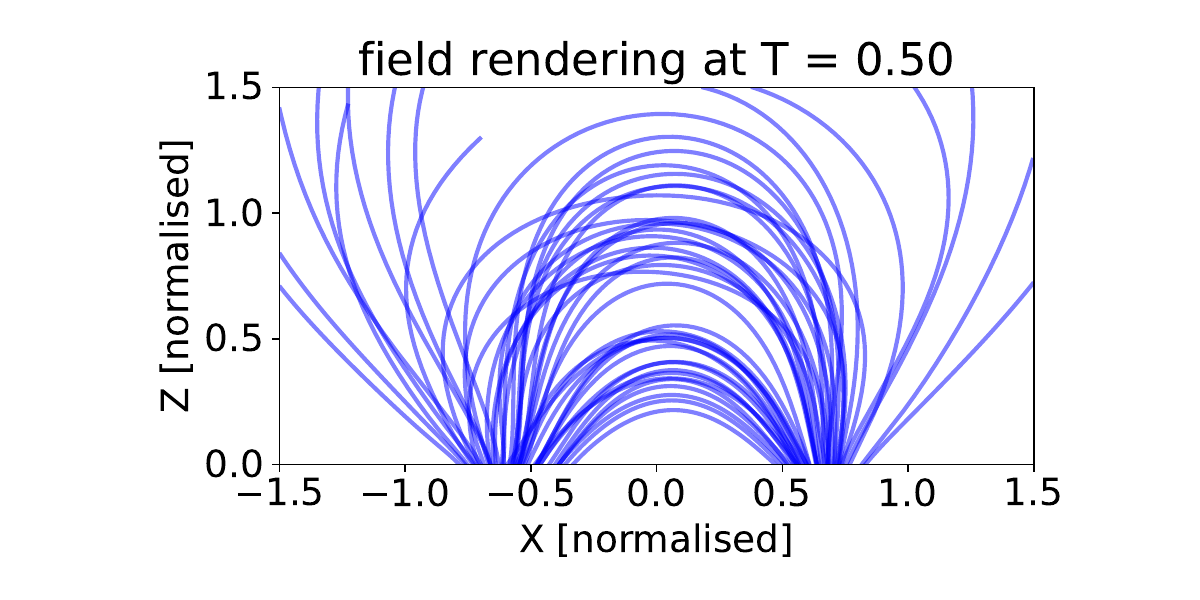}
    \includegraphics[width=0.33\textwidth]{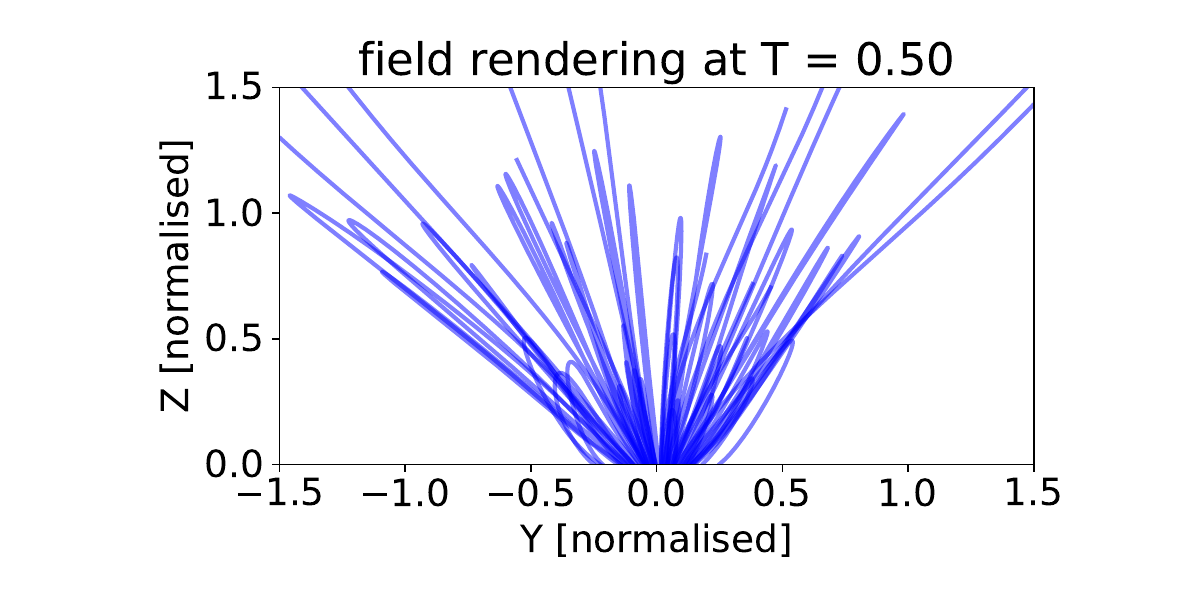}
    \includegraphics[width=0.33\textwidth]{plots/final-J-T0.50.pdf} 
    \includegraphics[width=0.33\textwidth]{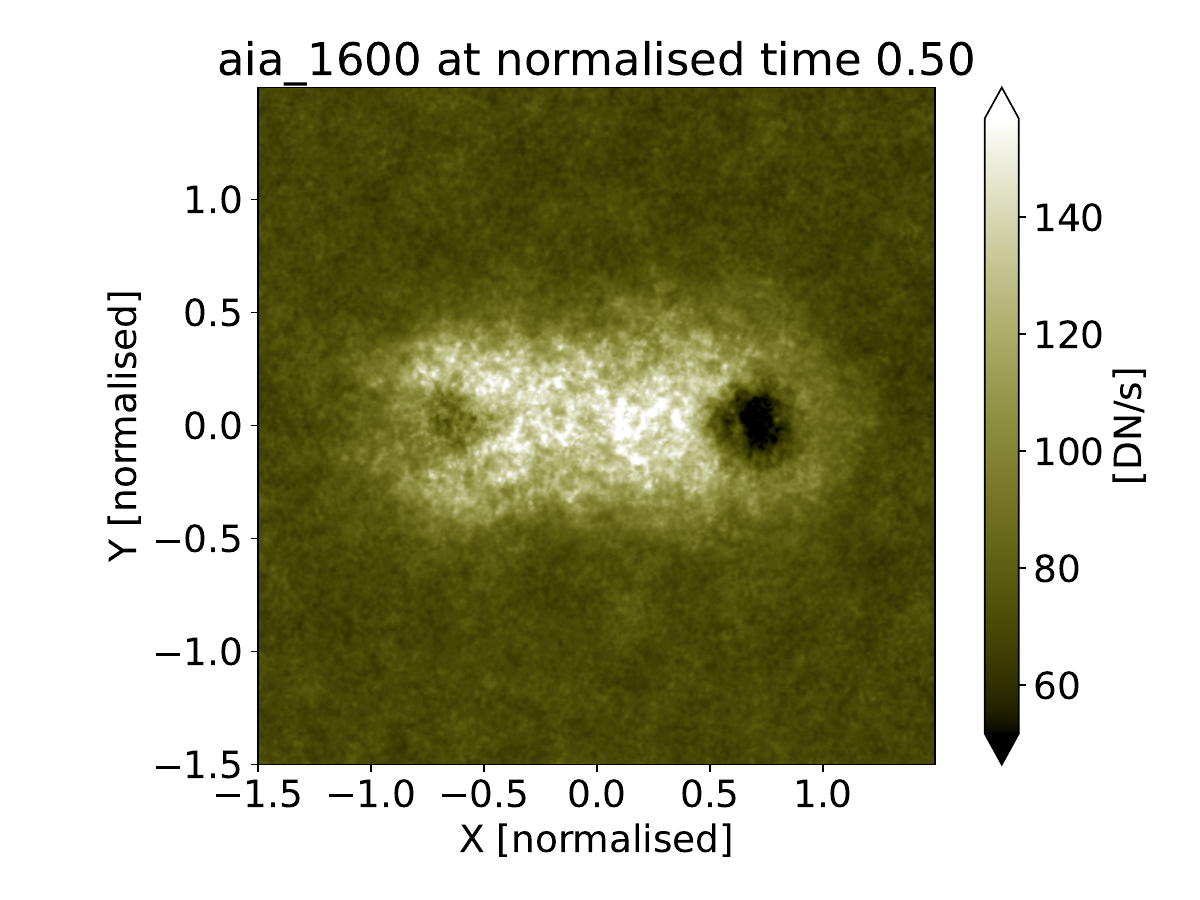} 
    \includegraphics[width=0.33\textwidth]{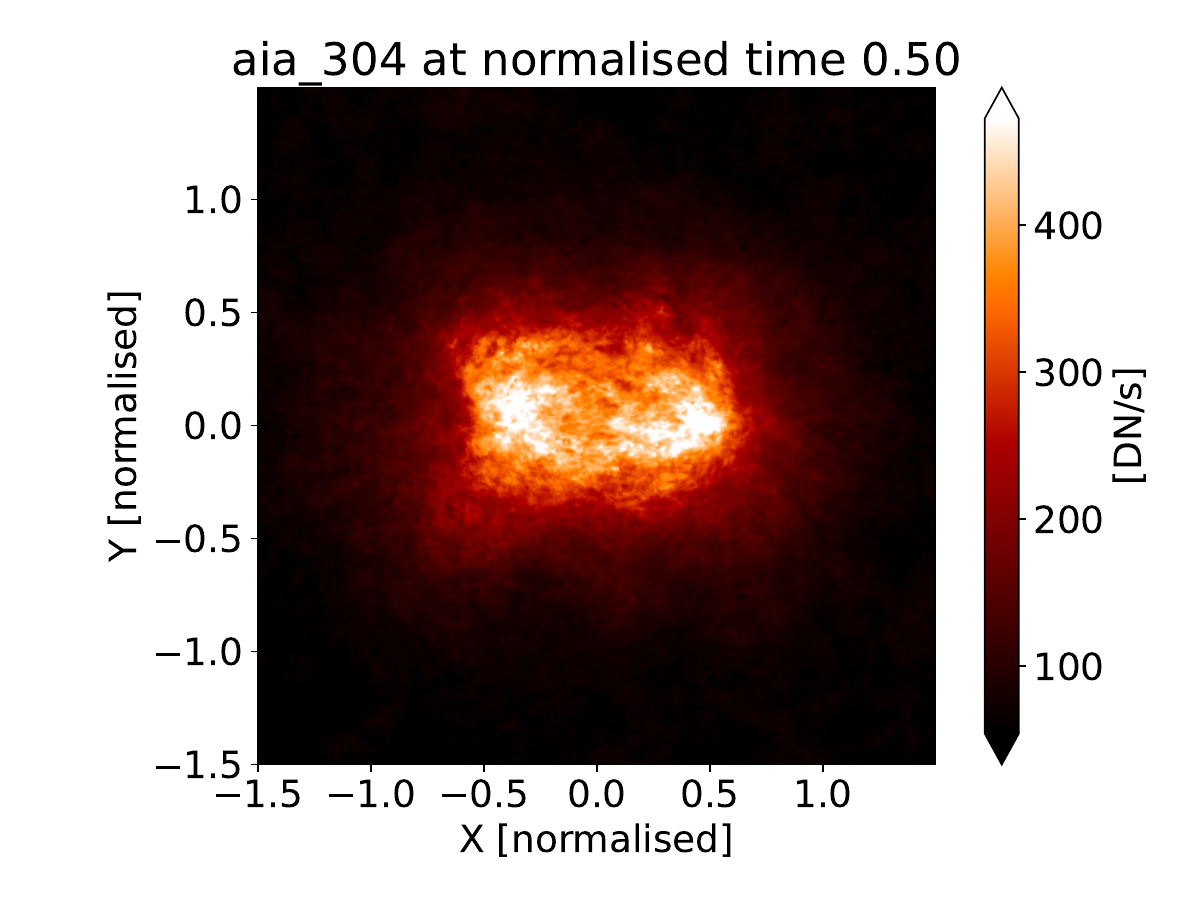} 
    \includegraphics[width=0.33\textwidth]{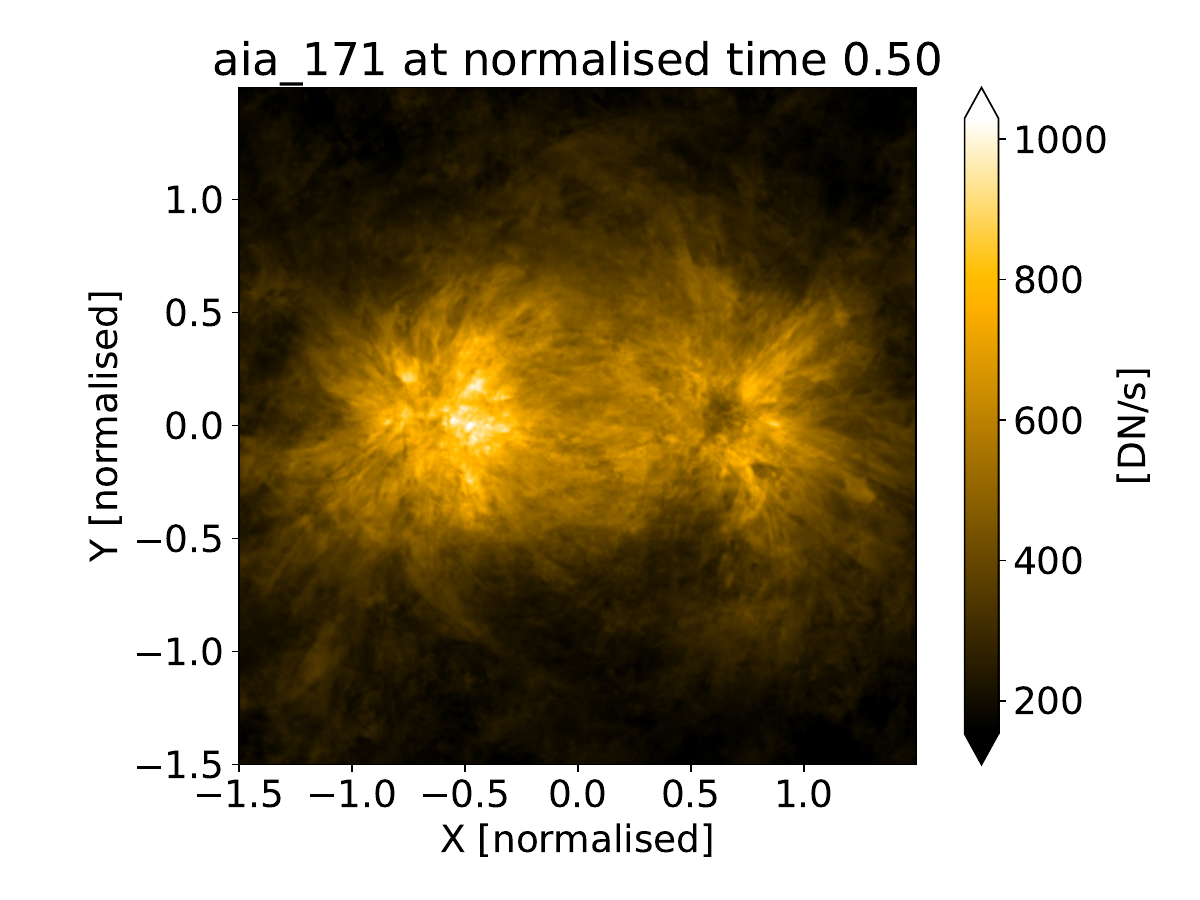} 
    \includegraphics[width=0.33\textwidth]{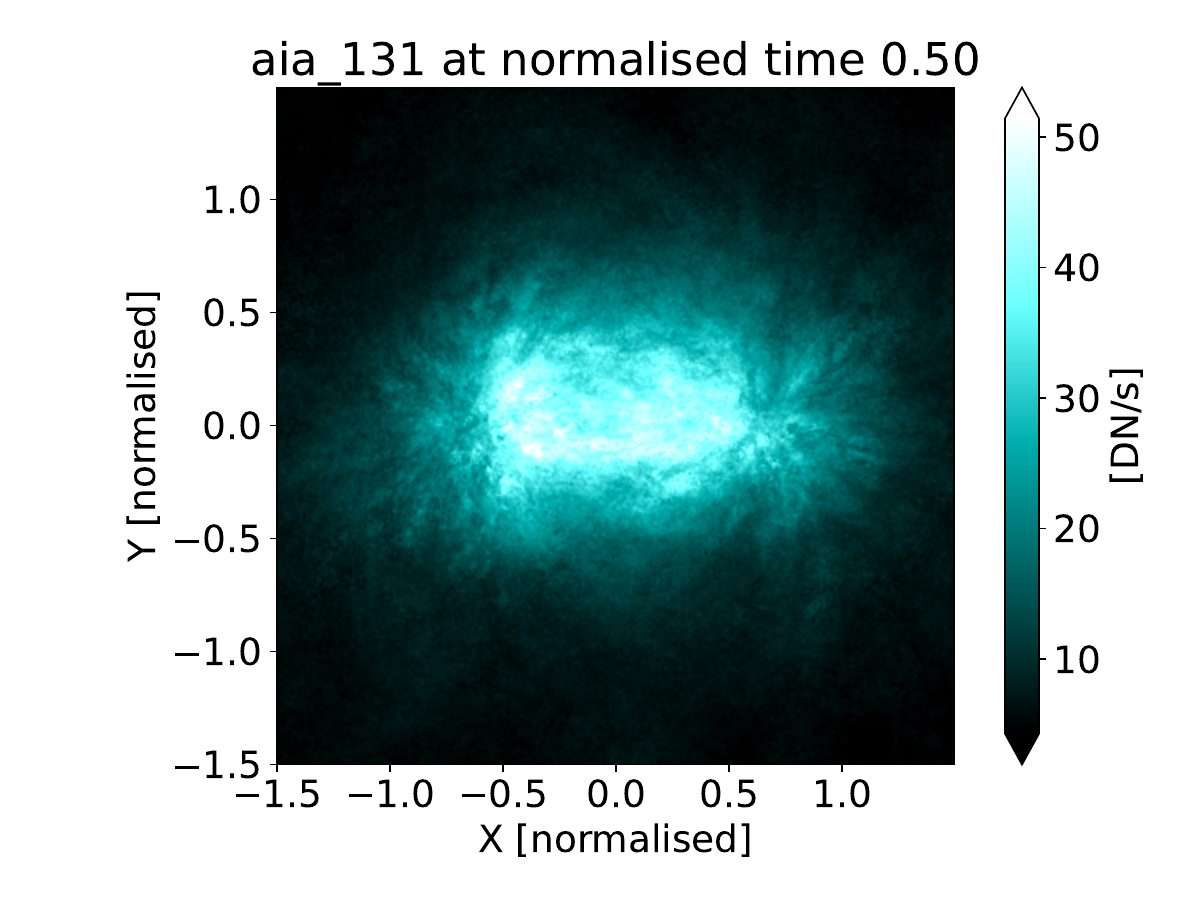} 
    \includegraphics[width=0.33\textwidth]{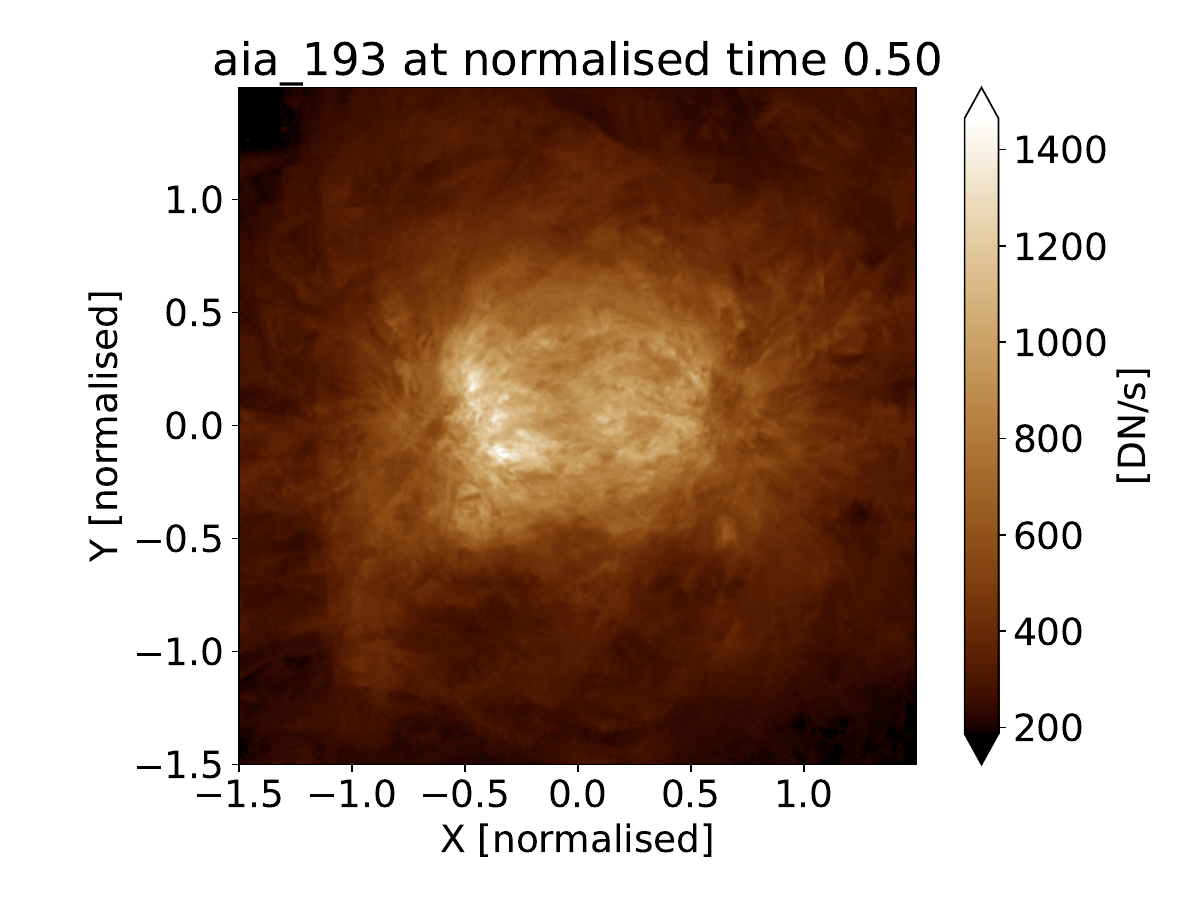} 
    \includegraphics[width=0.33\textwidth]{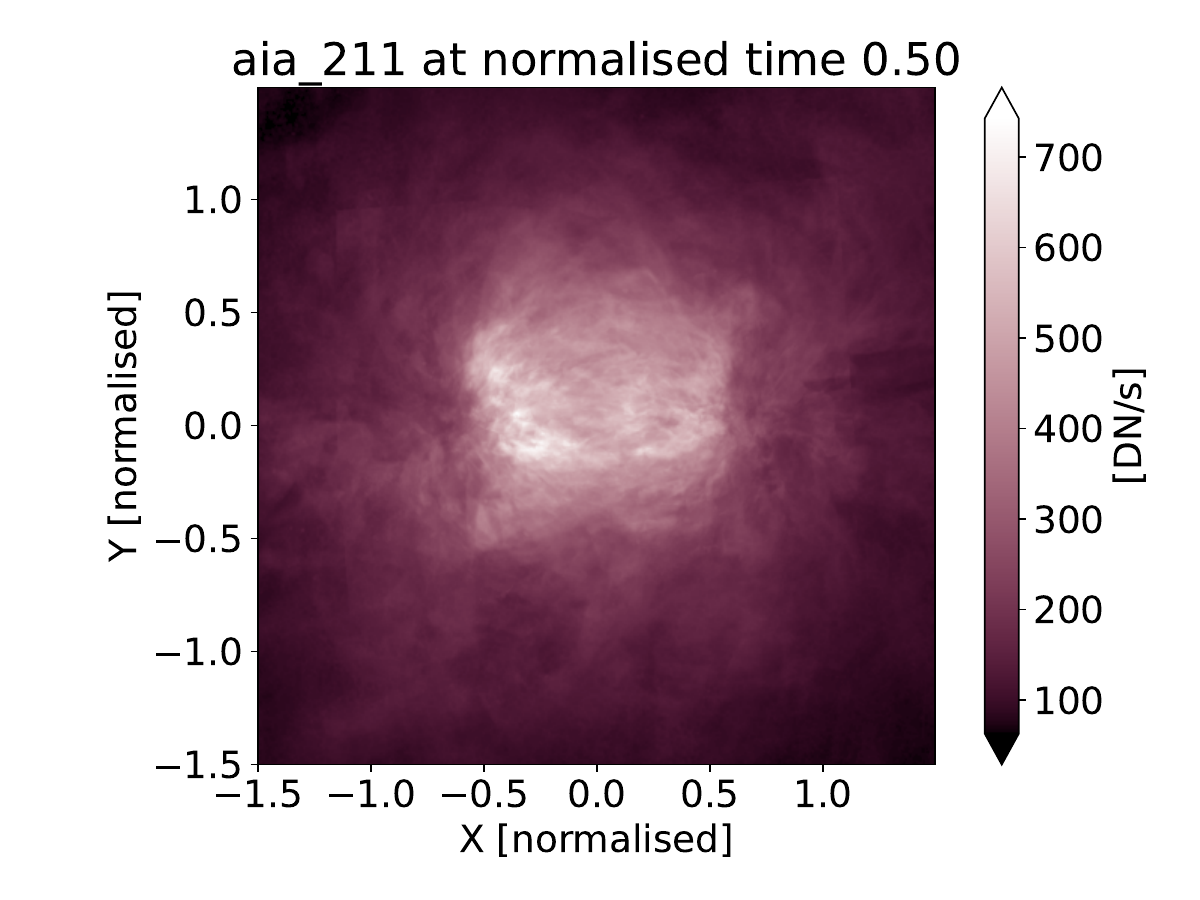} 
    \includegraphics[width=0.33\textwidth]{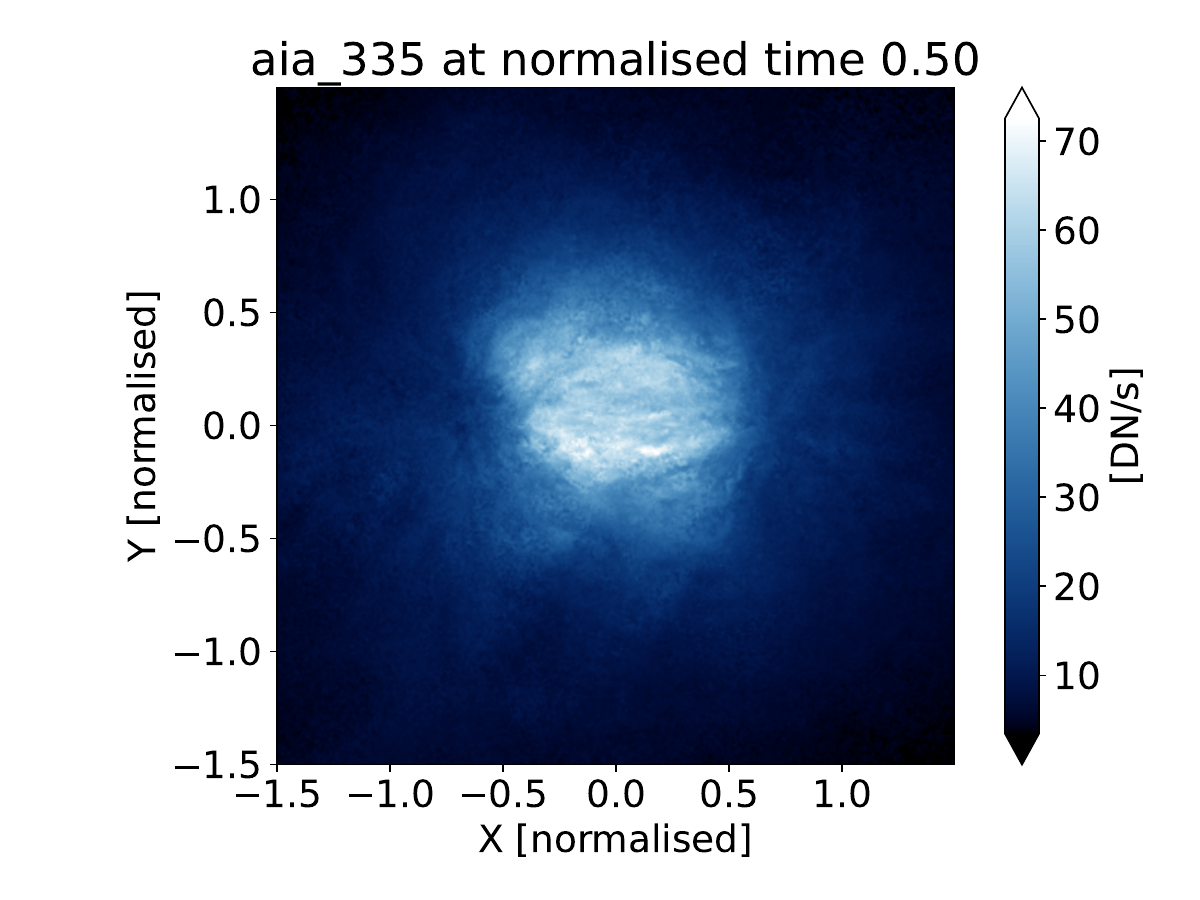} 
    \includegraphics[width=0.33\textwidth]{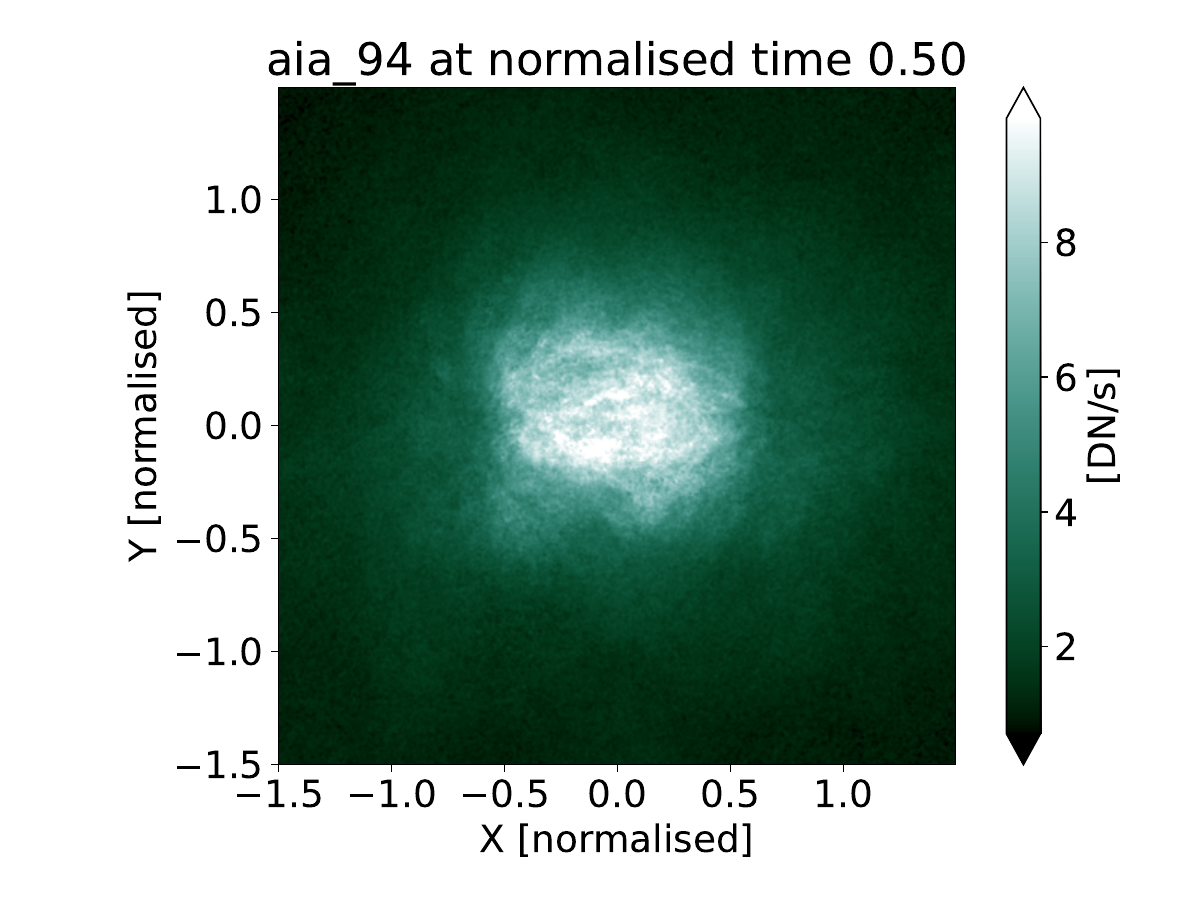} 
    \includegraphics[width=0.33\textwidth]{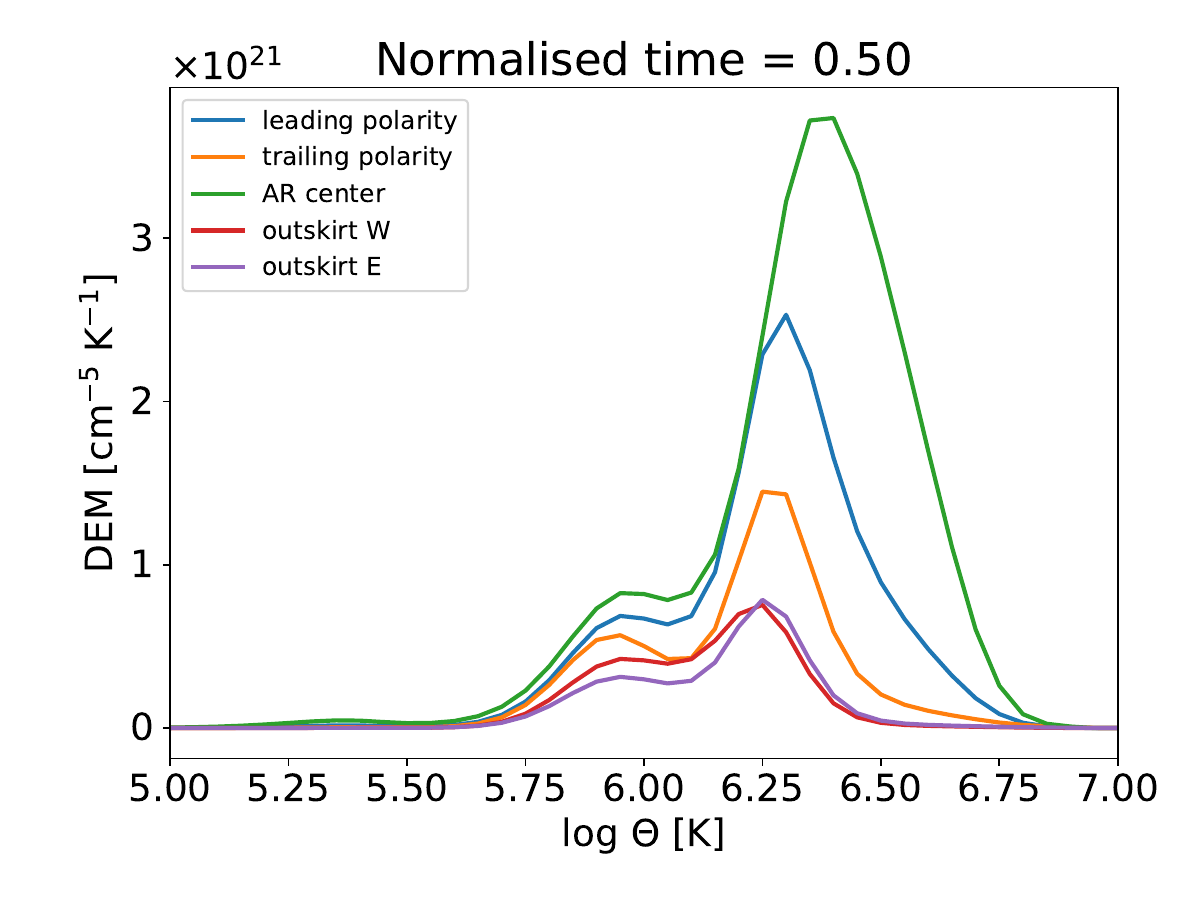}
    \caption{Derived quantities at normalised time $T=0.50$.}
\end{figure}
\newpage

\begin{figure}[!h]
    \includegraphics[width=0.33\textwidth]{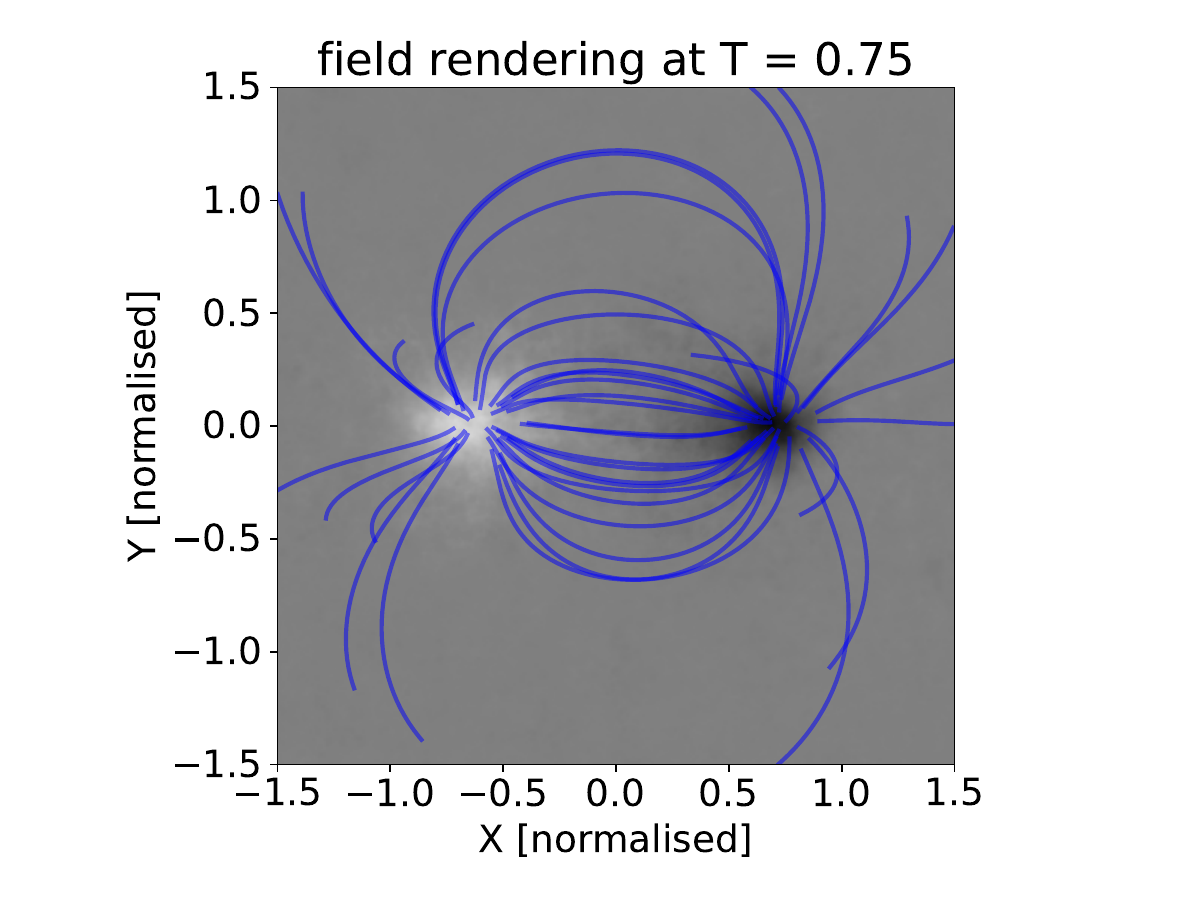}
    \includegraphics[width=0.33\textwidth]{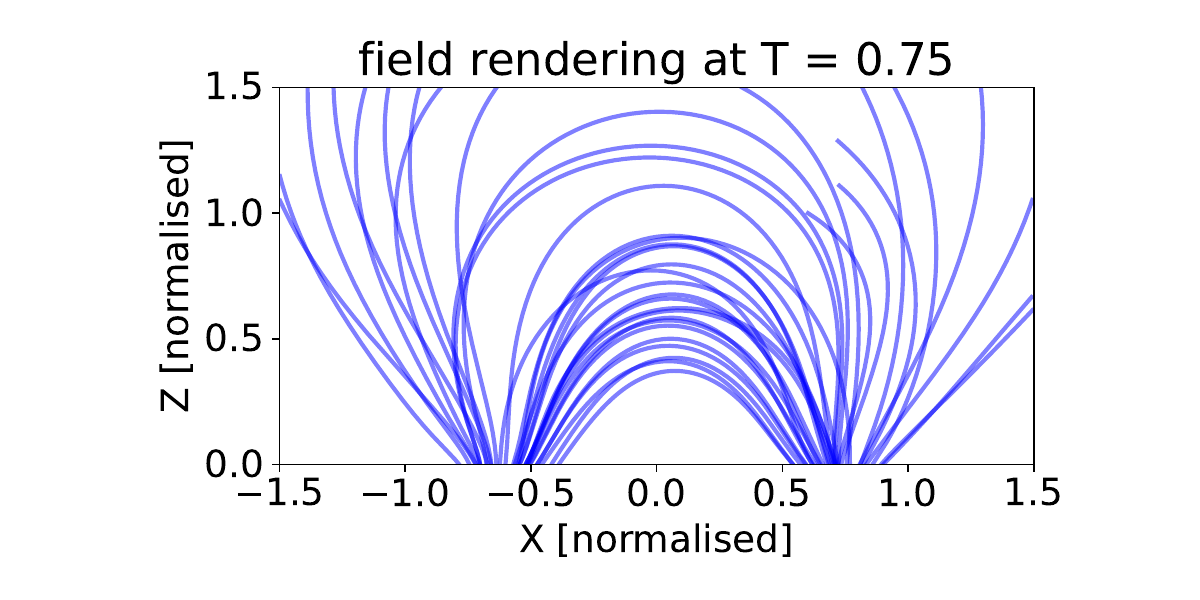}
    \includegraphics[width=0.33\textwidth]{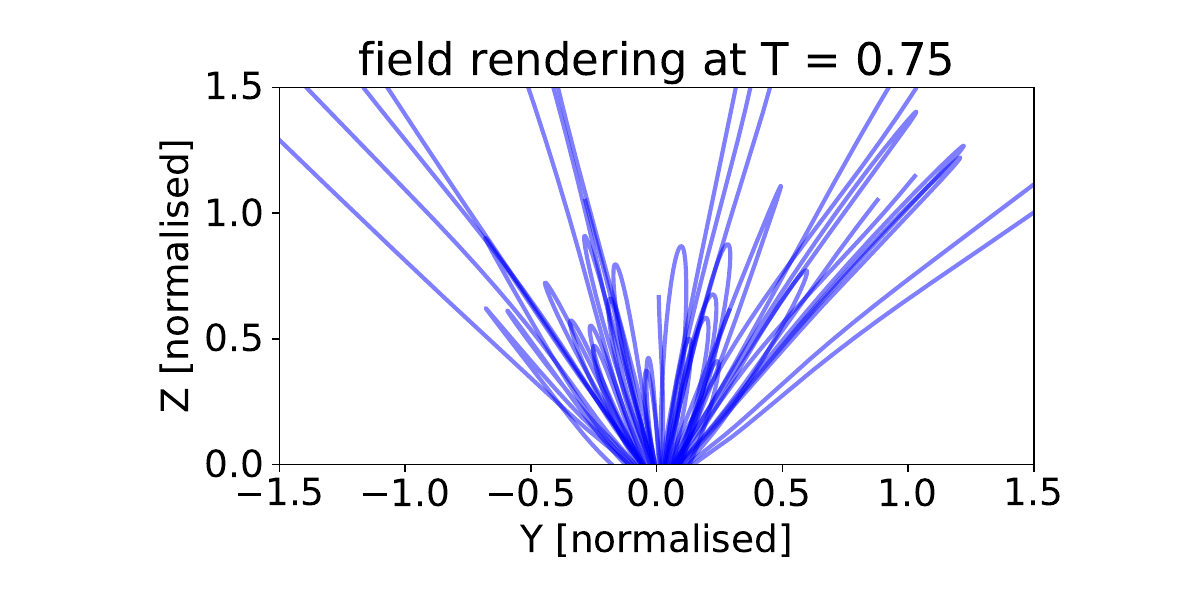}
    \includegraphics[width=0.33\textwidth]{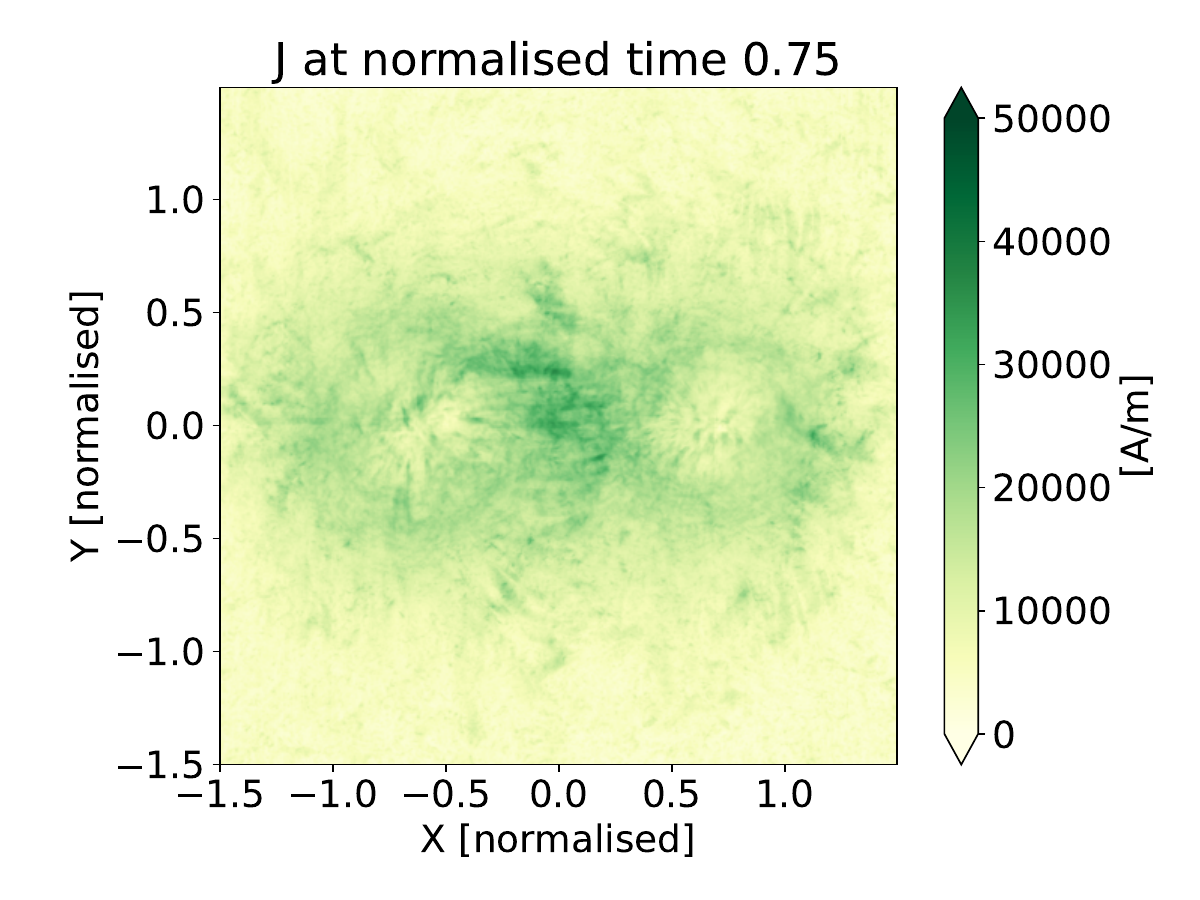} 
    \includegraphics[width=0.33\textwidth]{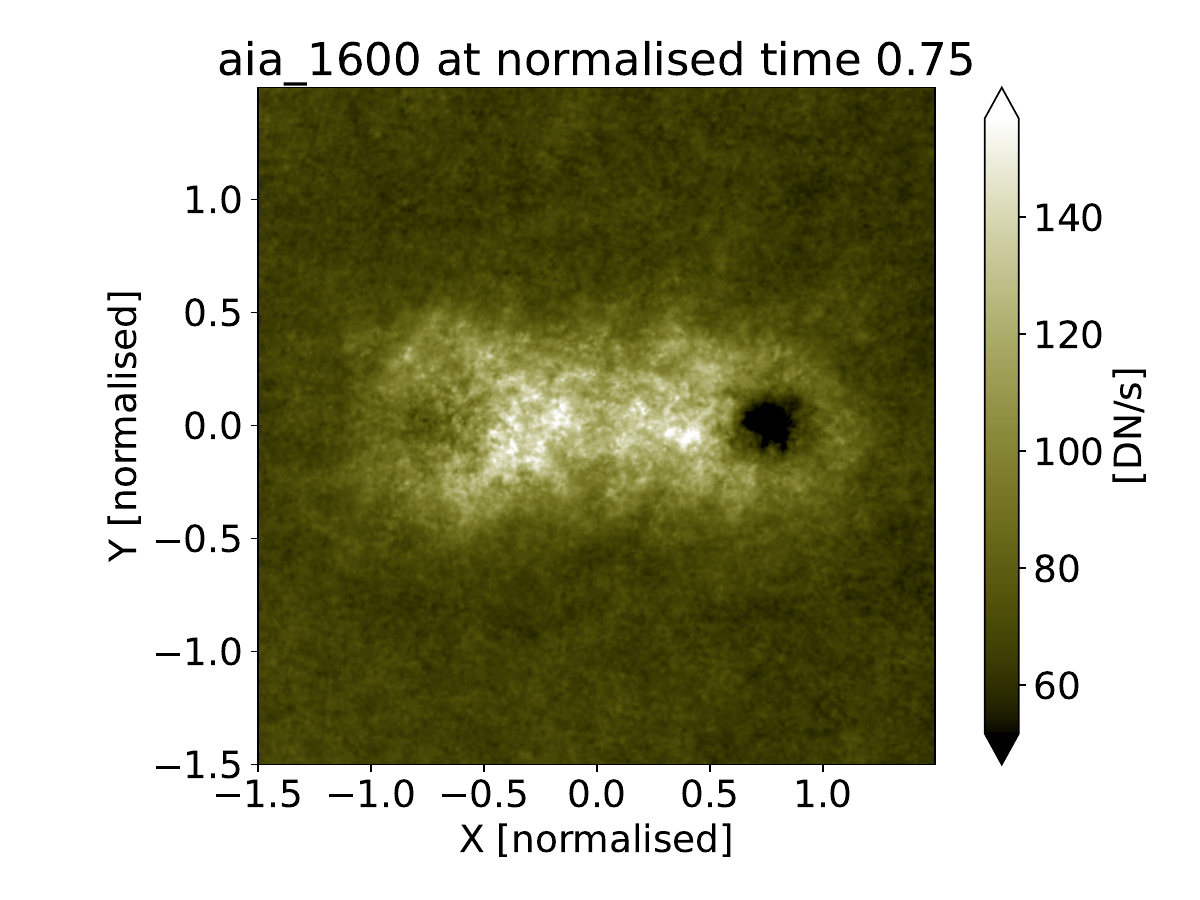} 
    \includegraphics[width=0.33\textwidth]{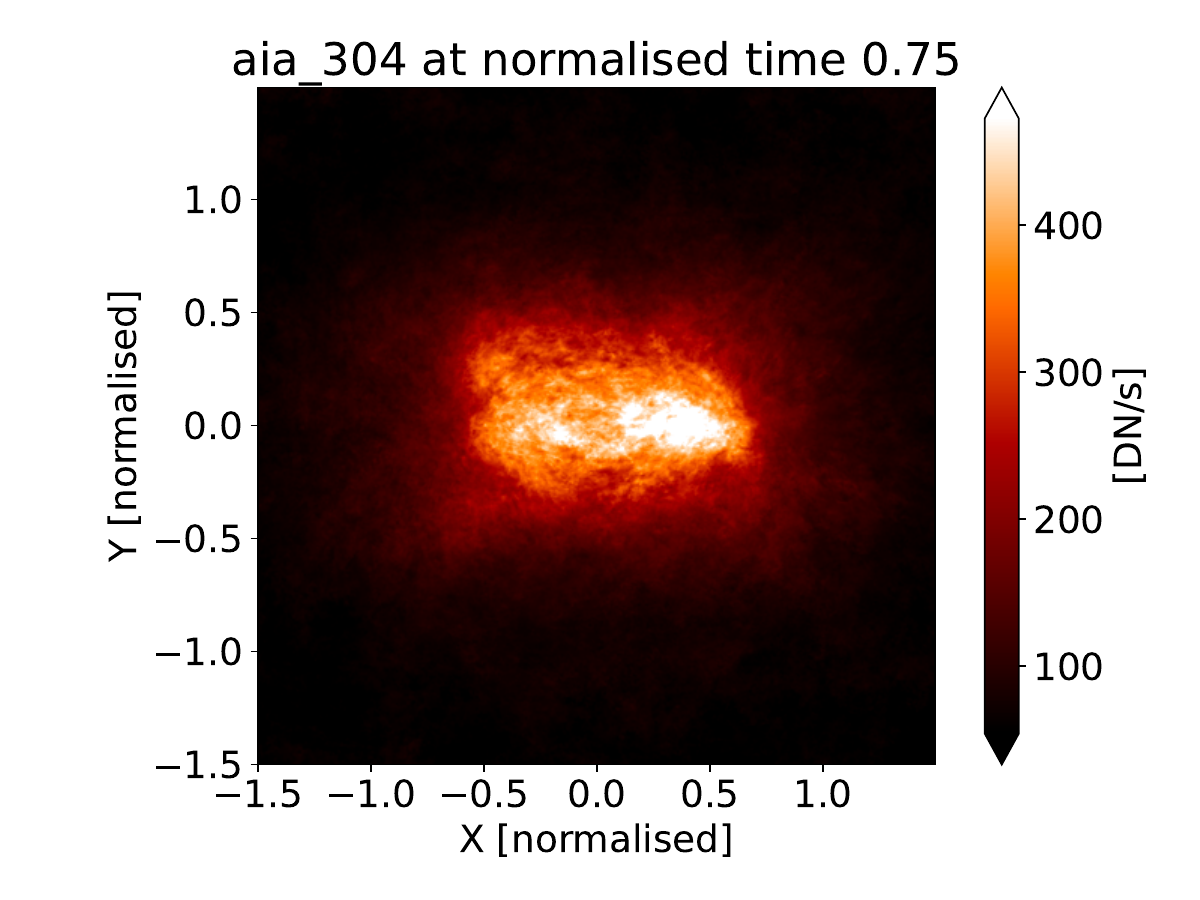} 
    \includegraphics[width=0.33\textwidth]{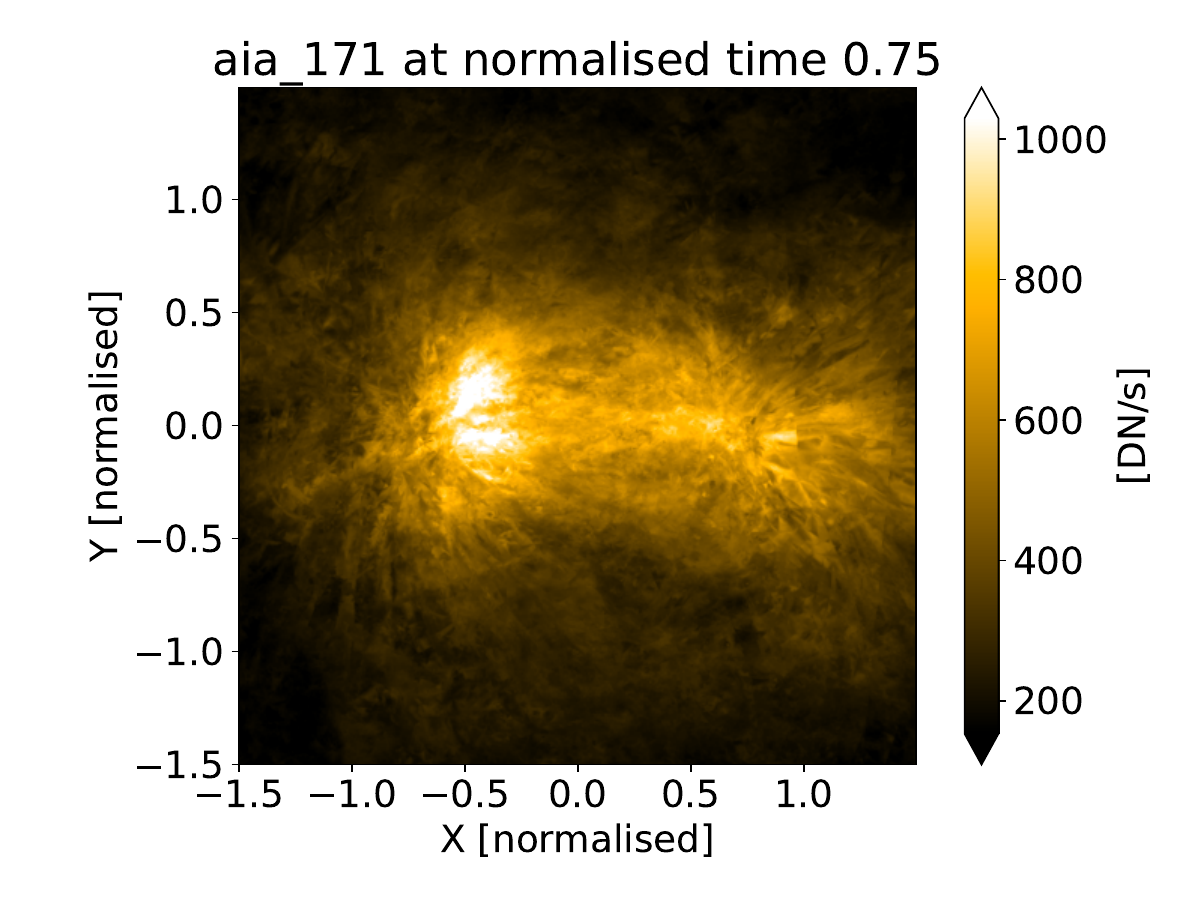} 
    \includegraphics[width=0.33\textwidth]{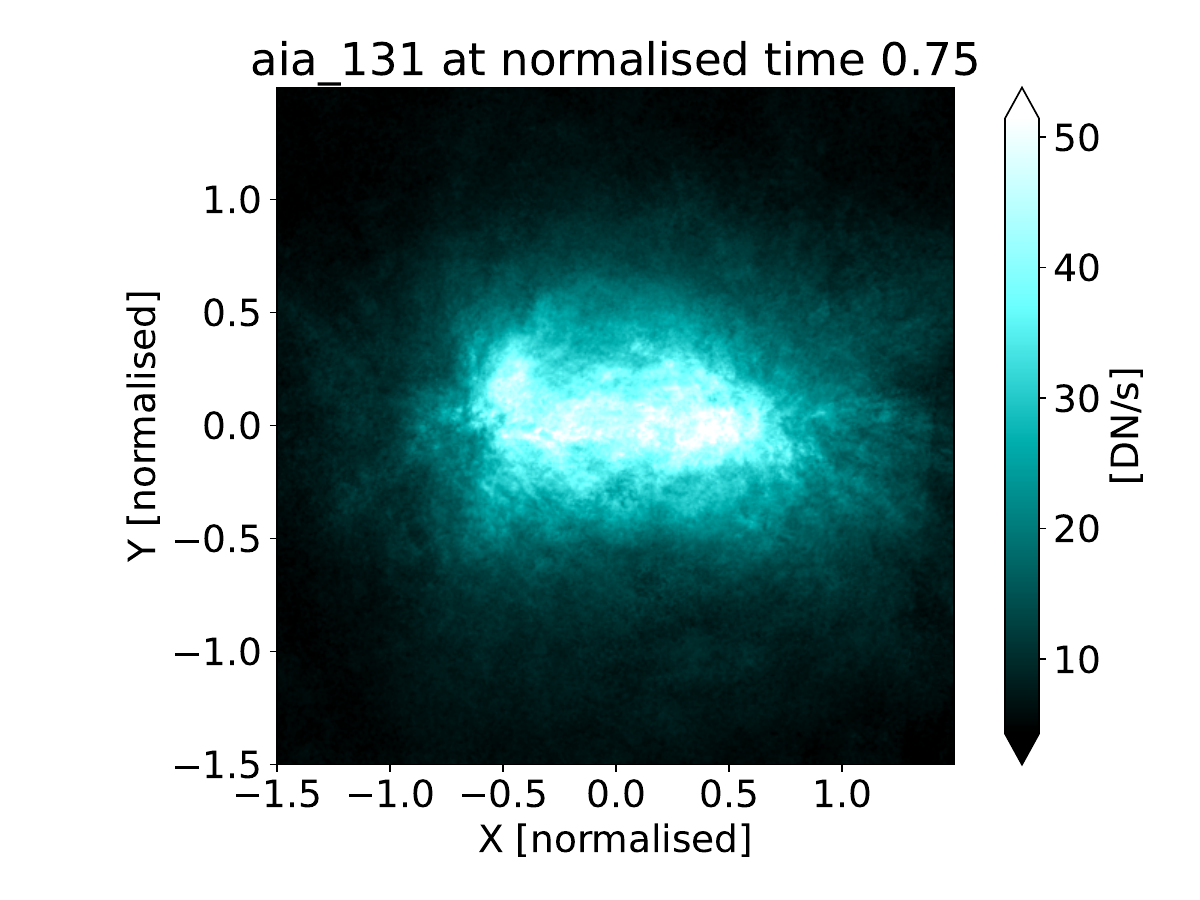} 
    \includegraphics[width=0.33\textwidth]{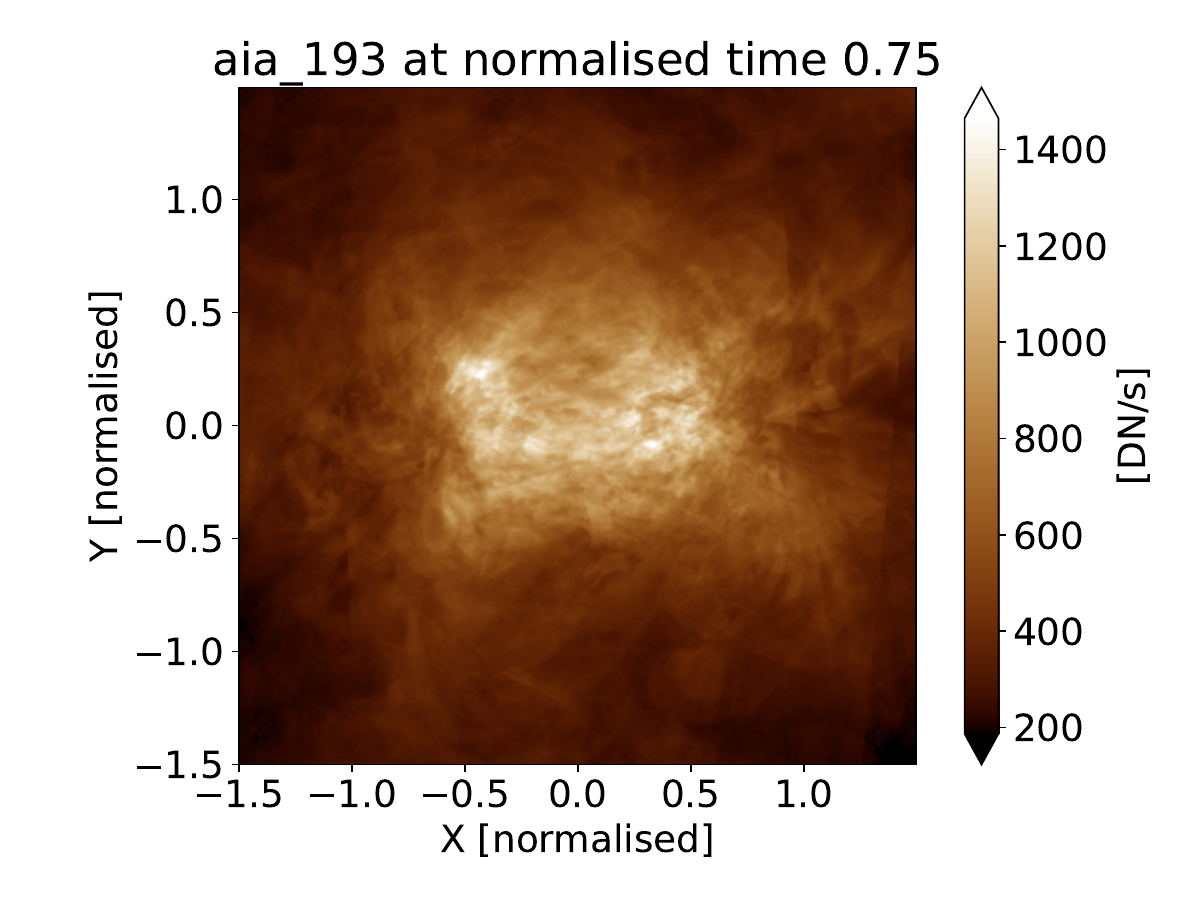} 
    \includegraphics[width=0.33\textwidth]{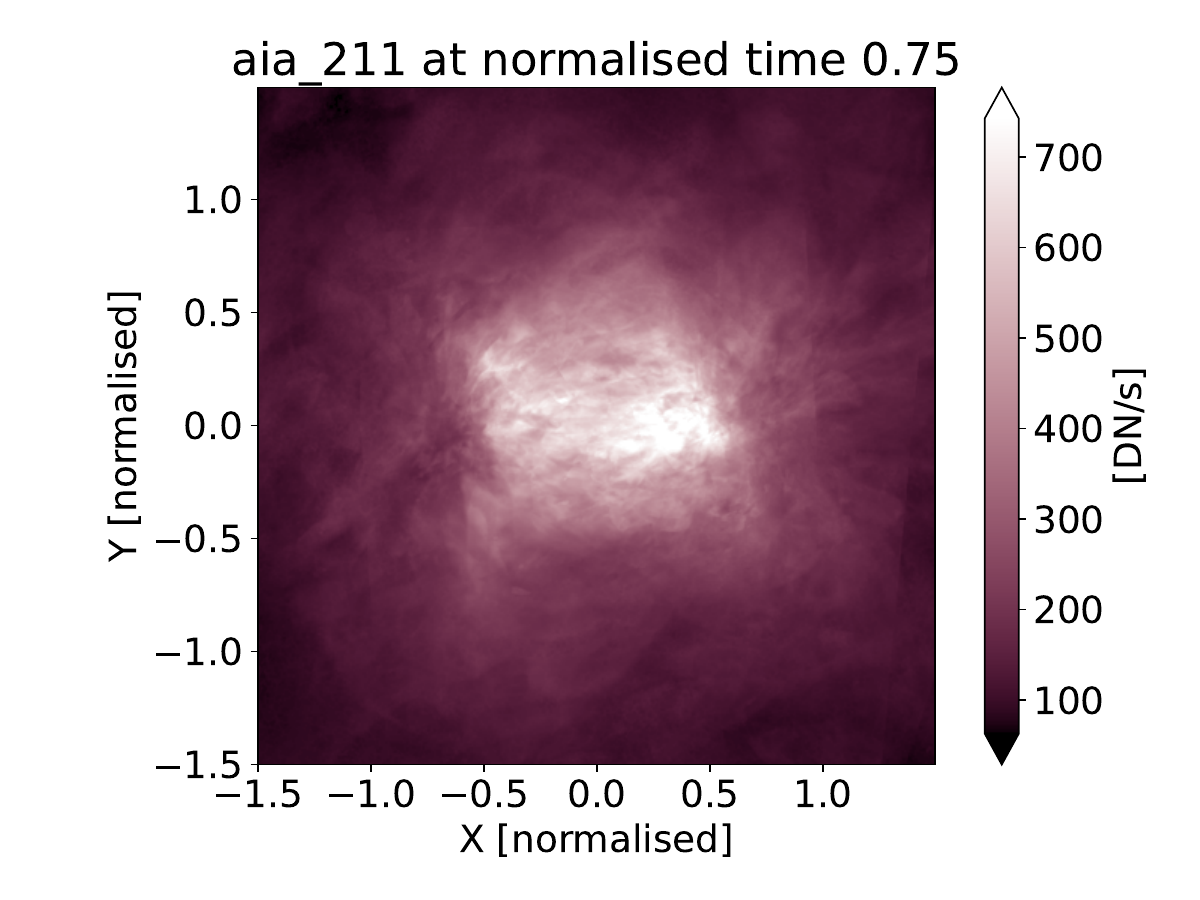} 
    \includegraphics[width=0.33\textwidth]{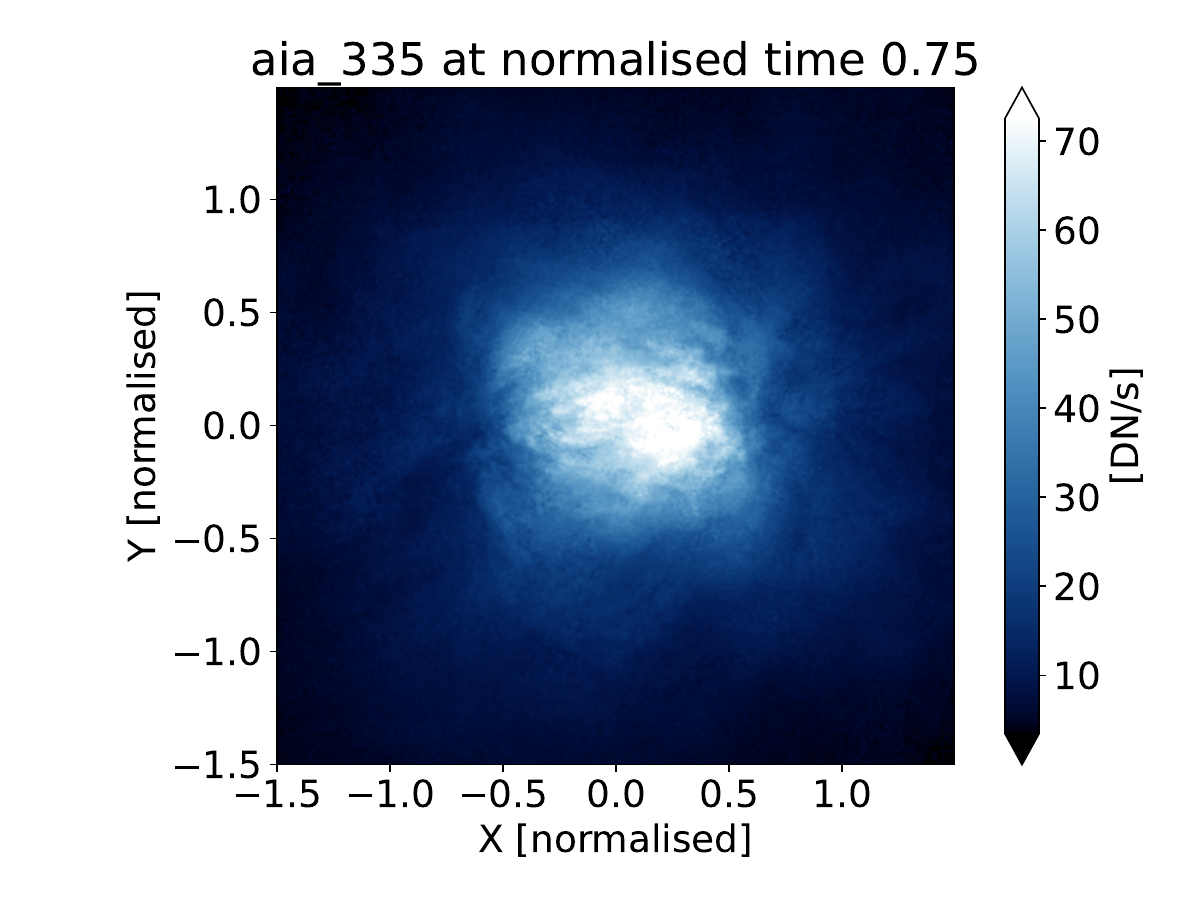} 
    \includegraphics[width=0.33\textwidth]{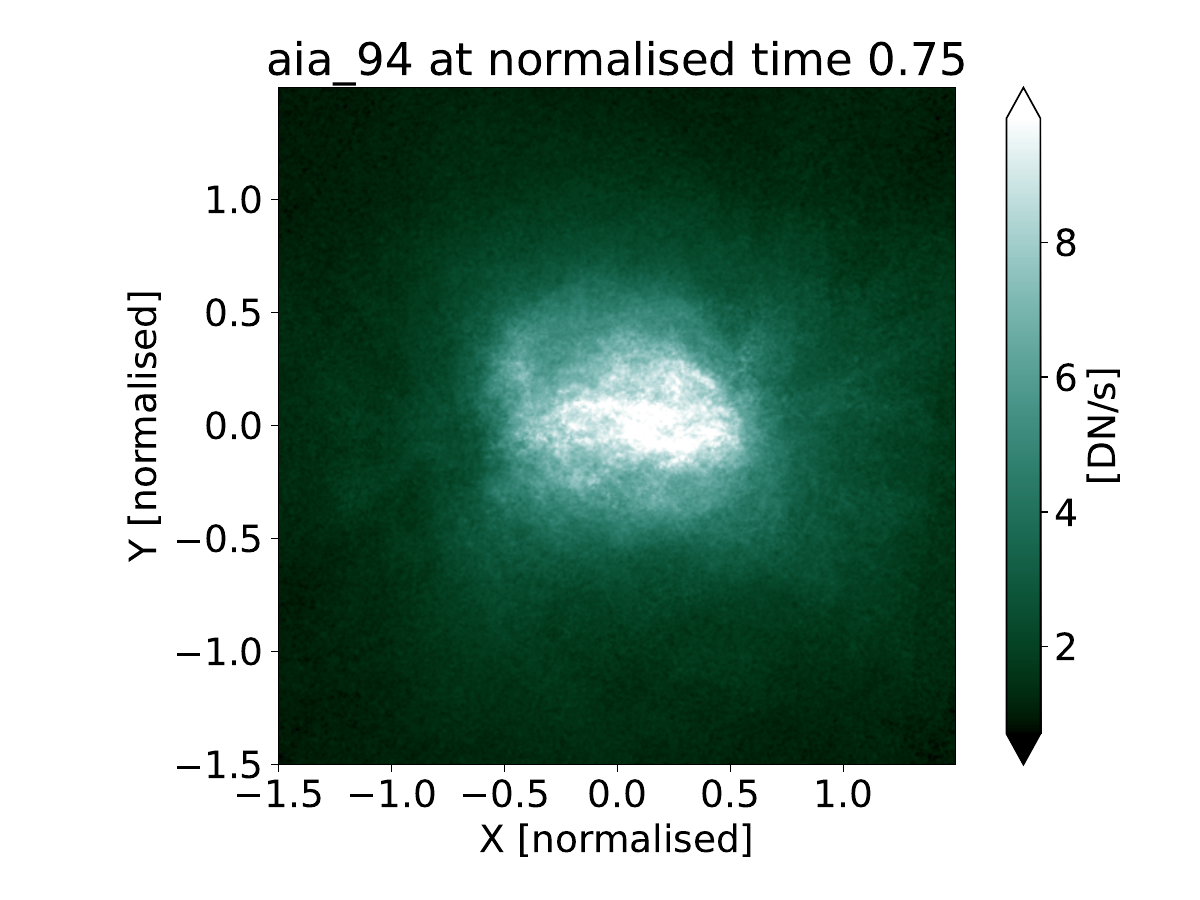} 
    \includegraphics[width=0.33\textwidth]{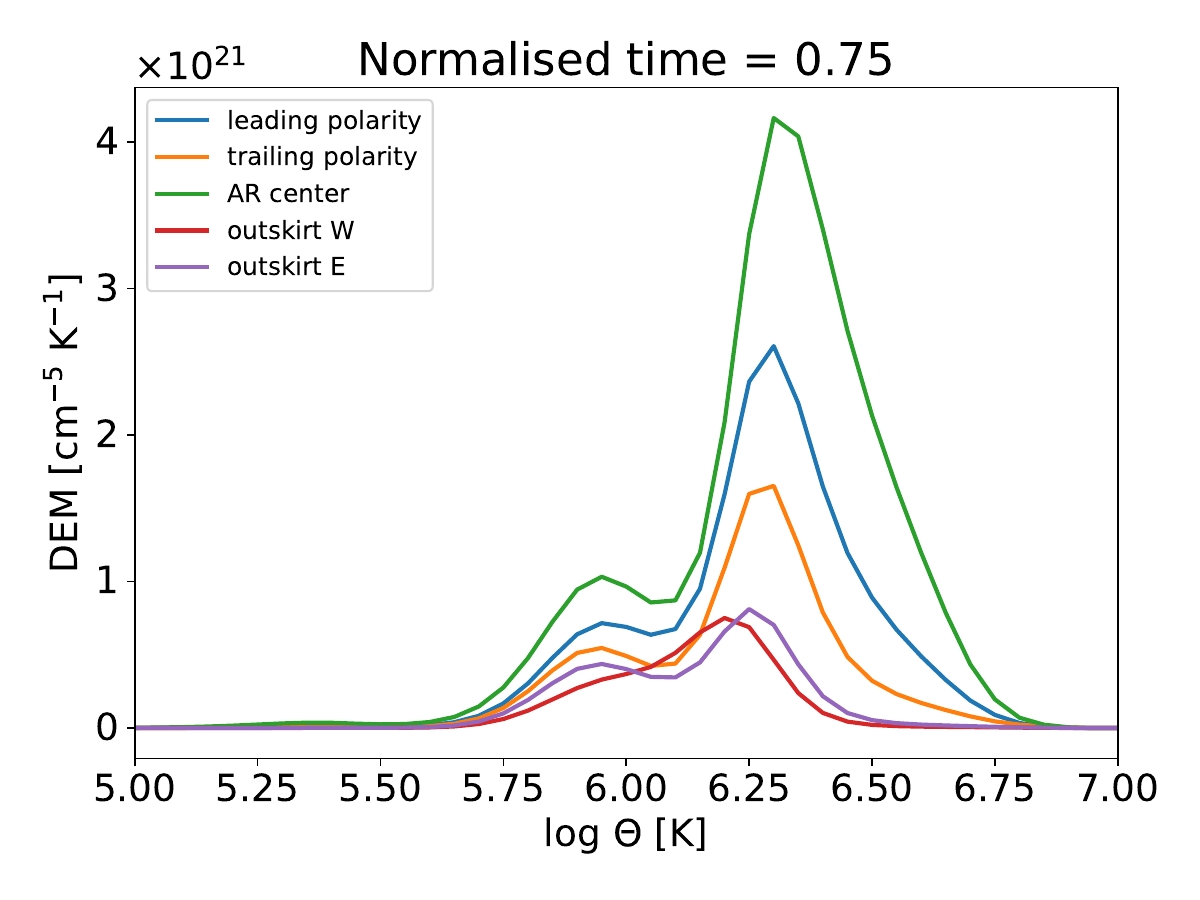}
    \caption{Derived quantities at normalised time $T=0.75$.}
\end{figure}
\newpage

\begin{figure}[!h]
    \includegraphics[width=0.33\textwidth]{plots/final-magnetogram-T1.00-XY-streamlines.pdf}
    \includegraphics[width=0.33\textwidth]{plots/final-magnetogram-T1.00-XZ-streamlines.pdf}
    \includegraphics[width=0.33\textwidth]{plots/final-magnetogram-T1.00-YZ-streamlines.pdf}
    \includegraphics[width=0.33\textwidth]{plots/final-J-T1.00.pdf} 
    \includegraphics[width=0.33\textwidth]{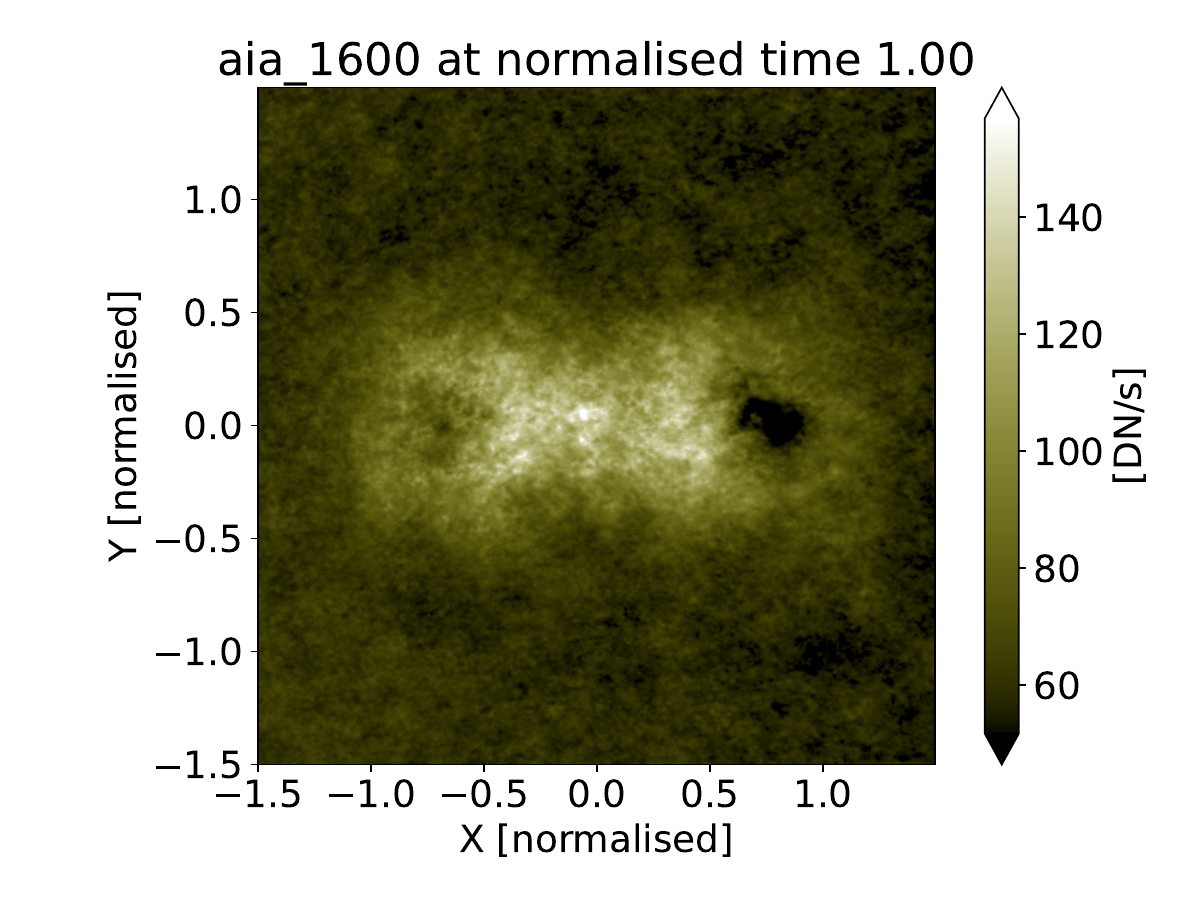} 
    \includegraphics[width=0.33\textwidth]{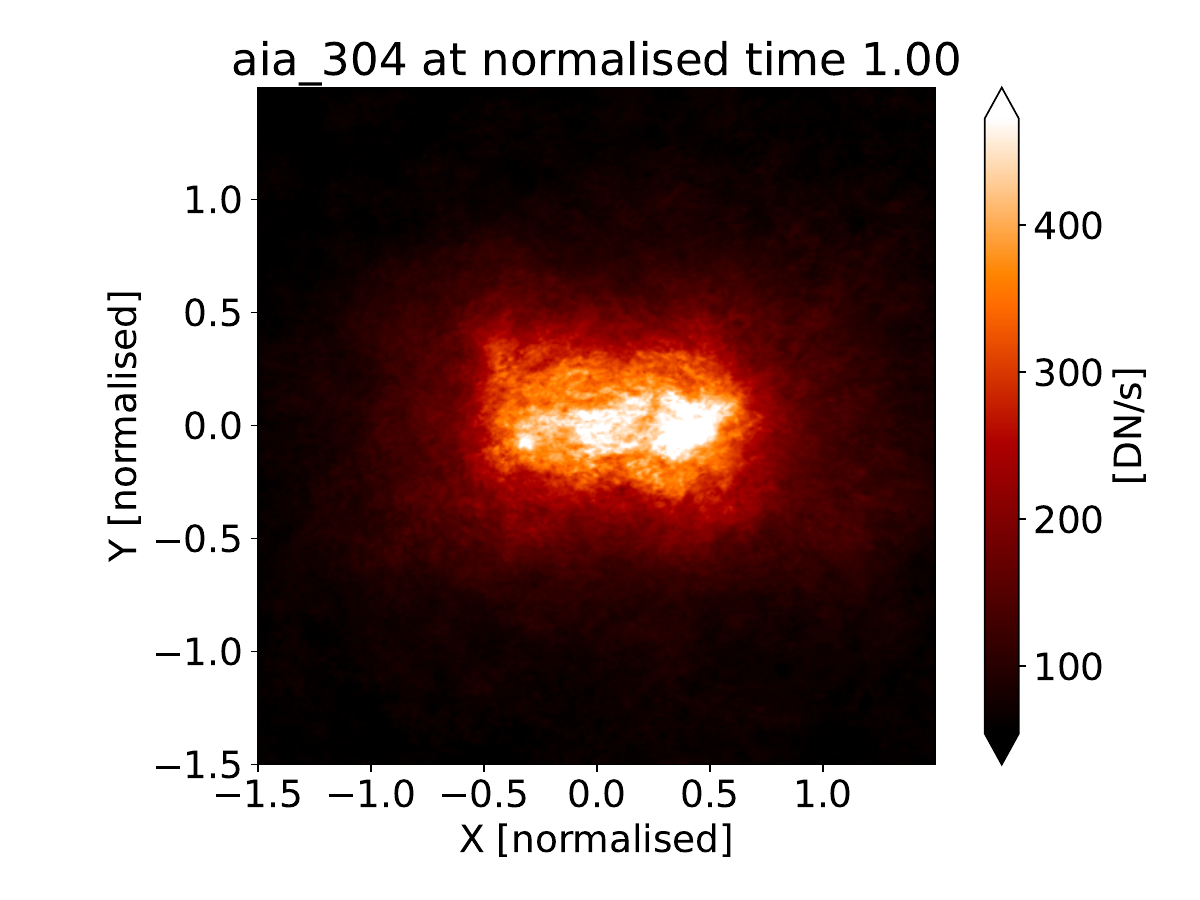} 
    \includegraphics[width=0.33\textwidth]{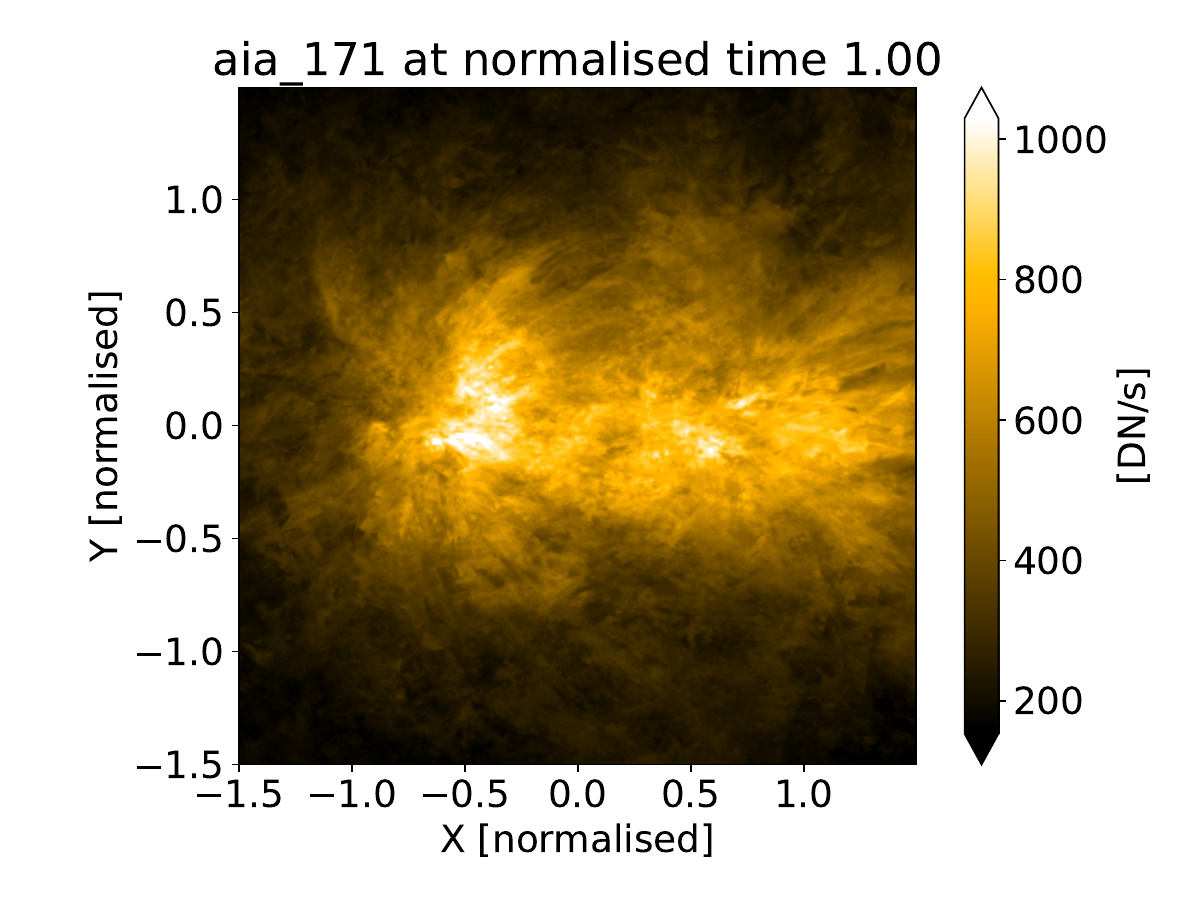} 
    \includegraphics[width=0.33\textwidth]{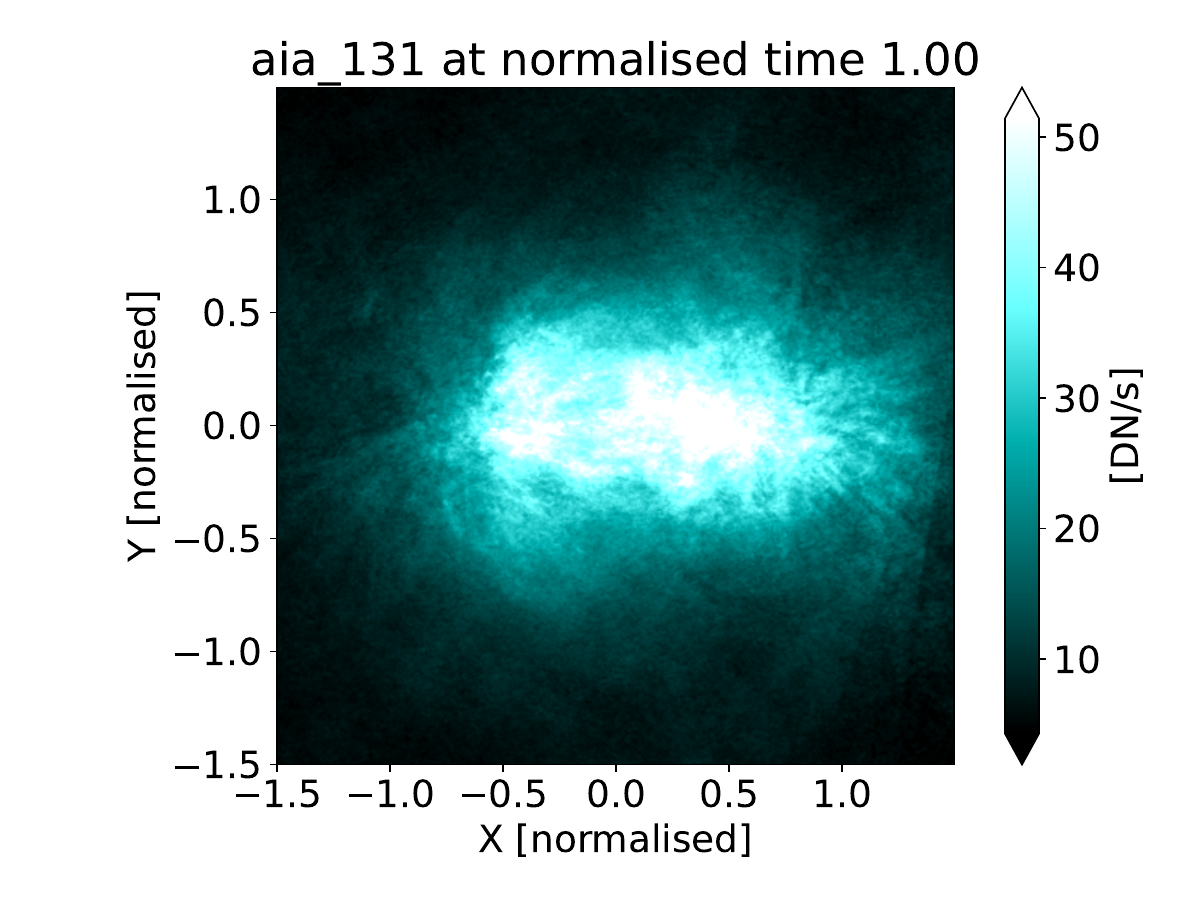} 
    \includegraphics[width=0.33\textwidth]{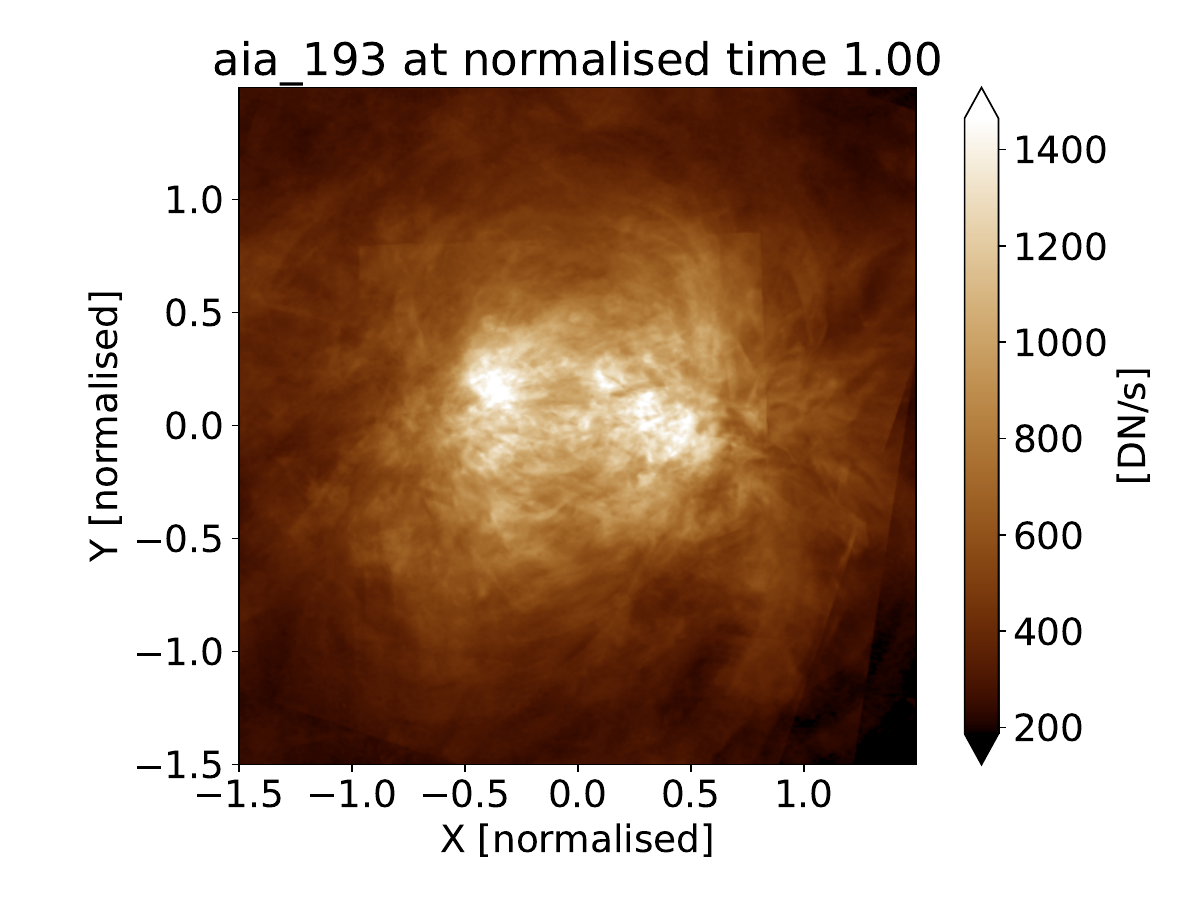} 
    \includegraphics[width=0.33\textwidth]{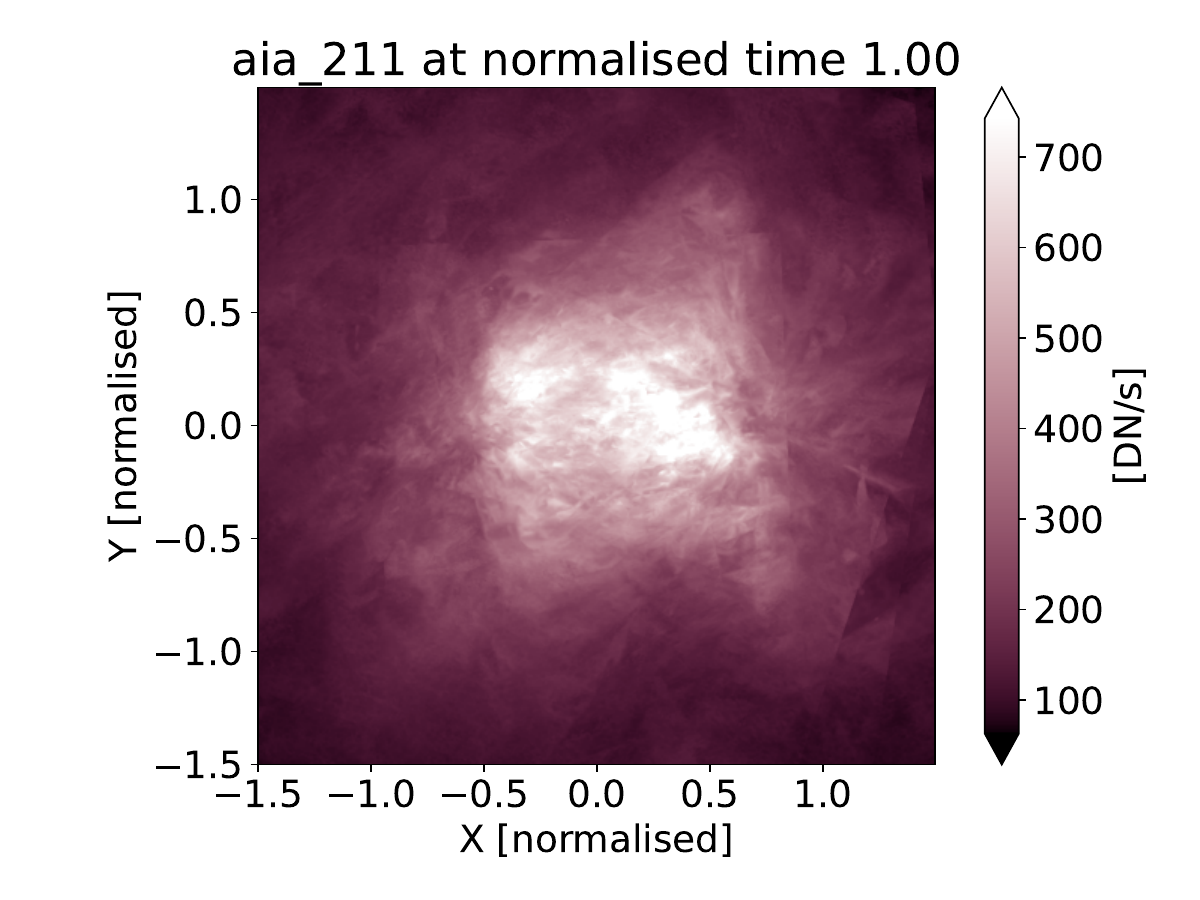} 
    \includegraphics[width=0.33\textwidth]{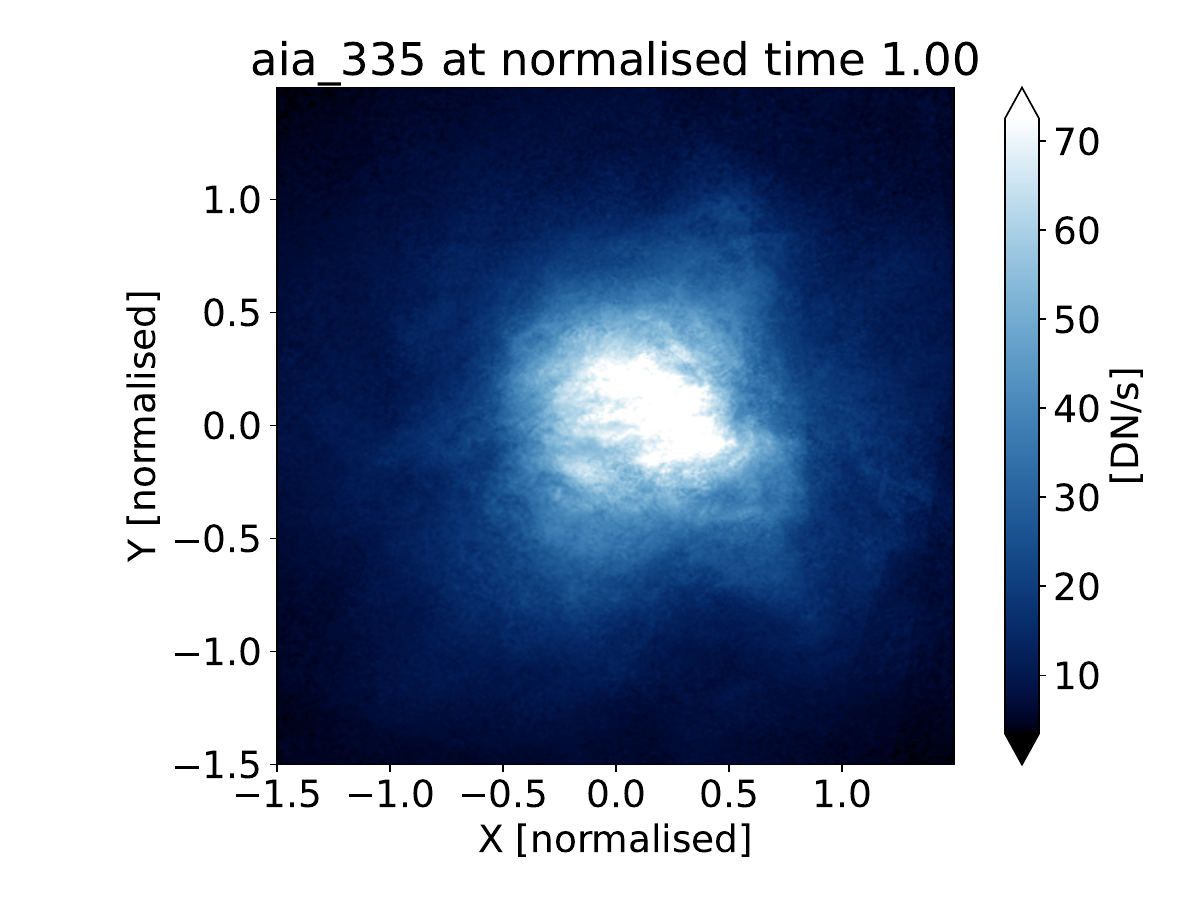} 
    \includegraphics[width=0.33\textwidth]{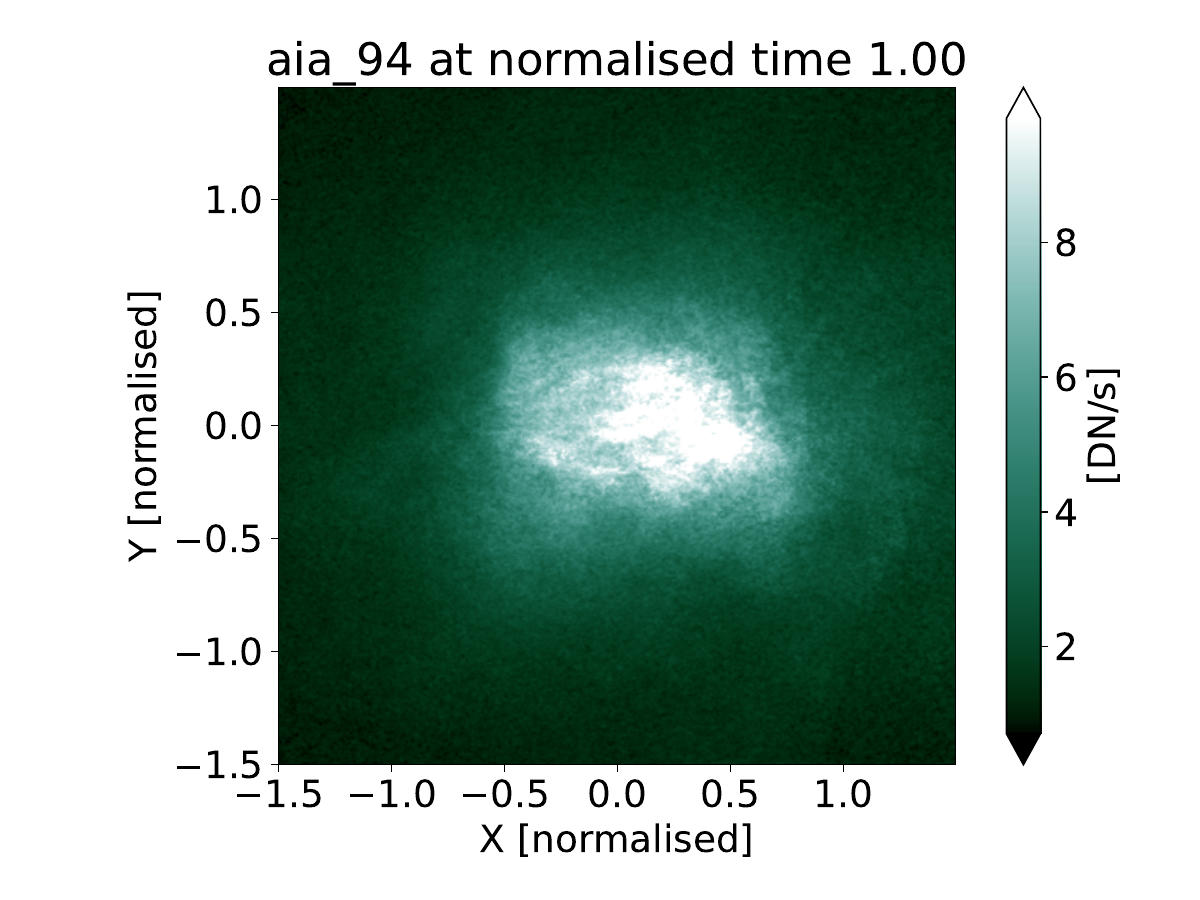} 
    \includegraphics[width=0.33\textwidth]{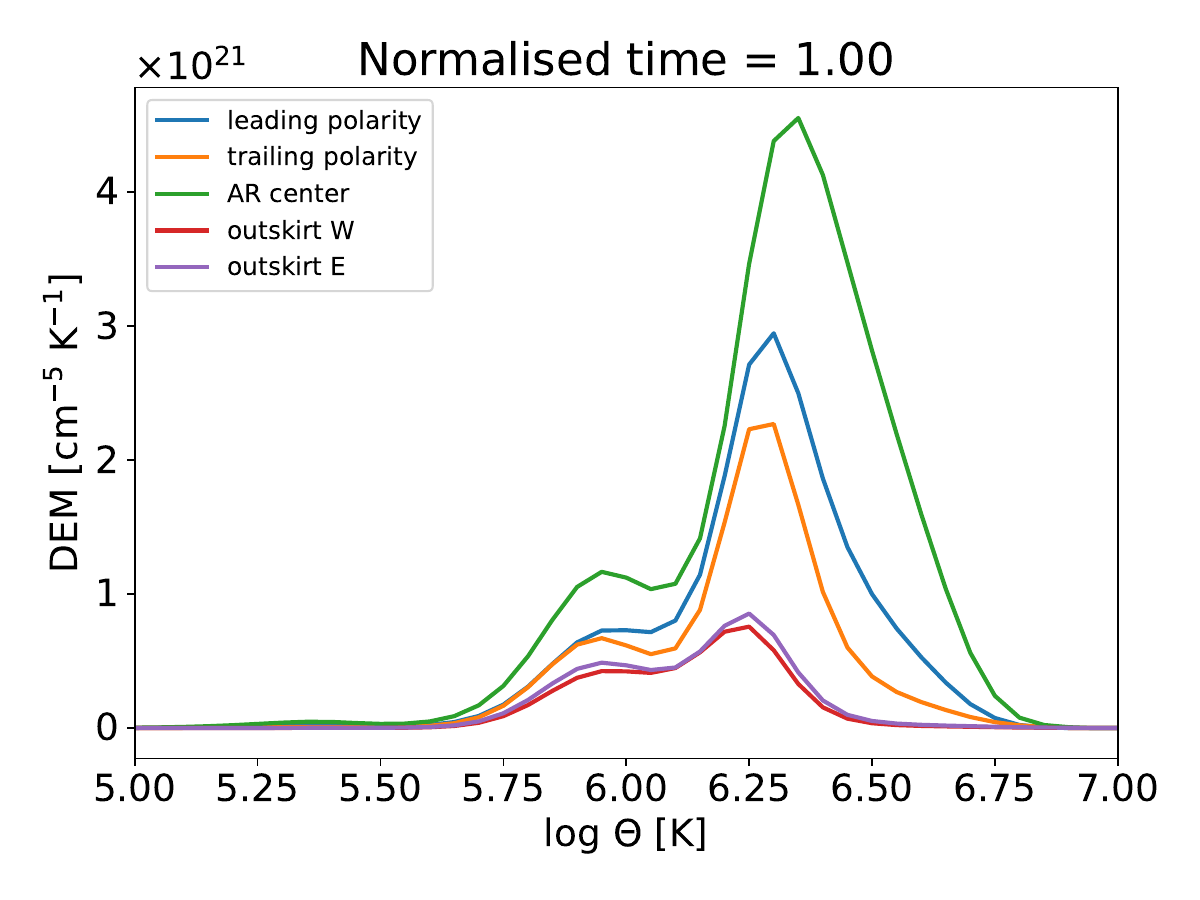}
    \caption{Derived quantities at normalised time $T=1.00$.}
\end{figure}

\begin{figure*}[!ht]
    \includegraphics[width=0.33\textwidth]{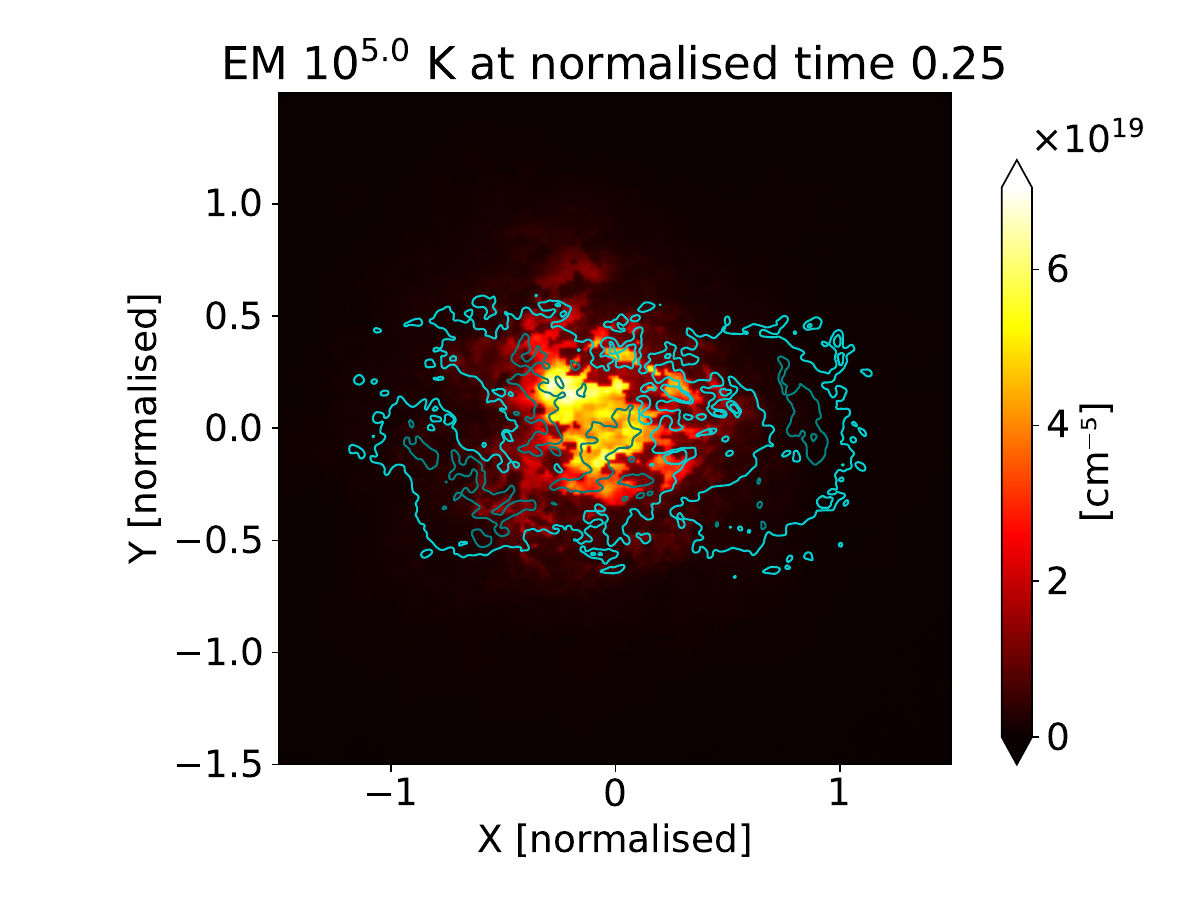} \includegraphics[width=0.33\textwidth]{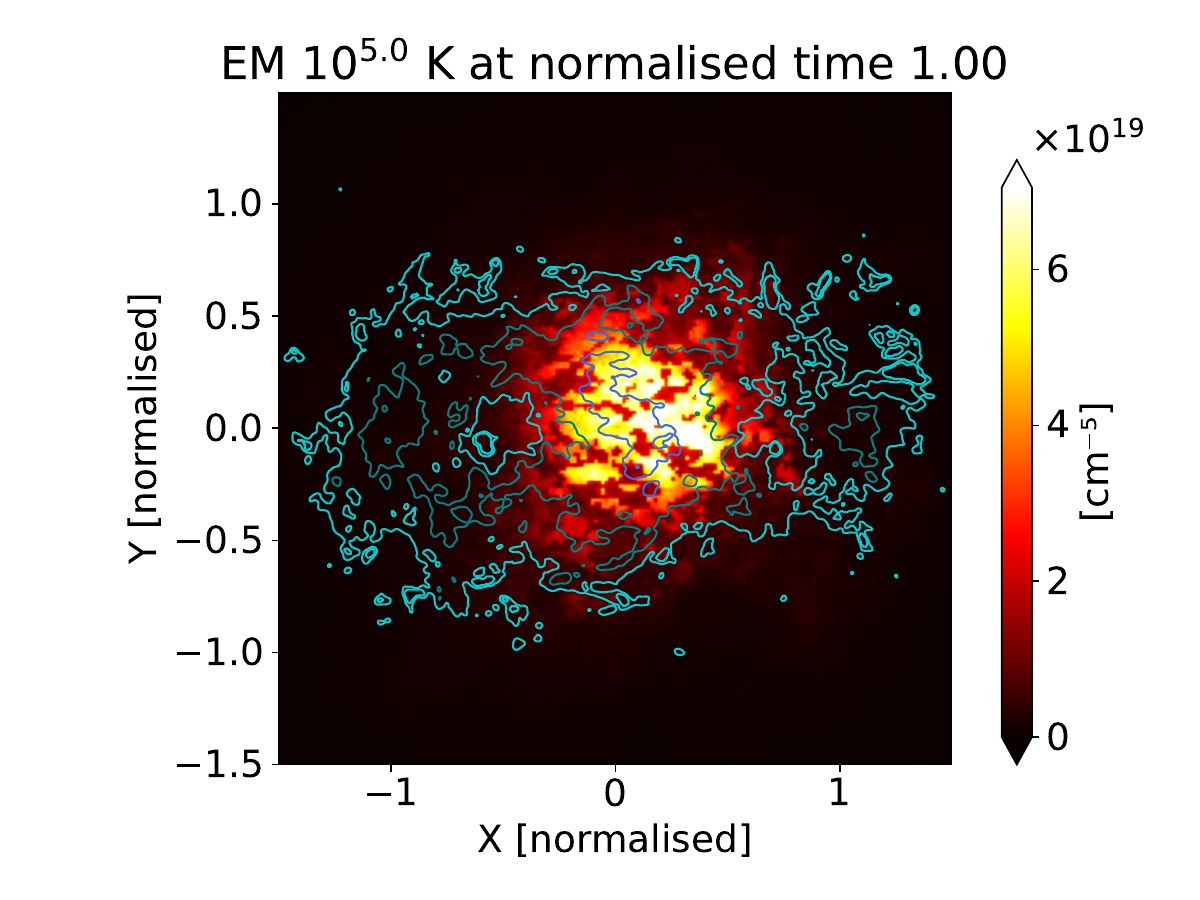} \\
    \includegraphics[width=0.33\textwidth]{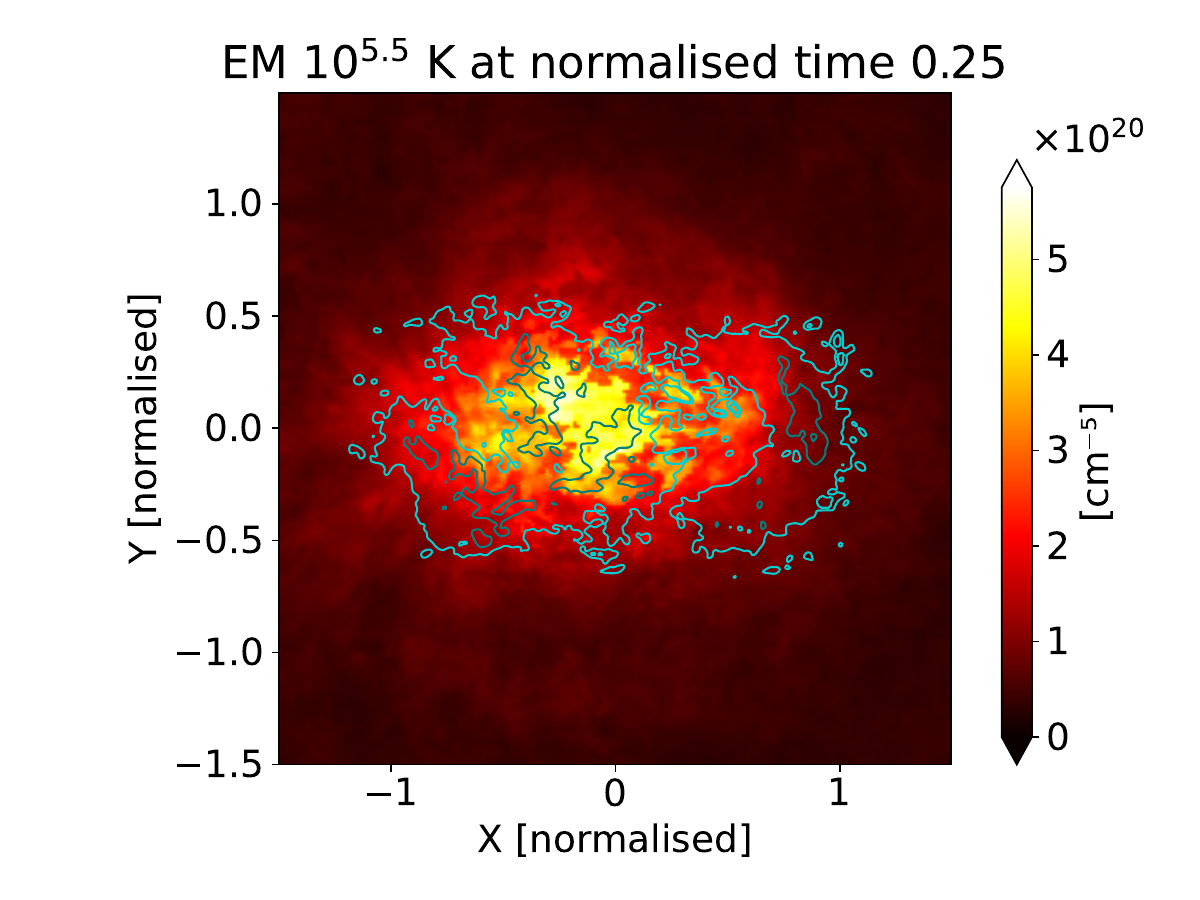} \includegraphics[width=0.33\textwidth]{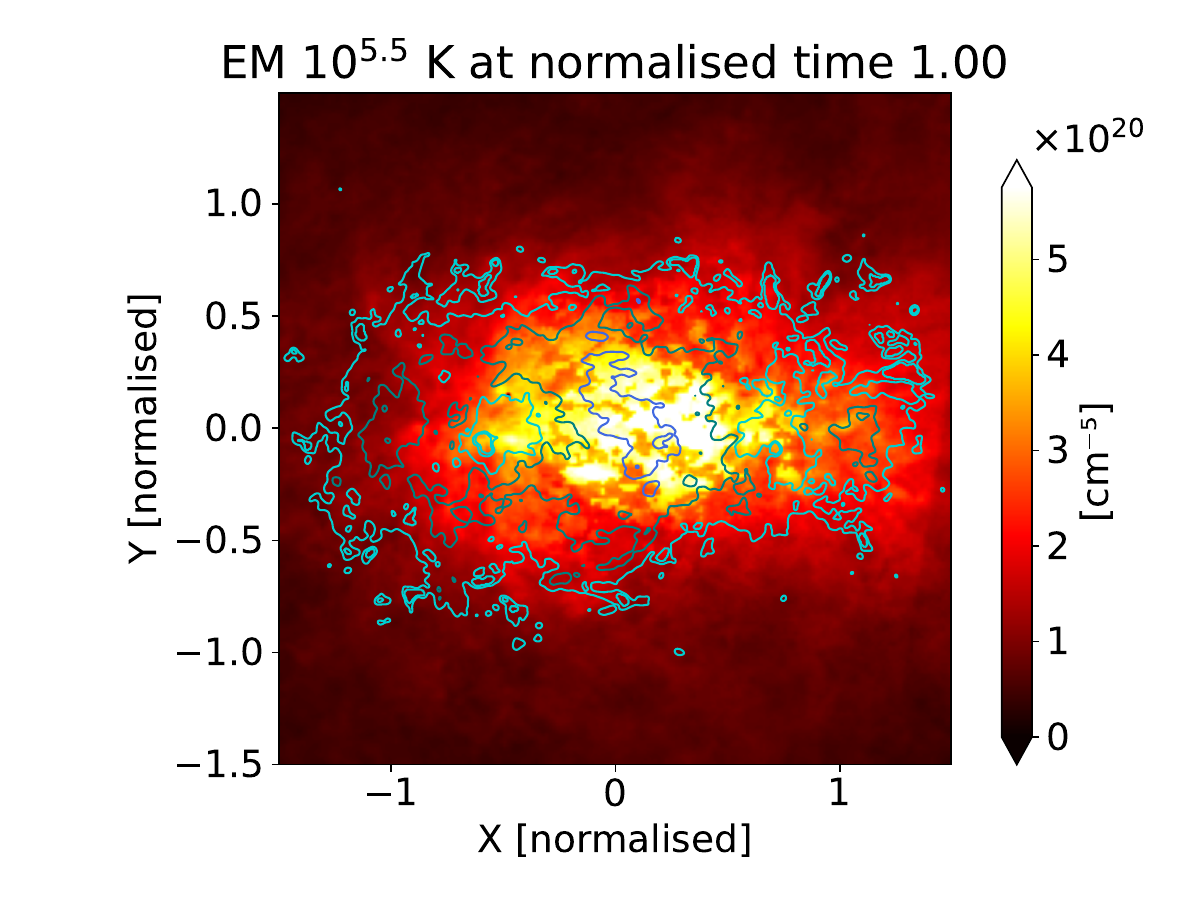} \\
    \includegraphics[width=0.33\textwidth]{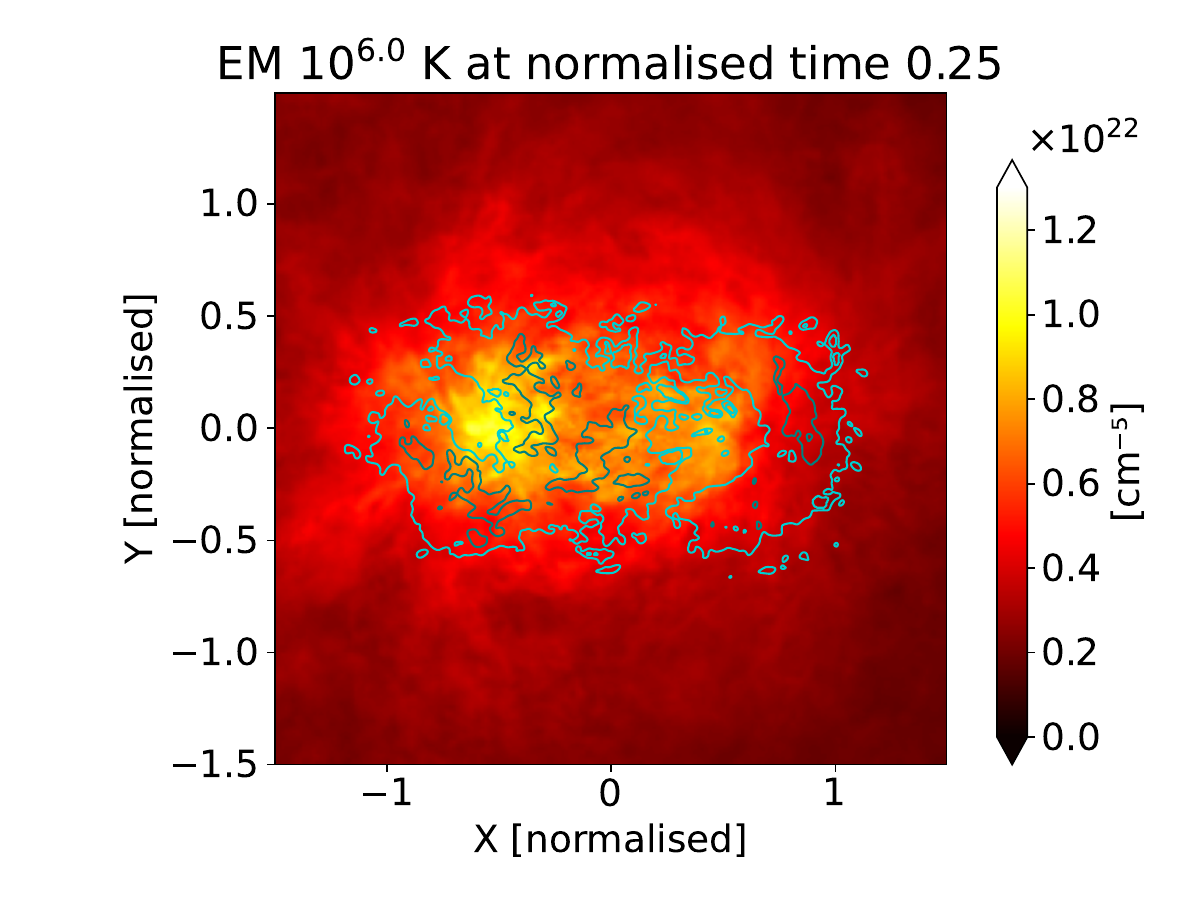} \includegraphics[width=0.33\textwidth]{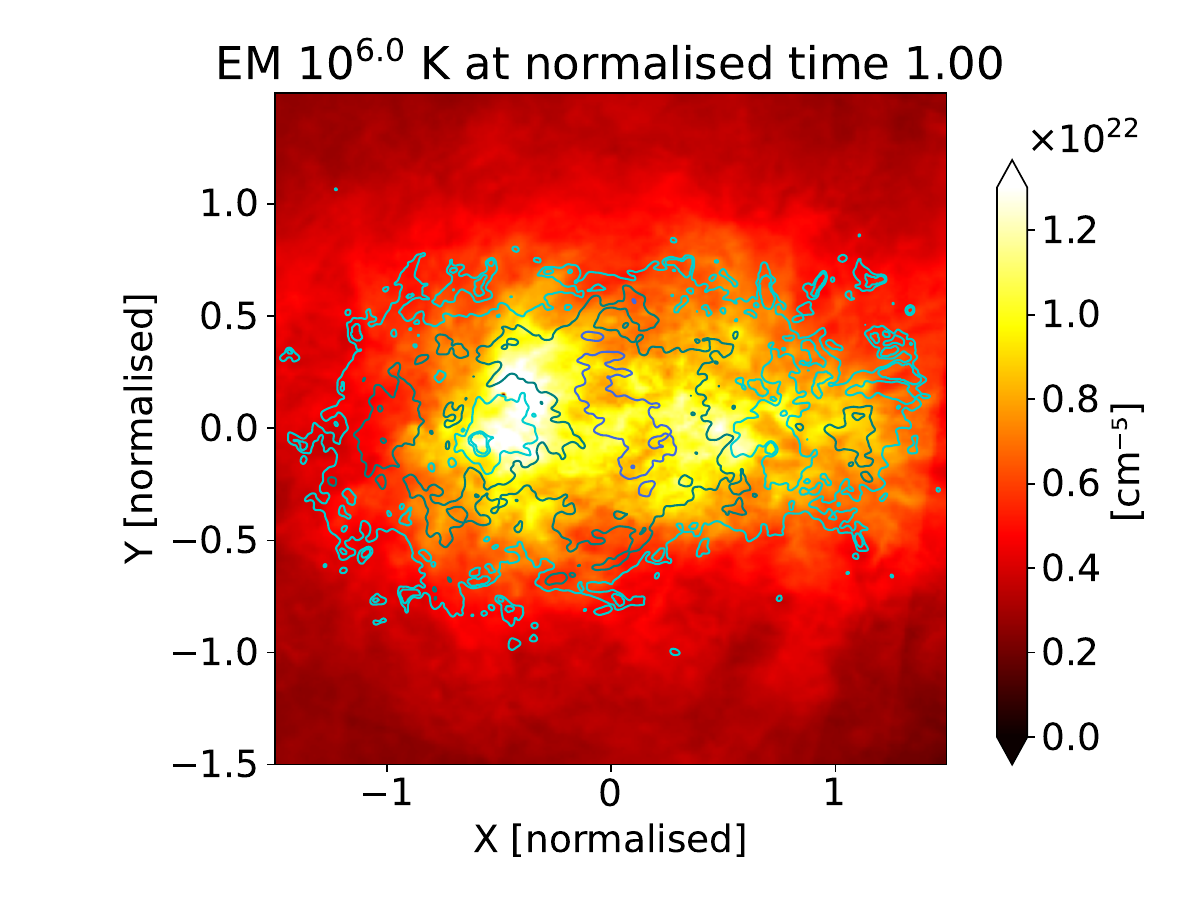}  \\
    \includegraphics[width=0.33\textwidth]{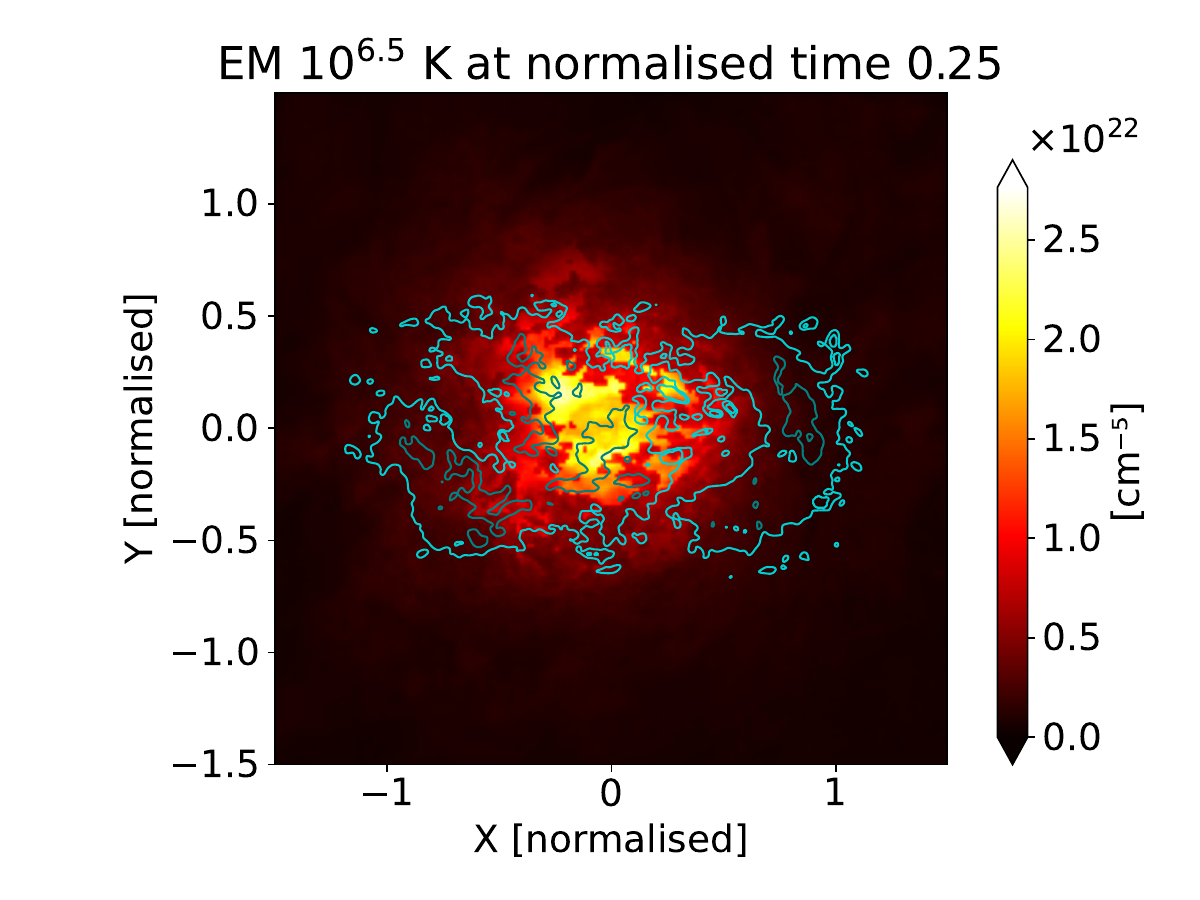} \includegraphics[width=0.33\textwidth]{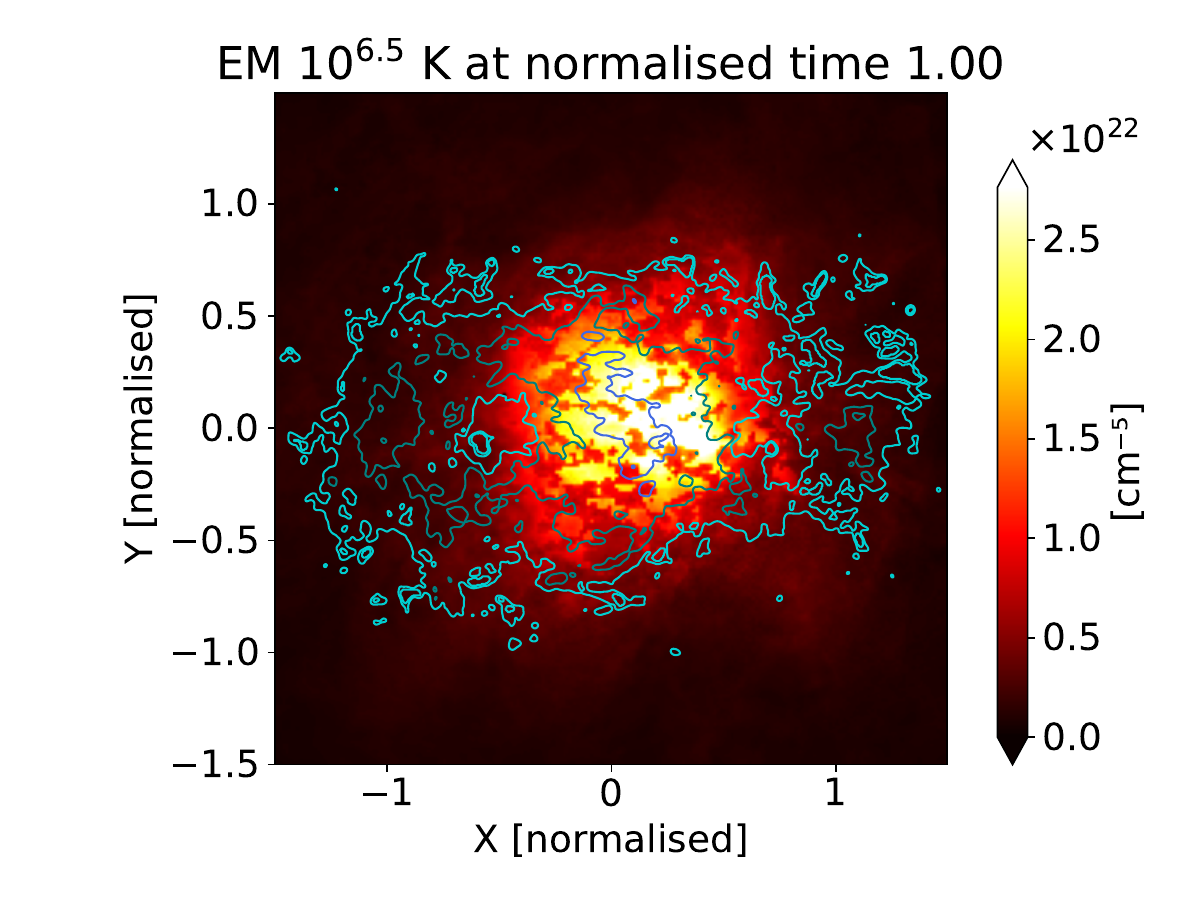} 
    \caption{Maps of inverted emission measure at $10^{5}$, $10^{5.5}$, $10^{6}$, and $10^{6.5}$~K for normalised time $T=0.25$ (left column) and $T=1.00$ (right column). Contours of the vertically integrated electric current at 10, 20, and 30~kA/m are overplotted for reference.}
    \label{fig:EM}
\end{figure*}

\end{appendix}

\end{document}